\RequirePackage{fix-cm}
\documentclass[aos,preprint]{imsart}
\usepackage{imsart}
\makeatletter
\let\journal@name\@empty
\makeatother
\RequirePackage{amsthm,amsmath,amsfonts,amssymb,mathtools,bm}
\RequirePackage[numbers,sort&compress]{natbib}
\RequirePackage[T1]{fontenc}
\RequirePackage{xcolor}
\RequirePackage[colorlinks,citecolor=blue,urlcolor=blue,hypertexnames=false]{hyperref}
\hypersetup{pdftitle={Cramer-type Gaussian and bootstrap approximations for maxima of self-normalized sums}}

\startlocaldefs

\theoremstyle{plain}
\newtheorem{theorem}{Theorem}[section]
\newtheorem{lemma}[theorem]{Lemma}
\newtheorem{corollary}[theorem]{Corollary}
\newtheorem{proposition}[theorem]{Proposition}
\theoremstyle{definition}
\newtheorem{example}{Example}[section]
\theoremstyle{definition}
\newtheorem{remark}{Remark}[section]

\numberwithin{equation}{section}
\newcommand{\E}{\mathbb E}
\newcommand{\Pp}{\mathbb P}
\newcommand{\cstar}{\mathbb P^*}
\newcommand{\R}{\mathbb R}
\newcommand{\norm}[1]{\lVert#1\rVert}
\newcommand{\bPhi}{\overline\Phi}
\DeclareMathOperator{\corr}{corr}
\DeclareMathOperator{\Cov}{Cov}

\newcommand{\1}{\mathbf 1}
\DeclareMathOperator{\Var}{Var}
\endlocaldefs

\DeclareFontShape{T1}{ptm}{m}{scit}{<->ssub*ptm/m/it}{}

\begin{document}
\begin{frontmatter}

\title{Cram\'er-type Gaussian and bootstrap approximations for maxima of self-normalized sums}

\runtitle{Cram\'er-type approximation for self-normalized maxima}
\ifcsname lx@add@author\endcsname
\makeatletter
\lx@add@author{Wenrui Wu}
\lx@add@affiliation{School of Mathematical Sciences, Peking University}
\lx@add@email{wenruiwu@stu.pku.edu.cn}
\lx@add@author{Xu Guo}
\lx@add@affiliation{School of Statistics, Beijing Normal University}
\lx@add@email{xustat12@bnu.edu.cn}
\lx@add@author{Wen-xin Zhou}
\lx@add@affiliation{Institute of Statistical Interdisciplinary Research, Southwestern University of Finance and Economics}
\lx@add@email{wxzhou.acad@gmail.com}
\makeatother
\else
\pdfsubject{Preprint with supplementary material}
\runauthor{W. Wu, X. Guo and W.-X. Zhou}
\begin{aug}
\author[A]{\fnms{Wenrui}~\snm{Wu}\ead[label=e1]{wenruiwu@stu.pku.edu.cn}}
\author[B]{\fnms{Xu}~\snm{Guo}\ead[label=e2]{xustat12@bnu.edu.cn}}
\author[C]{\fnms{Wen-xin}~\snm{Zhou}\ead[label=e3]{wxzhou.acad@gmail.com}}
\address[A]{School of Mathematical Sciences,
Peking University\printead[presep={,\ }]{e1}}
\address[B]{School of Statistics,
Beijing Normal University\printead[presep={,\ }]{e2}}
\address[C]{Institute of Statistical Interdisciplinary Research, Southwestern University of Finance and Economics\printead[presep={,\ }]{e3}}
\end{aug}
\fi

\begin{abstract}
We establish Cram\'er-type Gaussian and multiplier bootstrap approximations for maxima of self-normalized sums under finite $r$th moment conditions, $2<r\le3$. Let $X_1,\ldots,X_n$ be independent centered random vectors in $\R^p$, possibly with different distributions. Write
\[
 M_n=\max_{1\le j\le p}
 \frac{|\sum_{i=1}^n X_{ij}|}{(\sum_{i=1}^n X_{ij}^2)^{1/2}},
 \qquad q_n(x)=\Pp(\norm{Z^{R_n}}_\infty>x),
\]
where $Z^{R_n}\sim N(0,R_n)$ and $R_n=\corr(\sum_{i=1}^n X_i)$. We derive a polynomial bound on the relative error in approximating $\Pp(M_n>x)$ by $q_n(x)$, allowing the average maximal $r$th moment to diverge. The matrix $R_n$ may be dense and singular, provided its absolute pairwise correlations are uniformly bounded away from one. Suppose, for instance, that the standardized observations have uniformly bounded marginal third absolute moments and the average maximal third moment is $O\{\log^{3/2}(ep)\}$. If $\log p=o(n^{1/10})$, both approximations to $\Pp(M_n>x)$ have vanishing relative error uniformly for $0\le x=o(n^{1/6})$, with convergence in probability for the bootstrap. We also study estimation of $q_n$ in relative error uniformly over all $x\ge0$. The multiplier bootstrap attains the minimax rate in probability over a class of distributions with unit marginal variances, the above correlation restriction and a prescribed bound on the maximal $r$th moment. If the average maximal moment grows too rapidly, the bootstrap can fail
at a threshold where the Gaussian approximation remains valid. Under the third moment and dimension conditions above, the bootstrap test has null rejection probability $\alpha_n\{1+o(1)\}$ for $\alpha_n=n^{-a}$ with any fixed $a>0$ and arbitrary $R_n$. We apply these results to minimax detection of one-sparse signals in a heavy-tailed model and to bootstrap inference for maxima of Studentized two-sample $U$-statistics, including Welch's $t$-statistics.
\end{abstract}
\ifcsname lx@add@keywords\endcsname
\makeatletter
\lx@add@classification[scheme=MSC2020]{Primary 62E20, 62F40, secondary 60F10}
\lx@add@keywords{Cram\'er-type moderate deviations, Gaussian approximation, multiplier bootstrap, self-normalized sums}
\makeatother
\else
\fi
\end{frontmatter}

\section{Introduction}\label{sec:introduction}
Let $X_i=(X_{i1},\ldots,X_{ip})^\top$, $i=1,\ldots,n$, be independent zero-mean random vectors, where the dimension $p=p_n$ may be much larger than the sample size $n$. Assume $0<n^{-1}\sum_{i=1}^n\E X_{ij}^2<\infty$ for each $j$.
For $1\le j\le p$, define the standardized and self-normalized sums
\begin{equation}\label{eq:intro-statistic}
 W_{n,j}=\frac{\sum_{i=1}^n X_{ij}}
              {\bigl(\sum_{i=1}^n \E X_{ij}^2\bigr)^{1/2}},
 \qquad
 T_{n,j}=\frac{\sum_{i=1}^n X_{ij}}
              {\bigl(\sum_{i=1}^n X_{ij}^2\bigr)^{1/2}}.
\end{equation}
Write $W_n=(W_{n,1},\ldots,W_{n,p})^\top$ and let
$Z^{R_n}\sim N(0,R_n)$, where
$R_n=\corr\bigl(\sum_{i=1}^n X_i\bigr)$.
Let $M_n=\max_{1\le j\le p}|T_{n,j}|$. We are interested in
approximating $\Pp(M_n>x)$ by $q_n(x)=\Pp\bigl(\norm{Z^{R_n}}_\infty>x\bigr)$
with vanishing relative error.

A basic problem in high-dimensional statistics is to approximate the
distribution of $\norm{W_n}_\infty=\max_{1\le j\le p}|W_{n,j}|$ by that
of $\norm{Z^{R_n}}_\infty$. Chernozhukov,
Chetverikov and Kato~\cite{cck2013} obtained Berry--Esseen bounds
with logarithmic dependence on $p$ and established the validity of the
Gaussian multiplier bootstrap. Subsequent work extended these
results to hyperrectangles~\cite{cck2017} and sharpened the Gaussian
and bootstrap approximations~\cite{dengzhang2020,koike2021dimension,lopeslinmueller2020}.
For instance, if $X_{ij}$'s are uniformly subexponential and
$\min_{j\le p}n^{-1}\sum_{i=1}^n\E X_{ij}^2$ is bounded away from zero,
Chernozhukov et al.~\cite{cckk2022} showed that
\begin{equation}\label{eq:intro-be}
 \sup_{x\ge0}\Bigl|\Pp\bigl(\norm{W_n}_\infty>x\bigr)
                   -\Pp\bigl(\norm{Z^{R_n}}_\infty>x\bigr)\Bigr|
 \le C\biggl\{\frac{\log^5(pn)}{n}\biggr\}^{1/4}.
\end{equation}
Faster rates are available under suitable moment and nondegeneracy
conditions~\cite{fangkoike2021stein,lopes2022implicit,cckoike2023,bong2026dual}.
For maxima of self-normalized sums, Chang et al.~\cite{chang2025self}
obtained a Berry--Esseen bound under polynomial moment conditions.
Applications of high-dimensional Gaussian and bootstrap approximations
include tests of mean vectors~\cite{changzhengzhouzhou2017,xueyao2020}
and moment inequalities~\cite{cck2019moment}, simultaneous inference for
regression coefficients~\cite{zhangzhang2014,vandegeer2014,javanmardmontanari2014,zhangcheng2017,dezeurebuhlmannzhang2017} and nonparametric confidence bands~\cite{cck2014bands,cck2016suprema}. See~\cite{cckk2023review} for a review.

However, Berry--Esseen-type bounds can be too coarse to control the
relative error in approximating small tail probabilities.
Consider, for example, $R_n=I_p$ and $p=n$. At $x_p=2\sqrt{\log p}$,
Mills' ratio gives
\begin{equation}\label{eq:intro-normal-tail}
 \Pp\bigl(\norm{Z^{I_p}}_\infty>x_p\bigr)
 =1-\bigl\{1-2\bPhi(x_p)\bigr\}^p
 \sim 2p\bPhi(x_p)
 \sim \frac{1}{p\sqrt{2\pi\log p}},
\end{equation}
where $\bPhi=1-\Phi$ and $\Phi$ is the standard normal distribution
function. Although the right-hand side of \eqref{eq:intro-be}
tends to zero, it exceeds the Gaussian tail probability in
\eqref{eq:intro-normal-tail} by a factor of order $p^{3/4}(\log p)^{7/4}$.
Thus \eqref{eq:intro-be} leaves open whether the ratio of the two
tail probabilities at $x_p$ tends to one.

To see the statistical implications, consider a test based on $\norm{W_n}_\infty$.
When the right-hand side of \eqref{eq:intro-be} tends to zero, the bound justifies the use of a Gaussian critical value at any fixed significance level. If the nominal level is $\alpha_n=o\{n^{-1/4}\log^{5/4}(pn)\}$, however, \eqref{eq:intro-be} alone cannot guarantee a vanishing relative size error. A Cram\'er-type approximation at the corresponding Gaussian quantile ensures that the null rejection probability is $\alpha_n\{1+o(1)\}$. Such relative tail accuracy is important in large-scale $t$-testing~\cite{fanhallyao2007,liushao2014} and in the choice of the penalty level for the square-root
lasso~\cite{bcw2011,bcw2014}.

In one dimension, Cram\'er-type moderate deviation theorems give
relative error bounds for tail probabilities.
For standardized sums, the classical results of Cram\'er~\cite{cramer1938}
and Petrov~\cite{petrov1965} require exponential moments. When the
variances are unknown, it is natural to use the self-normalized sums in \eqref{eq:intro-statistic}. A further
advantage of self-normalization is that Cram\'er-type moderate
deviations hold under finite low-order moment
conditions~\cite{shao1997,shao1999,delapena2009}.
For i.i.d.\ univariate observations with $\E X_1=0$,
$\E X_1^2>0$ and $\E|X_1|^r<\infty$, $2<r\le3$, the general result of Jing, Shao
and Wang~\cite{jsw2003} gives
$\Pp(T_{n,1}>x)/\bPhi(x)\to1$ uniformly for $0\le x=o(n^{1/2-1/r})$.
Further developments include refined tail expansions~\cite{robinsonwang2005,wang2005limit,wang2011refined},
extensions to dependent observations~\cite{chenshaowuxu2016,gaoshaoshi2022}
and results for Studentized $U$-statistics~\cite{laishaowang2011,shaozhou2016,changshaozhou2016}. In the high-dimensional setting, Cram\'er-type approximations for
$M_n$ have become available only recently. To the best of our
knowledge, Qiu, Chen and Shao~\cite{qiu2025self}
were the first to obtain such results for dependent coordinates.
Suppose that $X_i$'s are identically distributed with uniformly bounded
standardized $r$th absolute moments, $2<r\le3$. Under additional
conditions on $R_n$, their Theorem~2.3 gives
\begin{equation}\label{eq:intro-qcs}
 \frac{\Pp(M_n>x)}{\Pp\bigl(\norm{Z^{I_p}}_\infty>x\bigr)}
 \longrightarrow 1
 \qquad\text{uniformly in $p\ge1$ for $x\to\infty$, $x=o(n^{1/2-1/r})$.}
\end{equation}
Their assumptions include bounds on sums of absolute correlations,
eigenvalue bounds on principal submatrices and diagonal dominance of their inverses.
In view of the conjecture in~\cite[Remark~2.4]{qiu2025self}, it is
natural to ask whether one can relax these structural assumptions
by retaining $R_n$ in the Gaussian approximation.

For ordinary sums, relative Gaussian approximations are available
under exponential moment conditions~\cite{kuchibhotla2021high} or
log-concavity~\cite{fangkoike2024logconcave}. Zhang and Lu~\cite{zhanglu2024startrek} established relative size accuracy for Gaussian multiplier tests under subexponential tails. For related work on bootstrap expansions, see~\cite{hall1992bootstrap,koike2026expansion,feng2026kth}.
Wu et al.~\cite{wu2026cramer} extended Cram\'er-type approximations to high-dimensional $U$-statistics. For self-normalized sums,
their Gaussian approximation covers the full classical moderate
deviation range for $p\le n^\kappa$ with admissible exponents
$\kappa < 1/10$. Their use of jackknife estimates of the reference correlation matrix is confined to bounded Wilcoxon kernels. In concurrent work, Chernozhukov and Chetverikov~\cite{cc2026rectangles}
derived relative Gaussian and multiplier bootstrap bounds
for high-dimensional rectangles. Under a one-sided correlation
gap and uniformly bounded marginal $r$th moments, their Gaussian
approximation for self-normalized maxima covers the full classical
range uniformly in $p$, with a logarithmic error bound.
Under a two-sided gap, they obtained a polynomial bound at
$x^2\asymp\log p\gtrsim\log n$. As the average maximal $r$th
moment grows, this bound vanishes over a narrower range.
For prescribed rectangles, their bootstrap results assume
bounded coordinates, uniformly sub-Weibull marginal tails with
shape parameter $\gamma\ge1$, or a uniformly bounded average
maximal moment of order $q>2$.

In this paper, we establish Cram\'er-type Gaussian and multiplier
bootstrap approximations for $M_n$ under finite $r$th moment
assumptions, $2<r\le3$. $X_i$'s need not be identically
distributed. We allow the average maximal $r$th moment to diverge
and derive a polynomial bound on the relative error of the Gaussian
approximation over the full classical moderate deviation range.
Since $R_n$ is generally unknown, we also study the optimal rate
for estimating $q_n$ in relative error uniformly over $x\ge0$. Let $M_n^*=\max_{j\le p}|T_{n,j}^*|$
denote the bootstrap statistic, where $T_{n,j}^*$ is defined in
\eqref{eq:boot-centered}, and let $\cstar$ denote probability
conditional on the data. Under the conditions of
Theorems~\ref{thm:gaussian} and~\ref{thm:bootstrap}, we show that,
for any $u_n=o(n^{1/2-1/r})$,
\begin{equation}\label{eq:intro-ratios}
 \sup_{0\le x\le u_n}
 \biggl|\frac{\Pp(M_n>x)}{q_n(x)}-1\biggr|\longrightarrow0,
 \qquad
 \sup_{x\ge0}
 \biggl|\frac{\cstar(M_n^*>x)}{q_n(x)}-1\biggr|
 \xrightarrow{\Pp}0.
\end{equation}
Thus, the bootstrap estimates $q_n(x)$ uniformly over all $x\ge0$
and approximates $\Pp(M_n>x)$ in relative error uniformly over
$0\le x\le u_n$.

Our main contributions are threefold. First, we derive
non-asymptotic relative error bounds that separate the effect
of dimension from that of the moderate deviation threshold.
Suppose, for instance, that $r=3$, the standardized marginal third
absolute moments are uniformly bounded and the absolute pairwise
correlations in $R_n$ are bounded away from one. If the average
maximal third moment is $O\bigl(\log^{3/2}(ep)\bigr)$, both the
Gaussian and the multiplier bootstrap approximations to
$\Pp(M_n>x)$ retain the optimal range $x=o(n^{1/6})$ when
$\log p=o(n^{1/10})$. Second, the multiplier bootstrap attains the minimax rate for
estimating $q_n$ in uniform relative error over the class in
Proposition~\ref{prop:minimax}. Compared with estimation at the single threshold \(x=\sqrt{2\log p}\), uniform estimation over all \(x\ge0\) incurs an additional factor of order \((\log\log p)^{1-2/r}\) in the minimax relative error rate, provided both rates tend to zero as \(p\to\infty\). Third, we study the calibration of bootstrap tests at
vanishing significance levels. Under the moment and dimension
conditions stated above for $r=3$, Theorem~\ref{thm:calibration}(i)
establishes relative size accuracy for arbitrary $R_n$ at nominal levels
$\alpha_n=n^{-a}$ with any fixed $a>0$. For $a\ge1/4$, a
Berry--Esseen bound of the form \eqref{eq:intro-be} cannot yield
this conclusion. If the absolute pairwise correlations are also
bounded away from one, Theorem~\ref{thm:calibration}(ii) extends
the result to levels satisfying $\log(1/\alpha_n)=o(n^{1/3})$. Our approximations require no exponential moments and impose no sparsity or eigenvalue conditions on $R_n$. Two examples illustrate the role of the correlation and moment conditions in \eqref{eq:intro-ratios}.
The Gaussian approximation can fail within the classical range when pairwise correlations approach one, even if the average maximal moment is bounded (Example~\ref{ex:vanishing-correlation-gap}). If the average maximal moment grows too rapidly, the bootstrap can fail at a threshold where the Gaussian approximation remains valid (Proposition~\ref{ex:bootstrap-envelope-failure}).

Our proof of the Gaussian approximation draws on two lines of work.
The classical Berry--Esseen bound follows from Esseen's smoothing
inequality~\cite{esseen1945}. In high dimensions, Lindeberg interpolation and Gaussian anti-concentration inequalities play a central role~\cite{chatterjee2006,cck2015comparison,cck2017,cckk2022}.
For self-normalized moderate deviations, the conjugate distribution
method~\cite{jsw2003,shaozhou2016} uses exponential tilting to reduce
the evaluation of a small tail probability to a normal approximation under the tilted distribution. To prove the first assertion in \eqref{eq:intro-ratios}, we combine
Lindeberg interpolation with exponential tilting for thresholds up
to order $\sqrt{\log(enp)}$. To control the contribution of large
observations, we use the fact that, on $\{M_n>x\}$, deleting any
$k<x^2$ observations leaves a self-normalized maximum exceeding
$\sqrt{x^2-k}$. For larger $x$, the sum of the pairwise
exceedance probabilities is negligible relative to $q_n(x)$. The desired approximation then follows from Bonferroni's inequalities and the univariate moderate deviation theorem of Jing et al.~\cite{jsw2003}.  By conditional Gaussianity, the second assertion in \eqref{eq:intro-ratios} reduces to bounding the effect of replacing the population correlation matrix by its sample counterpart.
A key difficulty is to obtain a relative error bound that does
not deteriorate as $x$ increases. To this end, we establish a
relative comparison inequality for Gaussian maxima
(see Lemma~\ref{s3-lem:global-gaussian} in the Supplementary Material).
The bound holds uniformly over $x\ge0$, and its logarithmic dependence on $p$ is sharp even for equicorrelated Gaussian vectors.

To illustrate the scope of our results, we apply our theory
to sparse signal detection and two-sample inference. In the first
application, we study a bootstrap test for a high-dimensional mean
vector against sparse alternatives~\cite{donohojin2004,halljin2008,halljin2010,delaiglehalljin2011}. For the heavy-tailed model in Example~\ref{ex:sparse-minimax}, the test attains the one-sparse minimax separation boundary $\{2\log(p/\alpha_n)/n\}^{1/2}$ on the standardized scale as $\alpha_n\to0$. We also derive the detection boundary of the maximum test for several weak signals under dependent noise. In the second application, we develop a jackknife multiplier
bootstrap for maxima of Studentized two-sample $U$-statistics
with possibly unbounded kernels, building on
\cite{chen2018ustat,chenkato2019incomplete,chenkato2020jackknife,changshaozhou2016,wu2026cramer}.
For the linear kernel $h(x,y)=x-y$, the procedure reduces to a test
based on the maximum of the absolute Welch $t$-statistics. We extend
the univariate moderate deviation results of~\cite{cao2007twosample,changshaozhou2016}
to this maximum and derive a finite-sample power bound. For
comparable sample sizes, we also establish relative size accuracy
at vanishing significance levels.

The remainder of this paper is organized as follows. Section~\ref{sec:gaussian} presents the Gaussian approximation.
Section~\ref{sec:bootstrap} studies the accuracy of the multiplier
bootstrap and its critical values. Sections~\ref{sec:sparse-detection}
and~\ref{sec:u-statistics} treat sparse signal detection and
two-sample inference. Section~\ref{sec:discussion} summarizes
our findings. Proofs are deferred to the supplement~\cite{wu2026supp}.

\noindent
\textit{Notation.}
Let $\Phi$ be the standard normal distribution function and
$\bPhi=1-\Phi$. For a positive semidefinite matrix $\Sigma$,
write $Z^\Sigma\sim N(0,\Sigma)$. We use $\cstar$ for probability
conditional on the data. Let $I_d$ be the $d\times d$ identity
matrix and $\mathbf1_d$ the vector of ones in $\R^d$.
Write $\norm{v}_\infty=\max_j|v_j|$ and
$\norm{A}_{\max}=\max_{j,k}|A_{jk}|$. For a random vector $U$,
$\corr(U)$ denotes its correlation matrix. For a covariance
matrix $A$ with positive diagonal, set
$\corr(A)_{jk}=A_{jk}/\sqrt{A_{jj}A_{kk}}$.
We set $0/0=0$ and $a/0=\operatorname{sign}(a)\infty$ for $a\ne0$.
Conditions on pairs of distinct coordinates are vacuous for $p=1$. Unless otherwise stated, $n\to\infty$ with $p=p_n$.
For positive sequences $a_n,b_n$, we write $a_n=O(b_n)$ if
$a_n/b_n$ is bounded, $a_n=o(b_n)$ if $a_n/b_n\to0$, and
$a_n\sim b_n$ if $a_n/b_n\to1$. We write $a_n\asymp b_n$ if
both $a_n/b_n$ and $b_n/a_n$ are bounded.
For random variables $U_n$, we write $U_n=O_{\Pp}(a_n)$ if
$U_n/a_n$ is bounded in probability and $U_n=o_{\Pp}(a_n)$
if $U_n/a_n\xrightarrow{\Pp}0$.
The positive constants $c,C$ may vary from line to line and
do not depend on $n$ or $p$.

\section{Cram\'er-type Gaussian approximation}\label{sec:gaussian}

\subsection{Setting and assumptions}
Let $X_1,\ldots,X_n$ be independent, centered random vectors in $\R^p$, where $p=p_n$ may grow with $n$. For $1\le j\le p$, set
\begin{equation}
\label{eq:standardization}
 \sigma_j^2=\frac1n\sum_{i=1}^n\E X_{ij}^2>0,
 \qquad Y_{ij}=X_{ij}/\sigma_j,
 \qquad Y_i=(Y_{i1},\ldots,Y_{ip})^\top.
\end{equation}
Recall that the self-normalized sums and their maximum in absolute
value are given by
\[
 T_{n,j}=\frac{\sum_{i=1}^n X_{ij}}{\bigl(\sum_{i=1}^n X_{ij}^2\bigr)^{1/2}},
 \qquad M_n=\max_{1\le j\le p}|T_{n,j}|.
\]
We study the relative error in approximating $\Pp(M_n>x)$ by the Gaussian tail $q_n(x)$, where
\begin{equation*}
 \begin{gathered}
  q_n(x)=\Pp\bigl(\norm{Z^{R_n}}_\infty>x\bigr) ~~\mbox{ and }~~
  R_n=\frac1n\sum_{i=1}^n\E(Y_iY_i^\top)
  =\corr\!\Big(\sum_{i=1}^nX_i\Big).
 \end{gathered}
\end{equation*}
For fixed $2<r\le3$, $K<\infty$ and $0\le\rho_0<1$, we introduce
the following conditions, which will be used in
Sections~\ref{sec:gaussian} and~\ref{sec:bootstrap}:
\begin{align}
 \max_{1\le i\le n}\max_{1\le j\le p}\E|Y_{ij}|^r
     &\le K,\tag{M.1}\label{ass:marginal}\\
 \frac1n\sum_{i=1}^n\E\norm{Y_i}_\infty^r
     &\le B_n^r,\qquad B_n\ge1,\tag{M.2}\label{ass:envelope}\\
 \max_{1\le j<k\le p}|(R_n)_{jk}|
     &\le\rho_0.\tag{C.1}\label{ass:absgap}
\end{align}
Condition~\eqref{ass:marginal} controls the marginal moments uniformly,
while \eqref{ass:envelope} bounds the average maximal $r$th moment by $B_n^r$,
which may diverge with $n$ and $p$. Condition~\eqref{ass:absgap}
bounds the absolute pairwise correlations in $R_n$ away from one.
We impose no further structural restrictions on $R_n$, which may be both dense and singular.

For simplicity, write $\ell_p=\log(ep)$ and $L_{n,p}=\log(enp)$, and set
\begin{equation*}
 D_{n,r}=\frac{B_n^r\ell_p^{r-1}L_{n,p}^{r/2}}{n^{(r-2)/2}},
 \qquad H_{n,r}(u)=\frac{(1+u)^r}{n^{(r-2)/2}},\quad u\ge0.
\end{equation*}

\subsection{Relative error bound and moderate deviation range}
The following theorem gives a non-asymptotic relative error bound
that separates the effects of the dimension and the maximal moment
from that of the deviation threshold.

\begin{theorem}
\label{thm:gaussian}
Assume \eqref{ass:marginal}, \eqref{ass:envelope}, and
\eqref{ass:absgap}. There are constants $c,C>0$ and $n_0$, depending
only on $r,K,\rho_0$, such that, whenever $n\ge n_0$, $u\ge0$,
$D_{n,r}\le c$ and $H_{n,r}(u)\le c$,
\begin{equation}
\label{eq:mainbound}
 \sup_{0\le x\le u}
 \biggl|\frac{\Pp(M_n>x)}{q_n(x)}-1\biggr|
 \le C\bigl\{D_{n,r}^{1/(r+1)}
              +H_{n,r}(u)+n^{-2}\bigr\}.
\end{equation}
Consequently, if $D_{n,r}\to0$ and
$u_n=o(n^{1/2-1/r})$, then
\begin{equation}
\label{eq:gaussian-ratio-limit}
 \sup_{0\le x\le u_n}
 \biggl|\frac{\Pp(M_n>x)}{q_n(x)}-1\biggr|\longrightarrow0.
\end{equation}
For fixed $r,K,\rho_0$, \eqref{eq:mainbound} holds uniformly over all arrays satisfying the stated assumptions.
\end{theorem}

\begin{remark}
The proof of Theorem~\ref{thm:gaussian} relies on three main ideas.
First, we consider bounded rows and fixed denominators. We apply
Lindeberg interpolation to a smooth approximation of the maximum.
Each centered row is replaced in turn by a centered Gaussian
vector with the same covariance matrix.
Second, for $x\le C\sqrt{L_{n,p}}$, we condition on the large
rows and apply the preceding approximation to the remaining sums.
We use exponential tilting to control fluctuations of the random
denominators on the tail event.
The probability of truncation may far exceed $q_n(x)$. To control
its contribution to the tail probability, we exploit the fact
that, on $\{M_n>x\}$, deleting any $k<x^2$ rows leaves a
self-normalized maximum exceeding $\sqrt{x^2-k}$.
This observation enables us to bound the truncation error by
$Cq_n(x)D_{n,r}^{1/(r+1)}$.
Finally, for larger $x$, we apply the univariate self-normalized
moderate deviation theorem of Jing et al.~\cite{jsw2003} to each
coordinate. Under \eqref{ass:absgap}, bounds on joint exceedance
probabilities and Bonferroni's inequalities yield the remaining
terms $H_{n,r}(u)+n^{-2}$.
In particular, we use \eqref{ass:envelope} only for
$x\le C\sqrt{L_{n,p}}$. For larger $x\le u$, \eqref{ass:marginal}
and \eqref{ass:absgap} suffice, provided that $H_{n,r}(u)$ is
sufficiently small.
\end{remark}

The following corollary gives an explicit range of $p$ in terms of $B_n$.

\begin{corollary}\label{cor:ranges}
Assume \eqref{ass:marginal}, \eqref{ass:envelope} and
\eqref{ass:absgap}, and define
\begin{equation}\label{eq:general-dimension-function}
 f_r(n,B_n)=\biggl(\frac{n^{r-2}}{B_n^{2r}}\biggr)^{1/(3r-2)}.
\end{equation}
If $\log p=o\bigl(f_r(n,B_n)\bigr)$, then
\eqref{eq:gaussian-ratio-limit} holds for every nonnegative
sequence $u_n=o(n^{1/2-1/r})$.
\end{corollary}

For $B_n=O(1)$ and $B_n=O(\sqrt{\ell_p})$, Corollary~\ref{cor:ranges}
allows $\log p=o(n^{(r-2)/(3r-2)})$ and $\log p=o(n^{(r-2)/(4r-2)})$,
respectively. In particular, for $r=3$, the corresponding ranges are
$\log p=o(n^{1/7})$ and $\log p=o(n^{1/10})$. Under \eqref{ass:absgap}, Chernozhukov and
Chetverikov~\cite[Corollary~2.13]{cc2026rectangles} bounded the
relative error in the Gaussian approximation to $\Pp(M_n>x)$ by
$CB_n^r H_{n,r}(x)$ for $x^2\asymp\ell_p\gtrsim\log(en)$, provided
that $B_n^r H_{n,r}(x)$ is sufficiently small. Their bound can be
sharper in this range. In \eqref{eq:mainbound}, $B_n$ enters only
through $D_{n,r}$. Thus, whenever $D_{n,r}\to0$, the Gaussian
approximation remains valid over the full classical moderate
deviation range.

\begin{remark}
\label{remark_2_2}
Condition~\eqref{ass:marginal} is a uniform marginal version of
the moment assumptions in classical self-normalized moderate
deviation theory~\cite{shao1999,jsw2003}. For $r=3$, the range
$x=o(n^{1/6})$ in Corollary~\ref{cor:ranges} is sharp even for $p=1$.
To see this, suppose that $X_1,\ldots,X_n$ are i.i.d.\ with mean
zero, unit variance, a finite third absolute moment and
$\gamma=\E X_1^3\ne0$. Applying
Theorem~1.2 of Wang~\cite{wang2005limit} to $X_i$ and $-X_i$ gives
$\Pp(M_n>x)/\{2\bPhi(x)\}\to\cosh(\gamma c^3/3)>1$
at $x=cn^{1/6}$ for each fixed $c>0$. Condition~\eqref{ass:envelope} is analogous to the maximal
fourth-moment requirement in Condition~(E.2) of Chernozhukov
et al.~\cite{cck2013}. Here we require only an $r$th moment,
with $2<r\le3$. The correlation bound \eqref{ass:absgap} also appears in
Qiu et al.~\cite{qiu2025self}. In Remark~2.4, they conjectured
that, for i.i.d.\ observations, \eqref{ass:marginal} alone
implies \eqref{eq:gaussian-ratio-limit} uniformly
in $p$ for arbitrary correlation matrices.
However, \cite{wbwu2026counterexample}
constructed a counterexample in which the pairwise correlations
approach one; see Theorem~3.2 therein. In his example, the marginal moments of every fixed
order are uniformly bounded, whereas the maximal third moment
diverges. As we show in Example~\ref{ex:vanishing-correlation-gap}
below, \eqref{eq:gaussian-ratio-limit} can fail without
\eqref{ass:absgap} even when $B_n$ is bounded and $D_{n,3}\to0$.
\end{remark}

\subsection{Examples}

The first two examples allow heavy-tailed observations and give explicit dimension ranges for different orders of $B_n$ in \eqref{ass:envelope}.
The third shows that the Gaussian approximation can fail as pairwise correlations approach one, even under \eqref{ass:marginal} and \eqref{ass:envelope}.

\begin{example}\label{ex:log-envelope}
Suppose $r=3$ and
\begin{equation*}
 X_i=A_iG_i,\qquad G_i\sim N(0,R^{(i)}),\qquad
 \E A_i^2=1,\qquad \max_{i\le n}\E|A_i|^3\le C_A,
\end{equation*}
where the pairs $(A_i,G_i)$ are independent across $i$, $A_i$ is
independent of $G_i$, and each $R^{(i)}$ is a correlation matrix.
Assume that $R_n=n^{-1}\sum_iR^{(i)}$ satisfies \eqref{ass:absgap}.
The laws of $A_i$ and the matrices $R^{(i)}$ may vary with $i$.
The Gaussian marginal tail bound gives
$\max_{i\le n}\E\norm{X_i}_\infty^3\le C\ell_p^{3/2}$,
so we may take $B_n=C\sqrt{\ell_p}$.
This model includes heavy-tailed scale mixtures. For instance, a
Pareto scale $A_i$ with index in $(3,4)$, normalized so that
$\E A_i^2=1$, has a finite third moment and an infinite fourth moment. Substitution in Theorem~\ref{thm:gaussian} yields
\begin{equation*}
 \sup_{0\le x\le u_n}
 \Bigg|\frac{\Pp(M_n>x)}{q_n(x)}-1\Bigg|
 \le C\Bigg\{
       \bigg(\frac{L_{n,p}^{10}}n\bigg)^{1/8}
       +\frac{(1+u_n)^3}{\sqrt n}+n^{-2}\Bigg\} \longrightarrow0
\end{equation*}
whenever $u_n=o(n^{1/6})$ and $\log p=o(n^{1/10})$.

\end{example}

\begin{example}\label{ex:polynomial-envelope}
Fix $0<\rho<1$. Let $V_{ij}$ be independent Pareto variables with
$\Pp(V_{ij}>t)=t^{-4}$ for $t\ge1$. Independently, let
$\eta_i$ and $\varepsilon_{ij}$ be independent Rademacher variables,
each taking the values $-1$ and $1$ with equal probability. Set
$\xi_{ij}=\frac{\varepsilon_{ij}V_{ij}}{\sqrt2}$, $X_{ij}=\sqrt\rho\,\eta_i+\sqrt{1-\rho}\,\xi_{ij}$.
The rows are independent and the coordinates share the bounded
factor $\eta_i$. A direct calculation gives
\[
 \E X_{ij}=0,\qquad \E X_{ij}^2=1,\qquad
 \sup_{i,j}\E|X_{ij}|^3<\infty,\qquad \E|X_{ij}|^4=\infty.
\]
Moreover, $R_n=(1-\rho)I_p+\rho\mathbf1_p\mathbf1_p^\top$,
so that \eqref{ass:absgap} holds with $\rho_0=\rho$. Since
$\Pp(\max_jV_{ij}>t)\le\min(1,pt^{-4})$, integration of the tail
and the $L^3$ triangle inequality give $(\E\norm{X_i}_\infty^3)^{1/3}
\le\sqrt\rho+2^{1/6}\sqrt{1-\rho}\,p^{1/4}$.
In fact, $\E\norm{X_i}_\infty^3\asymp p^{3/4}$ as $p\to\infty$
(see the supplement).
Taking $B_n=Cp^{1/4}$ gives
$D_{n,3}=O\{n^{-1/2}p^{3/4}\log^{7/2}(en)\}$ for $p$
of at most polynomial order. Consequently, Theorem~\ref{thm:gaussian}
gives $\Pp(M_n>x)/q_n(x)\to1$ uniformly for $0\le x=o(n^{1/6})$
when $p=o(n^{2/3}\log^{-14/3}(en))$.
By comparison, taking $B_n=(Kp)^{1/3}$ from \eqref{ass:marginal}
in Corollary~\ref{cor:ranges} gives the more restrictive
sufficient condition $p\ell_p^{7/2}=o(\sqrt n)$.

\end{example}

\begin{example}\label{ex:vanishing-correlation-gap}
For $n\ge2$, let $p=\lfloor\exp(n^{1/20})\rfloor$ and $L=\log p$, and set
$\pi_n=(nL)^{-1}$, $a_n=(nL)^{1/3}$ and $\delta_n=a_n^2\pi_n=(nL)^{-1/3}$.
Let $G_i$ be standard normal, $J_i$ Bernoulli with mean $\pi_n$,
and $\varepsilon_{ij}$ Rademacher, all mutually independent. Define
\begin{equation}\label{eq:vanishing-gap-array}
 X_{ij}=\frac{G_i+a_n J_i\varepsilon_{ij}}{\sqrt{1+\delta_n}},
 \qquad 1\le i\le n,\quad 1\le j\le p.
\end{equation}
The rows are i.i.d.\ with centered, unit-variance coordinates and
$\E\norm{X_i}_\infty^3<11$. Thus \eqref{ass:marginal} and \eqref{ass:envelope}
hold with $r=3$ and a constant $B_n$, while $(R_n)_{jk}=(1+\delta_n)^{-1}\to1$
for every $j\ne k$. Hence no fixed $\rho_0<1$ satisfies \eqref{ass:absgap}.
Take $x_n=(2\delta_n L)^{-1/2}=n^{1/6}/(\sqrt 2\,L^{1/3})$.
Although $D_{n,3}\to0$ and $x_n=o(n^{1/6})$, we have
\begin{equation}\label{eq:vanishing-gap-ratio}
 \Pp(M_n>x_n)\sim 2\bPhi(x_n),\qquad q_n(x_n)\sim 2e\bPhi(x_n),
 \qquad \frac{\Pp(M_n>x_n)}{q_n(x_n)}\longrightarrow e^{-1}.
\end{equation}
To see why the Gaussian approximation fails, note that the columns
coincide whenever $J_1=\cdots=J_n=0$. As shown in the supplement,
the event that at least one $J_i=1$ contributes only
$O\{\bPhi(x_n)/L\}$ to $\Pp(M_n>x_n)$. Yet these rare observations
reduce the pairwise correlations from one to $(1+\delta_n)^{-1}$,
increasing the Gaussian tail probability at $x_n$ by a factor
asymptotic to $e$.
\end{example}

The Gaussian tail probability $q_n(x)$ depends on the population
correlation matrix $R_n$, which is generally unknown. In the next
section, we study how accurately the multiplier bootstrap can
estimate $q_n(x)$ in relative error.

\section{Cram\'er-type multiplier bootstrap}\label{sec:bootstrap}

\subsection{Construction}
Let $e_1,\ldots,e_n$ be i.i.d.\ $N(0,1)$ multipliers independent
of $X_1,\ldots,\allowbreak X_n$. For $1\le j\le p$, define
\begin{equation}\label{eq:boot-centered}
 T_{n,j}^*
 =\frac{\sum_{i=1}^n e_i(X_{ij}-\bar X_j)}
       {\bigl\{\sum_{i=1}^n(X_{ij}-\bar X_j)^2\bigr\}^{1/2}},
 \qquad \bar X_j=\frac1n\sum_{i=1}^n X_{ij}.
\end{equation}
The self-normalized multiplier bootstrap statistic is
$M_n^*=\max_{1\le j\le p}|T_{n,j}^*|$. Write $\cstar$ for
probability conditional on $X_1,\ldots,X_n$. With $Y_i$ as in \eqref{eq:standardization} and
$\bar Y=n^{-1}\sum_{i=1}^nY_i$, define the sample covariance
and correlation matrices
\[
 \widehat\Sigma_n=\frac1n\sum_{i=1}^n(Y_i-\bar Y)(Y_i-\bar Y)^\top,
 \qquad
 \widehat R_n=
 \begin{cases}
 \corr(\widehat\Sigma_n),&\min_j(\widehat\Sigma_n)_{jj}>0,\\
 I_p,&\text{otherwise}.
 \end{cases}
\]
Since standardization leaves the sample correlations unchanged,
$\widehat R_n$ can be computed directly from the $X_i$.
When all sample variances are positive,
\[
 (T_{n,1}^*,\ldots,T_{n,p}^*)^\top
       \mid X_1,\ldots,X_n\sim N(0,\widehat R_n).
\]
On this event, replacing $R_n$ by $\widehat R_n$ in $q_n(x)$ gives
$\cstar(M_n^*>x)$. If a sample variance is zero, the corresponding
bootstrap coordinate is zero and $I_p$ serves only to define $\widehat R_n$.

Chernozhukov et al.~\cite{cck2013,cck2017} established bounds on
the absolute error of the multiplier bootstrap for high-dimensional
sums. Here we first study the relative error in estimating $q_n(x)$
by $\cstar(M_n^*>x)$. We then combine this result with the Gaussian
approximation to obtain a direct bootstrap approximation to
$\Pp(M_n>x)$. Finally, we study the accuracy of bootstrap critical
values at vanishing significance levels.

\subsection{Relative error bounds for the multiplier bootstrap}
Let $a_r=1-2/r$ and $z_p=\log(e\ell_p)$, and put
\begin{equation}\label{eq:sharp-rate}
 S_{n,r}=B_n^2\ell_p(z_p/n)^{a_r},\qquad
 s_{n,r}=B_n^2\ell_p n^{-a_r},\qquad
 A_{n,r}=\frac{D_{n,r}}{L_{n,p}^{r/2}} .
\end{equation}
The following theorem gives pointwise and uniform relative error
bounds for estimating the Gaussian tail $q_n$ by the multiplier
bootstrap.
\begin{theorem}\label{thm:bootstrap}
Assume \eqref{ass:envelope} and \eqref{ass:absgap}.
If $S_{n,r}\to0$, then
\begin{equation}\label{eq:bootstrapglobal}
 \sup_{x\ge0}
 \Bigg|\frac{\cstar(M_n^*>x)}{q_n(x)}-1\Bigg|
 =O_{\Pp}(S_{n,r})=o_{\Pp}(1).
\end{equation}
For any deterministic sequence $x_n\ge0$, if $s_{n,r}\to0$, then
\[
 \biggl|\frac{\cstar(M_n^*>x_n)}{q_n(x_n)}-1\biggr|
 =O_{\Pp}(s_{n,r}).
\]
We also have the following non-asymptotic bound.
There are constants $c,C>0$ and $n_0$, depending only
on $r,\rho_0$, such that, for $n\ge n_0$, $t\ge1$ and
$tA_{n,r}\le c$, there is an event $\mathcal E_n(t)$ with
$\Pp\{\mathcal E_n(t)^c\}\le C/t$. On this event,
$\min_j(\widehat\Sigma_n)_{jj}>0$ and
\begin{equation}\label{eq:bootprob}
 \sup_{x\ge0}
 \biggl|\frac{\cstar(M_n^*>x)}{q_n(x)}-1\biggr|
 \le C(tA_{n,r})^{2/r}.
\end{equation}

\end{theorem}

\begin{remark}
For $r=3$ and $B_n=O(\sqrt{\ell_p})$, the uniform relative error
in \eqref{eq:bootstrapglobal} is $O_{\Pp}\{(\ell_p^6 z_p/n)^{1/3}\}$
whenever $\ell_p^6 z_p=o(n)$. At a prescribed threshold, the
relative error is $O_{\Pp}\{(\ell_p^6/n)^{1/3}\}$ whenever
$\log p=o(n^{1/6})$.

The proof of Theorem~\ref{thm:bootstrap} relies on three main ideas.
First, we establish a relative comparison inequality for Gaussian
maxima. Under \eqref{ass:absgap}, a perturbation of size $\Delta$
in the correlation matrix, measured in the maximum norm, changes
the logarithm of the Gaussian tail probability by at most
$C\Delta\ell_p$ uniformly over $x\ge0$ for small $\Delta$.
When $\Delta\ell_p$ is sufficiently small, the same bound holds
for the relative error. Together with a maximal moment inequality
for the sample covariance matrix, this gives \eqref{eq:bootprob}.
The products $Y_{ij}Y_{ik}$ need only have finite moments of order $r/2$.
Second, to obtain the sharper rates, we study the logarithm of the
Gaussian tail probability as a function of the covariance matrix.
After truncation, we expand this function under one or two rank-one
perturbations. To control the bias, we replace each outer product
in turn by the average of two independent copies. The linear terms
then cancel in conditional expectation.
Finally, we use a martingale inequality to bound the deviation
of the log tail probability from its mean at a fixed threshold.
We apply the same inequality to differences of log tail probabilities at nearby thresholds and obtain the uniform rate in \eqref{eq:bootstrapglobal} by chaining.
\end{remark}

Combining Theorems~\ref{thm:gaussian} and~\ref{thm:bootstrap} yields
a direct bootstrap approximation to $\Pp(M_n>x)$ over the full
classical moderate deviation range. For consistency alone, we can
relax the dimension restriction by combining Theorem~\ref{thm:bootstrap}
with the Gaussian approximation of Chernozhukov and
Chetverikov~\cite[Theorem~2.8]{cc2026rectangles}.

\begin{corollary}\label{cor:direct}
Assume \eqref{ass:marginal}, \eqref{ass:envelope} and
\eqref{ass:absgap}, and let $u_n=o(n^{1/2-1/r})$.
If $D_{n,r}\to0$, then
\begin{equation}\label{eq:direct}
 \sup_{0\le x\le u_n}
 \biggl|\frac{\cstar(M_n^*>x)}{\Pp(M_n>x)}-1\biggr|
 =O_{\Pp}\bigl\{D_{n,r}^{1/(r+1)}+H_{n,r}(u_n)+n^{-2}\bigr\}
 =o_{\Pp}(1).
\end{equation}
Under the weaker condition $S_{n,r}\to0$, the left-hand side
of \eqref{eq:direct} still converges to zero in probability.
\end{corollary}

\begin{remark}
For $D_{n,r}\le1$, we have
$S_{n,r}\le A_{n,r}^{2/r}\le D_{n,r}^{1/(r+1)}$.
Thus, combining the non-asymptotic bounds in \eqref{eq:mainbound}
and \eqref{eq:bootprob} yields the same rate for the direct
bootstrap approximation as for the Gaussian approximation.
For instance, suppose that $r=3$, $B_n=O(\sqrt{\ell_p})$
and $u_n=o(n^{1/6})$. If $\log p=o(n^{1/10})$, the relative
error in \eqref{eq:direct} is
$O_{\Pp}\bigl\{(L_{n,p}^{10}/n)^{1/8}
+n^{-1/2}(1+u_n)^3\bigr\}$.
Under the weaker condition $\ell_p^6 z_p=o(n)$, the direct
bootstrap approximation to $\Pp(M_n>x)$ remains uniformly
consistent in relative error over the same range.
\end{remark}

For a prescribed rectangle, Chernozhukov and
Chetverikov~\cite[Theorem~3.2(2)]{cc2026rectangles} bounded the
relative error of the multiplier bootstrap for arbitrary $R_n$.
Their result requires a uniformly bounded average maximal moment
of order $q>2$ and restricts the rate at which the Gaussian exit
probability may decay. Under \eqref{ass:absgap}, our bound in
\eqref{eq:bootstrapglobal} allows $B_n$ to diverge and holds
simultaneously over all $x\ge0$, even when $q_n(x)$ is
arbitrarily small.

\subsection{Minimax rates for estimating the Gaussian tail}
The bound in Corollary~\ref{cor:direct} accounts for both the
Gaussian approximation error for $M_n$ and the error in estimating
$q_n$. For the latter, Theorem~\ref{thm:bootstrap} gives the rate
$s_{n,r}$ at any prescribed threshold and the rate
$S_{n,r}=s_{n,r}z_p^{1-2/r}$ uniformly over $x\ge0$.
The following proposition gives matching lower bounds at
$t_p=\sqrt{2\log p}$ and uniformly over $x\ge0$, even for
i.i.d.\ observations.

\begin{proposition}\label{prop:minimax}
Fix $2<r\le3$, $B_0>1$ and $0<\rho_0<1$. For $B_n\ge B_0$,
let $\mathcal P_{n,p}$ be the class of zero-mean distributions
$P$ on $\R^p$ with unit marginal variances,
$\E_P\norm{X}_\infty^r\le B_n^r$ and correlation matrix $R_P$
satisfying \eqref{ass:absgap}. Write
$q_P(x)=\Pp\bigl(\norm{Z^{R_P}}_\infty>x\bigr)$.
There exists a constant $c>0$ depending only on $r,B_0,\rho_0$
such that, as $p\to\infty$,
\[
 \inf_{\widehat q}\sup_{P\in\mathcal P_{n,p}} P^{\otimes n}
 \biggl\{\sup_{x\ge0}\biggl|\frac{\widehat q(x)}{q_P(x)}-1\biggr|
 \ge c\min\bigl\{1,S_{n,r}\bigr\}\biggr\}
 \ge \tfrac12-o(1)
\]
uniformly over $n\ge1$ and $B_n\ge B_0$. The infimum is over all
estimators of $q_P$ based on $n$ independent observations from $P$.
If we replace the supremum over $x\ge0$ by the relative error
at $t_p=\sqrt{2\log p}$ and $S_{n,r}$ by $s_{n,r}$, the
left-hand side is bounded below by a positive constant.
\end{proposition}

\begin{remark}
To establish the uniform lower bound in
Proposition~\ref{prop:minimax}, we construct
$m=\lfloor(\log p)^{1/4}\rfloor$ equicorrelated blocks with
unknown correlations and an additional block with a fixed
correlation. Each of the first $m$ blocks dominates the Gaussian
tail at a different threshold. For each such block, only a random
subset of observations is informative about its correlation.
With probability tending to one, the sample contains no such
observations for at least one block. This accounts for the
additional factor $(\log m)^{1-2/r}\asymp z_p^{1-2/r}$.
\end{remark}

Together, Theorem~\ref{thm:bootstrap} and
Proposition~\ref{prop:minimax} establish the minimax rates of
convergence in probability for estimating $q_P$ in relative error
over $\mathcal P_{n,p}$. The multiplier bootstrap attains the rate
$s_{n,r}$ at $t_p$ and $S_{n,r}$ uniformly over $x\ge0$, provided
the respective rates tend to zero. In particular, as $p\to\infty$,
uniform consistency in relative error over this class is possible
if and only if $S_{n,r}\to0$. In $\mathcal P_{n,p}$, the marginal $r$th absolute moments may grow
with $B_n$. The following proposition shows that even when the
marginal third absolute moments are uniformly bounded, some
restriction on the growth of $B_n$ is still needed to guarantee
the validity of the multiplier bootstrap.

\begin{proposition}\label{ex:bootstrap-envelope-failure}
Set $p=n^4$, $\rho=9/10$ and $\pi_n=n^{-3}$. Let the variables
$G_i$, $H_{ij}$ and $I_{ij}$ be mutually independent, with
$G_i,H_{ij}\sim N(0,1)$ and $I_{ij}\sim\mathrm{Bernoulli}(\pi_n)$.
Define
\begin{equation}\label{eq:bootstrap-spike-array}
 W_{ij}=\sqrt{\rho}\,G_i+\sqrt{1-\rho}\,H_{ij},\qquad
 X_{ij}=W_{ij}+n(I_{ij}-\pi_n).
\end{equation}
The rows are i.i.d.\ with mean zero and common marginal variance
$\sigma_n^2=1+n^{-1}(1-n^{-3})$. For $Y_{ij}=X_{ij}/\sigma_n$,
we have $\sup_{i,j}\E|Y_{ij}|^3<11$ and
$(R_n)_{jk}=\rho/\sigma_n^2\le9/10$ for $j\ne k$.
Thus \eqref{ass:marginal} and \eqref{ass:absgap} hold with $r=3$,
whereas $(\E\norm{Y_i}_\infty^3)^{1/3}\asymp n$.
At $x_n=\sqrt{\log n}$,
\begin{equation}\label{eq:bootstrap-spike-tails}
 \Pp(M_n>x_n)\sim q_n(x_n)\to0,\qquad
 \cstar(M_n^*>x_n)\xrightarrow{\Pp}1.
\end{equation}
Consequently, both tail ratios in \eqref{eq:bootstrapglobal}
and \eqref{eq:direct} diverge in probability at $x_n$, even though
$\log p=o(n^{1/10})$ and $x_n=o(n^{1/6})$.
\end{proposition}

To see why the bootstrap fails, note that with probability tending
to one, each row $i$ has a column $j$ in which $I_{ij}=1$ and
$I_{kj}=0$ for all $k\ne i$. In each such column, the
single large observation makes $T_{n,j}^*$ close to $e_i$.
Since $\max_{i\le n}|e_i|/\sqrt{\log n}\xrightarrow{\Pp}\sqrt2$,
these columns alone suffice for $M_n^*$ to exceed $x_n$ with
conditional probability tending to one.

Example~\ref{ex:vanishing-correlation-gap} and
Proposition~\ref{ex:bootstrap-envelope-failure} illustrate the
distinct roles of the correlation and maximal moment conditions.
In Example~\ref{ex:vanishing-correlation-gap}, the Gaussian
approximation fails as the pairwise correlations approach one,
yet the multiplier bootstrap approximates $\Pp(M_n>x_n)$ with
vanishing relative error, as shown in the supplement. In
Proposition~\ref{ex:bootstrap-envelope-failure}, the correlations
stay bounded away from one and the Gaussian approximation remains
valid at the threshold where the bootstrap fails.

\subsection{Examples}\label{sec:bootstrap-examples}
The next two examples show that both the Gaussian and multiplier
bootstrap approximations to $\Pp(M_n>x)$ remain valid beyond
the scope of Theorem~2.3 of Qiu et al.~\cite{qiu2025self}.
In the first example, replacing $R_n$ by $I_p$ changes the order
of the tail probability. In the second, the independent Gaussian
approximation remains valid even though the diagonal dominance
condition in their theorem fails.

\begin{example}
\label{ex:dense-factor}
Consider the scale mixture in Example~\ref{ex:log-envelope} with
\begin{equation}\label{eq:dense-factor-model}
 X_{ij}=A_i\bigl(\sqrt{\rho}\,G_{i0}+\sqrt{1-\rho}\,G_{ij}\bigr),
 \qquad A_i=\sqrt{(\nu-2)/\nu}\,V_i,
\end{equation}
where $0<\rho<1$ and $3<\nu<4$ are fixed. The variables $V_i$,
$G_{i0}$ and $G_{ij}$ are mutually independent, with $G_{i0},G_{ij}$
standard normal and $\Pp(V_i>t)=t^{-\nu}$ for $t\ge1$.
Each coordinate has unit variance and infinite fourth moment.
In this case, $R_n=(1-\rho)I_p+\rho\mathbf1_p\mathbf1_p^\top$
and we may take $B_n=C\sqrt{\ell_p}$ for $r=3$.
Suppose that $\ell_p^6z_p=o(n)$ and $u_n=o(n^{1/6})$. Then the
Gaussian and multiplier bootstrap approximations to $\Pp(M_n>x)$
have vanishing relative errors uniformly over $0\le x\le u_n$,
with convergence in probability for the latter.

Now let $p\to\infty$. Since $\sum_{j<k}|(R_n)_{jk}|=\rho p(p-1)/2$,
the summability condition~(2.5) in Theorems~2.2 and~2.3 of
Qiu et al.~\cite{qiu2025self} fails. To see the effect of replacing
$R_n$ by $I_p$, take $t_p=\sqrt{2\log p}$.
Although $p\bPhi(t_p)\to0$, as required in their Theorem~2.2,
\[
 \Pp(M_n>t_p)\sim q_n(t_p)=o\bigl(p\bPhi(t_p)\bigr),\qquad
 \Pp\bigl(\norm{Z^{I_p}}_\infty>t_p\bigr)\sim 2p\bPhi(t_p).
\]
The discrepancy is even more pronounced at lower thresholds.
For any fixed $1-\rho<b<1$, let $t_{p,b}=\sqrt{2b\log p}$. Then
\begin{equation}\label{eq:dense-factor-tails}
 q_n(t_{p,b})\to0,\qquad \Pp\bigl(\norm{Z^{I_p}}_\infty>t_{p,b}\bigr)\to1,\qquad
 \frac{\Pp(M_n>t_{p,b})}{\Pp\bigl(\norm{Z^{I_p}}_\infty>t_{p,b}\bigr)}\to0.
\end{equation}
Let $c_{I,\alpha}$ denote the $(1-\alpha)$ quantile of
$\norm{Z^{I_p}}_\infty$. For every fixed $0<\alpha<1$, using
$c_{I,\alpha}$ as the critical value gives
$\Pp(M_n>c_{I,\alpha})\to0$.
\end{example}

\begin{example}\label{ex:inverse-blocks}
Let $p=3m$ and let $X_1,\ldots,X_n$ be independent $N(0,R_n)$
vectors with
\begin{equation}\label{eq:inverse-block-model}
 R_n=\operatorname{diag}(R_0,\ldots,R_0),\qquad
 R_0=\begin{pmatrix}1&3/5&3/5\\3/5&1&0\\3/5&0&1\end{pmatrix}.
\end{equation}
Here \eqref{ass:absgap} holds with $\rho_0=3/5$, and we may
again take $B_n=C\sqrt{\ell_p}$ for $r=3$. Under the conditions on
$p$ and $u_n$ in Example~\ref{ex:dense-factor}, the relative error in
\eqref{eq:gaussian-ratio-limit} tends to zero and the bootstrap
errors in \eqref{eq:bootstrapglobal} and \eqref{eq:direct} tend to
zero in probability.

The matrix $R_n$ satisfies conditions~(2.4), (2.5), (2.11) and
(2.12) of Qiu et al.~\cite{qiu2025self}. However, the first row
of $R_0^{-1}$ is $(25/7,-15/7,-15/7)$. This violates the
diagonal dominance condition~(2.13) on inverses of principal
submatrices, so their Theorem~2.3 does not apply.
Nevertheless, as $p=3m\to\infty$,
\[
 \sup_{x\ge0}\biggl|\frac{q_n(x)}{\Pp\bigl(\norm{Z^{I_p}}_\infty>x\bigr)}-1\biggr|
 \longrightarrow0.
\]
Thus the independent Gaussian tail also approximates $\Pp(M_n>x)$
with vanishing relative error uniformly over $0\le x\le u_n$.
In particular, $\Pp(M_n>c_{I,\alpha})\to\alpha$ for every fixed
$0<\alpha<1$. This example shows that condition~(2.13) of
Qiu et al.~\cite{qiu2025self} is not necessary for the validity of
the independent Gaussian approximation.
\end{example}

For fixed $\alpha\in(0,1)$, we have
$2p\bPhi(c_{I,\alpha})\to-\log(1-\alpha)>0$ as $p\to\infty$.
Thus in both examples $c_{I,\alpha}$ lies outside the range of
Theorem~2.2 of Qiu et al.~\cite{qiu2025self}. As shown in
Section~\ref{sec:critical-values}, the multiplier bootstrap test
has asymptotic size $\alpha$ in both examples.

\subsection{Bootstrap rates under a fourth moment condition}
Both examples in Section~\ref{sec:bootstrap-examples} satisfy
\eqref{ass:envelope} with $r=3$ and $B_n=C\sqrt{\ell_p}$.
In the first example, even the marginal fourth moments are infinite, whereas in the second, $\E\norm{Y_i}_\infty^4=O(\ell_p^2)$.
The next proposition shows how a bound on the maximal fourth
moment can improve the uniform rate for estimating $q_n$.

\begin{proposition}\label{prop:fourth}
Assume \eqref{ass:absgap} and suppose that
\begin{equation}\tag{M.3}\label{ass:fourth}
 \frac1n\sum_{i=1}^n\E\norm{Y_i}_\infty^4\le B_{n,4}^4.
\end{equation}
Let $F_{n,4}=B_{n,4}^2\ell_p^{3/2}n^{-1/2}$.
If $F_{n,4}\to0$, then
\begin{equation}\label{eq:fourth-bound}
 \sup_{x\ge0}
 \biggl|\frac{\cstar(M_n^*>x)}{q_n(x)}-1\biggr|
 =O_{\Pp}(F_{n,4}).
\end{equation}
\end{proposition}

For $B_{n,4}=O(1)$, the uniform relative error in
\eqref{eq:fourth-bound} is
$O_{\Pp}\bigl\{(\ell_p^3/n)^{1/2}\bigr\}$ whenever
$\log p=o(n^{1/3})$.
For $B_{n,4}=O(\sqrt{\ell_p})$, as in
Example~\ref{ex:inverse-blocks}, the corresponding rate is
$O_{\Pp}\bigl\{(\ell_p^5/n)^{1/2}\bigr\}$ whenever
$\log p=o(n^{1/5})$. In both cases, the fourth moment condition removes the factor
$z_p$ from the dimension restriction in Theorem~\ref{thm:bootstrap} with $r=3$.
For $B_{n,4}=O(\sqrt{\ell_p})$, it further reduces the power
of $\ell_p$ from six to five. To see how the fourth moment enters the bound, note that under
the assumptions of Proposition~\ref{prop:fourth}, both
$\norm{\widehat\Sigma_n-R_n}_{\max}$ and $\norm{\widehat R_n-R_n}_{\max}$
are $O_{\Pp}\bigl\{B_{n,4}^2(\ell_p/n)^{1/2}\bigr\}$.
The relative comparison inequality for Gaussian maxima contributes
a factor of $\ell_p$, giving \eqref{eq:fourth-bound}.
When both Theorem~\ref{thm:bootstrap} with $r=3$ and
Proposition~\ref{prop:fourth} apply, we may take the smaller
of $S_{n,3}$ and $F_{n,4}$.

The exponent $1/5$ also appears in the multiplier bootstrap
bound of Chernozhukov et al.~\cite[Theorem~2.2]{cckk2022}
for maxima of ordinary sums. Under uniformly sub-exponential
tails and nondegenerate marginal variances, they bounded the
absolute size error of the resulting tests.
Here \eqref{eq:fourth-bound} controls the relative error in
estimating $q_n(x)$ uniformly over $x\ge0$, even for arbitrarily
small $q_n(x)$. The improvement in estimating $q_n$ leaves the rate in
\eqref{eq:direct} unchanged. Indeed, for $r=3$ and $D_{n,3}\le1$,
the term $D_{n,3}^{1/4}$ in the Gaussian approximation bound
\eqref{eq:mainbound} is at least as large as $S_{n,3}$.

For consistency alone, however, the fourth moment condition allows
larger dimensions. Suppose that \eqref{ass:marginal} holds with
$r=3$ in addition to the assumptions of Proposition~\ref{prop:fourth}.
Combining \eqref{eq:fourth-bound} with the Gaussian approximation of
Chernozhukov and Chetverikov~\cite[Theorem~2.8]{cc2026rectangles}
gives uniform relative consistency of the direct bootstrap
approximation to $\Pp(M_n>x)$ over $0\le x\le u_n$ for
$u_n=o(n^{1/6})$. In particular, if $B_{n,4}=O(\sqrt{\ell_p})$,
then $\log p=o(n^{1/5})$ suffices.

\subsection{Bootstrap critical values and relative size accuracy}
\label{sec:critical-values}
The preceding results compare tail probabilities at deterministic
thresholds. In a bootstrap test, the statistic and its critical
value are computed from the same observations. Zhang and
Lu~\cite[Propositions~C.1 and~C.2]{zhanglu2024startrek} derived
relative error bounds for rejection probabilities of tests calibrated
by Gaussian multiplier quantiles. They assumed i.i.d.\ observations
with sub-exponential tails.

The following proposition gives an explicit bound on the relative
size error by bracketing the bootstrap critical value between two
deterministic Gaussian quantiles. A related bound appears in
Chernozhukov and Chetverikov~\cite[(3.3)]{cc2026rectangles}.
We apply the proposition to two-sample $U$-statistics in
Section~\ref{sec:u-statistics}.

\begin{proposition}\label{prop:quantile-transfer}
Let $M\ge0$ be a statistic and $W\ge0$ a random variable.
For a $p\times p$ correlation matrix $\Sigma$, write
$q(x)=\Pp\bigl(\norm{Z^\Sigma}_\infty>x\bigr)$.
Let $\mathcal E$ be an event determined by the observations,
with $\Pp(\mathcal E^c)\le\zeta$ for some $0\le\zeta\le1$.
Suppose that, on $\mathcal E$, the conditional law of $W$ given
the observations is that of the sup norm of a centered Gaussian
vector with unit marginal variances.
Assume that, for some $u,e\ge0$ and $0\le d<1$,
\begin{equation}\label{eq:quantile-error}
 \sup_{0\le x\le u}
 \biggl|\frac{\Pp(M>x)}{q(x)}-1\biggr|\le e,
 \qquad
 \sup_{0\le x\le u}
 \biggl|\frac{\cstar(W>x)}{q(x)}-1\biggr|\le d
 \quad\text{on }\mathcal E.
\end{equation}
For $0<\alpha<1$, define the conditional $(1-\alpha)$ quantile
of $W$ by
\begin{equation}\label{eq:multiplier-critical}
 \widehat c_{1-\alpha}
 =\inf\{x\ge0:\cstar(W\le x)\ge1-\alpha\}.
\end{equation}
If
\begin{equation}\label{eq:quantile-localization}
 \alpha\le1-d,\qquad
 q(u)\le\frac{\alpha}{1+d},
\end{equation}
then
\begin{equation}\label{eq:quantile-relative-size}
 \biggl|\frac{\Pp(M>\widehat c_{1-\alpha})}{\alpha}-1\biggr|
 \le\frac{e+d}{1-d}+\frac{\zeta}{\alpha}.
\end{equation}
\end{proposition}

\begin{remark}
Let $Q(\beta)$ be the Gaussian quantile satisfying
$q\{Q(\beta)\}=\beta$ for $0<\beta\le1$.
On $\mathcal E$, \eqref{eq:quantile-error} and
\eqref{eq:quantile-localization} give
\[
 Q\!\biggl(\frac{\alpha}{1-d}\biggr)
 \le \widehat c_{1-\alpha}
 \le Q\!\biggl(\frac{\alpha}{1+d}\biggr)
 \le u.
\]
Both deterministic quantiles lie in $[0,u]$, so we can apply
\eqref{eq:quantile-error} at each of them to obtain
\eqref{eq:quantile-relative-size}. In particular, under
\eqref{eq:quantile-localization}, $e+d\to0$ and $\zeta=o(\alpha)$
suffice for relative size accuracy.
\end{remark}

The term $\zeta/\alpha$ in \eqref{eq:quantile-relative-size}
arises from bounding the contribution of $\mathcal E^c$ to the
absolute size error by $\Pp(\mathcal E^c)$. When $\alpha$ tends
to zero, this argument requires the exceptional probability to be
of smaller order than $\alpha$, which can be particularly
restrictive under finite moment assumptions. For $M_n$, we
overcome this difficulty by directly controlling the joint
probability of a large covariance estimation error and a tail
exceedance. The following theorem allows independent observations
with different distributions under finite $r$th moment conditions,
$2<r\le3$.

For $0<\alpha_n\le\bar\alpha<1$, define $\widehat c_{1-\alpha_n}$
by \eqref{eq:multiplier-critical} with $W=M_n^*$ and set
\begin{equation}\label{eq:calibration-threshold}
 u_n=\sqrt{2\log(4p/\alpha_n)},\qquad
 J_{n,r}(u)=A_{n,r}(1+u)^r
 =\frac{B_n^r\ell_p^{r-1}(1+u)^r}{n^{(r-2)/2}}.
\end{equation}

\begin{theorem}
\label{thm:calibration}
Assume \eqref{ass:envelope}. In case~\textup{(ii)}, assume also
\eqref{ass:marginal} and \eqref{ass:absgap}.
Consider the following two choices of $e_{n,\alpha_n}$:
\begin{equation}\label{eq:calibration-conditions}
 e_{n,\alpha_n}=
 \begin{cases}
 J_{n,r}(u_n)^{1/(r+1)}
 &\text{\rm(i) if }J_{n,r}(u_n)\to0,\\
 D_{n,r}^{1/(r+1)}+H_{n,r}(u_n)+n^{-2}
 &\text{\rm(ii) if }D_{n,r}+H_{n,r}(u_n)\to0.
 \end{cases}
\end{equation}
In each case, for all sufficiently large $n$,
\begin{equation}\label{eq:calibration-rate}
 \biggl|\frac{\Pp(M_n>\widehat c_{1-\alpha_n})}{\alpha_n}-1\biggr|
 \le Ce_{n,\alpha_n}\longrightarrow0.
\end{equation}
The constant $C$ depends only on $r$ and $\bar\alpha$ in
{\rm(i)}, and additionally on $K$ and $\rho_0$ in {\rm(ii)}. The bound holds uniformly over classes of arrays for which these parameters are fixed and the stated
convergence is uniform.
\end{theorem}

\begin{remark}
To prove part~(i), we condition on the large observations and
retain their contribution to the bootstrap covariance matrix.
We then use exponential tilting to bound the probability that
a coordinate exceeds the threshold while a covariance entry
deviates from its conditional mean.
For $u_n\le C\sqrt{L_{n,p}}$, part~(ii) follows from part~(i).
For larger $u_n$, we group the coordinates according to the
contribution of the large observations to their quadratic sums.
\end{remark}

To compare the two cases, suppose that $D_{n,r}\to0$.
If $\log(1/\alpha_n)=O(L_{n,p})$, then $J_{n,r}(u_n)=O(D_{n,r})$,
so part~(i) gives relative size accuracy for arbitrary $R_n$.
This includes every nominal level $\alpha_n=n^{-a}$ with fixed $a>0$.
Under \eqref{ass:marginal} and \eqref{ass:absgap}, part~(ii)
extends this conclusion to all levels satisfying
$\log(1/\alpha_n)=o(n^{1-2/r})$. For instance, if $r=3$ and $B_n=O(\sqrt{\ell_p})$, then
$\log p=o(n^{1/10})$ ensures that $D_{n,3}\to0$. In this case,
part~(i) covers all such polynomial levels for arbitrary $R_n$,
and part~(ii) allows $\log(1/\alpha_n)=o(n^{1/3})$ under
\eqref{ass:marginal} and \eqref{ass:absgap}.

At a fixed nominal level $\alpha\in(0,1)$, a weaker growth
condition suffices for asymptotic size accuracy.
Under \eqref{ass:marginal}, \eqref{ass:envelope} and
\eqref{ass:absgap}, we have $\Pp(M_n>\widehat c_{1-\alpha})\to\alpha$
whenever $s_{n,r}\to0$.
Indeed, we apply the pointwise bound in Theorem~\ref{thm:bootstrap}
at two deterministic Gaussian quantiles with tail probabilities
just above and below $\alpha$. With probability tending to one,
the bootstrap critical value lies between these two quantiles.
The Gaussian approximation of Chernozhukov and
Chetverikov~\cite[Theorem~2.8]{cc2026rectangles} at both quantiles
then gives the desired conclusion. For $r=3$ and
$B_n=O(\sqrt{\ell_p})$, it suffices that $\log p=o(n^{1/6})$.
In particular, the multiplier bootstrap test has asymptotic
size $\alpha$ in both examples of Section~\ref{sec:bootstrap-examples}.

We apply Theorem~\ref{thm:calibration} to sparse signal detection
in Section~\ref{sec:sparse-detection}. With separate centering in
each sample, the same argument yields the relative size bound
for Welch's test in Section~\ref{sec:s5-two-sample-inference}.

\section{Application: sparse signal detection}
\label{sec:sparse-detection}

Max-type tests have long been used to detect sparse signals in
high dimensions~\cite{donohojin2004,halljin2008}. We refer to Chen~\cite{chen2026icm} for a recent review of high-dimensional signal detection. In this section, we study how the nominal level and dependence among coordinates affect the detection boundary of the multiplier bootstrap test. We first consider a single signal at an unknown location and then turn to the case of several weak signals.

Let $X_1,\ldots,X_n$ be independent random vectors with common
unknown mean $\mu$. Write
\begin{equation}
\label{eq:sparse-model}
 X_i=\mu+\epsilon_i\in\R^p,\qquad
 \E\epsilon_i=0,\qquad
 \sigma_j^2=\frac1n\sum_{i=1}^n\E\epsilon_{ij}^2>0,
 \qquad n\ge2.
\end{equation}
For a fixed joint law of the errors, let $\Pp_\mu$ and $\E_\mu$ denote
probability and expectation under the mean vector $\mu$. Throughout this section, \eqref{ass:marginal} and \eqref{ass:envelope} refer to the standardized errors
$Y_{ij}=\epsilon_{ij}/\sigma_j$, and \eqref{ass:absgap} refers to their aggregate correlation matrix $R_n=n^{-1}\sum_i\E(Y_iY_i^\top)$. We test the global null hypothesis $H_0:\mu=\mu^0$ against sparse alternatives in which $\mu$ and $\mu^0$ differ
in only a few coordinates.

\subsection{Test construction and simultaneous inference}

Write $\bar X_j=n^{-1}\sum_iX_{ij}$ and
$S_j=\sum_i(X_{ij}-\bar X_j)^2$. For a candidate mean
$\theta\in\R^p$, define
\begin{equation}
\label{eq:sparse-statistic}
 T_j(\theta)=
 \frac{\sum_i(X_{ij}-\theta_j)}
      {\bigl\{\sum_i(X_{ij}-\theta_j)^2\bigr\}^{1/2}},\qquad
 M(\theta)=\max_{j\le p}|T_j(\theta)|.
\end{equation}
As in Section~\ref{sec:bootstrap}, let $e_1,\ldots,e_n$ be
i.i.d.\ standard normal variables independent of the observations.
Using the same multiplier $e_i$ for all coordinates of $X_i$,
define
\begin{equation}
\label{eq:sparse-bootstrap}
 M_n^*=\max_{j\le p}
       \frac{\bigl|\sum_i e_i(X_{ij}-\bar X_j)\bigr|}{\sqrt{S_j}},\qquad
 \widehat c_{1-\alpha}=\inf\{x\ge0:\cstar(M_n^*\le x)\ge1-\alpha\}.
\end{equation}
The bootstrap test, denoted as
\[
\varphi_{n,\alpha}(\mu^0)
=\mathbf1\bigl\{M(\mu^0)>\widehat c_{1-\alpha}\bigr\} ,
\]
rejects $H_0$ when $M(\mu^0)>\widehat c_{1-\alpha}$. Inverting the test gives simultaneous confidence intervals
for the coordinates of $\mu$. For $0\le c<\sqrt n$, set
\begin{equation*}
 h_n(c)=\frac{c}{\sqrt{1-c^2/n}},\quad
 w_j(c)=\frac{\sqrt{S_j}}{n}h_n(c),\quad
 \mathcal C(c)=\prod_{j=1}^p
       [\bar X_j-w_j(c),\bar X_j+w_j(c)].
\end{equation*}
For $c\ge\sqrt n$, set $\mathcal C(c)=\R^p$.
Writing $\widehat\sigma_{j,n}^2=S_j/n$, we have
\begin{equation*}
 M(\theta)>c
 \quad\Longleftrightarrow\quad
 \sqrt n|\bar X_j-\theta_j|>\widehat\sigma_{j,n}h_n(c)
 \quad\text{for some }j\le p,
 \qquad 0\le c<\sqrt n.
\end{equation*}
It follows that $\mathcal C(c)=\{\theta:M(\theta)\le c\}$.
The simultaneous confidence intervals also provide a simple
procedure for signal selection. We declare a signal in
coordinate $j$ if the $j$th interval in $\mathcal C(\widehat c_{1-\alpha})$ excludes $\mu_j^0$. Let $\widehat{\mathcal S}_\alpha$ denote the set of selected
coordinates.

The next proposition gives relative error bounds for the test
size and the simultaneous noncoverage probability. It also
establishes asymptotic strong control of the familywise error
rate at fixed or vanishing nominal levels.

\begin{proposition}
\label{g04-main-a:simultaneous}
Let $0<\alpha_n\le\bar\alpha<1$. Suppose that the standardized
errors in \eqref{eq:sparse-model} satisfy the assumptions of
part~\textup{(i)} or \textup{(ii)} of Theorem~\ref{thm:calibration}.
Let $e_{n,\alpha_n}$ be the corresponding rate in
\eqref{eq:calibration-conditions}. Then, for all sufficiently large $n$,
\begin{equation*}
 \begin{aligned}
 \biggl|\frac{\Pp_{\mu^0}\{\varphi_{n,\alpha_n}(\mu^0)=1\}}
                    {\alpha_n}-1\biggr|
 &\le Ce_{n,\alpha_n}\longrightarrow0,\\
 \biggl|\frac{\Pp_\mu\{\mu\notin\mathcal C(\widehat c_{1-\alpha_n})\}}
                    {\alpha_n}-1\biggr|
 &\le Ce_{n,\alpha_n}\longrightarrow0.
 \end{aligned}
\end{equation*}
Let $\mathcal H_0(\mu)=\{j:\mu_j=\mu_j^0\}$. Then
\begin{equation*}
 \Pp_\mu\{\widehat{\mathcal S}_{\alpha_n}\cap\mathcal H_0(\mu)\ne\varnothing\}
 \le\alpha_n\{1+Ce_{n,\alpha_n}\}.
\end{equation*}
For a fixed joint law of the errors, the last two bounds hold
uniformly over $\mu\in\R^p$.
\end{proposition}

\begin{remark}
Centering removes $\mu$ from $M_n^*$, and $M(\mu)$ depends
only on the errors. Applying Theorem~\ref{thm:calibration} to
the errors therefore gives the first two bounds. The third
follows because a false selection implies that at least one
confidence interval fails to cover its true mean.

For a fixed error law, the probability of at least one false
selection is maximized at the global null, where it equals the
rejection probability, $\alpha_n\{1+o(1)\}$. Thus this probability
tends to zero uniformly over $\mu$ if and only if $\alpha_n\to0$.
For related results on sparse Gaussian detection, see Donoho and
Jin~\cite[Theorems~1.2 and~1.3]{donohojin2004}.
Fan et al.~\cite{fanhallyao2007} also emphasized the need for
accurate calibration at vanishing per-test significance levels
in simultaneous $t$-testing.
\end{remark}

\subsection{Power and a one-sparse minimax boundary}
We first study how signal strength affects the power of the
bootstrap test. For a single signal at an unknown location,
we then determine how the minimax separation boundary depends
on the nominal level.

Conditional on the observations, $T_{n,j}^*$ in \eqref{eq:boot-centered}
is standard normal if $S_j>0$ and is zero otherwise.
A union bound therefore gives, for every sample,
\begin{equation}
\label{eq:sparse-critical-upper}
 \widehat c_{1-\alpha}
 \le b_{p,\alpha}
 :=\sqrt{2\log(2p/\alpha)},
 \qquad 0<\alpha<1.
\end{equation}
Let $\Delta_j=\sqrt n\,|\mu_j-\mu_j^0|/\sigma_j$ denote the
standardized signal strength at coordinate $j$. The next proposition gives finite-sample lower bounds on power and signal selection probabilities, as well as upper bounds on the expected half-widths of the simultaneous confidence intervals.

\begin{proposition}
\label{g04-main-a:power}
Suppose that \eqref{eq:sparse-model} and \eqref{ass:marginal}
hold. Let $0<\alpha<1$ and $b_{p,\alpha}<\sqrt n$.
If coordinate $j$ satisfies
\begin{equation}\label{eq:sparse-finite-power-condition}
 \Delta_j>a+\sqrt{1+v}\,h_n(b_{p,\alpha})
\end{equation}
for some $a,v>0$, then
\begin{equation}
\label{eq:sparse-finite-power}
 \Pp_\mu\{\varphi_{n,\alpha}(\mu^0)=1\}
 \ge\Pp_\mu\{j\in\widehat{\mathcal S}_\alpha\}
 \ge1-a^{-2}-2^{r/2}K n^{-(r-2)/2}v^{-r/2}.
\end{equation}
If \eqref{eq:sparse-finite-power-condition} holds with the same
$a,v$ for all $j$ in a set $\mathcal S$ of size $s_0$, then
\begin{equation*}
 \Pp_\mu\{\mathcal S\subseteq\widehat{\mathcal S}_\alpha\}
 \ge1-s_0\{a^{-2}+2^{r/2}K n^{-(r-2)/2}v^{-r/2}\}.
\end{equation*}
For every $\mu$, the expected half-widths satisfy
$\E_\mu w_j(\widehat c_{1-\alpha})
 \le\frac{\sigma_j\sqrt{n-1}}{n}h_n(b_{p,\alpha})$, $j\le p$.

Now let $0<\alpha_n<1$ and suppose that, for some fixed $\eta>0$,
\begin{equation}
\label{eq:sparse-single-consistency}
 \log(p/\alpha_n)\to\infty,\qquad \log(p/\alpha_n)=o(n), \qquad
 \max_{1 \le j\le p}\Delta_j\ge(1+\eta)\sqrt{2\log(2p/\alpha_n)}.
\end{equation}
Then $\Pp_\mu\{\varphi_{n,\alpha_n}(\mu^0)=1\}\to1$.

Under the assumptions of Proposition~\ref{g04-main-a:simultaneous}
alone, the following bound on the half-widths holds for every
$\mu\in\R^p$.
\[
 \max_{j\le p}
 \frac{\sqrt n\,w_j(\widehat c_{1-\alpha_n})}{\sigma_j b_{p,\alpha_n}}
 \le1+o_{\Pp}(1).
\]
\end{proposition}

Chebyshev's inequality for the sample mean gives the term
$a^{-2}$ in \eqref{eq:sparse-finite-power}. The second error
term follows from a moment inequality of order $r/2$ for the
centered sum of squared errors.

To examine whether the threshold in \eqref{eq:sparse-single-consistency}
is sharp for a single signal at an unknown location, we consider
a class of Gaussian scale mixtures that includes distributions
with infinite fourth moments. We first verify that the bootstrap
test has size $\alpha_n\{1+o(1)\}$ uniformly over the null
distributions in this class.

\begin{example}
\label{ex:sparse-minimax}
Fix $2<r\le3$, $r<\nu<4$, $A_0,C_A\ge1$ and $0\le\rho_0\le1$.
Let $\mathfrak P_{n,p}$ be the class of models of the form
\begin{equation*}
 \begin{gathered}
 X_i=\mu+D_\sigma a_i A_i Z_i,\qquad
 D_\sigma=\operatorname{diag}(\sigma_1,\ldots,\sigma_p),\quad\sigma_j>0,\\
 Z_i\sim N(0,R),\qquad R_{jj}=1,\qquad
 \max_{j<k}|R_{jk}|\le\rho_0,\\
 0\le a_i\le A_0,\qquad \frac1n\sum_i a_i^2=1,\qquad
 \E A_i^2=1,\qquad \Pp(A_i>x)\le C_Ax^{-\nu}\quad\text{for }x>0.
 \end{gathered}
\end{equation*}
The $a_i$ are deterministic. The pairs $(A_i,Z_i)$ are
independent across $i$, and each $A_i$ is nonnegative and
independent of $Z_i$. Then $R_n=R$, and \eqref{ass:marginal}
and \eqref{ass:envelope} hold uniformly over $\mathfrak P_{n,p}$
with $B_n=C\sqrt{\ell_p}$.

Taking $a_i=A_i=1$ gives the i.i.d.\ Gaussian model. If instead
$A_i=\sqrt{(\nu-2)/\nu}\,V_i$ with $\Pp(V_i>x)=x^{-\nu}$ for
$x\ge1$, then $\E A_i^2=1$ but $\E|X_{ij}|^4=\infty$ for
all $j$ whenever $a_i>0$.

Let $\mathfrak P_{n,p}^{\,0}$ denote the subclass with $\mu=\mu^0$.
For $0<\alpha_n\le\bar\alpha<1$, suppose that the assumptions of
either part of Theorem~\ref{thm:calibration} hold with
$B_n=C\sqrt{\ell_p}$. Then
\begin{equation*}
 \sup_{P\in\mathfrak P_{n,p}^{\,0}}
 \biggl|\frac{\E_P\varphi_{n,\alpha_n}(\mu^0)}{\alpha_n}-1\biggr|
 \le Ce_{n,\alpha_n}\longrightarrow0.
\end{equation*}
In particular, let $\alpha_n=n^{-a}$ for any fixed $a>0$.
In both dimension regimes considered below, part~(i) of
Theorem~\ref{thm:calibration} applies even when $\rho_0=1$.
For $p\asymp n^D$ with fixed $D>0$, the relative size error is
$O\bigl\{n^{-(r-2)/(2r+2)}(\log n)^{(2r-1)/(r+1)}\bigr\}$.
For exponentially growing $p$, the error is $O(n^{-\eta_g})$ for
\begin{equation}
\label{eq:sparse-exponential-regime}
 \log p\asymp n^d,\qquad
 0<d<\frac{r-2}{4r-2},\qquad
 \eta_g=\frac{(r-2)/2-(2r-1)d}{r+1}.
\end{equation}
If $\rho_0<1$, part~(ii) covers all levels $0<\alpha_n\le\bar\alpha<1$
with $\log(1/\alpha_n)=o(n^{1-2/r})$ in both ranges of $p$.
\end{example}

In the setting of Example~\ref{ex:sparse-minimax}, let
$L_*=\log(p/\alpha_n)$. For $t>0$ and $C_0>0$, define
\begin{equation*}
 \begin{aligned}
 \mathcal A_n(t)&=\{P\in\mathfrak P_{n,p}:
       \#\{j:\mu_j\ne\mu_j^0\}=1,\ \max_j\Delta_j\ge t\},\\
 \mathcal T_n(C_0\alpha_n)&=
 \{\psi:\R^{n\times p}\to[0,1]:
       \sup_{P\in\mathfrak P_{n,p}^{\,0}}\E_P\psi\le C_0\alpha_n\}.
 \end{aligned}
\end{equation*}
Each alternative in $\mathcal A_n(t)$ has a single signal of
strength at least $t$ at an unknown location. The class
$\mathcal T_n(C_0\alpha_n)$ consists of all measurable, possibly
randomized tests of size at most $C_0\alpha_n$ over
$\mathfrak P_{n,p}^{\,0}$. The following theorem shows that the threshold in
\eqref{eq:sparse-single-consistency} is sharp to first order
for one-sparse alternatives as $\alpha_n\to0$.

\begin{theorem}\label{thm:one-sparse}
Suppose that $\alpha_n\to0$ and that the assumptions of
part~\textup{(i)} or \textup{(ii)} of Theorem~\ref{thm:calibration}
hold uniformly over the class in Example~\ref{ex:sparse-minimax}
with $B_n=C\sqrt{\ell_p}$. For any fixed $0<\eta<1$ and
$0<C_0<\infty$,
\begin{equation}
\label{eq:sparse-minimax-bounds}
 \begin{aligned}
 \inf_{P\in\mathcal A_n((1+\eta)\sqrt{2L_*})}
       \E_P\varphi_{n,\alpha_n}(\mu^0)&\longrightarrow1,\\
 \sup_{\psi\in\mathcal T_n(C_0\alpha_n)}
 \inf_{P\in\mathcal A_n((1-\eta)\sqrt{2L_*})}
       \E_P\psi&\longrightarrow0.
 \end{aligned}
\end{equation}
\end{theorem}

The first limit in \eqref{eq:sparse-minimax-bounds} follows from
Proposition~\ref{g04-main-a:power}, since
\[
 h_n(b_{p,\alpha_n})\sim b_{p,\alpha_n}
 =\{2(L_*+\log 2)\}^{1/2}\sim\sqrt{2L_*}.
\]
To prove the second limit, we average the likelihood ratios over
the $p$ possible signal locations in the independent Gaussian submodel.

By Example~\ref{ex:sparse-minimax}, the bootstrap test satisfies
the size constraint for any fixed $C_0>1$ once $n$ is sufficiently
large. It therefore attains the minimax separation boundary for
one-sparse alternatives over $\mathfrak P_{n,p}$. On the scale
$|\mu_j-\mu_j^0|/\sigma_j$, the boundary is
\[
 \sqrt{\frac{2\log(p/\alpha_n)}{n}}.
\]
Fix $0<\eta<1$. The power of the bootstrap test tends to one
uniformly over one-sparse alternatives with a shift of at least
$1+\eta$ times this boundary. At $1-\eta$ times the boundary,
every test satisfying the size constraint has power tending to
zero along some sequence of one-sparse alternatives.

Consider the test that rejects when $M(\mu^0)>b$, where
$b=b_{p,\alpha_n}$ is the deterministic bound in
\eqref{eq:sparse-critical-upper}. By the proof of
Proposition~\ref{g04-main-a:power}, this test has the same lower
bound on power and hence attains the same first-order separation
boundary. It is, however, conservative. Since $b=o(n^{1/2-1/r})$,
the moderate deviation theorem of Jing et al.~\cite{jsw2003},
a union bound and Mills' ratio give
\[
 \sup_{P\in\mathfrak P_{n,p}^{\,0}}P\{M(\mu^0)>b\}
 \le \{1+o(1)\}2p\bPhi(b)=O(\alpha_n/b)=o(\alpha_n).
\]
The bootstrap critical value adapts to the dependence among
coordinates and yields a null rejection probability of
$\alpha_n\{1+o(1)\}$ uniformly over $\mathfrak P_{n,p}^{\,0}$.
Thus the bootstrap test attains the same first-order separation
boundary while maintaining relative size accuracy at vanishing
nominal levels.

\begin{remark}
The benefit of the Cram\'er-type approximation in this application
lies in calibrating the test at vanishing nominal levels.
To compare it with the Berry--Esseen bound in \eqref{eq:intro-be},
consider the subclass of Example~\ref{ex:sparse-minimax} satisfying
$\sup_{i,j}\E\exp(Y_{ij}^2/K_0^2)\le2$ for some fixed $K_0>0$.
Let $p\asymp n^D$ and $\alpha_n=n^{-a}$ for fixed $D,a>0$.

Suppose first that $R_n$ is known and choose $c_{n,\alpha_n}$
so that $q_n(c_{n,\alpha_n})=\alpha_n$. For the standardized
sums, \eqref{eq:intro-be} gives an absolute error bound of order
$n^{-1/4}L_{n,p}^{5/4}$. By Bernstein's inequality for the sums
of squares and Gaussian anti-concentration~\cite{cck2015comparison},
self-normalization adds an error of order $n^{-1/2}L_{n,p}^{3/2}$.
Dividing by $\alpha_n$ gives
\[
 \biggl|\frac{\Pp_{\mu^0}\{M(\mu^0)>c_{n,\alpha_n}\}}{\alpha_n}-1\biggr|
 \le Cn^{a-1/4}(\log n)^{5/4}.
\]
On the same subclass, we may take $r=3$ and $B_n=C\sqrt{\ell_p}$.
Proposition~\ref{g04-main-a:simultaneous} and
Theorem~\ref{thm:calibration}(i) then give
\[
 \biggl|\frac{\Pp_{\mu^0}\{\varphi_{n,\alpha_n}(\mu^0)=1\}}
 {\alpha_n}-1\biggr|=O\bigl\{n^{-1/8}(\log n)^{5/4}\bigr\}=o(1).
\]
Thus, for every fixed $a>0$, the Cram\'er-type approximation
guarantees relative size accuracy for the bootstrap test.
For $a\ge1/4$, the Berry--Esseen bound in \eqref{eq:intro-be}
alone is inconclusive even when $R_n$ is known.
\end{remark}

\subsection{Several weak signals under dependent noise}
By Proposition~\ref{g04-main-a:power}, a single sufficiently
strong signal ensures consistency of the bootstrap test.
We now show that the test can also detect several weaker signals,
even when each falls below the threshold in
\eqref{eq:sparse-single-consistency}. We study how sparsity and
dependence among coordinates affect its power under finite moment
assumptions.

Assume \eqref{ass:envelope} for the standardized errors and suppose that
\begin{equation}
\tag{A.1}\label{eq:sparse-noise-conditions}
 p\longrightarrow\infty,
 \qquad
 \frac{B_n^r\ell_p^{3r/2-1}}{n^{(r-2)/2}}\longrightarrow0.
\end{equation}
For $0<\alpha_n\le\bar\alpha<1$ with
$\log(1/\alpha_n)=O(\log p)$, we have $u_n=O(\sqrt{\ell_p})$.
Hence \eqref{eq:sparse-noise-conditions} implies $J_{n,r}(u_n)\to0$.
By Theorem~\ref{thm:calibration}(i), the null rejection probability
is $\alpha_n\{1+o(1)\}$ for arbitrary $R_n$. To study power, we impose two conditions on $R_n$.
For some fixed $\tau\in(0,1]$, suppose that
\begin{equation}
\tag{A.2}\label{eq:sparse-covariance-class}
 \begin{gathered}
 R_n=Q_n+\tau^2\Gamma_n,\qquad Q_n\succeq0,\quad\Gamma_n\succeq0,\\
 (Q_n)_{jj}=1-\tau^2,\qquad(\Gamma_n)_{jj}=1,\qquad \omega_n:=\E\norm{Z^{Q_n}}_\infty=o(\sqrt{\log p}).
 \end{gathered}
\end{equation}
For a deterministic sequence $\gamma_n\downarrow0$, assume that
\begin{equation}
\tag{A.3}\label{eq:sparse-correlation-graph}
 d_n:=\max_{j\le p}
       \#\{k\ne j:|(\Gamma_n)_{jk}|>\gamma_n\},\qquad
 \log(d_n+1)=o(\log p).
\end{equation}
The matrix $Q_n$ may be dense, provided its Gaussian maximum is negligible on the $\sqrt{\log p}$ scale. In each row of $\Gamma_n$, at most $d_n$ off-diagonal entries exceed $\gamma_n$ in absolute value. When $\tau=1$, we have $Q_n=0$. Condition~\eqref{eq:sparse-correlation-graph}
allows block diagonal correlation matrices with blocks of size
$p^{o(1)}$ and arbitrary within-block correlations, including
perfect correlation. It also allows dense matrices whose
off-diagonal entries tend uniformly to zero. More generally, $\operatorname{rank}(Q_n)=o(\log p)$ suffices
for the bound on $\omega_n$ in \eqref{eq:sparse-covariance-class},
since $\omega_n\le\sqrt{(1-\tau^2)\operatorname{rank}(Q_n)}$.
For instance, if $R_n=\rho\mathbf1_p\mathbf1_p^\top+(1-\rho)I_p$
with fixed $0\le\rho<1$, we may take $Q_n=\rho\mathbf1_p\mathbf1_p^\top$,
$\tau=\sqrt{1-\rho}$ and $\Gamma_n=I_p$.
As we shall see, $\tau$ determines the leading term of the
bootstrap critical value at a fixed nominal level.

Following Donoho and Jin~\cite{donohojin2004} and Hall and
Jin~\cite{halljin2010}, we use $\beta\in(0,1)$ and $\varrho>0$
to describe sparsity and signal strength, respectively.
For each error law, let $\mathcal B_n(\beta,\varrho)$ consist
of all mean vectors $\mu$ such that
\[
 \#\bigl\{j\le p:\Delta_j\ge\sqrt{2\varrho\log p}\bigr\}
 \ge\lfloor p^{1-\beta}\rfloor.
\]
The shifts may have arbitrary signs. For exactly
$\lfloor p^{1-\beta}\rfloor$ nonzero shifts of common standardized
magnitude $\sqrt{2\varrho\log p}$, part~(i) of the following
theorem gives a sharp transition in power at a fixed nominal level.
Part~(ii) establishes minimax optimality in the very sparse
regime $3/4\le\beta<1$ for classes of error laws containing
the specified Gaussian submodel.

\begin{theorem}
\label{cor:sparse-power}
Assume \eqref{ass:envelope} and
\eqref{eq:sparse-noise-conditions}--\eqref{eq:sparse-correlation-graph}.
Fix $\alpha,\beta\in(0,1)$ and $\varrho>0$.

\textup{(i)} The detection boundary of the bootstrap test is
$\varrho_\tau(\beta)=\tau^2\bigl(1-\sqrt{1-\beta}\bigr)^2$.
Specifically,
\begin{equation}\label{eq:sparse-factor-power}
 \sqrt{\varrho}+\tau\sqrt{1-\beta}>\tau
 \quad\Longrightarrow\quad
 \inf_{\mu\in\mathcal B_n(\beta,\varrho)}
 \Pp_\mu\{\varphi_{n,\alpha}(\mu^0)=1\}\longrightarrow1.
\end{equation}
If $\varrho<\varrho_\tau(\beta)$, the rejection probability
converges to $\alpha$ uniformly over all $\mu$ with at most
$\lfloor p^{1-\beta}\rfloor$ nonzero shifts and
$\max_j\Delta_j\le\sqrt{2\varrho\log p}$.

\textup{(ii)} Let $3/4\le\beta<1$. Suppose the assumptions hold
uniformly over a class of error laws for fixed $r$ and $\tau$.
If the class contains the i.i.d.\ Gaussian model with unit
marginal variances and equicorrelation $1-\tau^2$, then
$\varrho_\tau(\beta)$ is minimax over this class.
Above the boundary, \eqref{eq:sparse-factor-power} holds uniformly
over the class. Below it, every test of asymptotic level $\alpha$
over the class has power at most $\alpha+o(1)$ along some sequence
of means $\mu_n\in\mathcal B_n(\beta,\varrho)$ in the Gaussian
submodel.
\end{theorem}

\begin{remark}
The proof of \eqref{eq:sparse-factor-power} combines Slepian's
inequality~\cite{slepian1962} with the local Gaussian and
bootstrap approximations underlying Sections~\ref{sec:gaussian}
and~\ref{sec:bootstrap}. Among the signal coordinates, the
maximum of the absolute Studentized statistics
$\sqrt n\,|\bar X_j-\mu_j^0|/\widehat\sigma_{j,n}$, divided by
$\sqrt{2\log p}$, is at least
$\sqrt{\varrho}+\tau\sqrt{1-\beta}-o_{\Pp}(1)$.
The second term comes from the maximum of the self-normalized
error sums with signs chosen to match the mean shifts.
The corresponding critical value
$h_n(\widehat c_{1-\alpha})/\sqrt{2\log p}$ converges in
probability to $\tau$.

For each alternative below the boundary in part~(i), we use the
same errors under the null and the alternative. Centering leaves
the bootstrap critical value unchanged. With probability tending
to one, the absolute test statistics on the support of $\mu-\mu^0$
lie below this critical value under both models. On this event,
the two decisions agree. Hence the power converges to $\alpha$.
\end{remark}

For $\tau=1$, Theorem~\ref{cor:sparse-power} recovers the
classical detection boundary for the maximum test under
independent Gaussian noise,
$\varrho_1(\beta)=\bigl(1-\sqrt{1-\beta}\bigr)^2$.
This boundary is minimax for $3/4\le\beta<1$~\cite{donohojin2004}.
For $1/2<\beta<1$, Hall and Jin~\cite[Theorem~3.9]{halljin2008}
proved consistency of the maximum test above this boundary
under a correlation decay assumption. They later developed
innovated higher criticism for correlated Gaussian
noise~\cite{halljin2010}.
Delaigle et al.~\cite{delaiglehalljin2011} studied higher
criticism based on bootstrap-calibrated $t$-statistics for
independent coordinates and i.i.d.\ observations.

Under \eqref{ass:envelope} and
\eqref{eq:sparse-noise-conditions}--\eqref{eq:sparse-correlation-graph},
our Gaussian and multiplier bootstrap approximations yield the
detection boundary for the maximum test with dependent coordinates
and finite $r$th moments, $2<r\le3$. The observations need not
be identically distributed. In the equicorrelated model above,
the required standardized signal strength at a fixed nominal
level is $\sqrt{1-\rho}$ times that under independence.

We conclude by examining how the sufficient condition for
consistency changes when $\alpha_n\to0$.
If $\log(1/\alpha_n)=o(\log p)$, \eqref{eq:sparse-factor-power}
continues to hold with $\alpha_n$ in place of $\alpha$.
If instead $\log(1/\alpha_n)/\log p\to a_*\in(0,\infty)$,
then $b_{p,\alpha_n}/\sqrt{2\log p}\to\sqrt{1+a_*}$.
In this case, the upper bound in \eqref{eq:sparse-critical-upper}
gives the following sufficient condition.
\begin{equation*}
 \sqrt{\varrho}+\tau\sqrt{1-\beta}>\sqrt{1+a_*}
 \quad\Longrightarrow\quad
 \inf_{\mu\in\mathcal B_n(\beta,\varrho)}
 \Pp_\mu\{\varphi_{n,\alpha_n}(\mu^0)=1\}\longrightarrow 1.
\end{equation*}
For instance, if $\tau=1$, $p\asymp n^D$ and $\alpha_n=n^{-a}$
for fixed $D,a>0$, then $a_*=a/D$ and the condition reduces to
$\sqrt{\varrho}+\sqrt{1-\beta}>\sqrt{1+a/D}$.

\section{Application: two-sample Studentized \texorpdfstring{$U$}{U}-statistics and
\texorpdfstring{$t$}{t}-tests}
\label{sec:u-statistics}

Many rank statistics and the difference of two sample means
can be written as two-sample $U$-statistics. In this section,
we study the accuracy of the jackknife multiplier bootstrap for
maxima of Studentized two-sample $U$-statistics. For general
kernels, we combine the Gaussian approximation of
Wu et al.~\cite{wu2026cramer} with the relative comparison
inequality for Gaussian maxima used in Section~\ref{sec:bootstrap}.
For the linear kernel $h(x,y)=x-y$ and comparable sample sizes,
we obtain explicit relative error bounds under weaker restrictions
on the dimension and establish relative size accuracy for the
bootstrap Welch test at vanishing nominal levels.

\subsection{Jackknife multiplier bootstrap for two-sample \texorpdfstring{$U$}{U}-statistics}
\label{sec:s5-two-sample-u}

Let $X_1,\ldots,X_{n_1}$ and $Y_1,\ldots,Y_{n_2}$ be two
independent samples in $\R^d$, with i.i.d.\ observations within
each sample. Write $\boldsymbol n=(n_1,n_2)$ and $n=\min(n_1,n_2)$.
Let $h=(h_1,\ldots,h_p)^\top\colon
(\R^d)^{s_1}\times(\R^d)^{s_2}\to\R^p$ be symmetric in each
sample, with fixed orders $1\le s_\nu<n_\nu$, $\nu=1,2$.
For index sets $I$ and $J$, write $X_I=(X_i:i\in I)$ and
$Y_J=(Y_k:k\in J)$, and let $1:s=\{1,\ldots,s\}$. Define
\begin{equation*}
 \theta =\E h(X_{1:s_1};Y_{1:s_2}),\qquad
 U_{\boldsymbol n}=\binom{n_1}{s_1}^{-1}\binom{n_2}{s_2}^{-1}
       \sum_{\substack{|I|=s_1\\|J|=s_2}}h(X_I;Y_J).
\end{equation*}
For $H=h(X_{1:s_1};Y_{1:s_2})$, the first-order projections are
\[
 g_1(x)=\E(H\mid X_1=x)-\theta,\qquad
 g_2(y)=\E(H\mid Y_1=y)-\theta.
\]
Write $g_\nu=(g_{\nu1},\ldots,g_{\nu p})^\top$ and set
\[
 \sigma_{1j}^2=\E g_{1j}(X_1)^2>0,\qquad
 \sigma_{2j}^2=\E g_{2j}(Y_1)^2>0,\qquad
 \varsigma_j^2=\sigma_{1j}^2+\sigma_{2j}^2.
\]
The linear projection of $U_{\boldsymbol n}$ has covariance
matrix $\Sigma_{\boldsymbol n}$ and correlation matrix
$R_{\boldsymbol n}$ given by
\begin{equation*}
 \Sigma_{\boldsymbol n}
   =\frac{s_1^2}{n_1}\Cov\{g_1(X_1)\}
     +\frac{s_2^2}{n_2}\Cov\{g_2(Y_1)\},\quad
 v_j^2=(\Sigma_{\boldsymbol n})_{jj},\quad
 (R_{\boldsymbol n})_{jk}
   =\frac{(\Sigma_{\boldsymbol n})_{jk}}{v_jv_k}.
\end{equation*}
Write $q_{\boldsymbol n}(x)=\Pp\bigl(\norm{Z^{R_{\boldsymbol n}}}_\infty>x\bigr)$.
In the moment conditions below, we write $g_1$ and $g_2$ for
$g_1(X_1)$ and $g_2(Y_1)$, respectively. For fixed $2<r\le3$,
$K,A\ge1$, $0<b_0\le1/\sqrt2$ and $0\le\rho_0<1$, we consider
the following conditions on the first-order projections.
\begin{align}
 \min_{\nu=1,2}\min_{j\le p}
       \frac{\sigma_{\nu j}}{\varsigma_j}
   &\ge b_0,
   \tag{B.1}\label{s5-ass:projection-balance}\\
 \max_{\nu=1,2}\max_{j\le p}
       \E|g_{\nu j}/\sigma_{\nu j}|^r
   &\le K,
   \tag{B.2}\label{s5-ass:projection-marginal}\\
 \max_{\nu=1,2}
       \E\Bigl[\max_{j\le p}|g_{\nu j}/\sigma_{\nu j}|^r\Bigr]
   &\le B_n^r,\qquad B_n\ge1.
   \tag{B.3}\label{s5-ass:projection-envelope}
\end{align}
For the kernel $h$ and the correlation matrix $R_{\boldsymbol n}$,
we further assume that
\begin{gather}
 |h_j(x_{1:s_1};y_{1:s_2})-\theta_j|^2 \le
 A\biggl\{
       \varsigma_j^2
       +\sum_{a=1}^{s_1}g_{1j}(x_a)^2
       +\sum_{b=1}^{s_2}g_{2j}(y_b)^2
   \biggr\},
 \qquad j\le p,
 \tag{B.4}\label{s5-ass:kernel-growth}\\
 \max_{j<k}|(R_{\boldsymbol n})_{jk}|\le\rho_0.
 \tag{B.5}\label{s5-ass:projection-correlation}
\end{gather}
Condition~\eqref{s5-ass:projection-balance} is a scale-invariant
version of the nondegeneracy condition in Wu et al.~\cite{wu2026cramer}.
It requires the two projection variances to be comparable for
each coordinate. Condition~\eqref{s5-ass:projection-marginal}
is a uniform version of the moment assumption in
Chang et al.~\cite[Theorem~2.2]{changshaozhou2016}, whereas
\eqref{s5-ass:projection-envelope} is the analogue of
\eqref{ass:envelope} for each projection vector.
Chen~\cite[condition~(E.2)]{chen2018ustat} imposed a related moment condition on the kernel itself. As in Chang et al.~\cite[equation~(2.7)]{changshaozhou2016},
condition~\eqref{s5-ass:kernel-growth} relates the growth of the
kernel to that of its first-order projections and thus allows
unbounded kernels.
Finally, \eqref{s5-ass:projection-correlation} applies
\eqref{ass:absgap} to $R_{\boldsymbol n}$.
The two sample sizes need not be of the same order. In particular,
$n_1/n_2$ may tend to zero or infinity.

Motivated by the classical jackknife method for $U$-statistics
(Arvesen~\cite{arvesen1969jackknife}), we follow
Chang et al.~\cite{changshaozhou2016} in estimating the first-order
projections. Specifically, let $q_{1i}$ be the average of
$h(X_I;Y_J)$ over all pairs $(I,J)$ with $|I|=s_1$, $|J|=s_2$
and $i\in I$. Define $q_{2k}$ analogously, replacing $i\in I$
by $k\in J$.
Since $n_\nu^{-1}\sum_{i=1}^{n_\nu}q_{\nu i}=U_{\boldsymbol n}$
for $\nu=1,2$, it is natural to center these averages at
$U_{\boldsymbol n}$. This leads to the jackknife scores and
Studentized statistics
\begin{equation}
\label{s5-eq:two-u-studentizer}
 \begin{gathered}
 \widehat g_{\nu i}=q_{\nu i}-U_{\boldsymbol n},\qquad
 \widehat\sigma_{\nu j}^{\,2}
   =\frac1{n_\nu-1}
      \sum_{i=1}^{n_\nu}\widehat g_{\nu i,j}^{\,2},
 \qquad \nu=1,2,\\
 \widehat v_j^{\,2}
   =\frac{s_1^2\widehat\sigma_{1j}^{\,2}}{n_1}
    +\frac{s_2^2\widehat\sigma_{2j}^{\,2}}{n_2},\qquad
 T_{\boldsymbol n,j}^{U}
   =\frac{U_{\boldsymbol n,j}-\theta_j}{\widehat v_j},
 \qquad
 M_{\boldsymbol n}^{U}
   =\max_{j\le p}|T_{\boldsymbol n,j}^{U}|.
 \end{gathered}
\end{equation}
To construct the bootstrap analogue of $M_{\boldsymbol n}^U$,
let $e_{\nu i}$, $\nu=1,2$, $i\le n_\nu$, be i.i.d.\ standard normal variables independent of the data. Applying these multipliers to the jackknife scores, we obtain
\begin{equation}
\label{s5-eq:two-u-bootstrap}
 T_{\boldsymbol n,j}^{U,*}
   =\sum_{\nu=1}^2\frac{s_\nu}{\sqrt{n_\nu(n_\nu-1)}}
       \sum_{i=1}^{n_\nu}e_{\nu i}
         \frac{\widehat g_{\nu i,j}}{\widehat v_j},\qquad
 M_{\boldsymbol n}^{U,*}=\max_{j\le p}|T_{\boldsymbol n,j}^{U,*}|.
\end{equation}
Conditional on the data, $(T_{\boldsymbol n,j}^{U,*})_{j\le p}$
is a centered Gaussian vector. Let $\widehat R_{\boldsymbol n}$
denote its conditional covariance matrix. Its $j$th diagonal
entry is one if $\widehat v_j>0$ and zero otherwise.

With $B_n$ as in \eqref{s5-ass:projection-envelope}, put
\begin{equation*}
 A_{n,r}=\frac{B_n^r\ell_p^{r-1}}{n^{(r-2)/2}},\qquad
 \varkappa_{\rho_0}
   =\frac{1-\rho_0}{2(1+\rho_0)},\qquad
 \kappa_*(r,\rho_0)
   =\frac{\varkappa_{\rho_0}(r-2)}
          {r+1+2\varkappa_{\rho_0}}.
\end{equation*}
The following theorem shows how the jackknife multiplier
bootstrap can be used to estimate $q_{\boldsymbol n}(x)$ and,
in turn, to approximate $\Pp(M_{\boldsymbol n}^U>x)$.

\begin{theorem}
\label{s5-prop:two-u}
Assume \eqref{s5-ass:projection-balance} and
\eqref{s5-ass:projection-envelope}--\eqref{s5-ass:projection-correlation}.
There exist constants $c,C>0$ and $n_0$ depending only on
$r,A,b_0,\rho_0,s_1,s_2$ with the following property.
If $n\ge n_0$, $t\ge1$ and $tA_{n,r}\le c$, there is an event
$\mathcal E_{\boldsymbol n}(t)$ determined by the data with
$\Pp\{\mathcal E_{\boldsymbol n}(t)^c\}\le C/t$.
On this event, all $\widehat v_j$ are positive and
\begin{equation}
\label{s5-eq:two-u-bootstrap-event}
 \sup_{x\ge0}
 \biggl|
   \frac{\cstar(M_{\boldsymbol n}^{U,*}>x)}
        {q_{\boldsymbol n}(x)}-1
 \biggr|
 \le C(tA_{n,r})^{2/r}.
\end{equation}

Suppose in addition that \eqref{s5-ass:projection-marginal} holds.
Fix $0\le\kappa<\kappa_*(r,\rho_0)$. If $p\le n^\kappa$ and
$u_n=o(n^{1/2-1/r})$, then
\begin{equation}
\label{s5-eq:two-u-direct}
 \sup_{0\le x\le u_n}
 \biggl|
   \frac{\cstar(M_{\boldsymbol n}^{U,*}>x)}
        {\Pp(M_{\boldsymbol n}^{U}>x)}-1
 \biggr|
 \xrightarrow{\Pp} 0.
\end{equation}
\end{theorem}

\begin{remark}
A difficulty in proving \eqref{s5-eq:two-u-bootstrap-event}
is that the jackknife scores $\widehat g_{\nu i}$ share
observations and hence cannot be treated as independent.
To see how we handle this dependence, consider $q_{1i}$.
Given $X_i$, kernel evaluations that share $X_i$ but use
disjoint blocks of the other observations are independent
with mean $\theta+g_1(X_i)$. Averaging these values over permutations of the
other observations within each sample recovers $q_{1i}$.
Jensen's inequality and a moment inequality for independent
sums then bound the $r$th moment of
$\max_{j\le p}\bigl|(q_{1i,j}-\theta_j-g_{1j}(X_i))/\sigma_{1j}\bigr|$.
We argue similarly for $q_{2k}$. Combining these bounds with
the covariance estimates for the first-order projections yields
$\ell_p\norm{\widehat R_{\boldsymbol n}-R_{\boldsymbol n}}_{\max}
\le C(tA_{n,r})^{2/r}$ on $\mathcal E_{\boldsymbol n}(t)$.
The relative comparison inequality for Gaussian maxima now
gives \eqref{s5-eq:two-u-bootstrap-event}. To obtain \eqref{s5-eq:two-u-direct}, we combine
\eqref{s5-eq:two-u-bootstrap-event} with the Gaussian approximation
for $M_{\boldsymbol n}^U$. Since the maximum of nonnegative
terms is bounded by their sum, \eqref{s5-ass:projection-marginal}
allows us to replace $B_n^r$ in \eqref{s5-ass:projection-envelope}
by $\min(B_n^r,Kp)$. With this choice, $A_{n,r}\to0$ whenever
$p\le n^\kappa$ for some fixed $0\le\kappa<(r-2)/2$.
Since $\kappa_*(r,\rho_0)<(r-2)/2$, the restriction
$p\le n^\kappa$ with $\kappa<\kappa_*(r,\rho_0)$ in
\eqref{s5-eq:two-u-direct} comes from the Gaussian approximation
for high-dimensional $U$-statistics in
Theorem~4.2 of Wu et al.~\cite{wu2026cramer}.
\end{remark}

To test $H_0:\theta=\theta^0$, we replace $\theta$ in
\eqref{s5-eq:two-u-studentizer} by $\theta^0$ and reject $H_0$
if the resulting maximum exceeds the conditional $(1-\alpha_n)$
quantile of $M_{\boldsymbol n}^{U,*}$.
To control the rejection probability at this random critical
value, we combine \eqref{s5-eq:two-u-bootstrap-event} and the
Gaussian approximation of Wu et al.~\cite[Theorem~4.2]{wu2026cramer}
with Proposition~\ref{prop:quantile-transfer}.
Under the assumptions for \eqref{s5-eq:two-u-direct}, the null
rejection probability is $\alpha_n\{1+o(1)\}$ provided that
$0<\alpha_n\le\bar\alpha<1$ and
\[
  \frac{\min(B_n^r,Kp)\ell_p^{r-1}}{n^{(r-2)/2}}
  =o(\alpha_n).
\]
Indeed, with $B_n^r$ replaced by $\min(B_n^r,Kp)$, taking
$t=(\alpha_n A_{n,r})^{-1/2}$ gives $tA_{n,r}\to0$ and
$1/t=o(\alpha_n)$. Thus the bound in \eqref{s5-eq:two-u-bootstrap-event}
tends to zero and $\Pp\{\mathcal E_{\boldsymbol n}(t)^c\}=o(\alpha_n)$. At a fixed nominal level, this condition follows from the restriction
on $p$ in Theorem~\ref{s5-prop:two-u}. For $r=3$ and fixed $p$, the sufficient condition reduces to $\sqrt n\,\alpha_n\to\infty$.

For the linear kernel $h(x,y)=x-y$, we can work directly with
the two sample means. For samples of comparable size, the
results in the next two subsections allow $p$ to grow faster
and the nominal level to tend to zero more rapidly. Moreover,
the observations within each sample need not be identically
distributed.

\subsection{Two-sample mean contrasts}
\label{sec:s5-two-sample-mean}

For $d=p$, $s_1=s_2=1$ and $h(x,y)=x-y$, we have
\[
 U_{\boldsymbol n}=\bar X-\bar Y,\qquad
 \widehat g_{1i}=X_i-\bar X,\qquad
 \widehat g_{2k}=-(Y_k-\bar Y).
\]
Thus the coordinates in \eqref{s5-eq:two-u-studentizer} reduce
to Welch's two-sample $t$-statistics, and the bootstrap in
\eqref{s5-eq:two-u-bootstrap} centers each sample separately.
For $p=1$, Cao~\cite{cao2007twosample} and Chang et al.~\cite{changshaozhou2016} studied moderate deviations for the two-sample $t$-statistic. In high dimensions, Xue and Yao~\cite{xueyao2020} obtained a Berry--Esseen-type bound for
the multiplier bootstrap under sub-exponential marginal tails.
Their test is based on unstudentized mean differences.
Here we consider the maximum of the absolute Welch statistics
and its bootstrap calibration under finite $r$th moment
conditions, $2<r\le3$.

Let $X_i^{(a)}\in\R^p$, $1\le i\le n_a$, $a=1,2$,
be independent with $\E X_i^{(a)}=\mu_a$. Write
$\epsilon_i^{(a)}=X_i^{(a)}-\mu_a$, $\theta=\mu_1-\mu_2$ and
$N=n_1+n_2$. In this subsection and the next, all asymptotic
statements are understood as $N\to\infty$. For $j\le p$, let
$v_j^2=\Var(\bar X_j^{(1)}-\bar X_j^{(2)})>0$.
Assume $n_1,n_2\ge2$. Unless otherwise stated, suppose that
$\min(n_1,n_2)\ge\lambda_0 N$ for some fixed $0<\lambda_0\le1/2$.
To express the centered and standardized mean difference as
a sum of independent random vectors, define
\begin{equation}
\label{eq:s5-t-standardized-array}
 \begin{aligned}
 A_{ij}=\frac{\sqrt N\,\epsilon_{ij}^{(1)}}{n_1v_j},
   &&1\le i\le n_1,\qquad
 A_{n_1+k,j}=-\frac{\sqrt N\,\epsilon_{kj}^{(2)}}{n_2v_j},
   &&1\le k\le n_2.
 \end{aligned}
\end{equation}
Then, for $j\le p$,
\[
 \frac1{\sqrt N}\sum_{l=1}^N A_{lj}
 =\frac{\bar X_j^{(1)}-\bar X_j^{(2)}-\theta_j}{v_j}.
\]
Writing $A_l=(A_{l1},\ldots,A_{lp})^\top$, we see that
$R=N^{-1}\sum_{l=1}^N\E(A_lA_l^\top)$ is the correlation matrix
of $\bar X^{(1)}-\bar X^{(2)}$. Here and in the next subsection,
\eqref{ass:marginal} and \eqref{ass:envelope} apply to the rows
$A_l$, and \eqref{ass:absgap} applies to $R$. We use $N$ in
place of $n$ in the definitions of $B_N$, $D_{N,r}$,
$H_{N,r}$ and $S_{N,r}$.

For a candidate mean contrast $\vartheta\in\R^p$,
define the Welch statistics by
\begin{equation}
\label{eq:s5-welch-statistic}
 \begin{gathered}
 s_{aj}^2
   =\frac1{n_a-1}\sum_{i=1}^{n_a}
        (X_{ij}^{(a)}-\bar X_j^{(a)})^2,\qquad
 \widehat v_j^2
   =\frac{s_{1j}^2}{n_1}+\frac{s_{2j}^2}{n_2},\\
 T_{\boldsymbol n,j}^{U}(\vartheta)
   =\frac{\bar X_j^{(1)}-\bar X_j^{(2)}-\vartheta_j}
          {\widehat v_j},\qquad
 M_{\boldsymbol n}^{U}(\vartheta)=\max_{j\le p}|T_{\boldsymbol n,j}^{U}(\vartheta)|.
 \end{gathered}
\end{equation}
At the true contrast $\vartheta=\theta$, we write
$T_{\boldsymbol n,j}^{U}$ and $M_{\boldsymbol n}^{U}$ for these
statistics. With i.i.d.\ standard normal multipliers $e_i^{(a)}$
independent of the data, the bootstrap statistic is
\begin{equation}
\label{eq:s5-welch-bootstrap}
 \begin{aligned}
 M_{\boldsymbol n}^{U,*}
 =\max_{j\le p}
 \frac{\bigl|V_{1j}^*-V_{2j}^*\bigr|}{\widehat v_j},\qquad
 V_{aj}^*=\frac{\sum_{i=1}^{n_a}e_i^{(a)}
           (X_{ij}^{(a)}-\bar X_j^{(a)})}{\sqrt{n_a(n_a-1)}},
 \quad a=1,2.
 \end{aligned}
\end{equation}
The following proposition gives explicit rates for the Gaussian and multiplier bootstrap approximations to the tail of $M_{\boldsymbol n}^{U}$.

\begin{proposition}
\label{ex:s5-welch}
Let $Q_R(x)=\Pp\bigl(\norm{Z^R}_\infty>x\bigr)$.

\textup{(i) Gaussian approximation.}
Suppose that $\min(n_1,n_2)\ge\lambda_0N$ and that
\eqref{ass:marginal}, \eqref{ass:envelope} and \eqref{ass:absgap} hold.
There exist constants $c,C>0$ depending only on
$r,K,\rho_0,\lambda_0$ such that the following bound holds
for all sufficiently large $N$. If $u\ge0$, $D_{N,r}\le c$
and $H_{N,r}(u)\le c$, then
\begin{equation}
\label{eq:s5-welch-gaussian}
 \sup_{0\le x\le u}
 \biggl|
   \frac{\Pp\{M_{\boldsymbol n}^{U}>x\}}{Q_R(x)}-1
 \biggr|
 \le C\bigl\{
      D_{N,r}^{1/(r+1)}
      +H_{N,r}(u)+N^{-2}
    \bigr\}.
\end{equation}

\textup{(ii) Estimation of the Gaussian tail.}
Suppose that $\min(n_1,n_2)\ge\lambda_0N$ and that
\eqref{ass:envelope} and \eqref{ass:absgap} hold.
If $S_{N,r}\to0$, then
\begin{equation}
\label{eq:s5-welch-bootstrap-gaussian}
 \sup_{x\ge0}
 \biggl|
   \frac{\cstar(M_{\boldsymbol n}^{U,*}>x)}{Q_R(x)}-1
 \biggr|
 =O_{\Pp}(S_{N,r})=o_{\Pp}(1).
\end{equation}
The bound in \eqref{eq:s5-welch-bootstrap-gaussian} also holds
for arbitrary $n_1,n_2\ge2$ if the average of
$\E\norm{A_l}_\infty^r$ within each sample is at most $B_N^r$.

\textup{(iii) Direct bootstrap approximation.}
As in part~\textup{(i)}, suppose that $\min(n_1,n_2)\ge\lambda_0N$
and that \eqref{ass:marginal}, \eqref{ass:envelope} and \eqref{ass:absgap} hold.
If $D_{N,r}\to0$ and $u_N=o(N^{1/2-1/r})$, then
\begin{equation}
\label{eq:s5-welch-direct}
 \sup_{0\le x\le u_N}
 \biggl|\frac{\cstar(M_{\boldsymbol n}^{U,*}>x)}
              {\Pp\{M_{\boldsymbol n}^{U}>x\}}-1\biggr|
 =O_{\Pp}\bigl\{
      D_{N,r}^{1/(r+1)}
      +H_{N,r}(u_N)+N^{-2}
    \bigr\}
 =o_{\Pp}(1).
\end{equation}
If $D_{N,r}\to0$ is replaced by $S_{N,r}\to0$, the left-hand
side of \eqref{eq:s5-welch-direct} still converges to zero in
probability.
\end{proposition}

\begin{remark}
To prove \eqref{eq:s5-welch-gaussian}, we apply
Theorem~\ref{thm:gaussian} to the array in
\eqref{eq:s5-t-standardized-array} before and after reversing
the signs in the second sample. This gives bounds for
$\bar\epsilon^{(1)}\pm\bar\epsilon^{(2)}$ on the same
self-normalized scale. Together, these bounds control the
effect of centering the two samples separately in the Welch
denominator. For consistency under $S_{N,r}\to0$, we use the
Gaussian approximation of Chernozhukov and
Chetverikov~\cite[Theorem~2.8]{cc2026rectangles}, as in
Corollary~\ref{cor:direct}.
\end{remark}

To compare the dimension restrictions, let $r=3$ and suppose
that $n\asymp N$. For general kernels, Theorem~\ref{s5-prop:two-u}
gives \eqref{s5-eq:two-u-direct} for $p\le n^\kappa$ with
$0\le\kappa<\kappa_*(3,\rho_0)\le1/10$. For the linear kernel,
suppose that $B_N=O(\sqrt{\ell_p})$ and $u_N=o(N^{1/6})$.
The rate in \eqref{eq:s5-welch-direct} holds if
$\log p=o(N^{1/10})$, whereas $\ell_p^6z_p=o(N)$ suffices
for consistency over the same range.

This approximation holds uniformly over deterministic thresholds. For testing, however, we compare the Welch statistic with a critical value computed from the same data. To establish relative size accuracy at vanishing nominal levels, we must account for this dependence.

\subsection{Bootstrap calibration and power of the Welch test}
\label{sec:s5-two-sample-inference}

We now use the multiplier bootstrap to test $H_0:\theta=\theta^0$
against $H_1:\theta\ne\theta^0$. Let $\Pp_\theta$ denote
probability under contrast $\theta$, suppressing the dependence
on the error distributions. For $\alpha\in(0,1)$, let
$\widehat c^U_{1-\alpha}$ be the conditional $(1-\alpha)$
quantile in \eqref{eq:multiplier-critical} with
$W=M_{\boldsymbol n}^{U,*}$. The resulting Welch test is
$\varphi^U_{\boldsymbol n,\alpha}=\mathbf1\{M_{\boldsymbol n}^U(\theta^0)>
\widehat c^U_{1-\alpha}\}$.
The following proposition establishes relative size accuracy
and gives a finite-sample lower bound on power. The latter
relies on the inequality $\widehat c^U_{1-\alpha}\le
b_{p,\alpha}=\sqrt{2\log(2p/\alpha)}$, as in
\eqref{eq:sparse-critical-upper}.

\begin{proposition}
\label{thm:s5-welch-inference}
For the size bound, assume $\min(n_1,n_2)\ge\lambda_0N$ and \eqref{ass:envelope}.
Let $0<\alpha_N\le\bar\alpha<1$ and define $u_N$ and $J_{N,r}$ as in
\eqref{eq:calibration-threshold} with $n=N$.
Suppose that either of the following conditions holds.
\begin{equation}\label{eq:s5-welch-level-conditions}
 \begin{aligned}
 &\text{\rm(i)}\quad J_{N,r}(u_N)\to0,\\
 &\text{\rm(ii)}\quad \eqref{ass:marginal}\text{ and }\eqref{ass:absgap}
 \text{ hold and }D_{N,r}+H_{N,r}(u_N)\to0.
 \end{aligned}
\end{equation}
Then, for all sufficiently large $N$,
\begin{equation}
\label{eq:s5-welch-relative-size}
 \biggl|
   \frac{\Pp_{\theta^0}
        \{\varphi^{U}_{\boldsymbol n,\alpha_N}=1\}}
        {\alpha_N}-1
 \biggr| \le C e_{N,\alpha_N}\longrightarrow0,
\end{equation}
where $e_{N,\alpha_N}$ is the corresponding rate in
\eqref{eq:calibration-conditions} with $n=N$. The constant $C$
depends only on $r,\bar\alpha$ and $\lambda_0$ in \textup{(i)},
and additionally on $K$ and $\rho_0$ in \textup{(ii)}.

For the power bound, we require only independence, a common
mean within each sample, $n_1,n_2\ge2$, $v_j>0$ for all $j$
and \eqref{ass:marginal}.
Let $\Delta_j=|\theta_j-\theta_j^0|/v_j$. For any $a,\delta>0$, if
\begin{equation}
\label{eq:s5-welch-finite-power-condition}
 \max_{j\le p}\Delta_j
   >a+\sqrt{1+\delta}\,b_{p,\alpha},
\end{equation}
then
\begin{equation}
\label{eq:s5-welch-finite-power}
 \Pp_\theta\{\varphi^{U}_{\boldsymbol n,\alpha}=1\}
 \ge
 1-a^{-2}
   -C_rK N^{-(r-2)/2}\delta^{-r/2}.
\end{equation}
Consequently, for any fixed $\eta>0$, if $\log(p/\alpha_N)\to\infty$
and $\max_{j\le p}\Delta_j\ge(1+\eta)b_{p,\alpha_N}$, then
\begin{equation}
\label{eq:s5-welch-consistency}
 \Pp_\theta\{\varphi^{U}_{\boldsymbol n,\alpha_N}=1\}
 \longrightarrow1.
\end{equation}
For fixed $p$ and $\alpha$, the power also tends to one if
$\max_{j\le p}\Delta_j\to\infty$.
\end{proposition}

\begin{remark}
For \eqref{eq:s5-welch-relative-size}, we adapt the proof of
Theorem~\ref{thm:calibration} to the two separately centered
samples. To prove \eqref{eq:s5-welch-finite-power},
choose $j$ maximizing $\Delta_j$. Under
\eqref{eq:s5-welch-finite-power-condition}, failure to reject
implies that $|\bar X_j^{(1)}-\bar X_j^{(2)}-\theta_j|>av_j$
or $\widehat v_j^2>(1+\delta)v_j^2$.
We apply Chebyshev's inequality to the mean difference and
Markov's inequality to $|\widehat v_j^2/v_j^2-1|^{r/2}$.
\end{remark}

The power bound in \eqref{eq:s5-welch-finite-power} places no explicit
restriction on the sample size ratio, but \eqref{ass:marginal} may do so.
For example, if all observations have the same positive variance
in some coordinate, Jensen's inequality applied to
\eqref{eq:s5-t-standardized-array} gives
$K\ge\{\max(n_1,n_2)/\min(n_1,n_2)\}^{r/2}$. For comparable sample sizes, \eqref{eq:s5-welch-relative-size}
allows smaller nominal levels than the general result in
Section~\ref{sec:s5-two-sample-u}. To see this, let $r=3$ and
$\alpha_N=N^{-a}$ for fixed $a>0$. For fixed $p$, the sufficient
condition in Section~\ref{sec:s5-two-sample-u} requires $a<1/2$. For the Welch test, case~(i) of \eqref{eq:s5-welch-level-conditions}
gives relative size accuracy for every $a>0$ and arbitrary $R$
when $B_N=O(\sqrt{\ell_p})$ and $\log p=o(N^{1/10})$.
If \eqref{ass:marginal} and \eqref{ass:absgap} also hold,
case~(ii) extends this conclusion to all levels
$0<\alpha_N\le\bar\alpha<1$ satisfying $\log(1/\alpha_N)=o(N^{1/3})$.

\section{Conclusion}
\label{sec:discussion}
In this paper, we have established Cram\'er-type Gaussian and
multiplier bootstrap approximations for maxima of self-normalized
sums under finite moment conditions. Our bounds quantify how
fast the dimension and the average maximal moment can grow while
both approximations retain the classical moderate deviation range.
Under \eqref{ass:envelope} and \eqref{ass:absgap}, if $S_{n,r}\to0$,
the multiplier bootstrap estimates the Gaussian tail $q_n(x)$
with relative error $O_{\Pp}(S_{n,r})$ uniformly over $x\ge0$.
As $p\to\infty$, this is the minimax rate of convergence in
probability over the class in Proposition~\ref{prop:minimax}.
We have also established relative size accuracy for bootstrap
tests at vanishing nominal levels, allowing arbitrary correlation
matrices under the conditions of Theorem~\ref{thm:calibration}(i).

In the Gaussian scale mixture model of Example~\ref{ex:sparse-minimax},
our test attains the one-sparse minimax separation boundary as
$\alpha_n\to0$. We have also derived the detection boundary of
the bootstrap test for several weak signals under dependent noise.
Finally, we have extended the multiplier bootstrap to maxima of
Studentized two-sample $U$-statistics. For the linear kernel
$h(x,y)=x-y$ and comparable sample sizes, the bootstrap Welch
test achieves relative size accuracy at vanishing nominal levels.

\section*{Statement on AI use}
The authors used ChatGPT and Codex to improve the language and
clarity of the manuscript and to check the proofs for errors.

\clearpage
\ifcsname lx@add@author\endcsname
\section*{Supplementary material}
\else
\specialsection*{Supplementary material}
\fi
\noindent\textbf{Supplement to ``Cram\'er-type Gaussian and bootstrap
approximations for maxima of self-normalized sums.''}

This supplement contains auxiliary lemmas and
proofs of the results in Sections~\ref{sec:gaussian}--\ref{sec:u-statistics}.

Appendix~\ref{app:auxiliary-lemmas} collects the auxiliary lemmas.
Appendices~\ref{app:gaussian-proofs} and~\ref{app:bootstrap-proofs}
give the proofs for the Gaussian and multiplier bootstrap
approximations in Sections~\ref{sec:gaussian} and~\ref{sec:bootstrap},
respectively. Appendices~\ref{app:s4-mean-inference}
and~\ref{app:two-sample-proofs} contain the proofs for the applications
to sparse signal detection and two-sample inference.

\medskip\noindent\textit{Notation.}
We use the notation of the main text. Equation numbers of the form (1.1) refer
to the main text, and numbers of the form (S.A.1) refer to this supplement.
Assumption labels such as (M.1), (C.1), (A.1), and (B.1) refer to the main text.
Constants may depend on $r$ and $K$ and, when a correlation bound is assumed, on $\rho_0$.

\begin{appendix}
\renewcommand{\theequation}{S.\thesection.\arabic{equation}}
\renewcommand{\theHsection}{S.\Alph{section}}
\renewcommand{\theHtheorem}{S.\thesection.\arabic{theorem}}

\section{Auxiliary lemmas}
\label{app:auxiliary-lemmas}
\subsection{Gaussian tails, smoothing functions, and relative comparison inequalities}
Let $\phi$ denote the standard normal density. For a correlation matrix $R$, write
\begin{equation}\label{eq:one-sided-gaussian-tail}
 q_R(t)=\Pp\bigl(\max_j Z_j^R>t\bigr).
\end{equation}
We reserve $Q_R$ for the tail probability of the absolute maximum, as in
\eqref{eq:absolute-gaussian-tail}.
Thus $q_{R_n}=q_n^+$ in \eqref{eq:one-sided-maxima}, whereas $Q_{R_n}=q_n$
and $Q_{R_P}=q_P$ for the law $P$ in Proposition~\ref{prop:minimax}.
The technique used in the following lemma appears in Lemmas~5 and~6
of Chernozhukov et al.~\cite{cck2015comparison}. Here we give the
argument for centered unit-variance vectors and derive a relative tail bound.

\begin{lemma}
\label{lem:hazard}
For all $s\le t$, we have
\begin{equation}\label{eq:hazard-integral}
 1\le\frac{q_R(s)}{q_R(t)}\le\frac{\bPhi(s)}{\bPhi(t)}.
\end{equation}
In particular, for $x\ge0$ and $h\ge0$,
\begin{equation}
\label{eq:hazard-shift}
 q_R(x)\ge\frac{c}{1+x}e^{-x^2/2},\qquad
 \frac{q_R(x-h)}{q_R(x)}\le e^{C(1+x)h}.
\end{equation}
For $u\ge0$, set $H=1+u$. If $-1\le x\le u$, $|h|\le1$, and $H|h|\le1$,
then $|q_R(x+h)/q_R(x)-1|\le CH|h|$. Also, for $x\ge0$ and an integer $k\ge1$,
\begin{equation}\label{eq:hazard-square}
 \begin{cases}
 q_R(\sqrt{x^2-k})/q_R(x)\le e^{Ck},&x^2>k,\\
 1/q_R(x)\le e^{Ck},&0\le x^2\le k.
 \end{cases}
\end{equation}
All these assertions include singular correlation matrices.
\end{lemma}
\begin{proof}
The key observation is that the density of a Gaussian maximum is a normal density times a nondecreasing factor. This yields a relative tail bound without a lower eigenvalue bound, and regularization then covers singular covariance matrices.

First suppose $R=(\rho_{jk})$ is positive definite, and put $M=\max_j Z_j^R$.
 Differentiating the distribution function of $M$ along the faces of its
 defining rectangle gives
\[
 f_M(t)=\phi(t)w(t),\qquad
 w(t)=\sum_{j=1}^p\Pp\{Z_k^R-\rho_{kj}Z_j^R
                   \le(1-\rho_{kj})t,\ k\ne j\}.
\]
Indeed, the residual vector in the $j$th summand is independent of $Z_j^R$,
 so that this summand is the conditional probability of the other
 coordinates being at most $t$, given $Z_j^R=t$. Each coefficient
 $1-\rho_{kj}$ is nonnegative. The events inside a summand therefore
 increase with $t$, and $w$ is nondecreasing. Consequently,
\[
 q_R(t)=\int_t^\infty\phi(v)w(v)\,dv
       \ge w(t)\bPhi(t),\qquad
 \frac{f_M(t)}{q_R(t)}\le\frac{\phi(t)}{\bPhi(t)}.
\]
Integration of the logarithmic derivative proves \eqref{eq:hazard-integral}. For a singular $R$, apply this inequality to $(R+\varepsilon I)/(1+\varepsilon)$ and let $\varepsilon\downarrow0$.
The maximum has a continuous distribution since every marginal is continuous.

The inclusion $\{Z_1^R>x\}\subseteq\{M>x\}$ gives $q_R(x)\ge\bPhi(x)$.
 Integrating $\phi$ over $[x,x+(1+x)^{-1}]$ gives
 $\bPhi(x)\ge c(1+x)^{-1}e^{-x^2/2}$. Thus the normal hazard is at most
 $C(1+t)$ for $t\ge0$, and at most a universal constant for $t<0$.
 Integrating this bound from $x-h$ to $x$ proves \eqref{eq:hazard-shift}.
 For $-1\le x\le u$ and $H|h|\le1$, the integral between $x$ and $x+h$
 is at most $CH|h|$, which gives the stated relative error.

When $x^2>k$, the integral from $s=\sqrt{x^2-k}$ to $x$ is at most
 $C\{(x-s)+(x^2-s^2)/2\}\le C(\sqrt{k}+k)\le C'k$.
 When $x^2\le k$, the displayed lower bound for $q_R(x)$ and $k\ge1$
 imply $q_R(x)^{-1}\le C(1+\sqrt{k})e^{k/2}\le e^{C'k}$.
 This proves \eqref{eq:hazard-square}.
\end{proof}

Following the smooth-maximum construction of
Chernozhukov et al.~\cite{cck2013,cck2015comparison}, fix a nondecreasing $h\in C^3(\R)$ which equals zero on
 $(-\infty,0]$, equals one on $[1,\infty)$, and has bounded derivatives
 through order three.
 For $\delta>0$, put
\begin{equation}\label{eq:softmax}
 \beta=\ell_p/\delta,\quad
 F(t)=\beta^{-1}\log\sum_{j=1}^pe^{\beta t_j},\quad
 \pi_j(t)=\frac{e^{\beta t_j}}{\sum_k e^{\beta t_k}},\quad
 f_a(t)=h\{(F(t)-a)/\delta\}.
\end{equation}

\begin{lemma}
\label{lem:smooth}
Write $m(t)=\max_jt_j$. Then $F$ satisfies the bound $m(t)\le F(t)\le m(t)+\delta$, and the indicator of $\{m(t) > x \}$ satisfies
\begin{equation}\label{eq:sandwich}
 f_{x+\delta}(t)\le\1\{m(t)>x\}\le f_{x-\delta}(t).
\end{equation}
Moreover,
\begin{equation}\label{eq:hessian}
 \sum_{j,k}|\partial_{jk}f_a(t)|
 \le C\ell_p\delta^{-2}\1\{a\le F(t)\le a+\delta\}.
\end{equation}
\end{lemma}
\begin{proof}
Write $m=m(t)$. The bounds on $F$ follow by factoring $e^{\beta m}$ from the sum and using
$1\le\sum_j e^{\beta(t_j-m)}\le p$. These bounds and the endpoint
values $h(0)=0$ and $h(1)=1$ give \eqref{eq:sandwich}.

Finally, note that $\partial_jF=\pi_j$ and
$\partial_{jk}F=\beta(\pi_j\1\{j=k\}-\pi_j\pi_k)$.
Hence $\sum_j|\partial_jF|=1$ and $\sum_{j,k}|\partial_{jk}F|\le2\beta$.
The chain rule gives
$\sum_{j,k}|\partial_{jk}f_a(t)|\le C(\delta^{-2}+\beta\delta^{-1})$
when $a\le F(t)\le a+\delta$. The derivatives vanish elsewhere.
This proves \eqref{eq:hessian} since $\ell_p\ge1$.
\end{proof}

\begin{lemma}
\label{lem:comparison}
Let $R_0$ and $R_1$ be arbitrary correlation matrices. For $u\ge0$, set
$H=1+u$ and $\Delta=\norm{R_1-R_0}_{\max}$. There are universal constants $c,C>0$
 such that, if $\Delta\ell_p H^2\le c$, then
\begin{equation*}
 \sup_{-1\le x\le u}\biggl|
 \frac{q_{R_1}(x)}{q_{R_0}(x)}-1\biggr|
 \le C\{\Delta\ell_p(1+u)^2\}^{1/2}.
\end{equation*}
The same bound holds for the tails of $\max_j|Z_j^R|$.
Both matrices may be singular.
\end{lemma}
\begin{proof}
The range $-1\le x<0$ will be useful for the centering shifts in
Subsection~\ref{app:joint}. There is nothing to prove if $\Delta=0$.
 Otherwise, put
\[
 \eta=(\Delta\ell_p H^2)^{1/2},\qquad \delta=\eta/H,
\]
 and assume that $\eta$ is sufficiently small.
 On one probability space, take independent $Z_0\sim N(0,R_0)$ and
 $Z_1\sim N(0,R_1)$, and define
 $W_t=\sqrt{1-t}\,Z_0+\sqrt t\,Z_1$, $0\le t\le1$.
 Each covariance $(1-t)R_0+tR_1$ has unit diagonal.
 As in the proof of Theorem~1 of Chernozhukov et al.~\cite{cck2015comparison},
 Gaussian interpolation gives, for $0<t<1$,
\begin{equation}\label{eq:gauss-interp}
 \frac{d}{dt}\E f_a(W_t)
  =\frac12\sum_{j,k}(R_1-R_0)_{jk}\E\partial_{jk}f_a(W_t).
\end{equation}
Indeed, the $Z_1$ term in the derivative of $\E f_a(W_t)$ is $(2\sqrt t)^{-1}\sum_j\E[Z_{1j}\partial_jf_a(W_t)]$. Applying Gaussian integration by parts,
\[
 \E[G_jg(G)]=\sum_k\Cov(G_j,G_k)\E\partial_kg(G),
\]
to $Z_1$ gives $\frac12\sum_{j,k}(R_1)_{jk}\E\partial_{jk}f_a(W_t)$. The same argument applies to the $Z_0$ term, with a minus sign.
The identity holds for singular matrices by writing each Gaussian vector as
a linear image of independent standard normals. Bounded second derivatives
justify integration up to the endpoints.
Define the finite number
\[
 \Gamma=\max\biggl(1,\sup_{0\le t\le1}\sup_{-1\le x\le u}
             \frac{\Pp(\max_jW_{tj}>x)}{q_{R_0}(x)}\biggr).
\]
For $a=x\pm\delta$, \eqref{eq:hessian} shows that the second derivatives of $f_a$ at $W_t$ vanish unless
 $x-2\delta\le\max_jW_{tj}\le x+2\delta$.
 Write $q_t(x)=\Pp(\max_jW_{tj}>x)$. Applying
 Lemma~\ref{lem:hazard} to the covariance matrix of $W_t$ gives
\[
 \Pp\{x-2\delta\le\max_jW_{tj}\le x+2\delta\}
 =q_t(x-2\delta)-q_t(x+2\delta)
 \le CH\delta q_t(x)\le CH\delta\Gamma q_{R_0}(x).
\]
Integrating \eqref{eq:gauss-interp} and using \eqref{eq:hessian} gives, uniformly in $t,x$,
\begin{equation}\label{eq:gauss-smooth-difference}
 |\E f_{x\pm\delta}(W_t)-\E f_{x\pm\delta}(Z_0)|
 \le C\Delta\ell_p H\delta^{-1}\Gamma q_{R_0}(x).
\end{equation}
Recall that \(\delta=\sqrt{\Delta\ell_p}, H\delta=\eta, \Delta\ell_p H\delta^{-1}=\eta\).
For any vector $v$, write $m(v)=\max_j v_j$. Applying \eqref{eq:sandwich}
at $x$ and $x\pm2\delta$ gives
\[
 \begin{aligned}
 \mathbf 1\{m(v)>x+2\delta\}
 &\le f_{x+\delta}(v)
 \le \mathbf 1\{m(v)>x\}, \\
 \mathbf 1\{m(v)>x\}
 &\le f_{x-\delta}(v)
 \le \mathbf 1\{m(v)>x-2\delta\}.
 \end{aligned}
\]
Combining these bounds with \eqref{eq:gauss-smooth-difference} gives
\[
\begin{aligned}
q_{R_0}(x+2\delta)-C\eta\Gamma q_{R_0}(x) \le q_t(x)\le q_{R_0}(x-2\delta)+C\eta\Gamma q_{R_0}(x).
\end{aligned}
\]
Since $2H\delta=2\eta\le1$, the relative shift bound in
Lemma~\ref{lem:hazard} gives
\[
 \frac{q_{R_0}(x-2\delta)}{q_{R_0}(x)}\le 1+C\eta,\qquad
 \frac{q_{R_0}(x+2\delta)}{q_{R_0}(x)}\ge 1-C\eta.
\]
Dividing the preceding smoothing bounds by $q_{R_0}(x)>0$
and applying these estimates, we obtain
\[
 1-C\eta-C\eta\Gamma
 \le \frac{q_t(x)}{q_{R_0}(x)}
 \le 1+C\eta+C\eta\Gamma
\]
uniformly for $0\le t\le1$ and $-1\le x\le u$.
Taking the supremum in the upper bound gives
$\Gamma\le1+C\eta+C\eta\Gamma$. For $C\eta\le1/2$, we have
$\Gamma\le(1+C\eta)/(1-C\eta)\le3$. Substituting into both bounds yields
\[
 \left|
 \frac{q_t(x)}{q_{R_0}(x)}-1
 \right|
 \le C\eta(1+\Gamma)
 \le4C\eta.
\]
Taking $t=1$ proves the result for $q_{R_1}$. For absolute maxima,
apply this result to $(Z^R,-Z^R)$. The maximum entrywise difference
of the augmented covariance matrices is still $\Delta$, and
$\ell_{2p}\le2\ell_p$.
\end{proof}

\subsection{Quadratic sums and deletion of rows}
\begin{lemma}
\label{lem:quadratic}
Let $\xi_1,\ldots,\xi_m$ be independent centered random vectors in $\R^p$,
where $m\le n$. Suppose that
\begin{equation}\label{eq:array-normalization}
 \sum_{i=1}^m\E\xi_{ij}^2=1,\qquad
 \max_{i,j}\E|\xi_{ij}|^r\le K_1 n^{-r/2}.
\end{equation}
Put $v_{ij}=\E\xi_{ij}^2$. For each $j$, let $Q_j$ be a sum of $\xi_{ij}^2$
 over some fixed rows and $v_{ij}$ over the others, possibly omitting one fixed row.
 There are constants $c>0,n_0$, depending only on $r,K_1$, such that
\begin{equation}\label{eq:quadratic-tail}
 \Pp\{\min_j Q_j<1/2\}\le p e^{-cn},\qquad n\ge n_0.
\end{equation}
\end{lemma}
\begin{proof}
Let $q=r/2\in(1,3/2]$. The inequality $e^{-z}\le1-z+C_q z^q$ for $z\ge0$ follows from Taylor's formula
 for $0\le z\le1$ and the bound $1+z\le2z^q$ for $z\ge1$.
 Thus, for each random summand and $t\ge0$,
\[
 \E e^{-t\xi_{ij}^2}
 \le\exp\{-tv_{ij}+C_qt^q\E|\xi_{ij}|^r\}.
\]
Deterministic summands contribute only the factor $e^{-tv_{ij}}$. Independence gives
\[
 \E e^{-tQ_j}
 \le\exp\biggl\{-t\E Q_j+C_qt^q\sum_{i=1}^m\E|\xi_{ij}|^r\biggr\}
 \le\exp\{-t\E Q_j+C K_1t^q n^{1-q}\}.
\]
By Lyapunov's inequality, $v_{ij}\le K_1^{2/r}/n$, so even with a row
 omitted, $\E Q_j\ge1-K_1^{2/r}/n\ge3/4$ for $n$ sufficiently large.
 Markov's inequality with $t=an$, where $a>0$ is small enough that
 $C K_1a^q\le a/8$, gives
 $\Pp(Q_j<1/2)\le e^{-an/8}$. The union bound proves
 \eqref{eq:quadratic-tail}.
\end{proof}

\begin{lemma}
\label{lem:delete}
For $z_1,\ldots,z_n\in\R$, let
$T=(\sum_i z_i)/(\sum_i z_i^2)^{1/2}$ and let $T_{-J}$ denote the same
statistic after deleting any set $J$ of $k$ indices. If $x>\sqrt{k}$, then
\begin{equation}\label{eq:delete-implication}
 T>x\quad\Longrightarrow\quad T_{-J}>\sqrt{x^2-k}.
\end{equation}
The same implication holds for coordinatewise maxima, with
the same deleted row indices in every coordinate.
\end{lemma}

\begin{proof}
Let $S,V$ be the sum and Euclidean norm of the entries outside $J$,
and let $S',V'$ be the corresponding quantities for the entries in $J$.
By Cauchy--Schwarz, $S'\le\sqrt{k}\,V'$. Put $y=\sqrt{x^2-k}$.
If $T_{-J}\le y$, then $S\le yV$, so a second application of
Cauchy--Schwarz gives
\[
 S+S'\le yV+\sqrt{k}\,V'
 \le\sqrt{y^2+k}\,\sqrt{V^2+(V')^2}
 =x\sqrt{V^2+(V')^2}.
\]
This gives $T\le x$ and proves \eqref{eq:delete-implication} by
contraposition. For a coordinatewise maximum exceeding $x$, apply
\eqref{eq:delete-implication} to any coordinate exceeding $x$.
\end{proof}

For the standardized observations
in \eqref{eq:standardization}, write
\begin{equation}\label{eq:one-sided-maxima}
 M_n^+=\max_{j\le p}\frac{\sum_iY_{ij}}{(\sum_iY_{ij}^2)^{1/2}},
 \qquad q_n^+(x)=q_{R_n}(x)=\Pp\bigl(\max_{j\le p}Z_j^{R_n}>x\bigr).
\end{equation}

\subsection{Two-coordinate exceedances and Gaussian union bounds}

For $a\le x\le u$ in the proof of Theorem~\ref{thm:gaussian}, we compare the
tail probability of the maximum with $p\bPhi(x)$. We truncate pairs of coordinates to
bound the joint exceedance probabilities in Bonferroni's inequality and compare the
Gaussian tail $q_R(x)$ in \eqref{eq:one-sided-gaussian-tail} with the same
sum of marginal tails. For related uses of truncation, see Shao and Zhou~\cite{shaozhou2016}.

\begin{lemma}
\label{lem:pair}
Let $\xi_i=(\xi_{i1},\xi_{i2})^\top$, $1\le i\le n$, be independent
centered random vectors satisfying
$\sum_i\E\xi_{ij}^2=1$, $\max_{i,j}\E|\xi_{ij}|^r\le K n^{-r/2}$,
and $\sum_i\E(\xi_{i1}\xi_{i2})\le\rho_0$ for some $0\le\rho_0<1$.
Set $T_j=\sum_i\xi_{ij}/(\sum_i\xi_{ij}^2)^{1/2}$ and
\[
 \delta_0=(1-\rho_0)/4,\qquad
 a_0=\frac{1-\delta_0}{1+\rho_0}
     =\frac12+\frac{1-\rho_0}{4(1+\rho_0)}.
\]
There are constants $c,C,c_1,n_0>0$, depending only on $r,K,\rho_0$,
such that, for $n\ge n_0$ and $x \ge 1$ with $\eta=x^r n^{1-r/2}\le c$,
\begin{equation}\label{eq:pair-bound}
 \Pp(T_1>x,T_2>x)\le \exp\{-a_0x^2+C\eta\}+2e^{-c_1n}.
\end{equation}
In particular, the joint probability is at most $Ce^{-a_0x^2}+2e^{-c_1n}$.
\end{lemma}

\begin{proof}
\textit{Step 1. Condition on the rows with $\norm{\xi_i}_\infty>x^{-1}$.}
Put $L=n^{1-r/2}$, $b=x^{-1}$, and $W_i=\max(|\xi_{i1}|,|\xi_{i2}|)$.
Let $E_i=\{W_i>b\}$, $p_i=\Pp(E_i)$, $N=\sum_i\1_{E_i}$, and
$\lambda=\sum_i p_i$. We have
$\E W_i^r\le\E|\xi_{i1}|^r+\E|\xi_{i2}|^r\le2K n^{-r/2}$.
On $E_i$, $W_i^s\le b^{s-r}W_i^r$ for $0\le s\le r$. It follows that
\begin{equation}\label{eq:pair-badcounts}
 p_i\le2K\eta/n,\qquad \lambda\le2K\eta,\qquad
 \sum_i\E(W_i^s\1_{E_i})\le2KLb^{s-r},\quad 0\le s\le r.
\end{equation}
Take $c$ small enough that $p_i\le1/2$ whenever $\eta\le c$.
Put $\mathcal J=\{i:W_i>b\}$. Fix $J$ with $k=|J|<x^2$ and $\Pp(\mathcal J=J)>0$. Conditional on $\mathcal J=J$,
the remaining pairs are independent, with row $i$ distributed as
$\xi_i$ given $E_i^c$. Denote these pairs by $\widetilde\xi_i$ and write
$S_j=\sum_{i\notin J}\widetilde\xi_{ij}$ and
$Q_j=\sum_{i\notin J}\widetilde\xi_{ij}^2$ for $j=1,2$.
We use $\Pp_J$ and $\E_J$ for probability and expectation under this law.
By \eqref{eq:pair-badcounts} with $s=1$,
\begin{equation}\label{eq:pair-conditional-mean}
 |\E_J S_j|
 \le\sum_{i\notin J}\frac{|\E(\xi_{ij}\1_{E_i})|}{1-p_i}
 \le2\sum_i\E(W_i\1_{E_i})\le CLx^{r-1}.
\end{equation}

\textit{Step 2. Bound the lower tails of $Q_1$ and $Q_2$.}
By H\"older's inequality, $\E\xi_{ij}^2\le K^{2/r}/n$.
Since $\sum_i\E\xi_{ij}^2=1$, applying \eqref{eq:pair-badcounts} with
$s=2$ gives
\begin{align}
 \E_J Q_j
 &=\sum_{i\notin J}\frac{\E(\xi_{ij}^2\1_{E_i^c})}{1-p_i}
 \ge 1-\sum_{i\in J}\E\xi_{ij}^2-\sum_{i\notin J}\E(\xi_{ij}^2\1_{E_i})
 \notag\\
 &\ge1-C\bigl(k/n+Lb^{2-r}\bigr)
 \ge1-C\bigl(x^2/n+\eta/x^2\bigr)\ge1-\delta_0/2.
 \label{eq:pair-Qmean}
\end{align}
Indeed, $x\ge1$ and $x^2/n=\eta^{2/r}n^{-2/r}$, so the last inequality
holds for $c$ sufficiently small and $n$ sufficiently large.
Put $q=r/2$. We have $\sum_{i\notin J}\E_J|\widetilde\xi_{ij}|^r\le2KL$.
As in the proof of \eqref{eq:quadratic-tail} in Lemma~\ref{lem:quadratic},
apply $e^{-z}\le1-z+C_qz^q$ to $z=s\widetilde\xi_{ij}^2$.
By independence and \eqref{eq:pair-Qmean}, for $s>0$ we have
\begin{align*}
 \Pp_J(Q_j<1-\delta_0)
 &\le e^{s(1-\delta_0)}
       \prod_{i\notin J}\E_J e^{-s\widetilde\xi_{ij}^2}\\
 &\le\exp\bigl\{s(1-\delta_0)-s\E_J Q_j+Cs^qL\bigr\}
 \le\exp\bigl\{-s\delta_0/2+Cs^qL\bigr\}.
\end{align*}
Take $s=dn$ with $d>0$ small enough that $Cd^{q-1}\le\delta_0/4$.
Then $s^qL=d^qn$, and a union bound over the two coordinates gives
\begin{equation}\label{eq:pair-denom-tail}
 \Pp_J\bigl(\min(Q_1,Q_2)<1-\delta_0\bigr)\le2e^{-c_1n},
 \qquad c_1=d\delta_0/4.
\end{equation}

\textit{Step 3. Bound the upper tail of $S_1+S_2$.}
Put $U_i=\widetilde\xi_{i1}+\widetilde\xi_{i2}$,
$V_i=U_i-\E_J U_i$, and $\mu=\E_J(S_1+S_2)$.
Since $|U_i|\le2b$, we have $|V_i|\le4b$. Jensen's inequality gives
\[
 \sum_{i\notin J}\E_J|V_i|^3
 \le8(2b)^{3-r}\sum_{i\notin J}\E_J|U_i|^r
 \le Cb^{3-r}\sum_{j=1}^2\sum_{i\notin J}\E_J|\widetilde\xi_{ij}|^r
 \le CLb^{3-r}.
\]
For the variance, $\sum_i\E(\xi_{i1}+\xi_{i2})^2
=2+2\sum_i\E(\xi_{i1}\xi_{i2})\le2(1+\rho_0)$. Hence
\begin{equation}\label{eq:pair-cumulants}
 \sum_{i\notin J}\E_J V_i^2\le\sum_{i\notin J}\E_J U_i^2
 \le\frac{\sum_i\E(\xi_{i1}+\xi_{i2})^2}{1-\max_i p_i}
 \le2(1+\rho_0)(1+C\eta/n),
\end{equation}
where the last step uses \eqref{eq:pair-badcounts}. For $0\le t\le x$,
$t|V_i|\le4$. Taylor's formula and $\E_J V_i=0$ give
$\log\E_J e^{tV_i}\le t^2\E_J V_i^2/2+Ct^3\E_J|V_i|^3$.
Summing over $i\notin J$ and using \eqref{eq:pair-cumulants} gives
\begin{equation}\label{eq:pair-log-mgf}
 \log\E_J e^{t(S_1+S_2)}
 \le t\mu+t^2(1+\rho_0)(1+C\eta/n)+Ct^3Lb^{3-r}.
\end{equation}
Let $y=\sqrt{x^2-k}$ and $a=\sqrt{1-\delta_0}$. When $Q_1,Q_2\ge a^2$,
the two inequalities $S_j/\sqrt{Q_j}>y$ imply $S_1+S_2>2ay$.
In \eqref{eq:pair-log-mgf}, take $t=ay/(1+\rho_0)\le x$. The choice
of $t$ gives
\[
 -2tay+t^2(1+\rho_0)=-\frac{a^2y^2}{1+\rho_0}=-a_0y^2.
\]
Also, $t|\mu|\le CLx^r=C\eta$ by \eqref{eq:pair-conditional-mean},
$t^3Lb^{3-r}\le Lx^r=\eta$, and $t^2\eta/n\le\eta$ since $x^2/n\le1$.
By \eqref{eq:pair-denom-tail} and the exponential Markov inequality,
\begin{align}
 \Pp_J\bigl(S_1/\sqrt{Q_1}>y,\ S_2/\sqrt{Q_2}>y\bigr)
 &\le2e^{-c_1n}+e^{-2tay}\E_J e^{t(S_1+S_2)}\notag\\
 &\le2e^{-c_1n}+\exp\bigl\{-a_0(x^2-k)+C\eta\bigr\}.
 \label{eq:pair-after-deletion}
\end{align}

\textit{Step 4. Average over the deleted rows.}
For $k<x^2$, applying \eqref{eq:delete-implication} in Lemma~\ref{lem:delete}
to each coordinate shows that $T_1>x$ and $T_2>x$ imply both
exceedances in \eqref{eq:pair-after-deletion}. For $k\ge x^2$,
$\exp\{-a_0(x^2-k)+C\eta\}\ge1$. Averaging over $J$ therefore gives
\[
 \Pp(T_1>x,T_2>x)
 \le2e^{-c_1n}+e^{-a_0x^2+C\eta}\E e^{a_0N}.
\]
Independence and
\eqref{eq:pair-badcounts} give
\[
 \E e^{a_0N}=\prod_i\bigl\{1+p_i(e^{a_0}-1)\bigr\}
 \le\exp\bigl\{(e^{a_0}-1)\lambda\bigr\}\le e^{C\eta},
\]
which proves \eqref{eq:pair-bound}. Finally, since $\eta\le c$,
$e^{-a_0x^2+C\eta}$ is at most $Ce^{-a_0x^2}$.
\end{proof}

\begin{lemma}
\label{lem:gaussian-union}
Suppose $R$ is a correlation matrix and $0\le\rho<1$. If
$\max_{j<k}R_{jk}\le\rho$, then, for $x\ge0$,
\[
 0\le1-\frac{q_R(x)}{p\bPhi(x)}
 \le Cp(1+x)\exp\biggl\{-\biggl(\frac1{1+\rho}-\frac12\biggr)x^2\biggr\}.
\]
\end{lemma}

\begin{proof}
Let $Z\sim N(0,R)$. For $j<k$, the event $\{Z_j>x,Z_k>x\}$ implies
$Z_j+Z_k>2x$. Since $\Var(Z_j+Z_k)=2(1+R_{jk})$, for $t\ge0$ we have
\begin{align*}
 \Pp(Z_j>x,Z_k>x)
 &\le e^{-2tx}\E e^{t(Z_j+Z_k)}\\
 &=\exp\bigl\{-2tx+t^2(1+R_{jk})\bigr\}
 \le\exp\bigl\{-2tx+t^2(1+\rho)\bigr\}.
\end{align*}
Taking $t=x/(1+\rho)$ gives $\Pp(Z_j>x,Z_k>x)\le e^{-x^2/(1+\rho)}$.
The union bound and the first two terms of the inclusion--exclusion
formula now give
\[
 0\le p\bPhi(x)-q_R(x)\le\sum_{j<k}\Pp(Z_j>x,Z_k>x)
 \le\binom p2 e^{-x^2/(1+\rho)}.
\]
Divide by $p\bPhi(x)$ and use $\bPhi(x)\ge c(1+x)^{-1}e^{-x^2/2}$, the one-dimensional case of \eqref{eq:hazard-shift}, to obtain the stated result.
\end{proof}

\subsection{Empirical covariance bounds and comparison of Gaussian maxima}
\label{app:s3-covariance}
\label{app:s3-bootstrap}

We first prove two maximal moment inequalities. We use them to control the largest entrywise error of the sample covariance matrix in Theorem~\ref{thm:bootstrap} and Proposition~\ref{prop:fourth}.

\begin{lemma}
\label{s3-lem:finite-moment}
Let $A_1,\ldots,A_n$ be independent random vectors in $\R^d$.
For $1<q\le2$, we have
\begin{equation}\label{s3-eq:finite-q}
 \E\biggl\|\sum_i(A_i-\E A_i)\biggr\|_\infty^q
 \le C_q\{\log(ed)\}^{q-1}\sum_i\E\norm{A_i}_\infty^q.
\end{equation}
If $\E A_i=0$ for each $i$, then for every fixed $s\ge2$,
\begin{equation}\label{s3-eq:mean-moment}
 \E\biggl\|\sum_i A_i\biggr\|_\infty^s
 \le C_s\{\log(ed)\}^{s/2}n^{s/2-1}\sum_i\E\norm{A_i}_\infty^s.
\end{equation}
In each inequality we assume the moment on the right is finite.
\end{lemma}

\begin{proof}
Let $A_1',\ldots,A_n'$ be independent copies of $A_1,\ldots,A_n$, and let
$\varepsilon_1,\ldots,\varepsilon_n$ be independent random signs, each
equal to $1$ or $-1$ with probability $1/2$, independent of both arrays.
For $m\ge1$, Jensen's inequality conditional on $A_1,\ldots,A_n$ and the symmetry of the independent differences
$A_i-A_i'$ give
\begin{align}
 \E\biggl\|\sum_i(A_i-\E A_i)\biggr\|_\infty^m
 &\le \E\biggl\|\sum_i(A_i-A_i')\biggr\|_\infty^m
  =\E\biggl\|\sum_i\varepsilon_i(A_i-A_i')\biggr\|_\infty^m\notag\\
 &\le 2^m\E\biggl\|\sum_i\varepsilon_i A_i\biggr\|_\infty^m.
 \label{s3-eq:symmetrization}
\end{align}
The last line uses $(a+b)^m\le2^{m-1}(a^m+b^m)$.

Fix $1<v\le2$. For deterministic vectors $a_i\in\R^d$, put $V_v=\sum_i\norm{a_i}_\infty^v$ and $Z=\norm{\sum_i\varepsilon_i a_i}_\infty$.
By homogeneity, we may take $V_v=1$.
Since $\log\cosh w\le\min(w^2/2,|w|)\le |w|^v$, independence gives
\[
 \log\E_\varepsilon\exp\biggl(t\sum_i\varepsilon_i a_{ij}\biggr)
 =\sum_i\log\cosh(ta_{ij})\le |t|^v\sum_i|a_{ij}|^v\le |t|^v.
\]
Applying Markov's inequality to the $2d$ signed sums gives
$\Pp_\varepsilon(Z>z)\le2d\exp(-tz+t^v)$ for $t,z>0$.
Set $v'=v/(v-1)$ and take $t=(z/v)^{1/(v-1)}$. Then
$-tz+t^v=-c_vz^{v'}$, where $c_v=(v-1)v^{-v'}$.
For $z\ge z_0=\{2\log(ed)/c_v\}^{1/v'}$, we have
$\log(2d)\le c_vz^{v'}/2$. Integrating the resulting tail bound yields
\begin{align*}
 \E_\varepsilon Z^m
 &=\int_0^\infty mz^{m-1}\Pp_\varepsilon(Z>z)\,dz\\
 &\le z_0^m+\int_{z_0}^\infty mz^{m-1}e^{-c_vz^{v'}/2}\,dz
 \le C_{v,m}\{\log(ed)\}^{m/v'}.
\end{align*}
Indeed, extending the last integral to $[0,\infty)$ gives
$(2/c_v)^{m/v'}\Gamma(1+m/v')$. Restoring the factor $V_v^{m/v}$ gives
\begin{equation}\label{s3-eq:signed-sum-moment}
 \E_\varepsilon Z^m\le
 C_{v,m}\{\log(ed)\}^{m(1-1/v)}
 \biggl(\sum_i\norm{a_i}_\infty^v\biggr)^{m/v}.
\end{equation}

Conditional on the $A_i$, take $a_i=A_i$ and $v=m=q$ in
\eqref{s3-eq:signed-sum-moment}. The logarithmic exponent is $q-1$,
and averaging in \eqref{s3-eq:symmetrization} gives
\eqref{s3-eq:finite-q}. For \eqref{s3-eq:mean-moment}, take $v=2$
and $m=s$ instead. Jensen's inequality gives
\[
 \biggl(\sum_i\norm{A_i}_\infty^2\biggr)^{s/2}
 =n^{s/2}\biggl(\frac1n\sum_i\norm{A_i}_\infty^2\biggr)^{s/2}
 \le n^{s/2-1}\sum_i\norm{A_i}_\infty^s.
\]
Substitution into \eqref{s3-eq:signed-sum-moment}, followed by
\eqref{s3-eq:symmetrization} with $\E A_i=0$, proves the result.
\end{proof}

\begin{lemma}
\label{s3-lem:covariance}
Let $2<s\le4$ and let $Y_1,\ldots,Y_n$ be independent centered random
vectors in $\R^p$. Suppose that $R_n=n^{-1}\sum_i\E(Y_iY_i^\top)$
has unit diagonal and that
$n^{-1}\sum_i\E\norm{Y_i}_\infty^s\le B_s^s$. Write
$\bar Y=n^{-1}\sum_iY_i$ and set
\begin{equation}\label{s3-eq:empirical-covariances}
 \widetilde\Sigma_n=\frac1n\sum_iY_iY_i^\top,\qquad
 \widehat\Sigma_n=\widetilde\Sigma_n-\bar Y\bar Y^\top,\qquad
 d_{n,s}=B_s^2(\ell_p/n)^{1-2/s}.
\end{equation}
If $\ell_p\le n$, then
\begin{equation}\label{s3-eq:covariance-moment}
 \E\Bigl[\max\bigl\{\norm{\widetilde\Sigma_n-R_n}_{\max},
                      \norm{\widehat\Sigma_n-R_n}_{\max}\bigr\}^{s/2}\Bigr]
 \le C_s d_{n,s}^{s/2}.
\end{equation}
Under the same condition, for every $t\ge1$ we have
\begin{equation}\label{s3-eq:covariance-event}
 \max\bigl\{\norm{\widetilde\Sigma_n-R_n}_{\max},
             \norm{\widehat\Sigma_n-R_n}_{\max}\bigr\}
 \le t^{2/s}d_{n,s}
\end{equation}
with probability at least $1-C_s/t$.
For any positive semidefinite matrix $C$ satisfying
$\norm{C-R_n}_{\max}\le\varepsilon\le1/2$,
\begin{equation}\label{s3-eq:correlation-lipschitz}
 \min_j C_{jj}\ge1/2,\qquad \norm{\corr(C)-R_n}_{\max}\le6\varepsilon.
\end{equation}
In particular, if $d_{n,s}\to0$, then
$\norm{\widehat\Sigma_n-R_n}_{\max}=O_{\Pp}(d_{n,s})$ and
$\norm{\widehat R_n-R_n}_{\max}=O_{\Pp}(d_{n,s})$. All diagonal
entries of $\widehat\Sigma_n$ are positive with probability tending to one. Here $\widehat R_n$ is the empirical correlation matrix defined in
Section~\ref{sec:bootstrap}.
\end{lemma}

\begin{proof}
Put $q=s/2\in(1,2]$ and regard the entries of $Y_iY_i^\top$ as a
vector $A_i$ of dimension $p^2$. Then
$\norm{A_i}_\infty^q=\max_{j,k}|Y_{ij}Y_{ik}|^q
=\norm{Y_i}_\infty^{2q}$. Applying \eqref{s3-eq:finite-q} with
$d=p^2$ and using $\log(ep^2)\le2\ell_p$ gives
\begin{align}
 \E\norm{\widetilde\Sigma_n-R_n}_{\max}^q
 &=n^{-q}\E\biggl\|\sum_i(A_i-\E A_i)\biggr\|_\infty^q\notag\\
 &\le C_s n^{-q}\ell_p^{q-1}\sum_i\E\norm{Y_i}_\infty^s
 \le C_sB_s^s(\ell_p/n)^{q-1}=C_s d_{n,s}^q.
 \label{s3-eq:raw-covariance-moment}
\end{align}
For the sample-mean term in \eqref{s3-eq:empirical-covariances},
$\norm{\bar Y\bar Y^\top}_{\max}=\norm{\bar Y}_\infty^2$.
Since $\E Y_i=0$, \eqref{s3-eq:mean-moment} with $d=p$ gives
\begin{align*}
 \E\norm{\bar Y\bar Y^\top}_{\max}^q
 &=n^{-s}\E\biggl\|\sum_i Y_i\biggr\|_\infty^s\\
 &\le C_s n^{-s}\ell_p^{s/2}n^{s/2-1}\sum_i\E\norm{Y_i}_\infty^s
 \le C_s B_s^s(\ell_p/n)^q\le C_s d_{n,s}^q.
\end{align*}
The last inequality follows from $\ell_p/n\le1$ and
$d_{n,s}^q=B_s^s(\ell_p/n)^{q-1}$. By \eqref{s3-eq:empirical-covariances},
both errors in \eqref{s3-eq:covariance-moment} are bounded by
$\norm{\widetilde\Sigma_n-R_n}_{\max}+\norm{\bar Y\bar Y^\top}_{\max}$.
Raising this sum to the power $q$ and using
$(a+b)^q\le2^{q-1}(a^q+b^q)$ proves \eqref{s3-eq:covariance-moment}.
Markov's inequality at $(t^{2/s}d_{n,s})^q=t d_{n,s}^q$ gives
\eqref{s3-eq:covariance-event}.

To prove \eqref{s3-eq:correlation-lipschitz}, note that $1-\varepsilon\le C_{jj}\le1+\varepsilon$ since $(R_n)_{jj}=1$.
The same bounds hold for $D_{jk}=\sqrt{C_{jj}C_{kk}}$. Since $|(R_n)_{jk}|\le1$,
\begin{align*}
 \bigl|(\corr(C))_{jk}-(R_n)_{jk}\bigr|
 &=\frac{|C_{jk}-(R_n)_{jk}+(R_n)_{jk}(1-D_{jk})|}{D_{jk}}\\
 &\le\frac{|C_{jk}-(R_n)_{jk}|+|1-D_{jk}|}{1-\varepsilon}
 \le\frac{2\varepsilon}{1-\varepsilon}\le4\varepsilon.
\end{align*}
Taking the maximum over $j,k$ gives \eqref{s3-eq:correlation-lipschitz}.

Finally, fix $t\ge1$. Since $B_s\ge1$ by Jensen's inequality and the unit diagonal of $R_n$,
$d_{n,s}\to0$ implies $\ell_p\le n$ and $t^{2/s}d_{n,s}\le1/2$ for all sufficiently large $n$. On the event in
\eqref{s3-eq:covariance-event}, \eqref{s3-eq:correlation-lipschitz}
with $C=\widehat\Sigma_n$ therefore gives
\[
 \min_j(\widehat\Sigma_n)_{jj}\ge1/2,\qquad
 \norm{\widehat R_n-R_n}_{\max}\le6t^{2/s}d_{n,s}.
\]
The probability of this event is at least $1-C_s/t$ for each fixed $t$.
Taking $t$ arbitrarily large proves the two bounds in probability.
\end{proof}

\begin{lemma}
\label{s3-lem:global-gaussian}
Let $R_0,R_1$ be $p\times p$ correlation matrices and put
$\Delta=\norm{R_1-R_0}_{\max}$. Write
\begin{equation}\label{eq:absolute-gaussian-tail}
 Q_R(x)=\Pp(\norm{Z^R}_\infty>x).
\end{equation}
If $|(R_0)_{jk}|\le\rho_0<1$ for $j\ne k$ and $\Delta\ell_p\le c_{\rho_0}$,
then
\begin{equation}\label{s3-eq:global-gaussian}
 \sup_{x\ge0}\biggl|\frac{Q_{R_1}(x)}{Q_{R_0}(x)}-1\biggr|
 \le C_{\rho_0}\Delta\ell_p .
\end{equation}
Both matrices may be singular. The constants depend only on $\rho_0$.
For $0<\rho_0<1$ and $h_p>0$ with $h_p\ell_p\to0$, there are
equicorrelation matrices satisfying these assumptions with $\Delta=h_p$
for which the left-hand side is at least $c'_{\rho_0}h_p\ell_p$
for all sufficiently large $p$.
\end{lemma}

\begin{proof}
For $x=O(\sqrt{\ell_p})$, a related comparison inequality follows from
Chernozhukov and Chetverikov~\cite[(3.1)]{cc2026rectangles}.
We adapt the geometric argument for Gaussian anti-concen\-tration
in Zhang~\cite{zhang2023second} and Fang et al.~\cite{fang2023degenerate}.
We retain the exterior probability in the bound on the surface integrals.
It suffices to consider positive definite matrices, $p\ge2$ and $x>0$.
Indeed, we can replace $R_i$ by $(1-\epsilon)R_i+\epsilon I_p$
and then let $\epsilon\downarrow0$ by continuity of the marginal
distributions. Write $R=(1-t)R_0+tR_1$, $0\le t\le1$, and choose
$c_{\rho_0}$ so that $|R_{jk}|\le\rho_+=(1+\rho_0)/2$ for $j\ne k$.
Let $f_R$ be the density of $Z^R$. For $j<k$ and signs
$\sigma,\tau\in\{-1,1\}$, put
\[
 I_{jk}^{\sigma\tau}
 =\int_{[-x,x]^{p-2}} f_R(z)\big|_{z_j=\sigma x,\,z_k=\tau x}
 \,dz_{-\{j,k\}} .
\]
The Gaussian density satisfies
$\partial_t f_R=\sum_{j<k}(R_1-R_0)_{jk}\partial_j\partial_k f_R$,
as follows by differentiating its Fourier transform. Integrating on
the box gives
\[
 |\partial_t Q_R(x)|\le \Delta\sum_{j<k,\sigma,\tau} I_{jk}^{\sigma\tau}.
\]

\textit{Step 1. Bound the sum by the exterior probability.}
Represent $Z^R_j=\langle v_j,g\rangle$ with $\norm{v_j}_2=1$,
$\langle v_j,v_k\rangle=R_{jk}$ and $g\sim N(0,I_p)$.
Let $K=\{y:|\langle v_j,y\rangle|\le x,\ j\le p\}$.
For each term, put $v=\sigma v_j$, $w=\tau v_k$,
$r_*=\langle v,w\rangle$ and let $F$ be the relative interior of the
face $\langle v,y\rangle=\langle w,y\rangle=x$ of $K$.
With $\phi_p$ the standard Gaussian density and $dS$ Euclidean surface
measure of dimension $p-2$, the change of variables along these two
normals gives
\[
 \int_F\phi_p(y)\,dS(y)=\sqrt{1-r_*^2}\,I_{jk}^{\sigma\tau}.
\]
In fact, the map from $\operatorname{span}(v,w)$ to the two inner
products has determinant of absolute value $\sqrt{1-r_*^2}$.

For $y\in F$ and $0<a,b<(1+x)^{-1}$, the closest point in $K$ to
$y+av+bw$ is $y$, since $\langle av+bw,z-y\rangle\le0$ for every
$z\in K$. Hence the sets swept out from distinct faces are disjoint
and lie outside $K$. The volume element is
$\sqrt{1-r_*^2}\,dS(y)\,da\,db$ and
\[
 \frac{\phi_p(y+av+bw)}{\phi_p(y)}
 =\exp\{-x(a+b)-\norm{av+bw}_2^2/2\}\ge e^{-4}.
\]
Thus the Gaussian probability of the region swept out from $F$
is at least
\[
 \frac{e^{-4}\sqrt{1-r_*^2}}{(1+x)^2}\int_F\phi_p(y)\,dS(y)
 =\frac{e^{-4}(1-r_*^2)}{(1+x)^2} I_{jk}^{\sigma\tau}.
\]
The union of these disjoint regions has probability at most
$\Pp(g\notin K)=Q_R(x)$. Since $|r_*|\le\rho_+$, summing over
the faces gives
\begin{equation}\label{s3-eq:gaussian-below-split}
 \sum_{j<k,\sigma,\tau}I_{jk}^{\sigma\tau}
 \le\frac{e^4(1+x)^2}{1-\rho_+^2}Q_R(x).
\end{equation}

\textit{Step 2. Bound the sum at larger thresholds.}
Each $I_{jk}^{\sigma\tau}$ is bounded by the bivariate marginal
density at the specified corner, namely
\[
 \frac{\exp\{-x^2/(1+r_*)\}}{2\pi\sqrt{1-r_*^2}}
 \le C_{\rho_0}\exp\{-x^2/(1+\rho_+)\}.
\]
Put $b_{\rho_0}=1/(1+\rho_+)-1/2>0$. Since $Q_R(x)\ge2\bPhi(x)$,
\eqref{eq:hazard-shift} in dimension one gives
\[
 \frac{\sum_{j<k,\sigma,\tau}I_{jk}^{\sigma\tau}}{Q_R(x)}
 \le C_{\rho_0}p^2(1+x)e^{-b_{\rho_0}x^2}.
\]
For $x\ge A_{\rho_0}\sqrt{\ell_p}$ with $b_{\rho_0}A_{\rho_0}^2\ge4$,
we have $p^2e^{-b_{\rho_0}x^2/2}\le1$, so the ratio is bounded by
$C_{\rho_0}$. For smaller $x$, \eqref{s3-eq:gaussian-below-split}
bounds it by $C_{\rho_0}\ell_p$. Consequently,
$|\partial_t\log Q_R(x)|\le C_{\rho_0}\Delta\ell_p$ uniformly in $x,t$.
Integration gives the same bound for
$|\log\{Q_{R_1}(x)/Q_{R_0}(x)\}|$. Exponentiating and using
$\Delta\ell_p\le c_{\rho_0}$ proves \eqref{s3-eq:global-gaussian}.

\textit{Step 3. Sharpness of the comparison bound.}
Fix $0<\rho<1$, put $v=\sqrt{1-\rho}$, and choose $c\in(v,1/v)$.
Set $b=\Phi^{-1}(1-1/p)$ and $x=cb$. Write $R(\rho)$ for the equicorrelation
matrix with off-diagonal entries $\rho$. For any fixed $t>0$, we show
\begin{equation}\label{eq:sharp-ratio}
 \frac{Q_{R(\rho+t/b^2)}(x)}{Q_{R(\rho)}(x)}
 \longrightarrow
 \exp\biggl\{-\frac{t(c-v)(1/v-c)}{2\rho^2}\biggr\}<1.
\end{equation}
Since $b^2\sim2\log p$, $\Delta\ell_p\to t/2$. Taking $t$ small shows that
the factor $\ell_p$ in \eqref{s3-eq:global-gaussian} cannot be replaced by $o(\ell_p)$ even in
this one-parameter family.

Let $\rho_p\to\rho$ and set $v_p=\sqrt{1-\rho_p}$. Use the representation
$Z_j=\sqrt{\rho_p}G+v_pG_j$ with independent standard normals.
Put $V_p=b(\max_{j\le p}G_j-b)$ and $y_p=(c-v_p)b/\sqrt{\rho_p}$.
The one-sided tail at $x$ equals
$\E\bPhi(y_p-v_p V_p/(b\sqrt{\rho_p}))$.
Since $p\bPhi(b)=1$, Mills' ratio gives
$p\bPhi(b+z/b)\to e^{-z}$ for fixed $z$. Thus
$\Pp(V_p\le z)=\{1-\bPhi(b+z/b)\}^p\to\exp(-e^{-z})$.
For $z\ge0$ and $b>0$, the density ratio
$\phi(w+z/b)/\phi(w)\le e^{-z}$ for $w\ge b$ gives
$\Pp(V_p>z)\le p\bPhi(b+z/b)\le e^{-z}$.
For each fixed $z$, we have
\[
 \frac{\bPhi(y_p-v_p z/(b\sqrt{\rho_p}))}{\bPhi(y_p)}
 \longrightarrow e^{\lambda z},\qquad \lambda=v(c-v)/\rho<1.
\]
Convergence is uniform on compact sets by monotonicity. For $z\ge0$
the ratio is bounded by $e^{\lambda' z}$ for any fixed
$\lambda<\lambda'<1$ and large $p$, since the normal hazard is
increasing and $\phi(y_p)/\bPhi(y_p)\sim y_p$. For $z<0$ it is at most
one. Choose $m>1$ with $m\lambda'<1$. The tail estimate for
$V_p$ gives $\sup_{p\ge3}\E\exp\{m\lambda'(V_p)_+\}<\infty$,
so the ratios evaluated at $V_p$ are uniformly integrable.
For $V$ with distribution function $\exp(-e^{-z})$, $e^{-V}$ is
standard exponential. Hence the limiting ratio after averaging is
$\E e^{\lambda V}=\Gamma(1-\lambda)$.

If $\max_j Z_j>x$ and $\min_j Z_j<-x$, then either $G\ge0$ and
$\min_j G_j<-x/v_p$, or $G<0$ and $\max_j G_j>x/v_p$.
The intersection probability is at most
$2p\bPhi(cb/v_p)=o(\bPhi(y_p))$ by Mills' ratio. Indeed,
$(c-v)/\rho<1/v<(c+v)/v^2$ implies
$(c-v)^2/\rho<c^2/v^2-1$. Consequently
$Q_{R(\rho_p)}(x)\sim2\Gamma(1-\lambda)\bPhi(y_p)$.
Apply this formula with $\rho_p=\rho+t/b^2$ and $\rho_p=\rho$.
The derivative of $(c-\sqrt{1-\rho})^2/(2\rho)$ is
$(c-v)(1/v-c)/(2\rho^2)$. Mills' ratio now gives \eqref{eq:sharp-ratio}.

Finally, fix $h_p>0$ with $h_p\ell_p\to0$ and take
$\rho=\rho_0/2$, $c=1$ and $t=1$. For large $p$,
the entire interval $[\rho,\rho+1/b^2]$ lies below $\rho_0$.
Partition it into $m_p=\lfloor1/(b^2h_p)\rfloor$ intervals of length
$h_p$ and a remainder of length less than $h_p$. Since
$h_p\ell_p\to0$, $m_p\to\infty$. By Step~2, the change in the log
tail over the remainder is $O_{\rho_0}(h_p\ell_p)=o(1)$.
By \eqref{eq:sharp-ratio}, the total change has a nonzero limit.
The triangle inequality therefore gives a full interval on which
the absolute change in the log tail is at least
$c_{\rho_0}'/m_p\ge c_{\rho_0}'b^2h_p$.
By Step~2 this change is also $o(1)$. Since $|e^z-1|\sim|z|$ as
$z\to0$ and $b^2\sim2\log p$, the matrices at the two endpoints
give the claimed lower bound in relative error.
\end{proof}

\section{Proofs for results on the Gaussian approximation}
\label{app:gaussian-proofs}

In this section, we prove \eqref{eq:mainbound} on either side of the threshold $a$ in \eqref{eq:split-def}. We then derive the dimension ranges in Examples~\ref{ex:log-envelope} and~\ref{ex:polynomial-envelope} and the tail ratio in Example~\ref{ex:vanishing-correlation-gap}. We write
\begin{equation}\label{eq:bf-gaussian-rates}
 s=(r-2)/2,\qquad
 D_{n,r}=\frac{B_n^r\ell_p^{r-1}L_{n,p}^{r/2}}{n^s},
 \qquad H_{n,r}(u)=\frac{(1+u)^r}{n^s}.
\end{equation}

For fixed $0\le\rho_0<1$, define
\begin{equation}\label{eq:split-def}
 \gamma=\frac{1-\rho_0}{8(1+\rho_0)},\qquad
 D_{\rho_0}=8/\gamma,\qquad a=\sqrt{D_{\rho_0}L_{n,p}}.
\end{equation}
Then $a_0-1/2=2\gamma$ for the exponent $a_0$ in \eqref{eq:pair-bound},
and $1/(1+\rho_0)-1/2=4\gamma$ for the exponent in
Lemma~\ref{lem:gaussian-union}. For $x\ge a$, we have
$2\gamma x(1+x)\ge2\gamma a^2=16L_{n,p}>1$, so
$(1+x)e^{-\gamma x^2}$ decreases on $[a,\infty)$.
Using $p\le e^{L_{n,p}}$ and $1+a\le C_{\rho_0}e^{L_{n,p}/2}$ gives
\begin{equation}\label{eq:overlap-negligible}
 \sup_{x\ge a}p(1+x)e^{-\gamma x^2}
 =p(1+a)e^{-8L_{n,p}}
 \le C_{\rho_0}e^{-13L_{n,p}/2}\le C_{\rho_0}n^{-4}.
\end{equation}

\subsection{Proof of Theorem~\ref{thm:gaussian}}
\begin{proof}
\textit{Step 1. Approximate the one-sided maximum up to $a$.}
First assume $(R_n)_{jk}\le\rho_0$ for $j\ne k$. Write $T_j=T_{n,j}$ as in \eqref{eq:intro-statistic}.
Then $M_n^+=\max_j T_j$, with $M_n^+$ and $q_n^+$ as in \eqref{eq:one-sided-maxima}.
Since $a^2=D_{\rho_0}L_{n,p}$ and $L_{n,p}\ge1$, we have
\[
 J_{n,r}(a)=D_{n,r}\frac{(1+a)^r}{L_{n,p}^{r/2}}
 \le (1+\sqrt{D_{\rho_0}})^r D_{n,r}.
\]
Choosing $c$ sufficiently small and applying the one-sided bound of
Lemma~\ref{cor:local-sharp} in Subsection~\ref{app:deterministic} with $v_n=a$, we obtain
\begin{equation}\label{eq:low-final}
 \sup_{0\le x\le\min(u,a)}
 \biggl|\frac{\Pp(M_n^+>x)}{q_n^+(x)}-1\biggr|
 \le CD_{n,r}^{1/(r+1)}.
\end{equation}

\textit{Step 2. Bound the one- and two-coordinate probabilities for $a\le x\le u$.}
For $\xi_{ij}=Y_{ij}/\sqrt n$, \eqref{eq:standardization} and
\eqref{ass:marginal} give $\sum_i\E\xi_{ij}^2=1$ and
$\max_i\E|\xi_{ij}|^r\le Kn^{-r/2}$. For $j\ne k$,
$\sum_i\E(\xi_{ij}\xi_{ik})=(R_n)_{jk}\le\rho_0$.
For each $j$, put $L_{r,j}=\sum_i\E|\xi_{ij}|^r$ and $d_j=L_{r,j}^{-1/r}$.
Then $L_{r,j}\le K n^{-s}$ and $d_j\ge K^{-1/r}n^{s/r}$.
Apply equation~(2.8) in Theorem~2.3 of Jing et al.~\cite{jsw2003} with
$\delta=r-2$ and total variance one. For $0<z\le d_j$, it gives
\[
 \biggl|\frac{\Pp(T_j\ge z)}{\bPhi(z)}-1\biggr|
 \le C\biggl(\frac{1+z}{d_j}\biggr)^r
 = C(1+z)^rL_{r,j}\le CK(1+z)^r n^{-s}.
\]
The event $\sum_i\xi_{ij}^2=0$ has probability at most $e^{-c_1 n}$ by Lemma~\ref{lem:quadratic} in dimension one.
By Jensen's inequality, $L_{r,j}\ge\sum_i(\E\xi_{ij}^2)^{r/2}\ge n^{-s}$,
so $d_j\le n^{s/r}$. By \eqref{eq:hazard-shift} in dimension one,
\[
 \frac{e^{-c_1n}}{\bPhi(d_j)}
 \le C(1+n^{s/r})\exp\{-c_1n+n^{2s/r}/2\}=o(n^{-s})
\]
uniformly in $j$. Thus our convention at zero leaves this bound unchanged.
For related scalar results, see Shao~\cite{shao1999} and de la Pe{\~n}a
et al.~\cite{delapena2009}. Since $(1+u)^r n^{-s}=H_{n,r}(u)\le c$,
we can choose $c$ so that $u\le d_j/2$ for every $j$. Set $z=x+h$ and
let $h\downarrow0$. The events $\{T_j\ge x+h\}$ increase to $\{T_j>x\}$,
and $\bPhi(x+h)\to\bPhi(x)$. Hence
\begin{equation}\label{eq:scalar-md}
 \max_{j\le p}\biggl|\frac{\Pp(T_j>x)}{\bPhi(x)}-1\biggr|
 \le C(1+x)^r n^{-s},\qquad 0\le x\le u .
\end{equation}
For $a\le x\le u$, we have $x\ge1$ and $x^r n^{-s}\le c$, so
\eqref{eq:pair-bound} applies to every pair $j\ne k$.
Put $S(x)=p\bPhi(x)$ and $a_0=1/2+2\gamma$, with $\gamma$ from
\eqref{eq:split-def}. Summing the two estimates gives
\begin{align*}
 \biggl|\sum_j\Pp(T_j>x)-S(x)\biggr|
 &\le C S(x)H_{n,r}(u),\\
 \sum_{j<k}\Pp(T_j>x,T_k>x)
 &\le C p^2\bigl(e^{-a_0x^2}+e^{-c_1n}\bigr).
\end{align*}
The union bound and the first Bonferroni lower bound place
$\Pp(M_n^+>x)$ between the sum of the marginal tails and that sum
minus the sum of the pair probabilities. Dividing by $S(x)$ and
using $\bPhi(x)\ge c(1+x)^{-1}e^{-x^2/2}$ from \eqref{eq:hazard-shift}
in dimension one yields
\begin{equation}\label{eq:non-gaussian-union}
 \biggl|\frac{\Pp(M_n^+>x)}{S(x)}-1\biggr|
 \le C\bigl\{H_{n,r}(u)+p(1+x)e^{-2\gamma x^2}
                       +p(1+x)e^{-c_1 n+x^2/2}\bigr\}.
\end{equation}
By \eqref{eq:overlap-negligible}, $p(1+x)e^{-2\gamma x^2}\le Cn^{-4}$
for $x\ge a$. For the last term, $\log p\le a^2\le u^2$ when this
interval is nonempty, and \eqref{eq:bf-gaussian-rates} gives
$(1+u)^2\le Cn^{2s/r}\le Cn^{1/3}$. Hence, for large $n$,
\[
 \log p+\log(1+u)-c_1n+u^2/2\le-c_1n/2 .
\]
For the Gaussian maximum, Lemma~\ref{lem:gaussian-union} gives
$0\le1-q_n^+(x)/S(x)\le Cp(1+x)e^{-4\gamma x^2}\le Cn^{-4}$
on $[a,\infty)$. In particular, $q_n^+(x)/S(x)\ge1/2$ for large $n$, so
\begin{align*}
 \biggl|\frac{\Pp(M_n^+>x)}{q_n^+(x)}-1\biggr|
 &\le 2\biggl(\biggl|\frac{\Pp(M_n^+>x)}{S(x)}-1\biggr|
                   +\biggl|\frac{q_n^+(x)}{S(x)}-1\biggr|\biggr)\\
 &\le C\{H_{n,r}(u)+n^{-2}\},\qquad a\le x\le u .
\end{align*}
In particular, applying just this step to both signs gives
\begin{equation}\label{eq:remote-only}
 \biggl|\frac{\Pp(M_n>x)}{q_n(x)}-1\biggr|
 \le C\{H_{n,r}(u)+n^{-2}\},\qquad
 \sqrt{D_{\rho_0}L_{n,2p}}\le x\le u ,
\end{equation}
under \eqref{ass:marginal}, \eqref{ass:absgap} and $H_{n,r}(u)\le c$ alone.

\textit{Step 3. Pass to the absolute maximum.}
Apply Steps~1--2 to $(Y_i,-Y_i)$. The one-sided maximum is $M_n$,
and its Gaussian tail is $q_n$. For distinct original coordinates
the signed correlations are $\pm(R_n)_{jk}\le\rho_0$ by
\eqref{ass:absgap}, and the two signs of coordinate $j$ have
correlation $-1$. The envelope in \eqref{ass:envelope} is still $B_n$.
Since $\ell_{2p}\le2\ell_p$ and $L_{n,2p}\le2L_{n,p}$, replacing $p$
by $2p$ multiplies $D_{n,r}$ in \eqref{eq:bf-gaussian-rates}
by at most a constant depending on $r$. This proves \eqref{eq:mainbound}
with $c,C,n_0$ depending only on $r,K,\rho_0$. If
$u_n=o(n^{s/r})$, then $(1+u_n)^r/n^s=o(1)$, so
$D_{n,r}\to0$ gives \eqref{eq:gaussian-ratio-limit}.
\end{proof}

\subsection{Proof of Corollary~\ref{cor:ranges}}
\begin{proof}
If $p\ge n^{s/2}$, then $L_{n,p}\le (1+2/s)\ell_p$ and
\[
 D_{n,r}\le C_r B_n^r n^{-s}\ell_p^{3r/2-1}
 = C_r\{\ell_p/f_r(n,B_n)\}^{3r/2-1}=o(1).
\]
For $p<n^{s/2}$, \eqref{ass:marginal} gives
$\E\norm{Y_i}_\infty^r\le\sum_j\E|Y_{ij}|^r\le Kp$.
Use $\min(B_n^r,Kp)$ in place of $B_n^r$ in \eqref{eq:bf-gaussian-rates}.
Since $L_{n,p}\le C_r\log(en)$, the resulting value of $D_{n,r}$ is at most
$C_r K n^{-s/2}\log^{3r/2-1}(en)=o(1)$.
In both cases \eqref{eq:mainbound} applies, and
$H_{n,r}(u_n)\to0$ for $u_n=o(n^{s/r})$.
\end{proof}

\subsection{Proof of Example~\ref{ex:log-envelope}}
\begin{proof}
Independence of $A_i$ and $G_i$ gives $\E X_i=0$ and
$\E(X_iX_i^\top)=\E A_i^2\,R^{(i)}=R^{(i)}$. Thus $Y_i=X_i$ in
\eqref{eq:standardization}, $R_n=n^{-1}\sum_i R^{(i)}$, and
$\E|Y_{ij}|^3\le C_A\E|Z|^3$ for $Z\sim N(0,1)$. To check \eqref{ass:envelope},
put $W_i=\norm{G_i}_\infty$ and $t_{2p}=\sqrt{2\log(2p)}$. For $t\ge0$,
a union bound gives $\Pp(W_i>t)\le2p e^{-t^2/2}$. Since
$2p e^{-t_{2p}^2/2}=1$, integration with $t=t_{2p}+y$ gives
\begin{align*}
 \E W_i^3
 &\le t_{2p}^3+6p\int_{t_{2p}}^\infty t^2 e^{-t^2/2}\,dt\\
 &\le t_{2p}^3+3\int_0^\infty(t_{2p}+y)^2 e^{-t_{2p}y}\,dy\\
 &=t_{2p}^3+3(t_{2p}+2/t_{2p}+2/t_{2p}^3)\le C\ell_p^{3/2}.
\end{align*}
Hence $\E\norm{Y_i}_\infty^3=\E|A_i|^3\E W_i^3\le C C_A\ell_p^{3/2}$.
With $r=3$, \eqref{eq:bf-gaussian-rates} now yields
\[
 D_{n,3}\le C\ell_p^{7/2}L_{n,p}^{3/2}/\sqrt n
 \le C L_{n,p}^5/\sqrt n .
\]
Substitution in \eqref{eq:mainbound} gives the term
$C(L_{n,p}^{10}/n)^{1/8}$. It tends to zero for $\log p=o(n^{1/10})$,
and $(1+u_n)^3/\sqrt n\to0$ for $u_n=o(n^{1/6})$.

\end{proof}

\subsection{Proof of Example~\ref{ex:polynomial-envelope}}
\begin{proof}
For the Pareto variable in the example,
$\E V_{ij}^q=4/(4-q)$ for $0<q<4$, and $\E V_{ij}^4=\infty$.
The independent sign in $\xi_{ij}=\varepsilon_{ij}V_{ij}/\sqrt2$
therefore gives $\E\xi_{ij}=0$, $\E\xi_{ij}^2=1$,
$\E|\xi_{ij}|^3=\sqrt2$ and $\E\xi_{ij}^4=\infty$.
Put $a=\sqrt\rho$ and $b=\sqrt{1-\rho}$. For $j\ne k$,
\[
 \E X_{ij}=0,\qquad \E X_{ij}^2=a^2+b^2=1,\qquad
 \E X_{ij}X_{ik}=a^2\E\eta_i^2=\rho .
\]
Thus $R_n=(1-\rho)I_p+\rho\mathbf1_p\mathbf1_p^\top$, and
$Y_i=X_i$. Minkowski's inequality gives
$(\E|Y_{ij}|^3)^{1/3}\le a+2^{1/6}b$. On
$\{|\xi_{ij}|>2a/b\}$, $|Y_{ij}|\ge b|\xi_{ij}|/2$, so
$\E|Y_{ij}|^4=\infty$.

To compute the envelope, put $W_i=\max_j V_{ij}$. Integration of
$\Pp(W_i>t)\le\min(1,pt^{-4})$ yields
\[
 \E W_i^3\le p^{3/4}+3p\int_{p^{1/4}}^\infty t^{-2}\,dt
 =4p^{3/4},\qquad
 (\E\norm{Y_i}_\infty^3)^{1/3}\le a+2^{1/6}b p^{1/4}.
\]
Conversely, $\Pp(W_i>p^{1/4})=1-(1-p^{-1})^p\ge1-e^{-1}$ and
$\norm{Y_i}_\infty\ge b W_i/\sqrt2-a$. Hence
$\E\norm{Y_i}_\infty^3\asymp p^{3/4}$ as $p\to\infty$.
Taking $B_n=Cp^{1/4}$ in \eqref{eq:bf-gaussian-rates}
gives, for $p\le n^D$ and fixed $D>0$,
\[
 D_{n,3}\le C_\rho n^{-1/2}p^{3/4}\ell_p^2L_{n,p}^{3/2}
 \le C_{\rho,D}\biggl(\frac{p\log^{14/3}(en)}{n^{2/3}}\biggr)^{3/4}.
\]
For $p=o(n^{2/3}\log^{-14/3}(en))$, we may take $D=2/3$, and
the last bound tends to zero. Taking $u_n=o(n^{1/6})$ in \eqref{eq:mainbound} completes the proof.
\end{proof}

\subsection{Proof of Example~\ref{ex:vanishing-correlation-gap}}
\begin{proof}
Write $a=a_n$, $\pi=\pi_n$, $\delta=\delta_n$ and $x=x_n$. In \eqref{eq:vanishing-gap-array}, $a^2\pi=\delta$ and $a^3\pi=1$.
Independence and $\E\varepsilon_{ij}=0$ give $\E X_{ij}=0$ and
\[
 \E X_{ij}^2=\frac{1+a^2\pi}{1+\delta}=1,\qquad
 \E X_{ij}X_{ik}=\frac{1}{1+\delta}\quad(j\ne k).
\]
Consequently, $Y_i=X_i$ in \eqref{eq:standardization}. Since
$\norm{X_i}_\infty\le |G_i|+a J_i$, we have
$\E\norm{Y_i}_\infty^3\le4(\E|G_i|^3+a^3\pi)<11$.
With $B_n=11^{1/3}$ and $\ell_p\asymp L_{n,p}\asymp L\sim n^{1/20}$,
\eqref{eq:bf-gaussian-rates} yields
\[
 D_{n,3}=O(n^{-1/2}L^{7/2})=O(n^{-13/40}),\qquad
 H_{n,3}(x)=O(n^{-1/2}x^3)=O(L^{-1}).
\]

Let $g_0,g_1,\ldots,g_p$ be independent standard normals. The Gaussian
vector with coordinates $(g_0+\sqrt\delta\,g_j)/\sqrt{1+\delta}$ has
correlation $R_n$. Put $A_p=\max_{j\le p}g_j$, $b=\sqrt{2L}$ and
$T=x\sqrt{1+\delta}$. Conditioning on $g_1,\ldots,g_p$ gives
\begin{equation}\label{eq:gap-one-sided}
 \Pp\Bigl(\max_{j\le p}Z_j^{R_n}>x\Bigr)
 =\E\bPhi(T-\sqrt\delta\,A_p).
\end{equation}
For $0<\eta<1$, the union bound gives
$\Pp\{A_p>(1+\eta)b\}\le p^{1-(1+\eta)^2}\to0$. Also
\[
 \Pp\{A_p\le(1-\eta)b\}\le
 \exp\{-p\bPhi((1-\eta)b)\}\to0
\]
by the normal tail lower bound in \eqref{eq:hazard-shift}. Thus $A_p/b\xrightarrow{\Pp}1$. Since $x\sqrt\delta\,b=1$ and
$\delta x^2=1/(2L)$, for $y=T-\sqrt\delta\,A_p$ we obtain
\[
 x(y-x)=\frac{\delta x^2}{\sqrt{1+\delta}+1}-\frac{A_p}{b}
 \xrightarrow{\Pp}-1.
\]
In particular, $y/x\xrightarrow{\Pp}1$ and $(y^2-x^2)/2\xrightarrow{\Pp}-1$.
Mills' ratio $\bPhi(z)\sim\phi(z)/z$ as $z\to\infty$ now gives
$\bPhi(y)/\bPhi(x)\xrightarrow{\Pp}e$.

To take expectations in \eqref{eq:gap-one-sided}, consider $(A_p)_+$.
As $T\ge x$, the shift bound in \eqref{eq:hazard-shift} gives
\[
 \frac{\bPhi(y)}{\bPhi(x)}
 \le\frac{\bPhi(x-\sqrt\delta\,(A_p)_+)}{\bPhi(x)}
 \le\exp\{C(1+x)\sqrt\delta\,(A_p)_+\}\le\exp(C'(A_p)_+/b).
\]
For $t\ge1$, $\Pp((A_p)_+/b>t)\le p e^{-t^2 b^2/2}=e^{-(t^2-1)L}$.
Integrating this bound with $L\ge1$ shows that
$\sup_{n:L\ge1}\E\exp(2C'(A_p)_+/b)<\infty$. The ratios are therefore
uniformly integrable, and the probability in \eqref{eq:gap-one-sided} is
asymptotic to $e\bPhi(x)$. By symmetry,
$\Pp(\min_{j\le p}Z_j^{R_n}<-x)\sim e\bPhi(x)$.
If both tail events occur, then $\sqrt\delta(\max_j g_j-\min_j g_j)>2T$.
Hence their intersection has probability at most
$2p\exp\{-T^2/(2\delta)\}$. By \eqref{eq:hazard-shift}, its ratio to
$\bPhi(x)$ is at most
\[
 C(1+x)\exp\{L-T^2/(2\delta)+x^2/2\}
 =C(1+x)\exp\{L-x^2/(2\delta)\}=o(1),
\]
since $x^2/(2\delta L)=1/(4\delta^2 L^2)\to\infty$ and $\log(1+x)=o(L)$.
It follows that $q_n(x)\sim2e\bPhi(x)$.

Put $N=\sum_i J_i$. Since $\E N=n\pi=1/L$, we have $\Pp(N=0)\to1$.
Given $N=0$, the columns coincide and $M_n$ has the law of
$|T_n^G|$, where $T_m^G=\sum_{i=1}^m G_i/(\sum_{i=1}^mG_i^2)^{1/2}$.
For integers $0\le k<x^2$, we have $m=n-k\sim n$ uniformly since $x^2=o(n)$.
Applying \eqref{eq:scalar-md} with $r=3$ to $G_i/\sqrt m$ and using symmetry gives, for $0\le z\le x$,
\begin{equation}\label{eq:gap-retained}
 \biggl|\frac{\Pp(|T_m^G|>z)}{2\bPhi(z)}-1\biggr|
 \le C(1+x)^3 m^{-1/2}=o(1)
\end{equation}
uniformly over these $k$. In particular, the contribution from $N=0$ is
$(1+o(1))2\bPhi(x)$.

Condition on the set $\{i:J_i=1\}$ and delete those $k=N$ rows. The
remaining columns coincide, and the entries of their common column are independent
standard normals multiplied by $(1+\delta)^{-1/2}$. When $1\le k<x^2$,
\eqref{eq:delete-implication} applied to both signs gives
\[
 \Pp(M_n>x\mid N=k)
 \le\Pp\bigl(|T_{n-k}^G|>\sqrt{x^2-k}\bigr)
 \le(1+o(1))2e^{Ck}\bPhi(x)
\]
by \eqref{eq:gap-retained} and \eqref{eq:hazard-square} in dimension one.
For $k\ge x^2$, the second bound in \eqref{eq:hazard-square} gives
$1\le e^{Ck}\bPhi(x)$. Finally, independence of the $J_i$ gives
\[
 \E[e^{CN}\1_{\{N\ge1\}}]
 =(1+\pi(e^C-1))^n-(1-\pi)^n
 \le e^{(e^C-1)/L}-1+1/L=O(L^{-1}).
\]
Multiplying each conditional probability by $\Pp(N=k)$ and summing over
$k\ge1$ yields $\Pp(M_n>x,N\ge1)=O(\bPhi(x)/L)$. Together with the
contribution from $N=0$, this proves \eqref{eq:vanishing-gap-ratio}.

It is instructive to examine how the multiplier bootstrap
introduced in Section~\ref{sec:bootstrap} performs at the
same threshold $x_n$. On $\{N=0\}$, the centered columns in \eqref{eq:boot-centered} coincide and have positive norm almost surely.
Thus the conditional law of $M_n^*$ is that of $|g_0|$ on this event, and
$\cstar(M_n^*>x_n)=2\bPhi(x_n)$ with probability tending to one.
By \eqref{eq:vanishing-gap-ratio},
\[
 \frac{\cstar(M_n^*>x_n)}{q_n(x_n)}\xrightarrow{\Pp} e^{-1},\qquad
 \frac{\cstar(M_n^*>x_n)}{\Pp(M_n>x_n)}\xrightarrow{\Pp}1.
\]
The multiplier bootstrap therefore retains relative accuracy for the tail of $M_n$ at $x_n$.
\end{proof}

\section{Proofs for results on the multiplier bootstrap}
\label{app:bootstrap-proofs}

We first establish \eqref{eq:bootprob} and then prove the uniform and
pointwise rates in Theorem~\ref{thm:bootstrap}.

\subsection{Event bound in Theorem~\ref{thm:bootstrap}}

\begin{proof}
\textit{Step 1. Control the empirical correlation error.}
For $Y_i$ in \eqref{eq:standardization}, define
\begin{equation}\label{eq:bf-bootstrap-rates}
 d_{n,r}=B_n^2(\ell_p/n)^{1-2/r},\qquad
 D_{n,r}=B_n^r\ell_p^{r-1}L_{n,p}^{r/2}n^{-(r-2)/2}.
\end{equation}
Thus
\begin{equation}\label{s3-eq:rate-identity}
 d_{n,r}\ell_p=A_{n,r}^{2/r},\qquad
 d_{n,r}\ell_p L_{n,p}=D_{n,r}^{2/r}.
\end{equation}
If $t\ge1$ and $tA_{n,r}\le c<1$, then
$(\ell_p/n)^{1-2/r}\le d_{n,r}\le c^{2/r}$, so $\ell_p\le n$.
By the average moment bound and \eqref{s3-eq:covariance-event} with $s=r$,
\begin{equation}\label{eq:bf-bootstrap-event}
 \mathcal E_n(t)=
 \bigl\{\norm{\widehat\Sigma_n-R_n}_{\max}\le t^{2/r}d_{n,r}\bigr\},
 \qquad \Pp\{\mathcal E_n(t)^c\}\le C_r/t .
\end{equation}
Choose $c$ so that $c^{2/r}\le1/2$ and $6c^{2/r}\le c_{\rho_0}$ in
Lemma~\ref{s3-lem:global-gaussian}. On $\mathcal E_n(t)$,
\eqref{s3-eq:correlation-lipschitz} gives
\begin{equation}\label{eq:bf-bootstrap-delta}
 \min_j(\widehat\Sigma_n)_{jj}\ge1/2,\qquad
 \Delta_n\ell_p\le6(tA_{n,r})^{2/r}\le c_{\rho_0},
 \qquad \Delta_n=\norm{\widehat R_n-R_n}_{\max}.
\end{equation}

\textit{Step 2. Identify the conditional Gaussian law.}
On $\{\min_j(\widehat\Sigma_n)_{jj}>0\}$, the squared denominator in
\eqref{eq:boot-centered} is $n\sigma_j^2(\widehat\Sigma_n)_{jj}$ in
coordinate $j$. Independence of the standard normal multipliers gives
\begin{align*}
 \E(T_{n,j}^*T_{n,k}^*\mid X_1,\ldots,X_n)
 &=\frac{\sum_i(X_{ij}-\bar X_j)(X_{ik}-\bar X_k)}
 {n\sigma_j\sigma_k\sqrt{(\widehat\Sigma_n)_{jj}(\widehat\Sigma_n)_{kk}}}\\
 &=\frac{(\widehat\Sigma_n)_{jk}}
 {\sqrt{(\widehat\Sigma_n)_{jj}(\widehat\Sigma_n)_{kk}}}
 =(\widehat R_n)_{jk}.
\end{align*}
The vector in \eqref{eq:boot-centered} is a linear function of these
multipliers. Thus, whenever $\min_j(\widehat\Sigma_n)_{jj}>0$,
\begin{equation}\label{eq:bf-multiplier-law}
 (T_{n,1}^*,\ldots,T_{n,p}^*)^\top\mid X_1,\ldots,X_n
 \sim N(0,\widehat R_n).
\end{equation}
With $Q_R$ as in \eqref{eq:absolute-gaussian-tail}, on $\mathcal E_n(t)$ in \eqref{eq:bf-bootstrap-event},
we have $\cstar(M_n^*>x)=Q_{\widehat R_n}(x)$ by
\eqref{eq:bf-bootstrap-delta}--\eqref{eq:bf-multiplier-law}.
Taking $R_0=R_n$ and $R_1=\widehat R_n$ in \eqref{s3-eq:global-gaussian}
is permitted by \eqref{ass:absgap} and \eqref{eq:bf-bootstrap-delta}.
Since $q_n=Q_{R_n}$, the relative error is at most
$C_{\rho_0}\Delta_n\ell_p\le C(tA_{n,r})^{2/r}$, giving
\eqref{eq:bootprob}.
\end{proof}

\subsection{Uniform and pointwise rates in Theorem~\ref{thm:bootstrap}}
\label{app:sharp}
\begin{proof}
Put $\ell=\ell_p$, $R=R_n$ and $a_r=1-2/r$. For a covariance
matrix $A$ with positive diagonal, write
\[
 F_x(A)=\log Q_{\corr(A)}(x),\qquad
 \mathcal N=\{A\succeq0:\norm{A-R}_{\max}\le\epsilon_0\}.
\]
Choose $\epsilon_0>0$ sufficiently small in terms of $\rho_0$.
For $A\succeq0$ with $\norm{A-R}_{\max}\le2\epsilon_0$,
\eqref{s3-eq:correlation-lipschitz} implies that all diagonal entries
lie in $[1/2,2]$ and all off-diagonal correlations are bounded in
absolute value by some fixed $\rho_*<1$. Constants below may depend
on $r$ and $\rho_0$. We first record two properties of $F_x$.

\smallskip\noindent
\textit{Step 1. Dependence on the threshold.}
Integrating the logarithmic derivative from the proof of Lemma~\ref{s3-lem:global-gaussian} along the segment between the normalized matrices shows that
$F_x$ has Lipschitz constant at most $C\ell$ in the maximum norm on $\mathcal N$
for all $x$. In fact, this constant is bounded by $C$ outside
\[
 \mathcal X=[c_1\sqrt\ell,C_1\sqrt\ell]
\]
for sufficiently small $c_1>0$ and sufficiently large $C_1$.
For large $x$, this follows from Step~2 of that proof. For small $x$,
the sets swept out in Step~1 lie in the box with threshold $x+2$.
The probability of this box is at most $Cp^{-c}$. By Slepian's inequality,
the one-sided maximum is stochastically no smaller than
$\sqrt{\rho_*}g_0+\sqrt{1-\rho_*}\max_{j\le p}g_j$ for independent
standard normals. Indeed, except with probability $Cp^{-c}$,
$g_0\ge-c_2\sqrt\ell$ and $\max_{j\le p}g_j\ge\sqrt\ell$ for large
$p$, where $c_2$ and then $c_1$ are sufficiently small.
Thus the sum of the pair integrals is at most $C\ell p^{-c}$
and the exit probability is bounded below for large $p$. For bounded
$p$, the initial $C\ell$ bound suffices. The normalization map is Lipschitz
on the indicated neighborhood.

For $x,y\in\mathcal X$, we claim that the Lipschitz constant of
$F_x-F_y$ is at most
\begin{equation}\label{eq:increment}
 C\ell\min\{1,\sqrt\ell\,|x-y|\}.
\end{equation}
Here and in Step~2, we first consider positive definite matrices and then pass
to the limit in the finite differences. We give details because the
smallest eigenvalue may vanish. For a correlation matrix $P$ in the
above range and $b\in\R^{2p}$, let $q(b)$ denote the probability of
leaving the box defined by $\sigma Z_j^P\le b_{j,\sigma}$,
$1\le j\le p$, $\sigma=\pm1$. Index the faces by $f=(j,\sigma)$
and write $\partial_f=\partial/\partial b_f$, $q_f=\partial_f q$
and $q_{fg}=\partial_f\partial_g q$, with analogous notation for
third derivatives. Write $\mathbf1=\mathbf1_{2p}$.
For $x\in\mathcal X$ and $\norm{b-x\mathbf1}_{\infty}\le\eta x$
with small fixed $\eta>0$, we have, for $k=1,2,3$,
\begin{equation}\label{eq:threefaces}
 \sum_{f_1,\ldots,f_k}|\partial_{f_1}\cdots\partial_{f_k}q(b)|
 \le C\ell^{k/2}q(b).
\end{equation}
The sum runs over all ordered $k$-tuples of faces, with repetitions allowed.
The following argument uses the geometry of nearby faces as in
\cite[Appendix~D]{cc2026rectangles}.

For distinct faces with different coordinate indices, the absolute
derivative is the corresponding face integral. Opposite faces give
zero mixed derivative. As in the proof of Lemma~\ref{s3-lem:global-gaussian},
write $Z_j^P=\langle v_j,g\rangle$ for $g\sim N(0,I_p)$ and consider
the polytope $K_b=\{y:\sigma\langle v_j,y\rangle\le b_{j,\sigma}
\text{ for all }j,\sigma\}$.
For a set $E$ of $k$ faces from different coordinates, let $I_E$
be the corresponding integral and $D_E$ the determinant of the Gram
matrix of their signed unit normals. The argument in
\eqref{s3-eq:gaussian-below-split} gives
\[
 \sum_{|E|=k} D_E I_E\le C(1+x)^k q(b).
\]
Indeed, at a point in the relative interior of the intersection,
move a distance in $(0,(1+x)^{-1})$ along each of the $k$ normals.
The original point is the unique projection of the resulting point
onto $K_b$. Thus the regions obtained from different $E$ are
disjoint and lie outside $K_b$. The surface and volume changes
of variables each contribute $\sqrt{D_E}$, and the density ratio
is at least $\exp\{-k(1+\eta)-k^2/2\}$. Passing to ordered
derivatives contributes a factor of $k!$.
For $k\le2$ the determinants are bounded below. For $k=3$,
consider the Gram matrices with determinant $D$ close to zero.
Interlacing bounds the two largest eigenvalues below by $1-\rho_*$,
so the smallest eigenvalue is of order $D$.
A unit eigenvector $u$ for the smallest eigenvalue satisfies
$|u^\top\mathbf1_3|\ge c>0$ for all sufficiently small $D$.
Otherwise a compactness argument would yield three distinct
collinear unit vectors, since the limiting null relation would be
an affine dependence. A line meets the unit sphere in at most two
points. Taking $\eta$ small, the three thresholds have projection
of magnitude at least $c x/2$ along $u$. The face integral is thus
at most $C D^{-1/2}\exp(-c' x^2/D)$ by the trivariate marginal
density. For sufficiently small fixed $D_0$ the sum over $D<D_0$
is at most $Cq(b)$ since $x\ge c_1\sqrt\ell$ and
$q(b)\ge\bPhi((1+\eta)x)$. Indeed, take $D_0$ so small that the density bound is at most
$C\exp(-A x^2)$ for $A>3/c_1^2+(1+\eta)^2/2+1$ and use Mills' ratio.
Use the weighted bound for $D\ge D_0$.

We now consider repeated indices. For $f=(j,\sigma)$ and $g=(k,\tau)$,
write $P_{fg}=\sigma\tau P_{jk}$ for the correlation of the signed
coordinates. Conditioning on face $f$ gives
\[
 q_{ff}=-b_f q_f-\sum_{g\ne f}P_{fg}q_{fg}.
\]
Indeed, the conditional thresholds are $b_g-P_{fg}b_f$, and the
opposite constraint is automatic. For $f$ and $g$ from different
coordinates, differentiate with respect to $b_g$ to obtain
\[
 q_{ffg}+P_{fg}q_{fgg}=-b_fq_{fg}-
 \sum_{h\notin\{f,g\}}P_{fh}q_{fgh}.
\]
Interchanging $f$ and $g$ gives a second equation. The resulting system has determinant $1-P_{fg}^2\ge1-\rho_*^2$.
Solving the system and summing over $f,g$ bounds the terms
with exactly two equal indices by
$C\{x\ell+\ell^{3/2}\}q(b)$. Finally,
\[
 q_{fff}=-q_f-b_fq_{ff}-\sum_{g\ne f}P_{fg}q_{ffg}.
\]
Summing this identity in absolute value proves \eqref{eq:threefaces}.
The chain rule gives the same bounds for $\log q$ with the
factor $q(b)$ omitted. Along a straight line
between correlation matrices, differentiation of the Gaussian
density as in Lemma~\ref{s3-lem:global-gaussian} expresses the
covariance derivative of the box probability as a signed sum of
mixed second derivatives, weighted by the changes in correlation.
In particular, put $\Delta=P_1-P_0$ and $P_t=P_0+t\Delta$ for
$0\le t\le1$. Let $q_t$ denote the corresponding exit probability. Then
\[
 \partial_t\log q_t(x\mathbf1)=\sum_{j<k}\sum_{\sigma,\tau=\pm1}
 \Delta_{jk}\sigma\tau\,
 \frac{(q_t)_{j\sigma,k\tau}(x\mathbf1)}{q_t(x\mathbf1)} .
\]
Differentiating the ratios in $x$ gives sums of
$q_{fgh}/q-q_{fg}q_h/q^2$. By \eqref{eq:threefaces},
\[
 |\partial_x\partial_t\log q_t(x\mathbf1)|
 \le C\ell^{3/2}\norm{\Delta}_{\max}.
\]
Integrating in $x$ and $t$ and using the Lipschitz bound for
normalization gives the second bound in \eqref{eq:increment}.
The first follows by applying the bound for $F_x$ at both endpoints.

\smallskip\noindent
\textit{Step 2. Expansion for one or two rank-one additions.}
For positive definite $A\in\mathcal N$, $x\in\mathcal X$ and a matrix $V$ with one
or two columns, write $d=\max_j\norm{V_{j\cdot}}_2$.
If $d\sqrt\ell\le c$, then
\begin{equation}\label{eq:lowrank}
 F_x(A+VV^\top)-F_x(A)
 =\mathcal T_{A,x}(VV^\top)+O(\ell^{3/2}d^3),
\end{equation}
where $\mathcal T_{A,x}$ is linear and independent of the number
of columns. To see this, divide row $j$ of $V$ by $\sqrt{A_{jj}}$
to obtain $v_j^\top$. For an independent standard normal vector $g$
of dimension at most two, the new exit probability equals
$\E q(x\mathbf1+w)$ for $P=\corr(A)$, where
\[
 w_{j,\sigma}=x(\sqrt{1+\norm{v_j}_2^2}-1)-\sigma v_j^\top g.
\]
On $\norm w_\infty\le\eta x$, Taylor's formula through order two
has absolute remainder divided by $q(x\mathbf1)$ at most
\[
 C\ell^{3/2}\norm w_\infty^3\exp(C\sqrt\ell\,\norm w_\infty)
\]
by \eqref{eq:threefaces} and integration of the log derivative.
Its expectation is $O(\ell^{3/2}d^3)$ since
$\norm w_\infty\le C(xd^2+d\norm g_2)$. The complementary event
requires $\norm g_2\ge c'x/d$ for $d>0$. Its contribution, including
the Taylor polynomial, is of the same order by Gaussian tail
integration and the bound $q(x\mathbf1)\ge\bPhi(x)$. The factor
$C(1+x)\exp(x^2/2)$ is absorbed by $\exp(-c''x^2/d^2)$ for small
$d$, since $x\ge c_1\sqrt\ell$.
Write $f=(j,\sigma)$ and $h=(k,\tau)$ for two faces. Then
\[
 \E w_f=\tfrac{x}{2}\norm{v_j}_2^2+O(xd^4),\qquad
 \E(w_fw_h)=\sigma\tau v_j^\top v_k+O(x^2d^4).
\]
By \eqref{eq:threefaces}, the two error terms contribute
$O(\ell^2d^4)$ after division by $q(x\mathbf1)$. Thus, with all
derivatives evaluated at $x\mathbf1$, the linear functional in
\eqref{eq:lowrank} is
\[
 \mathcal T_{A,x}(VV^\top)=
 \frac{x\sum_f q_f\norm{v_j}_2^2+
       \sum_{f,h}q_{fh}\sigma\tau v_j^\top v_k}{2q(x\mathbf1)} .
\]
Indeed, $v_j^\top v_k=(VV^\top)_{jk}/\sqrt{A_{jj}A_{kk}}$.
The displayed functional is $O(\ell d^2)$, so taking logarithms
adds an error of order $\ell^2d^4\le C\ell^{3/2}d^3$.
This proves \eqref{eq:lowrank}. At singular matrices
we use this expansion only in differences where the linear terms
cancel, so continuity of probabilities suffices.

\smallskip\noindent
\textit{Step 3. Truncation and the mean log tail.}
Let $z=\log(e\ell)$ for the supremum, and $z=1$ for a prescribed
threshold. Put
\[
 h=B_n^2 n^{-a_r}z^{-2/r},\quad
 s_*=\ell zh,\quad
 U_i=n^{-1/2}Y_i\1\{\norm{Y_i}_\infty\le\sqrt{nh}\},
 \quad A=\sum_i U_iU_i^\top.
\]
Thus $s_*=S_{n,r}$ in the uniform case and $s_*=s_{n,r}$ in the
pointwise case. Suppose $s_*\to0$. We have
\begin{equation}\label{eq:truncmom}
 \E\norm{\widetilde\Sigma_n-A}_{\max}\le zh,\qquad
 \sum_i\E\norm{U_i}_\infty^k\le zh^{k/2}\quad(k=3,4),
 \qquad \sum_i\E\norm{U_i}_\infty^2\le p,
\end{equation}
since $B_n^r n^{1-r/2}=zh^{r/2}$ and the aggregate variances
are one. Thus $\norm{\E A-R}_{\max}\le zh$.
Outside $\mathcal X$ the first step and
Lemma~\ref{s3-lem:covariance} already give the asserted rate,
since $B_n^2(\ell/n)^{a_r}\le s_*$. On $\mathcal X$ extend $F_x$
from $\mathcal N$ to all symmetric matrices with Lipschitz constant
$C\ell$ and range $[-C\ell,0]$, denoting the extension by $f_x$.
For example, take the infimum of
$F_x(D)+C\ell\norm{A-D}_{\max}$ over $D\in\mathcal N$, and truncate
to that range. The range follows from $Q_P(x)\ge2\bPhi(x)$.

We claim
\begin{equation}\label{eq:meanlog}
 \sup_{x\in\mathcal X}|\E f_x(A)-F_x(R)|\le Cs_*.
\end{equation}
For each $m$ that is a power of two, let $A_m$ be the average of $m$ independent
copies of $A$. Replace each summand $U_iU_i^\top/m$ separately
by $(U_i'U_i'^\top+U_i''U_i''^\top)/(2m)$ using two fresh copies.
This transforms the law of $A_m$ into that of $A_{2m}$.
In each replacement, the remaining matrix $D$ is independent of the inserted vectors and has mean
within $zh+h$ of $R$ and total variance per entry at most $zh^2/m$,
with summands bounded by $h/m$. Bernstein's inequality gives
\[
 \Pp(D\notin\mathcal N)\le 2p^2\exp(-c m/h).
\]
The same bound holds with $\epsilon_0$ halved and for $A_m$.
With $\norm{D-R}_{\max}\le\epsilon_0/2$, both arguments belong
to $\mathcal N$ for large $n$. In \eqref{eq:lowrank} the linear
terms cancel in conditional expectation. For singular $D$, this
follows by first adding $\varepsilon I_p$ and then letting
$\varepsilon\downarrow0$. On the complementary event, use the Lipschitz bound
and independence of the inserted vectors. For a row of type $i$,
the two remainder bounds are therefore
$C\ell^{3/2}m^{-3/2}\E\norm{U_i}_\infty^3$ and
$C\ell m^{-1}\E\norm{U_i}_\infty^2\,p^2e^{-cm/h}$.
There are $m$ copies of each row. Summing and using
\eqref{eq:truncmom} gives
\[
 |\E f_x(A_m)-\E f_x(A_{2m})|
 \le C\ell^{3/2}zh^{3/2}m^{-1/2}
       +C\ell p^3\exp(-c m/h).
\]
The first term sums over dyadic $m$ to
$O(s_*\sqrt{\ell h})$. Since $\ell h=o(1)$, we have
$p^3e^{-c/h}\le e^{-c/(2h)}=o(h)$, so the second term sums to
$o(s_*)$.
For each fixed array, $A_m\to\E A$ almost surely as $m\to\infty$.
Bounded convergence and $|F_x(\E A)-F_x(R)|\le C\ell zh$
prove \eqref{eq:meanlog}.

\smallskip\noindent
\textit{Step 4. Fluctuations on a threshold grid.}
If $f$ has Lipschitz constant $D$ in the maximum norm, exposing the
$U_i$ successively gives martingale differences bounded by $2Dh$
with conditional variances at most $D^2\E\norm{U_i}_\infty^4$. To see this,
compare each conditional expectation with that obtained by
omitting row $i$. Hence for $t\ge1$,
\begin{equation}\label{eq:gridtail}
 \Pp\{|f(A)-\E f(A)|> CDh(\sqrt{zt}+t)\}\le2e^{-t}.
\end{equation}
Write $\E_i$ for conditional expectation given $U_1,\ldots,U_i$,
with $\E_0=\E$, and put $V_i=\E_i f(A)-\E_{i-1}f(A)$.
For $|\theta|\le(2Dh)^{-1}$, Taylor's formula gives
$\E_{i-1}e^{\theta V_i}\le\exp(C\theta^2\E_{i-1}V_i^2)$. Iterate and optimize the exponential bound for both signs
using \eqref{eq:truncmom}.
With $f=f_x$, this proves the pointwise assertion for the truncated
matrix, by \eqref{eq:meanlog} and $\Pp(A\notin\mathcal N)=o(1)$.

For the uniform bound, take a grid of mesh at most $1/\sqrt\ell$ on
$\mathcal X$ with $O(\ell)$ points and refine it by bisection.
At level $j\ge1$, for each new point $x$ and a neighboring parent
$y$, extend $F_x-F_y$ from $\mathcal N$ with Lipschitz constant
$C\ell 2^{-j}$ by \eqref{eq:increment}. Truncate the extension to
$[-C2^{-j},C2^{-j}]$, using the first derivative in
\eqref{eq:threefaces}. Denote by $\mu_x$ the conditional mean of
$F_x(A)$ given $A\in\mathcal N$. The expectation of the increment
extension differs from $\mu_x-\mu_y$ by at most
$C2^{-j}\Pp(A\notin\mathcal N)$. At level zero the corresponding
error for $f_x$ is at most $C\ell\Pp(A\notin\mathcal N)$.
Apply \eqref{eq:gridtail} to these extensions with $t=C_2(z+j+u)$,
$u\ge1$, including $f_x$ at level zero. A union bound over at most
$C\ell 2^j$ points per level costs $Ce^{-u}$ for large fixed $C_2$.
On $\{A\in\mathcal N\}$ outside these exceptions, telescoping gives
\[
 \sup_{x\in\mathcal X}|F_x(A)-\mu_x|
 \le C\ell h\sum_{j\ge0}2^{-j}(z+j+u)
      + C\ell\Pp(A\notin\mathcal N).
\]
Both $F_x(A)$ and $\mu_x$ are continuous in $x$ on this
event, so the bound extends from the grids to the entire interval.
The series is $O(z+u)$, and $\ell\Pp(A\notin\mathcal N)=o(s_*)$
by Step~3. Since
$|\mu_x-\E f_x(A)|\le C\ell\Pp(A\notin\mathcal N)$,
\eqref{eq:meanlog} gives the uniform log error $O_{\Pp}(s_*)$.

Finally, \eqref{s3-eq:mean-moment} gives
$\norm{\bar Y}_\infty^2=O_{\Pp}(B_n^2\ell/n)=O_{\Pp}(zh)$
since $\ell=o(n^{a_r})$ and $a_r\le1/3$. Thus
$\norm{\widehat\Sigma_n-A}_{\max}=O_{\Pp}(zh)$ by
\eqref{eq:truncmom}. Both matrices belong to $\mathcal N$ with
probability tending to one. By Step~1 the change in log tail is
$O_{\Pp}(s_*)$. By \eqref{eq:truncmom}, the same bound holds
for the uncentered matrix $\widetilde\Sigma_n$.
Exponentiating and using \eqref{eq:bf-multiplier-law}
proves the assertions. The estimates are uniform when $s_*$ tends
to zero uniformly.
\end{proof}

\subsection{Proof of Corollary~\ref{cor:direct}}

\begin{proof}
For $0\le x\le u_n$, denote
\[
 a_n(x)=\frac{\Pp(M_n>x)}{q_n(x)}-1,\qquad
 b_n(x)=\frac{\cstar(M_n^*>x)}{q_n(x)}-1.
\]
Whenever $\sup_{0\le x\le u_n}|a_n(x)|\le1/2$, we have
\begin{equation}\label{s3-eq:direct-ratio}
 \biggl|\frac{\cstar(M_n^*>x)}{\Pp(M_n>x)}-1\biggr|
 =\frac{|b_n(x)-a_n(x)|}{1+a_n(x)}
 \le2\{|a_n(x)|+|b_n(x)|\}.
\end{equation}
First suppose that $D_{n,r}\to0$. Since $u_n=o(n^{1/2-1/r})$,
$H_{n,r}(u_n)\to0$. Thus \eqref{eq:mainbound} gives
$\sup_{0\le x\le u_n}|a_n(x)|=o(1)$.
Also, $S_{n,r}\le A_{n,r}^{2/r}\le D_{n,r}^{1/(r+1)}$ eventually,
since $z_p\le\ell_p$. Combining \eqref{eq:mainbound} and
\eqref{eq:bootstrapglobal} in \eqref{s3-eq:direct-ratio}
proves \eqref{eq:direct}.

For the second assertion, we use the bound of Chernozhukov and
Chetverikov~\cite[Theorem~2.8]{cc2026rectangles} for the absolute
maximum. Write $\omega(t)=\{\log(e+1/t)\}^{-1/2}$ and
$I_{n,r}(u)=n^{1-r/2}\{\log(en)+u^2\}^{r/2}$.
The standardized rows $Y_i$ in \eqref{eq:standardization} are
independent and centered, and $n^{-1}\sum_i\E Y_iY_i^\top=R_n$
has unit diagonal. Under \eqref{ass:marginal} and
$|(R_n)_{jk}|\le\rho_0<1$ for $j\ne k$, their result gives
\begin{equation}\label{eq:cc-rate}
 \sup_{0\le x\le u}
 \biggl|\frac{\Pp(M_n>x)}{q_n(x)}-1\biggr|
 \le C\omega\bigl(I_{n,r}(u)\bigr)
 \qquad\text{if } I_{n,r}(u)\le c.
\end{equation}
Here \eqref{ass:absgap} implies the required correlation bound,
and $I_{n,r}(u_n)\to0$. Hence, for $S_{n,r}\to0$,
\eqref{s3-eq:direct-ratio}, \eqref{eq:cc-rate} and
\eqref{eq:bootstrapglobal} yield
\[
 \sup_{0\le x\le u_n}
 \biggl|\frac{\cstar(M_n^*>x)}{\Pp(M_n>x)}-1\biggr|
 =O_{\Pp}\bigl\{S_{n,r}+\omega\bigl(I_{n,r}(u_n)\bigr)\bigr\}
 =o_{\Pp}(1).
\]
\end{proof}

\subsection{Proof of Proposition~\ref{prop:minimax}}

\begin{proof}
Put $L=\log p$ and $m=\lfloor L^{1/4}\rfloor$. We construct a block-diagonal
correlation matrix in which each of $m$ blocks determines
the Gaussian tail at its own threshold. Only a random subset of the
rows carries information about each block's correlation.

\textit{Step 1. Choose the blocks and thresholds.}
For an equicorrelation block of size $d$ and
correlation $\rho$, denote the absolute Gaussian tail by $Q_{d,\rho}$.
For $a>0$, $0<\rho<1$, put $v=\sqrt{1-\rho}$ and
\[
 g_{a,\rho}(s)=(s-\sqrt a\,v)/\sqrt\rho.
\]
If $\log d=aL+O(1)$ and $v<s/\sqrt a<1/v$, then
\begin{equation}\label{eq:minimax-block-tail}
 \log Q_{d,\rho}(s\sqrt{2L})=-L g_{a,\rho}(s)^2+O(\log L).
\end{equation}
For $b_d=\Phi^{-1}(1-1/d)$, increasing $\rho$ by $b_d^{-2}$
also decreases the log tail by at least a positive constant.
Both assertions hold uniformly on compact subsets of this parameter
range, with a common bound on $|\log d-aL|$.

To see this, put $c_d=s\sqrt{2L}/b_d$. Since
$b_d^2=2aL+O(\log L)$, we have $c_d=s/\sqrt a+o(1)$.
Along every convergent parameter sequence in the compact set,
the argument for \eqref{eq:sharp-ratio} in
Lemma~\ref{s3-lem:global-gaussian} applies with $c_d$ in place of
$c$. In particular, $v(c_d-v)/\rho$ stays below a common
$\lambda'<1$, so the same integrable bound applies to both tails.
The unperturbed tail is comparable to
$\bPhi((s\sqrt{2L}-vb_d)/\sqrt\rho)$, which gives
\eqref{eq:minimax-block-tail} by Mills' ratio. The log ratio satisfies
\[
 \log\frac{Q_{d,\rho+b_d^{-2}}(s\sqrt{2L})}
               {Q_{d,\rho}(s\sqrt{2L})}
 =-\frac{(c_d-v)(1/v-c_d)}{2\rho^2}+o(1).
\]
The leading term is bounded away from zero on the negative side.
The subsequence argument gives both uniform assertions.

Fix $0<\rho_*<\rho_f<\rho_0$. Since
$g_{1,\rho}(1)=\sqrt\rho/(1+\sqrt{1-\rho})$ increases in $\rho$,
choose $a_*<1$ close enough to one that
$g_{a_*,\rho_*}(1)<g_{1,\rho_f}(1)$ and the strict range conditions
above hold. Define $f(s)=g_{a_*,\rho_*}(s)-(s-1)^2$.
Its tangent at $u$ is
\begin{gather*}
 f(u)+f'(u)(s-u)=f(s)+(s-u)^2=g_{a(u),\rho(u)}(s),\\
 \rho(u)=f'(u)^{-2},\qquad
 a(u)=\frac{(u-f(u)/f'(u))^2}{1-\rho(u)} .
\end{gather*}
By continuity, on a small closed interval $I$ about $1$ of positive
length, $f>0$, $g_{1,\rho_f}>f$, $0<a(u)<1$, $0<\rho(u)<\rho_0$
and $u-f(u)/f'(u)>0$. We take $I$ small enough that
\eqref{eq:minimax-block-tail} applies uniformly to all $s,u\in I$
and to the pair $(1,\rho_f)$.

Take $m$ equally spaced points $s_j$ spanning $I$ and set
$x_j=s_j\sqrt{2L}$, $d_j=\lfloor p^{a(s_j)}\rfloor$,
$\rho_j=\rho(s_j)$. Since $a_{\max}=\max_{u\in I}a(u)<1$,
$\sum_j d_j\le m p^{a_{\max}}=o(p)$. Use a final block of size
$p-\sum_jd_j\sim p$ with correlation $\rho_f$.
Allow the correlation of block $j$ to vary over
$J_j=[\rho_j,\rho_j+b_{d_j}^{-2}]$. These intervals lie in
$(0,\rho_0)$ for large $p$, since $\min_{u\in I}a(u)>0$ and
$\max_{u\in I}\rho(u)<\rho_0$.
At $x_j$ the sum of all other block tails is $o(1)$ times the
tail of block $j$, uniformly in these choices. Indeed, the perturbations
change the leading terms in \eqref{eq:minimax-block-tail} by $O(1)$,
whereas for $k\ne j$,
\[
 g_{a(s_k),\rho_k}(s_j)^2-f(s_j)^2
 \ge 2f(s_j)(s_j-s_k)^2\ge c/m^2 .
\]
The final block has a fixed positive gap in squared values.
Thus the ratio of the sum of the other tails to the $j$th tail
is at most $Cm\exp\{-cL/m^2+C\log L\}=o(1)$.
All the tails tend to zero uniformly since $\min_I f>0$.

\textit{Step 2. Separate the target tails.}
Put $\kappa=(B_n^r-1)/2$ and
\begin{gather*}
 \tau=\min\{1/2,\kappa,(\log m)/(4n)\},\qquad
 A=(\kappa/\tau)^{1/r},\\
 \sigma^2=1+\tfrac{\tau}{2}(A^2-1),\qquad
 w=\frac{\tau A^2}{2\sigma^2}\asymp\min\{1,B_n^2\tau^{1-2/r}\}.
\end{gather*}
Here $\kappa\asymp B_n^r$ uniformly for $B_n\ge B_0$, and
$\sigma^2\asymp 1+\tau A^2$. Let $h=\epsilon\min\{L^{-1},w\}$ for a sufficiently small fixed
$\epsilon>0$. Divide $J_j$ into $\lceil |J_j|/h\rceil$ equal
intervals. By Step~1 and telescoping, some interval
$[\rho_{j0},\rho_{j1}]$ gives a log tail decrease at $x_j$ of
at least $chL$, since $|J_j|\asymp L^{-1}$.
For $\theta\in\{0,1\}^m$ use correlation $\rho_{j\theta_j}$ in
block $j$, and let $q_\theta$ be the resulting Gaussian tail.
If $\theta,\theta'$ differ only at $j$, then
\begin{equation}\label{eq:minimax-bit-separation}
 |q_\theta(x_j)-q_{\theta'}(x_j)|
 \ge chL\max\{q_\theta(x_j),q_{\theta'}(x_j)\}.
\end{equation}
Indeed, let $Q_0,Q_1$ be the two tails of block $j$ at $x_j$
and let $P_{-j}$ be the probability that all other blocks stay
within $[-x_j,x_j]$. By independence of the Gaussian blocks,
\[
 |q_\theta(x_j)-q_{\theta'}(x_j)|
 =P_{-j}(Q_0-Q_1)\ge P_{-j}Q_0(1-e^{-chL}).
\]
Step~1 gives $P_{-j}=1-o(1)$ and bounds both full tails by $2Q_0$.
Since $hL\le\epsilon$, this proves \eqref{eq:minimax-bit-separation}
even when $hL$ is arbitrarily small.

\textit{Step 3. Construct the observations.}
An equicorrelated sign vector with correlation $b\in[0,1]$ uses
one common Rademacher sign with probability $b$ and independent
Rademacher signs otherwise. In row $i$, draw $D_i\sim
\operatorname{Bernoulli}(\tau)$ and independent fair bits $U_{ij}$,
$1\le j\le m$, independent of $D_i$. Call row $i$ active for block
$j$ if $D_iU_{ij}=1$. If the row is inactive for block $j$, use a sign
vector with correlation $\rho_{j0}$ in that block. Otherwise use $A$
times a sign vector with correlation
\[
 \rho_{j0}+(\rho_{j\theta_j}-\rho_{j0})/w .
\]
This belongs to $[0,1]$ since $h\le\epsilon w$ and the $\rho_{j0}$
are bounded away from one. Divide each of these blocks by $\sigma$.
Use an unscaled sign vector with correlation $\rho_f$ in the final
block. Draw the sign vectors independently given the indicators,
and repeat independently across rows.

The resulting law $P_\theta$ is centered with unit marginal variances.
For each $j\le m$, the rows active for block $j$ contribute a fraction
$w$ of each marginal variance in that block, giving precisely the
prescribed correlation.
Conditional centering gives zero cross-block covariances, and
$\E_{P_\theta}\norm X_\infty^r\le1+\tau A^r=1+\kappa\le B_n^r$.
Thus $P_\theta\in\mathcal P_{n,p}$ and $q_{P_\theta}=q_\theta$.

\textit{Step 4. Bound the probability of estimation error.}
Give $\theta$ the uniform prior and reveal the row and block indicators
$D_i$ and $U_{ij}$ to the estimator. The count $N=\sum_{i=1}^n D_i$ has mean at most
$(\log m)/4$ and variance no larger than its mean. Hence
$\Pp\{N>(\log m)/2\}\le4/\log m$ by Chebyshev's inequality.
Conditional on the $D_i$, the events that block $j$ has no active row,
$1\le j\le m$, are independent and each has probability $2^{-N}$.
For $N\le(\log m)/2$, the conditional probability that each of the
first $m$ blocks has an active row is at most
$\exp(-m2^{-N})\le\exp(-m^{1-(\log 2)/2})=o(1)$,
uniformly in $n$ and $B_n$.
Select the first block $j\le m$ with no active row when one exists and
reveal all bits except $\theta_j$. This selection depends only
on the indicators. Conditional on them and the revealed bits, the
law of the observations is the same for both values of $\theta_j$.
Thus the remaining bit is fair even given the observations.
By \eqref{eq:minimax-bit-separation},
the two possible targets at $x_j$ have disjoint relative error
intervals of radius $c'hL$ for small enough $c'>0$. The prior
average failure probability is therefore at least $1/2-o(1)$.
The worst-case failure probability is at least this large even
if the estimator uses the additional information. Finally,
$\kappa\ge(B_0^r-1)/2>0$ gives
$\tau\asymp\min\{1,(\log m)/n\}$ uniformly. Since $B_n\ge B_0$,
$L\asymp\ell_p$ and $\log m\asymp z_p$, we obtain
\[
 hL\asymp\min\{1,Lw\}
 \asymp\min\{1,B_n^2\ell_p(z_p/n)^{1-2/r}\}
 =\min\{1,S_{n,r}\}.
\]

For the single threshold, take one block of size $p$ with a fixed
initial correlation in $(0,\rho_0)$ and $s=a=1$ in Step~1. Use
$\tau=\min\{\kappa,1/(4n)\}$ in Steps~2--3. Then
$hL\asymp\min\{1,s_{n,r}\}$. The event that no row is active has
probability at least $1-n\tau/2\ge7/8$. On this event, the bit remains
fair. The same interval argument gives a failure probability of at least $7/16$.
\end{proof}

\subsection{Proof of Proposition~\ref{ex:bootstrap-envelope-failure}}

\begin{proof}
By independence in \eqref{eq:bootstrap-spike-array}, each $W_{ij}$ is standard normal and $\Cov(W_{ij},W_{ik})=\rho$ for $j\ne k$. Hence
$\E X_{ij}=0$, $\sigma_n^2=\E X_{ij}^2=1+n^2\pi_n(1-\pi_n)$,
and $(R_n)_{jk}=\rho/\sigma_n^2$ for $j\ne k$. Since $n^3\pi_n=1$,
\[
 \E|n(I_{ij}-\pi_n)|^3
 =n^3\pi_n(1-\pi_n)\bigl\{(1-\pi_n)^2+\pi_n^2\bigr\}\le1 .
\]
It follows that $\E|Y_{ij}|^3\le4(\E|W_{ij}|^3+1)<11$.
For a fixed row $i$, the probability that some $I_{ij}=1$ is
$1-(1-\pi_n)^p\to1$, and
$\Pp(\max_j|W_{ij}|>n/2)\le2p e^{-n^2/8}\to0$. On the intersection
of $\{\max_j I_{ij}=1\}$ and $\{\max_j|W_{ij}|\le n/2\}$ we have
$\max_j|X_{ij}|\ge n(1-\pi_n)-n/2\ge n/3$ for large $n$.
Also, $\max_j|X_{ij}|\le n+\max_j|W_{ij}|$, and \eqref{s3-eq:example-gaussian-third} gives
$\E\max_j|W_{ij}|^3\le C\ell_p^{3/2}$. Since $\sigma_n\to1$,
these bounds give $(\E\norm{Y_i}_\infty^3)^{1/3}\asymp n$.

For independent standard normals $g_0,g_1,\ldots,g_p$ and a sequence
$c_n\in[0,1]$ with $c_n\to\rho$, the triangle inequality gives
\[
 \biggl|\max_{j\le p}\bigl|\sqrt{c_n}\,g_0+\sqrt{1-c_n}\,g_j\bigr|
       -\sqrt{1-c_n}\max_{j\le p}|g_j|\biggr|\le\sqrt{c_n}|g_0|.
\]
Since $p=n^4$ and $x_n=\sqrt{\log n}$, \eqref{s3-eq:iid-gaussian-max-limit}
implies
\begin{equation}\label{s3-eq:spike-gaussian-maximum}
 \frac{1}{x_n}\max_{j\le p}\bigl|\sqrt{c_n}\,g_0+\sqrt{1-c_n}\,g_j\bigr|
 \xrightarrow{\Pp}\sqrt{8(1-\rho)}=\sqrt{4/5}<1 .
\end{equation}
Taking $c_n=\rho/\sigma_n^2$ gives the law of $Z^{R_n}$ and hence
$q_n(x_n)\to0$. By \eqref{eq:cc-rate}, since $x_n=o(n^{1/6})$,
$\Pp(M_n>x_n)\sim q_n(x_n)$.

Write $W_{\cdot j}=(W_{1j},\ldots,W_{nj})^\top$ and
\begin{equation}\label{s3-eq:spike-original-event}
 \mathcal A_n=\bigl\{\max_j\bigl|n^{-1}\|W_{\cdot j}\|_2^2-1\bigr|\le n^{-1/4}\bigr\}.
\end{equation}
Each $\|W_{\cdot j}\|_2^2$ has the $\chi^2_n$ law. The log moment-generating function of $\|W_{\cdot j}\|_2^2-n$ is
$n\{-t-\tfrac12\log(1-2t)\}\le2nt^2$ for $|t|\le1/4$.
Taking $t=\pm n^{-1/4}/4$ and summing over columns bounds the probability that $\mathcal A_n$ fails by $2p e^{-\sqrt n/8}=o(1)$. Thus $\Pp(\mathcal A_n)\to1$.
In \eqref{eq:boot-centered}, let
$\Pi=I_n-\mathbf1_n\mathbf1_n^\top/n$, and let $f_i$ be the $i$th
coordinate vector in $\R^n$. For each row $i$, a given column has
$I_{ij}=1$ and $I_{lj}=0$ for all $l\ne i$ with probability
$\pi_n(1-\pi_n)^{n-1}$. By independence across the Bernoulli columns,
the probability that some row has no such column is at most
\[
 n\{1-\pi_n(1-\pi_n)^{n-1}\}^p
 \le n\exp\{-p\pi_n(1-\pi_n)^{n-1}\}\le ne^{-cn}.
\]
For any such column $j$, we have $\Pi X_{\cdot j}=n\Pi f_i+\Pi W_{\cdot j}$.
Put $u_i=\Pi f_i/\|\Pi f_i\|_2$ and
$v_j=\Pi X_{\cdot j}/\|\Pi X_{\cdot j}\|_2$.
Since $\|\Pi f_i\|_2=\sqrt{1-1/n}$, on $\mathcal A_n$ we have
\[
 \|v_j-u_i\|_2
 \le\frac{2\|\Pi W_{\cdot j}\|_2}{n\|\Pi f_i\|_2}
 \le\frac{2\sqrt{n(1+n^{-1/4})}}{n\sqrt{1-1/n}}\le Cn^{-1/2}.
\]
The first inequality follows by adding and subtracting
$\Pi X_{\cdot j}/(n\|\Pi f_i\|_2)$ and using the reverse triangle inequality.
Together with \eqref{s3-eq:spike-original-event}, this proves
\begin{equation}\label{s3-eq:spike-multiplier-event}
 \Pp(\mathcal V_n)\to1,\qquad
 \mathcal V_n=\bigl\{\max_{i\le n}\min_{j\le p}\|v_j-u_i\|_2\le Cn^{-1/2}\bigr\}.
\end{equation}

Given the observations, for each $i$ choose the smallest $j(i)$
minimizing $\|v_j-u_i\|_2$. Let $e=(e_1,\ldots,e_n)^\top$
be the multiplier vector and $\bar e=n^{-1}\sum_i e_i$. On
$\mathcal V_n$, $e^\top(v_{j(i)}-u_i)$ is conditionally centered normal
with variance at most $C^2/n$. Thus
\[
 \cstar\bigl(\max_{i\le n}|e^\top(v_{j(i)}-u_i)|>1\bigr)
 \le 2n e^{-n/(2C^2)} .
\]
By \eqref{eq:boot-centered}, $M_n^*=\max_j|e^\top v_j|$, and
$e^\top u_i=(e_i-\bar e)/\sqrt{1-1/n}$. It follows that on $\mathcal V_n$,
\[
 \cstar(M_n^*\le x_n)
 \le \Pp\biggl(\frac{\max_{i\le n}|e_i-\bar e|}{\sqrt{1-1/n}}
                       \le x_n+1\biggr)+2n e^{-n/(2C^2)}.
\]
Under the multiplier law,
$\max_i|e_i|/x_n\xrightarrow{\Pp}\sqrt2$ by
\eqref{s3-eq:iid-gaussian-max-limit} with $p=n$, and $\bar e/x_n\to0$
in probability. The right-hand side therefore tends to zero. By
\eqref{s3-eq:spike-multiplier-event}, $\cstar(M_n^*>x_n)\to1$ in
probability. The three limits in \eqref{eq:bootstrap-spike-tails} now give
the asserted divergences.
\end{proof}

\subsection{Proof of Example~\ref{ex:dense-factor}}
\begin{proof}
Put $c_\nu=\sqrt{(\nu-2)/\nu}$ and
$W_{ij}=\sqrt{\rho}\,G_{i0}+\sqrt{1-\rho}\,G_{ij}$ in
\eqref{eq:dense-factor-model}. For $0<s<\nu$, the Pareto density gives
$\E V_i^s=\nu\int_1^\infty v^{s-\nu-1}\,dv=\nu/(\nu-s)$.
Thus $\E A_i^2=1$, $\E A_i^3=c_\nu^3\nu/(\nu-3)<\infty$, and
$\E A_i^4=\infty$. Each $W_{ij}$ is standard normal and independent
of $A_i$, so $\E X_{ij}=0$, $\E X_{ij}^2=1$,
$\E|X_{ij}|^3=\E A_i^3\,\E|W_{ij}|^3<\infty$ and $\E|X_{ij}|^4=\infty$.
For $j\ne k$, $\E(X_{ij}X_{ik})=\E A_i^2\,\E(W_{ij}W_{ik})=\rho$,
which proves the expression for $R_n$ and verifies \eqref{ass:absgap}.
To bound the maximal third moment, use
$\Pp(\norm{W_i}_\infty>t)\le\min(1,2pe^{-t^2/2})$. With
$h=\sqrt{2\log(2p)}$, integration by parts and
$\int_h^\infty e^{-t^2/2}\,dt\le h^{-1}e^{-h^2/2}$ give
\begin{equation}\label{s3-eq:example-gaussian-third}
\begin{aligned}
 \E\norm{W_i}_\infty^3
 &\le h^3+6p\int_h^\infty t^2e^{-t^2/2}\,dt\\
 &\le h^3+6p(h+h^{-1})e^{-h^2/2}
 \le C\ell_p^{3/2}.
\end{aligned}
\end{equation}
Since $Y_i=X_i$ in \eqref{eq:standardization} and $A_i$ is independent
of $W_i$, we obtain $\E\norm{Y_i}_\infty^3
=\E A_i^3\,\E\norm{W_i}_\infty^3\le C_\nu\ell_p^{3/2}$.
This proves \eqref{ass:marginal} and \eqref{ass:envelope} with $r=3$
and $B_n=C\sqrt{\ell_p}$. Substitution into \eqref{eq:sharp-rate} gives
\begin{equation}\label{s3-eq:factor-rates}
 S_{n,3}\le C(\ell_p^6 z_p/n)^{1/3}=o(1).
\end{equation}
Since $u_n=o(n^{1/6})$, \eqref{eq:cc-rate},
Theorem~\ref{thm:bootstrap}, and Corollary~\ref{cor:direct} now give
convergence to zero of the relative errors in
\eqref{eq:gaussian-ratio-limit}, \eqref{eq:bootstrapglobal} and \eqref{eq:direct}.

For the two conditions on sums of correlations in Qiu et al.~\cite{qiu2025self},
we have
\[
 \sum_{j<k}|(R_n)_{jk}|=\frac{\rho p(p-1)}2,\qquad
 \max_{j\le p}\sum_{k=1}^p(R_n)_{jk}^2=1+(p-1)\rho^2 .
\]
In their condition~(2.5), the exponent $c_0$ must satisfy
$c_0<2/(1+\rho_0)\le 2/(1+\rho)<2$. Dividing the first sum by
$p^{c_0}$ therefore gives a quantity tending to infinity.
The second sum also diverges, violating their condition~(2.11).

To prove \eqref{eq:dense-factor-tails}, take independent standard normals
$G_0,G_1,\ldots,G_p$ and put $a_p=\sqrt{2\log p}$ and
$H_p=\max_{j\le p}|G_j|$. For $0<\varepsilon<1$,
\begin{align*}
 \Pp\bigl(H_p>(1+\varepsilon)a_p\bigr)
 &\le 2p\exp\bigl\{-(1+\varepsilon)^2a_p^2/2\bigr\}\to0,\\
 \Pp\bigl(H_p\le(1-\varepsilon)a_p\bigr)
 &=\bigl\{1-2\bPhi((1-\varepsilon)a_p)\bigr\}^p
 \le\exp\bigl\{-2p\bPhi((1-\varepsilon)a_p)\bigr\}\to0 .
\end{align*}
For the last limit, \eqref{eq:hazard-shift} in dimension one gives
$p\bPhi((1-\varepsilon)a_p)\ge c\,p^{1-(1-\varepsilon)^2}/(1+a_p)\to\infty$.
Together these estimates prove
\begin{equation}\label{s3-eq:iid-gaussian-max-limit}
 H_p/\sqrt{2\log p}\xrightarrow{\Pp}1 .
\end{equation}
The vector with coordinates $\sqrt{\rho}\,G_0+\sqrt{1-\rho}\,G_j$
has covariance $R_n$. The reverse triangle inequality gives
\[
 \biggl|\max_{j\le p}\bigl|\sqrt{\rho}\,G_0+\sqrt{1-\rho}\,G_j\bigr|
       -\sqrt{1-\rho}\,H_p\biggr|
 \le\sqrt{\rho}\,|G_0|.
\]
Since $|G_0|/a_p\to0$ in probability,
$\norm{Z^{R_n}}_\infty/a_p\to\sqrt{1-\rho}$ in probability.

For the comparison at $t_p=a_p$, fix
$0<\delta<1-\sqrt{1-\rho}$. By the union bound,
\[
 q_n(t_p)\le
 2\bPhi\biggl(\frac{\delta t_p}{\sqrt\rho}\biggr)
 +2p\bPhi\biggl(\frac{(1-\delta)t_p}{\sqrt{1-\rho}}\biggr)
 =O(p^{-c})
\]
for some $c>0$, since $(1-\delta)^2>1-\rho$.
By Mills' ratio, $2p\bPhi(t_p)\sim(\pi\log p)^{-1/2}$.
Consequently, $q_n(t_p)=o\bigl(p\bPhi(t_p)\bigr)$, whereas
$\Pp(H_p>t_p)=1-\{1-2\bPhi(t_p)\}^p\sim2p\bPhi(t_p)$.
Since $\ell_p^6z_p=o(n)$ implies $t_p=o(n^{1/6})$,
\eqref{eq:cc-rate} gives $\Pp(M_n>t_p)\sim q_n(t_p)$.

For fixed $0<\eta<\sqrt{1-\rho}$, put
$t_\pm=(\sqrt{1-\rho}\pm\eta)a_p$. Then $t_+=o(n^{1/6})$,
$q_n(t_-)\to1$, and $q_n(t_+)\to0$. By \eqref{eq:cc-rate},
$\Pp(M_n>t_\pm)=(1+o(1))q_n(t_\pm)$, so
$M_n/a_p\xrightarrow{\Pp}\sqrt{1-\rho}$ as well.
For fixed $1-\rho<b<1$, we have
$t_{p,b}/a_p=\sqrt b\in(\sqrt{1-\rho},1)$. The limits for
$\norm{Z^{R_n}}_\infty/a_p$ and $H_p/a_p$ therefore give the first
two limits in \eqref{eq:dense-factor-tails}.
Since $t_{p,b}=O(\sqrt{\log p})=o(n^{1/6})$,
\eqref{eq:cc-rate} gives $\Pp(M_n>t_{p,b})=(1+o(1))q_n(t_{p,b})$,
proving the third limit. Finally, let $c_{I,\alpha}$ be the
$(1-\alpha)$ quantile of $H_p$. For fixed $0<\alpha<1$,
\eqref{s3-eq:iid-gaussian-max-limit} gives $c_{I,\alpha}/a_p\to1$.
Hence $c_{I,\alpha}>t_{p,b}$ for all large $p$ and
$\Pp(M_n>c_{I,\alpha})\le\Pp(M_n>t_{p,b})\to0$.
\end{proof}

\subsection{Proof of Example~\ref{ex:inverse-blocks}}
\begin{proof}
By \eqref{eq:inverse-block-model}, each marginal is standard normal
and $\max_{j<k}|(R_n)_{jk}|=3/5$. Applying \eqref{s3-eq:example-gaussian-third} to $X_i$ gives
$\E\norm{X_i}_\infty^3\le C\ell_p^{3/2}$. Thus \eqref{ass:marginal},
\eqref{ass:envelope}, and \eqref{ass:absgap} hold with $r=3$,
$B_n=C\sqrt{\ell_p}$, and $\rho_0=3/5$. Substitution into
\eqref{eq:sharp-rate}
gives the same bound as in \eqref{s3-eq:factor-rates}.
As in Example~\ref{ex:dense-factor}, \eqref{eq:cc-rate},
Theorem~\ref{thm:bootstrap} and Corollary~\ref{cor:direct} give
convergence to zero of the relative errors in
\eqref{eq:gaussian-ratio-limit}, \eqref{eq:bootstrapglobal} and \eqref{eq:direct}.

There are two nonzero entries above the diagonal in each of the $m=p/3$ blocks.
Consequently
\[
 \sum_{j<k}|(R_n)_{jk}|=2m(3/5)=2p/5,\qquad
 \max_{j\le p}\sum_{k=1}^p(R_n)_{jk}^2=1+2(3/5)^2=43/25 .
\]
Thus conditions~(2.4), (2.5), and (2.11) of Qiu et al.~\cite{qiu2025self}
hold with $\rho_0=3/5$ and any fixed $1<c_0<2/(1+\rho_0)=5/4$.
The characteristic polynomial of $R_0$ in \eqref{eq:inverse-block-model} is
$\det(tI_3-R_0)=(t-1)\{(t-1)^2-18/25\}$. The smallest eigenvalue
of $R_0$ is $1-3\sqrt{2}/5>0$. The same lower bound holds for $R_n$ and,
by interlacing, for every principal submatrix of $R_n$. This verifies
their condition~(2.12). For condition~(2.13), take the three indices of
one block. Since $\det R_0=7/25$, the cofactor formula gives
\[
 R_0^{-1}=\frac17
 \begin{pmatrix}25&-15&-15\\-15&16&9\\-15&9&16\end{pmatrix},
 \qquad
 (R_0^{-1})_{11}-\sum_{j=2}^3|(R_0^{-1})_{1j}|=-5/7 .
\]
Their condition~(2.13) requires this difference to be at least
$\omega_{0,3}>0$ for every such principal submatrix, so their Theorem~2.3 does not apply.

Nevertheless, the independent Gaussian reference is accurate as $p=3m\to\infty$.
Let $s(x)=Q_{R_0}(x)$ and $t(x)=Q_{I_3}(x)$ be the two block tails in \eqref{eq:absolute-gaussian-tail}.
Applying Lemma~\ref{lem:gaussian-union} to both signs of the three coordinates gives
$s(x)\sim t(x)\sim6\bPhi(x)$ as $x\to\infty$.
By independence across blocks, $q_n(x)=F_m(s(x))$ and $Q_{I_p}(x)=F_m(t(x))$, where $F_m(v)=1-(1-v)^m$.
Since $F_m$ is increasing and concave on $[0,1]$ with $F_m(0)=0$,
\[
 \biggl|\frac{q_n(x)}{Q_{I_p}(x)}-1\biggr|
 \le\biggl|\frac{s(x)}{t(x)}-1\biggr|.
\]
On every bounded interval $[0,B]$, both block tails are at least $2\bPhi(B)>0$,
so $q_n(x)$ and $Q_{I_p}(x)$ tend to one uniformly there.
Letting $m\to\infty$ and then $B\to\infty$, we obtain
\[
 \sup_{x\ge0}|q_n(x)/Q_{I_p}(x)-1|\to0.
\]
Together with \eqref{eq:cc-rate}, this proves the asserted relative
approximation to $\Pp(M_n>x)$ on $[0,u_n]$. For fixed $0<\alpha<1$,
\[
 2p\bPhi(c_{I,\alpha})=p\{1-(1-\alpha)^{1/p}\}\longrightarrow
 -\log(1-\alpha).
\]
Thus $c_{I,\alpha}\sim\sqrt{2\log p}=o(n^{1/6})$. Applying
\eqref{eq:cc-rate} with $u=c_{I,\alpha}$ and using the uniform
Gaussian comparison above gives
$\Pp(M_n>c_{I,\alpha})\to\alpha$.
\end{proof}

\subsection{Proof of Proposition~\ref{prop:fourth}}

\begin{proof}
For the fourth moment in \eqref{ass:fourth}, put
\begin{equation}\label{eq:bf-fourth-rates}
 d_{n,4}=B_{n,4}^2(\ell_p/n)^{1/2},\qquad
 F_{n,4}=d_{n,4}\ell_p=B_{n,4}^2\ell_p^{3/2}n^{-1/2}.
\end{equation}
For any $j$, Jensen's inequality and \eqref{eq:standardization} give
\[
 B_{n,4}^4\ge n^{-1}\sum_i\E Y_{ij}^4
 \ge\bigl(n^{-1}\sum_i\E Y_{ij}^2\bigr)^2=1.
\]
Consequently, $(\ell_p/n)^{1/2}\le d_{n,4}\le F_{n,4}\to0$,
so $\ell_p\le n$ eventually. For fixed $t\ge1$, \eqref{s3-eq:covariance-event}
with $s=4$ yields
\[
 \mathcal E_{n,4}(t)=\bigl\{\norm{\widehat\Sigma_n-R_n}_{\max}
 \le t^{1/2}d_{n,4}\bigr\},\qquad
 \Pp\{\mathcal E_{n,4}(t)^c\}\le C/t.
\]
For all sufficiently large $n$, $t^{1/2}d_{n,4}\le1/2$ and
$6t^{1/2}F_{n,4}\le c_{\rho_0}$. On $\mathcal E_{n,4}(t)$,
\eqref{s3-eq:correlation-lipschitz} and \eqref{eq:bf-fourth-rates}
therefore give
\[
 \min_j(\widehat\Sigma_n)_{jj}\ge1/2,\qquad
 \ell_p\norm{\widehat R_n-R_n}_{\max}\le6t^{1/2}d_{n,4}\ell_p
      =6t^{1/2}F_{n,4}.
\]
By \eqref{eq:bf-multiplier-law} and \eqref{s3-eq:global-gaussian},
the supremum in \eqref{eq:fourth-bound} is at most
$Ct^{1/2}F_{n,4}$ on $\mathcal E_{n,4}(t)$.
Choosing $t$ so that $C/t$ is arbitrarily small proves \eqref{eq:fourth-bound}.
If $B_{n,4}\le C\sqrt{\ell_p}$, then \eqref{eq:bf-fourth-rates} gives
$F_{n,4}\le C(\ell_p^5/n)^{1/2}$.
When $S_{n,3}\to0$ as well, Theorem~\ref{thm:bootstrap}
and \eqref{eq:fourth-bound} give $O_{\Pp}\{\min(S_{n,3},F_{n,4})\}$.
Under the assumptions of Corollary~\ref{cor:direct} with $r=3$
and $D_{n,3}\to0$, we have $S_{n,3}\le D_{n,3}^{1/4}$ eventually.
Thus combining this
estimate with \eqref{eq:mainbound} in \eqref{s3-eq:direct-ratio}
leaves the rate in \eqref{eq:direct} unchanged.

For the consistency assertion following Proposition~\ref{prop:fourth},
assume in addition \eqref{ass:marginal} with $r=3$ and let
$u_n=o(n^{1/6})$. Then $I_{n,3}(u_n)\to0$. Combining
\eqref{eq:cc-rate} and \eqref{eq:fourth-bound} in
\eqref{s3-eq:direct-ratio}, we obtain
\[
 \sup_{0\le x\le u_n}
 \biggl|\frac{\cstar(M_n^*>x)}{\Pp(M_n>x)}-1\biggr|
 =O_{\Pp}\bigl\{F_{n,4}+\omega\bigl(I_{n,3}(u_n)\bigr)\bigr\}
 =o_{\Pp}(1)
\]
whenever $F_{n,4}\to0$. For $B_{n,4}=O(\sqrt{\ell_p})$,
$\log p=o(n^{1/5})$ suffices.
\end{proof}

\subsection{Proof of Proposition~\ref{prop:quantile-transfer}}
\label{app:s3-quantile-transfer}

\begin{proof}
Write $\Sigma=AA^\top$ with $A$ of full column rank
$k=\operatorname{rank}(\Sigma)$. If $g\sim N(0,I_k)$, then
$Z^\Sigma$ has the law of $Ag$. Every row $A_j$ has Euclidean norm
one. For $v\ge0$,
\[
 \Pp(\norm{Ag}_\infty=v)
 \le\sum_{j=1}^p\{\Pp(A_jg=v)+\Pp(A_jg=-v)\}=0,
\]
so $q$ is continuous. For $0\le v<w$, choose any $g_0\ne0$ and
rescale it to make $\norm{Ag_0}_\infty=(v+w)/2$. By continuity, an
open ball about $g_0$ lies in $\{g:v<\norm{Ag}_\infty<w\}$ and has
positive Gaussian probability. Hence $q(v)>q(w)$. Since
$q(0)=1$ and $q(x)\to0$ as $x\to\infty$, there is a unique
$Q(\beta)\ge0$ satisfying $q(Q(\beta))=\beta$ for $0<\beta\le1$.
Set
\begin{equation}\label{eq:bf-quantile-endpoints}
 c_-=Q\bigl(\alpha/(1-d)\bigr),\qquad
 c_+=Q\bigl(\alpha/(1+d)\bigr).
\end{equation}
By \eqref{eq:quantile-localization}, $\alpha/(1-d)\le1$ and
$q(u)\le q(c_+)$. Hence $0\le c_-\le c_+\le u$.

On the event $\mathcal E$ in Proposition~\ref{prop:quantile-transfer},
the argument above applies also to $q_X(v)=\cstar(W>v)$.
Thus $q_X$ is continuous and strictly decreasing, and the quantile in
\eqref{eq:multiplier-critical} satisfies $q_X(\widehat c_{1-\alpha})=\alpha$.
By \eqref{eq:quantile-error} and \eqref{eq:bf-quantile-endpoints},
\[
 q_X(c_-)\ge(1-d)q(c_-)=\alpha,\qquad
 q_X(c_+)\le(1+d)q(c_+)=\alpha.
\]
Monotonicity gives
\begin{equation}\label{eq:bf-quantile-bracket}
 c_-\le\widehat c_{1-\alpha}\le c_+\qquad\text{on }\mathcal E .
\end{equation}
Intersecting each rejection event with $\mathcal E$ in
\eqref{eq:bf-quantile-bracket} gives
\[
 \{M>c_+\}\cap\mathcal E
 \subseteq\{M>\widehat c_{1-\alpha}\}\cap\mathcal E
 \subseteq\{M>c_-\}\cap\mathcal E .
\]
Taking probabilities, using $\Pp(\mathcal E^c)\le\zeta$, and applying
the first inequality of \eqref{eq:quantile-error} at $c_+$ and $c_-$ yields
\begin{align*}
 \Pp(M>\widehat c_{1-\alpha})
 &\ge\Pp(M>c_+)-\zeta\ge (1-e)\frac{\alpha}{1+d}-\zeta,\\
 \Pp(M>\widehat c_{1-\alpha})
 &\le\Pp(M>c_-)+\zeta\le (1+e)\frac{\alpha}{1-d}+\zeta .
\end{align*}
After division by $\alpha$, the lower and upper endpoints differ from
one by $(e+d)/(1+d)+\zeta/\alpha$ and $(e+d)/(1-d)+\zeta/\alpha$,
respectively. This proves \eqref{eq:quantile-relative-size}.
\end{proof}

\subsection{Comparison with fixed denominators}\label{app:fixed-denom}

The proof of Theorem~\ref{thm:calibration} also gives the size bounds
in Proposition~\ref{thm:s5-welch-inference}. Steps~1--3 condition
on the large rows. The remaining covariance error is controlled
jointly with an exceedance. Steps~4--6 treat the more distant tail
under \eqref{ass:absgap} using \eqref{eq:remote-only}.

We first compare sums with fixed denominators.
Write $\ell=\ell_p$, $L=L_{n,p}$ and $s=(r-2)/2$. Here and in the next two subsections,
we extend the notation for Gaussian tails to covariance matrices $C$
with positive diagonal by setting
$Q_C=Q_{\corr(C)}$ and $q_C=q_{\corr(C)}$ for the absolute and
one-sided maxima, respectively.

\begin{lemma}\label{lem:joint-fixed}
Let $U_1,\ldots,U_m$ be independent centered random vectors in $\R^p$
and $G$ an independent centered Gaussian vector. Suppose that
$C=\Cov(G)+\sum_i\E U_iU_i^\top$ has unit diagonal. For $v\ge0$, put
\[
 H=1+v,\qquad \epsilon=\biggl(\ell^2H^3
                  \sum_i\E\norm{U_i}_\infty^3\biggr)^{1/4}.
\]
If $\max_i\norm{U_i}_\infty\le b$ almost surely, $bH\le C_1$ and
$\epsilon\le c$, then
\[
 \sup_{-1\le x\le v}
 \biggl|\frac{\Pp(\norm{G+\sum_i U_i}_\infty>x)}{Q_C(x)}-1\biggr|
 \le C'\epsilon .
\]
The same conclusion holds for the one-sided maximum and its
corresponding Gaussian tail. The constants depend only on $C_1$.
\end{lemma}

\begin{proof}
We prove the assertion for the one-sided maximum, writing $q_C$ for
its Gaussian tail. Applying this result to the vectors augmented
by their negatives gives the assertion for the absolute maximum,
since $\ell_{2p}\le2\ell_p$. We may assume $\epsilon>0$.

\textit{Step 1. A tail bound for the intermediate sums.}
Let $Z_i$ be independent centered Gaussian vectors with covariance
matrices $C_i=\E U_iU_i^\top$, independent of $G$ and the $U_i$. Put
\[
 D_i=G+\sum_{a\le i}Z_a+\sum_{a>i}U_a,\qquad
 \Gamma=\max_{0\le i\le m}\sup_{-1\le x\le v}
 \frac{\Pp(\max_jD_{ij}>x)}{q_C(x)}.
\]
Fix $1\le i\le m$. For $0\le t\le1$, let $T_t=D_i-Z_i+\sqrt{1-t}\,Z_i$.
Adding an independent copy of $\sqrt t\,Z_i$ to $T_t$ gives a vector
with the law of $D_i$. Given $T_t$, the added term at a maximizing
coordinate of $T_t$ is nonnegative with probability at least
$1/2$. Hence, for $a\ge0$ and $-1\le x\le v$,
\[
 \Pp(\max_j T_{tj}>x-a)
 \le 2\Gamma q_C(x-a)\le C'\Gamma q_C(x)e^{C'Ha}
\]
by Lemma~\ref{lem:hazard}. For $x-a<-1$, the first inequality follows
from $q_C(x-a)\ge1/2$ and $\Gamma\ge1$.

\textit{Step 2. Lindeberg interpolation.}
Take $\delta=\epsilon/H$ and $f=f_{x\pm\delta}$ in
\eqref{eq:softmax}. Differentiating the weights $\pi_j$ gives
$\sum_{j,k,l}|\partial_{jkl}F|\le6\beta^2$.
As in \eqref{eq:hessian}, the chain rule thus yields
\[
 \sum_{j,k,l}|\partial_{jkl}f(y)|
 \le C'\ell^2\delta^{-3}\1\{\max_j y_j>x-3\delta\}.
\]
Write $V_t=T_t+\sqrt t\,U_i$. For $0<t<1$, Gaussian integration by parts gives
\[
 \frac{d}{dt}\E f(V_t)=
 \frac{1}{2\sqrt t}\sum_j\E\{U_{ij}\partial_j f(V_t)\}
 -\frac12\sum_{j,k}(C_i)_{jk}\E\partial_{jk}f(V_t).
\]
Expand the gradient to first order at $T_t$ and replace the Hessian
in the second term by its value at $T_t$. Since $T_t$ is independent
of $U_i$, the terms involving the Hessian at $T_t$ cancel, and the
constant term in the gradient expansion contributes zero in expectation.
The absolute value of the derivative is bounded by
\begin{align*}
 C'\sqrt t\,\ell^2\delta^{-3}
 &\bigl(\E\norm{U_i}_\infty^3+
    \norm{C_i}_{\max}\E\norm{U_i}_\infty\bigr)
 \Pp(\max_jT_{tj}>x-3\delta-b)\\
 &\le C'\ell^2\delta^{-3}\Gamma q_C(x)\E\norm{U_i}_\infty^3 .
\end{align*}
Here $\norm{C_i}_{\max}\E\norm{U_i}_\infty
\le\E\norm{U_i}_\infty^3$ by H\"older's inequality, and
$H(3\delta+b)\le3\epsilon+C_1$. The endpoints $V_0$ and $V_1$
are $D_i$ and $D_{i-1}$, respectively. Since
$\ell^2\delta^{-3}\sum_i\E\norm{U_i}_\infty^3=\epsilon$,
integration and telescoping give, for every $0\le i\le m$,
\[
 \bigl|\E f_{x\pm\delta}(D_i)-\E f_{x\pm\delta}(D_m)\bigr|
 \le C'\epsilon\Gamma q_C(x).
\]
By \eqref{eq:sandwich}, the two Gaussian expectations lie between
$q_C(x+2\delta)$ and $q_C(x-2\delta)$. Lemma~\ref{lem:hazard}
therefore bounds the relative error of each intermediate tail by
$C'\epsilon(1+\Gamma)$. Thus
$\Gamma\le1+C'\epsilon(1+\Gamma)$. Taking $c$ sufficiently small
proves the lemma.
\end{proof}

\subsection{Proof of Theorem~\ref{thm:calibration} and the Welch size bounds}
\label{app:joint}
\begin{proof}
In the one-sample case, take $\alpha=\alpha_n$,
$\xi_i=Y_i/\sqrt n$, $M=M_n$, $M^*=M_n^*$ and
$\widehat c=\widehat c_{1-\alpha}$. For the Welch test under $H_0$,
use the assumptions for the size bound in Proposition~\ref{thm:s5-welch-inference},
with $N=n_1+n_2$ and $\min(n_1,n_2)\ge\lambda_0N$. In this case, take $n=N$,
$\alpha=\alpha_N$ and $\xi_i=A_i/\sqrt N$ from
\eqref{eq:s5-t-standardized-array} throughout the proof, with
\[
 M=M_{\boldsymbol n}^{U}(\theta^0),\qquad
 M^*=M_{\boldsymbol n}^{U,*},\qquad
 \widehat c=\widehat c^{U}_{1-\alpha_N}.
\]
All rates then use $N$. Constants may depend on $r$ and $\bar\alpha$.
They may also depend on $K$ and $\rho_0$ in (ii) and on $\lambda_0$
for the Welch test.
Put $u=\sqrt{2\log(4p/\alpha)}$ and $H=1+u$.
In (i), set $d=J_{n,r}(u)^{1/(r+1)}$.
For (ii), fix a sufficiently large $A$ depending only on $\rho_0$.
Whenever $u\le A\sqrt L$, part (i) gives the claimed bound in (ii)
since $J_{n,r}(u)\le C_AD_{n,r}$.
Thus we use Steps~1--3 throughout (i) and in this range of (ii).
For $u>A\sqrt L$ in (ii), Steps~1 and~4--6 need only
\eqref{ass:marginal}, \eqref{ass:absgap} and
\[
 \Lambda_n+H_{n,r}(u)\to0,\qquad
 \Lambda_n=\sum_i\Pp\{\norm{\xi_i}_\infty>L^{-1/2}\}.
\]
Indeed, \eqref{ass:envelope} gives $\Lambda_n\le
B_n^r n^{-s}L^{r/2}=D_{n,r}/\ell^{r-1}$.
In all cases, $u=o(n^{1/2-1/r})$.

\smallskip\noindent
\textit{Step 1. Control the effect of centering.}
Write
\[
 R=\sum_i\E\xi_i\xi_i^\top,\qquad V=\sum_i\xi_i\xi_i^\top,\qquad
 T_j=\frac{\sum_i\xi_{ij}}{\sqrt{V_{jj}}},\qquad
 M_0=\max_j|T_j|.
\]
Here $R$ has unit diagonal and $M=M_0$ for one sample.
For Welch, $T_j=S_j^-$ in \eqref{eq:s5-welch-raw-ratios}.
For Steps~2--3, take $w^2=8\{H^2+\log(1/d)\}$.
For Steps~4--6, take $w^2=8(H^2+L)$.
Set $h=C_0w^2/n$ for a sufficiently large fixed $C_0$.
Let $\mathcal F$ be the event that
$\min_j V_{jj}\ge1/2$, $M_0\le w$ and, for Welch, also
$\max_j|S_j^+|\le w$. Reversing the signs of all rows in the second
sample leaves $R$ and the moment bounds unchanged.

For Steps~2--3, put $D=B_n^r n^{-s}$. For either sign choice in
the second sample, as well as for one sample,
$\max_j\sum_i\E|\xi_{ij}|^r\le D$ and
$Dw^r\le Cd^{r+1}\{1+\log(1/d)\}^{r/2}=o(1)$.
Here we apply Jing et al.~\cite[Theorem~2.3]{jsw2003}
directly with total variance one and $\sum_i\E|\xi_{ij}|^r\le D$.
The condition $Dw^r=o(1)$ places $w$ in the range of that theorem.
Applying its upper bound to both signs gives
$\Pp(|T_j|>w)\le C\bPhi(w)$ and the same bound for $S_j^+$ in
the Welch case. For the denominator, the exponential moment
inequality in the proof of Lemma~\ref{lem:quadratic} gives
\[
 \Pp(V_{jj}<1/2)
 \le e^{t/2}\E e^{-t V_{jj}}
 \le \exp(-t/2+CDt^{r/2}).
\]
Take $t=w^2$.
Using $\alpha=4pe^{-u^2/2}$ gives
$\Pp(\mathcal F^c)\le Cp e^{-w^2/2}\le C\alpha d$.
This argument uses only \eqref{ass:envelope}.

For Steps~4--6, $w=O(H)$ since $u>A\sqrt L$.
Apply \eqref{eq:scalar-md} at $w$ to the same signed coordinates,
now using \eqref{ass:marginal}. Together with
Lemma~\ref{lem:quadratic}, this gives
\[
 \Pp(\mathcal F^c)\le Cp e^{-w^2/2}+pe^{-cn}\le C\alpha n^{-4},
\]
since $u^2=o(n^{1-2/r})$.

Use one block for the one-sample statistic and one block per sample
for the Welch statistic. For each block $I$, write $s_I=\sum_{i\in I}\xi_i$.
On $\mathcal F$, $|(s_I)_j|\le w\sqrt{V_{jj}}$ by the bounds on the
sum and difference. Indeed, in the Welch case the two block sums
divided by $\sqrt{V_{jj}}$ are $(S_j^-+S_j^+)/2$ and
$(S_j^--S_j^+)/2$. Given the data, the covariance of the scaled
multiplier numerator is
\[
 \widehat C=\sum_I \kappa_I
 \left(\sum_{i\in I}\xi_i\xi_i^\top-\frac{s_I s_I^\top}{|I|}\right),
\]
where $\kappa_I=1$ for one sample and $\kappa_I=|I|/(|I|-1)$
for Welch, by \eqref{eq:bf-multiplier-law} and \eqref{eq:bf-welch-cov}.
As $|I|$ is bounded below by a fixed multiple of $n$,
$|\widehat C_{jk}-V_{jk}|\le Cw^2\sqrt{V_{jj}V_{kk}}/n$.
Thus all diagonal entries of $\widehat C$ are positive on $\mathcal F$ for
large $n$. On this event, the multiplier vector has unit marginal variances
and correlation matrix $\widehat R=\corr(\widehat C)$. For the Welch
statistic, $\widehat C_{jj}=\widehat v_j^2/v_j^2$, so the absolute
statistic in coordinate $j$ equals $|T_j|\sqrt{V_{jj}/\widehat C_{jj}}$.
Normalizing the entries gives, on $\mathcal F$,
\begin{equation}\label{eq:joint-centering}
 (1-h)M_0\le M\le(1+h)M_0,\qquad
 \norm{\widehat R-\corr(V)}_{\max}\le h.
\end{equation}
For Steps~4--6,
\[
 hH^2\le CH^4/n
 =CH_{n,r}(u)(H/\sqrt n)^{4-r}
 \le CH_{n,r}(u).
\]

\smallskip\noindent
\textit{Step 2. Condition on the large rows in (i).}
Here $d^{r+1}=B_n^rn^{-s}\ell^{r-1}H^r=o(1)$.
Since $B_n,\ell,H\ge1$, we have
\begin{equation}\label{eq:joint-log}
 H\le n^{1/6},\qquad B_n\ell H\le n^{1/4},\qquad
 d^{-2}\le n^{1/4}/(B_nH).
\end{equation}
Indeed, $(B_n\ell H)^{r-1}\le n^sd^{r+1}$,
$s/r\le1/6$, $s/(r-1)\le1/4$ and $2s/(r+1)\le1/4$.
In particular, $d\ge n^{-1/8}$, so $w^2\le C(H^2+\log n)$.
It follows that
\[
 h\ell H^2/d^2\le C n^{-3/4}\ell H(H^2+\log n)
 =O(n^{-1/6}).
\]
Set $b=d/(\ell H)$, $z_i=\norm{\xi_i}_\infty$ and
$\lambda=B_n^rn^{-s}b^{-r}=d\ell$. By \eqref{ass:envelope},
$\sum_i\E z_i^r\le\lambda b^r$. For $p_i=\Pp(z_i>b)$, put
\[
 J_*=\{i:p_i>1/2\},\qquad J=J_*\cup\{i:z_i>b\},\qquad k=|J|.
\]
We include all rows in $J_*$ to ensure that the conditioning
probability for each retained row is at least $1/2$. Since
$\sum_i p_i\le\lambda$, $|J_*|\le2\lambda$ and, for $t>0$,
\begin{equation}\label{eq:count-mgf}
 \E e^{tk}\le\exp\{(2t+e^t-1)\lambda\}.
\end{equation}
Taking $t=\frac12\log(1/d)$ gives
$\Pp(k>C_1H^2)\le\exp(C\sqrt d\,\ell-tC_1H^2)\le\alpha d$
for large fixed $C_1$, since $\ell\le H^2$ and $\alpha=4pe^{-u^2/2}$.

Condition on the exact set $J$ with $k\le C_1H^2$ and on the values of its rows.
Write $\Pp_J$, $\E_J$ and $\Cov_J$ for probability, expectation and
covariance under this conditional law. The remaining rows are independent
with their respective laws truncated at $b$. Write
$\mu_i=\E_J\xi_i$, $U_i=\xi_i-\mu_i$ for $i\notin J$, and put
\[
 S=\sum_{i\notin J}\E_J U_iU_i^\top,\qquad
 V_g=\sum_{i\notin J}\xi_i\xi_i^\top,\qquad
 B=\sum_{i\in J}\xi_i\xi_i^\top,\qquad C_*=S+B .
\]
We claim that
\begin{equation}\label{eq:joint-truncation}
 \begin{aligned}
 \sum_{i\notin J}\norm{\mu_i}_\infty&\le C\lambda b,&
 \norm{S-R}_{\max}&\le C(k+\lambda)b^2,\\
 \sum_{i\notin J}\E_J\norm{U_i}_\infty^3&\le C\lambda b^3,&
 \sum_{i\notin J}\norm{\mu_i}_\infty^2&\le C\lambda b^2 .
 \end{aligned}
\end{equation}
Indeed, for $a=1,2$,
$\sum_i\E[z_i^a\1\{z_i>b\}]\le\lambda b^a$.
Since $\E\xi_i=0$ and $1-p_i\ge1/2$ for $i\notin J$, this
proves the first inequality. The last follows from
$\norm{\mu_i}_\infty\le b$. The third follows by centering and
$\sum_{i\notin J}\E_J z_i^3\le2b^{3-r}\sum_i\E z_i^r$.
For the second inequality, splitting at $b$ shows that the unconditional
second moments of the deleted rows contribute at most $kb^2+\lambda b^2$
to each entry. For the retained rows, the omitted tails contribute
at most $\lambda b^2$ in total to each entry in absolute value.
For each retained index, the change from dividing its
truncated second moment by $1-p_i$ is at most $2p_i b^2$.
Together with the centering bound, this proves \eqref{eq:joint-truncation}.
In particular, $\min_j S_{jj}\ge1/2$, since $(k+\lambda)b^2=O(d^2)$.

\smallskip\noindent
\emph{A joint bound for a sum and a covariance error.}
Put $D_{lm}=(V_g-\E_J V_g)_{lm}$ and
$W^0_j=\sum_{i\notin J}U_{ij}/\sqrt{S_{jj}}$. For $0\le v\le H$, $q\ge1$ and signs $\sigma,\tau$, we claim that
\begin{equation}\label{eq:tilt-joint}
 \Pp_J\{\sigma W^0_j>v,\ \tau D_{lm}>q b^2\ell\}
 \le C\bPhi(v)\exp\{-cq\ell\log(1/d)\}.
\end{equation}
The same bound with $\bPhi(v)$ replaced by one holds without the
first event.

In the proof of \eqref{eq:tilt-joint}, all sums over $i$ run over $i\notin J$.
For these indices, set
\[
 X_i'=\frac{\sigma U_{ij}}{\sqrt{S_{jj}}},\qquad
 W_i'=\frac{\tau}{b^2}\bigl(\xi_{il}\xi_{im}-\E_J[\xi_{il}\xi_{im}]\bigr).
\]
Then $\sigma W^0_j=\sum_i X_i'$ and $\tau D_{lm}/b^2=\sum_i W_i'$. Let $t=c_0\log(1/d)$ with $c_0>0$ small,
$L_i'=vX_i'+tW_i'$ and $Z_t=\E_J\exp(\sum_i L_i')$.
Here $|X_i'|\le Cb$, $|W_i'|\le2$, $\sum_i\E_J[(X_i')^2]=1$ and
\[
 \sum_i\E_J\{ |X_i'/b|^3+|W_i'|^2+
                  |X_i'W_i'|/b\}\le C\lambda .
\]
The mixed term follows by bounding each product of uncentered factors
by $C z_i^3/b^3$ and using H\"older's inequality for the products of
their expectations. Expanding $e^{vX_i'}$ to order two and
$e^{tW_i'}$ to order one, with $vb\le C$, gives
\[
 \log Z_t\le v^2/2+C e^{Ct}\lambda\le v^2/2+C\ell .
\]
Indeed, the sum of the remainders is bounded by
$C\lambda\{(vb)^3+t^2 e^{2t}+vbt\}$, and $\lambda\le d\ell$.
This proves the marginal bound by taking $v=0$ and using Markov's
inequality, since $t\to\infty$.

Under the product law tilted by $\exp(\sum_i L_i')/Z_t$, the variance of
$\sum_i X_i'$ is $1+O(e^{Ct}\lambda b^2)=1+o(1)$. To see this, use
$\E_J e^{L_i'}\ge1$ and
$|e^{L_i'}-1|\le Ce^{Ct}(|X_i'|/b+|W_i'|)$.
The sum of the changes in second moments is bounded by
$Ce^{Ct}\sum_{i\notin J}\E_J z_i^3/b\le Ce^{Ct}\lambda b^2$, using
$|X_i'|\le C(z_i+\E_J z_i)$ and
$|W_i'|\le(z_i^2+\E_J z_i^2)/b^2$. Indeed, with $m_i=\E_J e^{L_i'}$,
the change for row $i$ is
$\Cov_J((X_i')^2,e^{L_i'})/m_i$. For the squared tilted mean, $z_i\le b$ and $m_i\ge1$ give
\[
 \left|\frac{\E_J[X_i'(e^{L_i'}-1)]}{m_i}\right|^2
 \le Ce^{Ct}(\E_J z_i^2)^2/b^2
 \le Ce^{Ct}\E_J z_i^3/b .
\]
The last step uses $(\E_J z_i^2)^2\le\E_J z_i^3\,\E_J z_i$.
Take $c_0$ small enough that $e^{Ct}\lambda b^2=o(1)$.
After centering under the tilted law, the summands $X_i'$ are bounded by $Cb$.
Their third absolute moments therefore sum to at most $Cb$ times
the total variance, which is bounded above and away from zero.
By the scalar Berry--Esseen inequality and translation of the interval,
the tilted probability that $\sum_i X_i'$ lies in any interval of length
$(1+v)^{-1}$ is at most $C\{(1+v)^{-1}+b\}\le C'/(1+v)$.
For $v\ge1$ and $a=0,1,\ldots$, if
$v+a/(1+v)\le\sum_i X_i'<v+(a+1)/(1+v)$ and $\sum_i W_i'>q\ell$,
the density of the original law relative to the tilted law
is at most $Z_t\exp(-v^2-a/2-tq\ell)$. Summing over $a$ bounds
the joint probability by
\[
 \frac{C}{1+v}\exp\{-v^2/2+C\ell-tq\ell\}
 \le C\bPhi(v)\exp(-tq\ell/2),
\]
which gives \eqref{eq:tilt-joint}. For $0\le v<1$, the marginal
bound suffices.

It follows that the failure of
\begin{equation}\label{eq:joint-clean}
 \norm{V_g-S}_{\max}\le C_3 b^2\ell=C_3d^2/(\ell H^2)
\end{equation}
has probability $O(\alpha d)$ \emph{jointly} with any of the
exceedances needed below, after averaging over $J$.
Here are the details. Write $z=\bPhi^{-1}(\alpha/2)$ and
let $\mathcal L$ be the event that \eqref{eq:joint-clean} fails.
Since $\norm{\E_J V_g-S}_{\max}\le C\lambda b^2$, it suffices to sum
over integers $q\ge\lfloor C_3/2\rfloor$ on the events
$q b^2\ell<\max_{l,m}|D_{lm}|\le(q+1)b^2\ell$.
On such an event, each $(V_g)_{jj}/S_{jj}$ differs from one by at
most $C(q+1)b^2\ell$. On $\mathcal F$, $M>\widehat c$ implies
$M_0>z/(1+h)$ by the unit marginal variances. On deleting the $k$
rows, Lemma~\ref{lem:delete} and \eqref{eq:joint-truncation} imply
\[
 \norm{W^0}_\infty>v_q,\qquad
 v_q=\bigl[z^2-C\{1+k+(q+1)d^2\}\bigr]_+^{1/2},
\]
provided the bracket is positive. Indeed, in this case
$z^2/(1+h)^2>k$ and $(q+1)b^2\ell$ is small if the constant in
$v_q$ is large enough, since $z\le u\le H$. For the exceeding
coordinate, deletion and subtraction of the conditional means give
\[
 |W_j^0|>
 \sqrt{z^2/(1+h)^2-k}\,
 \sqrt{(V_g)_{jj}/S_{jj}}-C\lambda b .
\]
The loss in the squared threshold relative to $z^2-k$ is at most
$C\{hz^2+(q+1)b^2\ell z^2+z\lambda b\}\le C'(q+1)d^2$,
which proves the claim. If $v_q=0$, we use the marginal bound alone.
Applying \eqref{eq:hazard-square} in dimension one with the integer
$\lceil C\{1+k+(q+1)d^2\}\rceil$ gives
$\bPhi(v_q)\le C\alpha\exp\{Ck+Cqd^2\}$.
This estimate also covers the marginal bound, up to a factor of
two, since $\bPhi(0)=1/2$. By \eqref{eq:tilt-joint} and a union bound
over at most $4p^3$ choices,
\[
 \Pp_J\bigl(\mathcal L\cap
       [(\{M>\widehat c\}\cap\mathcal F)\cup
       \{\norm{W^0}_\infty>z\}]\bigr)
 \le C\alpha e^{Ck}\exp\{-c'\ell\log(1/d)\}.
\]
Indeed, $v_q\le z$, so the same bound applies to the second
exceedance. The sum over $q$ is bounded, apart from $C\alpha e^{Ck}$,
by
\[
  p^3\sum_{q\ge\lfloor C_3/2\rfloor}
       \exp\{Cqd^2-cq\ell\log(1/d)\}.
\]
Since $\log p\le\ell$, we can take $c'>2$ by choosing $C_3$
large enough. By \eqref{eq:count-mgf},
$\E e^{Ck}\le\exp(C'\lambda)$ and $\lambda=d\ell$.
Integration over $J$ and its rows, restricted to $k\le C_1 H^2$,
therefore gives $O(\alpha d)$.

\smallskip\noindent
\textit{Step 3. Compare conditional tails and integrate over the removed rows.}
On $\mathcal A=\mathcal F\cap\{\eqref{eq:joint-clean}\text{ holds}\}$,
the diagonal entries of $V$ and $C_*$ are bounded away from zero. As $V-C_*=V_g-S$,
normalizing the diagonals costs at most a constant factor in the
maximum entry norm, uniformly in $B$. Indeed, scale both matrices
by the inverse square root of the diagonal of $C_*$ and apply
\eqref{s3-eq:correlation-lipschitz}. By \eqref{eq:joint-centering}
and the bound on $h$ in Step~2,
$\norm{\widehat R-\corr(C_*)}_{\max}\le Cd^2/(\ell H^2)$.
Lemma~\ref{lem:comparison} thus gives
\[
 \sup_{0\le x\le u}
 \left|\frac{\cstar(M^*>x)}{Q_{C_*}(x)}-1\right|\le C_2d.
\]
Define $x_\pm$ by $Q_{C_*}(x_\pm)=\alpha/(1\pm C_2d)$.
They are fixed under $\Pp_J$. For large $n$,
$C_2d\le\min(1/2,1-\bar\alpha)$ and $Q_{C_*}(u)\le\alpha/2$,
so $0\le x_-\le\widehat c\le x_+\le u$ on $\mathcal A$.

Put $a_j=\sqrt{(C_*)_{jj}}$ and introduce independent standard
normals $g_i$, $i\in J$, independent of the data. We include the $g_i$ in the
probability space under $\Pp_J$. Define
\[
 W_j=\frac{1}{a_j}\left(\sum_{i\notin J}U_{ij}
                       +\sum_{i\in J}g_i\xi_{ij}\right).
\]
Under $\Pp_J$, the covariance matrix of $W$ is $\corr(C_*)$.
Lemma~\ref{lem:joint-fixed} at $u+1$ gives
\begin{equation}\label{eq:joint-hybrid}
 \Pp_J(\norm W_\infty>x)=Q_{C_*}(x)\{1+O(d)\},\qquad -1\le x\le u+1 .
\end{equation}
Indeed, $\min_j a_j\ge1/\sqrt2$,
$\norm{U_i}_\infty\le2b$ and $bH\le d$. By
\eqref{eq:joint-truncation}, the fourth power of the replacement
error is bounded by $C\ell^2H^3\lambda b^3=Cd^4$.

The number $k$ need not be small. Separate
$J_1=\{i:z_i>1/H\}$ from $J_0=J\setminus J_1$. Put
\[
 k_1=|J_1|,\quad T=H\sum_{i\in J_0}z_i,\quad
 U=\ell H^2\sum_{i\in J_0}z_i^2 .
\]
These variables are fixed under $\Pp_J$. Under the original law, $\E k_1\le B_n^rn^{-s}H^r\le d^{r+1}$,
$\E T\le3H\lambda b\le3d^2$ and
$\E U\le3\ell H^2\lambda b^2\le3d^3$.
For the last two bounds, the rows in $J_*$ with $z_i\le b$
contribute at most $2\lambda b^a$ to the sum of $a$th moments,
$a=1,2$. For each fixed $t>0$, independence and $e^{ty}-1\le(e^t-1)y$
for $0\le y\le1$ yield
\begin{equation}\label{eq:joint-medium}
 \E e^{t(k_1+T)}\le 1+C_t d^2,\qquad
 \Pp(\mathcal B^c)\le Cd,\qquad
 \mathcal B=\{k_1=0,\ T\le d,\ U\le d^2\}.
\end{equation}

On $\mathcal B$, $\norm B_{\max}\le d^2/(\ell H^2)$, so
Lemma~\ref{lem:comparison} compares $Q_S$ and $Q_{C_*}$ with
relative error $O(d)$ on $[-1,u+1]$. The same argument as for
\eqref{eq:joint-hybrid}, omitting the Gaussian term and using
$\sqrt{S_{jj}}$ as normalizers, shows that $Q_{C_*}$ approximates
the tail of $\norm{W^0}_\infty$ with the same relative error bound.
On $\mathcal A\cap\mathcal B$,
\[
 \{\norm{W^0}_\infty>x_++\Delta\}
 \subseteq\{M>\widehat c\}
 \subseteq\{\norm{W^0}_\infty>x_--\Delta\},\qquad
 \Delta=C_3d/H.
\]
Indeed, the change in the threshold from the denominators and
centering is bounded by $C\{u(h+d^2/(\ell H^2))+\lambda b+T/H\}$.
By Lemma~\ref{lem:hazard}, the two outer events each have conditional
probability $\alpha\{1+O(d)\}$ before intersection with $\mathcal A$.

For the remaining configurations, it suffices to prove an upper bound.
On $\{M>\widehat c\}\cap\mathcal A$, some signed coordinate of
$\bigl((\sum_{i\notin J}U_{ij}+\sum_{i\in J_1}\xi_{ij})/a_j\bigr)_{j\le p}$
exceeds $y=x_--C_4(d+T)/H$. This follows from the same
estimate with normalizers $a_j$, since
$|V_{jj}/a_j^2-1|\le Cd^2/(\ell H^2)$ on $\mathcal A$
regardless of the size of $B$. Given the data, choose the first
such signed coordinate. The Gaussian replacement
$\sum_{i\in J}g_i\xi_{ij}$ is centered normal with variance
$B_{jj}$. Since
$|\sum_{i\in J_1}\xi_{ij}|\le\sqrt{k_1 B_{jj}}$, replacing the
observed sum over $J_1$ by this Gaussian sum preserves the signed
exceedance with probability at least $\bPhi(\sqrt{k_1})$.
If $B_{jj}=0$, both sums vanish. For $y\ge0$,
\eqref{eq:joint-hybrid} and \eqref{eq:hazard-shift} therefore give
\[
 \Pp_J(M>\widehat c,\mathcal A)
 \le\frac{\Pp_J(\norm W_\infty>y)}{\bPhi(\sqrt{k_1})}
 \le C\alpha e^{C(k_1+T)} .
\]
Here $1/\bPhi(\sqrt{k_1})\le C e^{Ck_1}$ and
$Q_{C_*}(y)\le e^{C(d+T)}Q_{C_*}(x_-)$.
For $y<0$, the latter inequality still holds by
\eqref{eq:hazard-shift}. Both absolute maxima exceed $y$ with
probability one, so the bound remains valid even if $y<-1$. By \eqref{eq:joint-medium},
$\E[e^{C(k_1+T)}\1\{\mathcal B^c\}]
\le \Pp(\mathcal B^c)+\E[e^{C(k_1+T)}-1]=O(d)$.
For the upper bound, it remains to account for $\mathcal L$ on
rejection. For the lower bound, the leftmost event in the inclusions
above implies $\norm{W^0}_\infty>z$ since $Q_{C_*}(z)\ge2\bPhi(z)=\alpha$
and hence $x_+\ge z$. The joint estimate in Step~2 therefore bounds
either loss on $\mathcal F$ by $O(\alpha d)$.
The remaining exceptions $\mathcal F^c$ and $k>C_1H^2$ also
have probability $O(\alpha d)$. Put
$\mathcal D=\mathcal B\cap\{k\le C_1H^2\}$, which is determined
by $J$ and its rows. Integrating the two outer probabilities over
$\mathcal D$ and using the upper bound on $\mathcal B^c$ gives
\[
 \alpha(1-Cd)\Pp(\mathcal D)-C\alpha d
 \le \Pp(M>\widehat c)
 \le \alpha(1+Cd)\Pp(\mathcal D)+C\alpha d .
\]
Since $\Pp(\mathcal D)\ge1-Cd$, this proves (i).

\smallskip\noindent
\textit{Step 4. Lower bound and deletion estimates when $u>A\sqrt L$.}
We now assume \eqref{ass:marginal} and \eqref{ass:absgap} and put
$\varepsilon_n=\Lambda_n+H_{n,r}(u)+n^{-2}=o(1)$.
For a sufficiently large fixed $A$, we claim that
\begin{equation}\label{eq:joint-target}
 \left|\frac{\Pp(M>\widehat c)}{\alpha}-1\right|\le C\varepsilon_n .
\end{equation}
For $1\le m\le p$, define $z_{m,\alpha}$ by $2m\bPhi(z_{m,\alpha})=\alpha$.
Then $u/2\le z_{1,\alpha}\le z_{m,\alpha}\le z_{p,\alpha}\le u$ for large $A$ and $n$,
since $2\bPhi(u/2)/\alpha\ge c e^{3u^2/8}/\{p(1+u)\}\to\infty$.
For any fixed $\rho<1$ with $\rho\ge0$, Lemma~\ref{lem:gaussian-union}
applied to the signed augmentation gives
\begin{equation}\label{eq:joint-union}
 (1-n^{-3})\,2m\bPhi(x)\le Q_P(x)\le 2m\bPhi(x),
 \qquad x\ge z_{1,\alpha},
\end{equation}
for every $m$-dimensional correlation matrix $P$ with absolute
off-diagonal entries at most $\rho$, provided $A$ is large enough
in terms of $\rho$. Indeed, $Cp(1+x)e^{-c_\rho x^2}\le n^{-3}$
since $x^2\ge A^2L/4$. We take $A$ large enough for $\rho_0$
and the second fixed bound in Step~6.

On $\mathcal F$, each multiplier coordinate is standard normal
conditional on the data, so $z_{1,\alpha}\le\widehat c\le z_{p,\alpha}$.
Taking $P=R$ in \eqref{eq:joint-union} gives
$Q_R(z_{p,\alpha})=\alpha\{1+O(n^{-3})\}$.
Choose $A$ large enough that
$u/2\ge\sqrt{D_{\rho_0}L_{n,2p}}$, using $L_{n,2p}\le2L$.
Then $z_{p,\alpha}/(1-h)\in[u/2,2u]$ and
$H_{n,r}(2u)\le2^r H_{n,r}(u)=o(1)$. Thus
\eqref{eq:remote-only} applies to $M_0$ at this threshold.
By Lemma~\ref{lem:hazard}, shifting $z_{p,\alpha}$ to $z_{p,\alpha}/(1-h)$ changes
$Q_R$ by a relative $O(hu^2)=O(\varepsilon_n)$. Hence
\[
 \Pp(M>\widehat c)
 \ge \Pp\{M_0>z_{p,\alpha}/(1-h)\}-\Pp(\mathcal F^c)
 \ge \alpha(1-C\varepsilon_n).
\]

For the upper bound, let $T_j^{(-I)}$ be $T_j$ after deleting a fixed
set of rows $I$, $|I|\le2u^2$. Uniformly in $I,j$,
\begin{equation}\label{eq:joint-deleted}
 \Pp(|T_j^{(-I)}|>y)\le C\bPhi(y),\qquad 0\le y\le2u .
\end{equation}
In fact, setting the deleted rows to zero leaves the remaining sum
with variance at least $1-K^{2/r}|I|/n=1-o(1)$. After standardization,
the marginal moment bound remains uniform. Apply \eqref{eq:scalar-md} to both signs using
$H_{n,r}(2u)=o(1)$.
For $y^2>|I|$, Lemma~\ref{lem:delete} applied to both signs gives
$|T_j^{(-I)}|>\sqrt{y^2-|I|}$ whenever $|T_j|>y$.
The retained rows are independent of the deleted values.
Thus \eqref{eq:joint-deleted} and \eqref{eq:hazard-square} give
\begin{equation}\label{eq:joint-deletion}
 \Pp\bigl(|T_j|>y\mid(\xi_i)_{i\in I}\bigr)
 \le Ce^{C|I|}\bPhi(y),\qquad 0\le y\le2u.
\end{equation}
For $y^2\le|I|$, the right-hand side dominates one by the normal tail
lower bound. Fixing the values of the deleted rows first shows that the
estimate also applies to thresholds in $[0,2u]$ determined by these rows.

\smallskip\noindent
\textit{Step 5. Control the covariance on the rejection event.}
Now take $J=\{i:\norm{\xi_i}_\infty>L^{-1/2}\}$, $k=|J|$,
$V_g=\sum_{i\notin J}\xi_i\xi_i^\top$ and $B=V-V_g$.
Then $\E k=\Lambda_n=o(1)$.
Independence and $\E e^{tk}\le\exp\{(e^t-1)\Lambda_n\}$
give $\Pp(k>u^2)\le C\alpha n^{-4}$ by taking a large fixed $t$.
For every sufficiently small fixed $\nu>0$, we claim
\begin{equation}\label{eq:joint-rare-cov}
 \Pp\bigl(\norm{V_g-R}_{\max}>\nu,\ M_0>z_{1,\alpha}/(1+h)\bigr)
 \le C\alpha n^{-4}.
\end{equation}

Fix $a>0$ small and let $\widetilde\Xi=(\widetilde\xi_{ij})$ be the matrix with entries
$\widetilde\xi_{ij}=\xi_{ij}\1\{i\notin J,\ |\xi_{ij}|\le a/u\}$.
By the marginal moment bound and H\"older's inequality, uniformly in $j$,
\[
 \begin{aligned}
 \sum_i\E(\xi_{ij}-\widetilde\xi_{ij})^2
 &\le Kn^{-s}(u/a)^{r-2}
   +\frac{K^{2/r}}n\sum_i\Pp(i\in J)^{1-2/r}\\
 &\le Kn^{-s}(u/a)^{r-2}+K^{2/r}(\Lambda_n/n)^{1-2/r}=o(1).
 \end{aligned}
\]
Consequently, $\norm{\E(\widetilde\Xi^\top\widetilde\Xi)-R}_{\max}=o(1)$ by Cauchy--Schwarz.
Each entry of $\widetilde\Xi^\top\widetilde\Xi$ is a sum of independent products bounded by
$a^2/u^2$ in absolute value, with total variance at most $a^2/u^2$
since $\sum_i\E \widetilde\xi_{ij}^2\le1$. Bernstein's inequality yields
\[
 \Pp\{\norm{\widetilde\Xi^\top\widetilde\Xi-R}_{\max}>\nu/2\}
 \le 2p^2\exp(-c_\nu u^2/a^2)\le C\alpha n^{-4}
\]
for sufficiently small $a$.

Choose $\delta>0$ so small that
$2\sqrt{(1+\nu/2)\delta}+\delta\le\nu/2$, and put $q=\lceil\delta L\rceil$.
Unless some column has at least $q$ entries with $|\xi_{ij}|>a/u$,
each column of $(\xi_{ij}\1\{i\notin J\}-\widetilde\xi_{ij})$ has squared norm
at most $(q-1)/L<\delta$. On $\{\norm{\widetilde\Xi^\top\widetilde\Xi-R}_{\max}\le\nu/2\}$
this implies $\norm{V_g-\widetilde\Xi^\top\widetilde\Xi}_{\max}\le\nu/2$ by Cauchy--Schwarz.
For each fixed column $l$,
$\sum_i \Pp(|\xi_{il}|>a/u)\le C_aH_{n,r}(u)$.
For a fixed set $I$ of $q\le2u^2$ rows and any coordinate $j$,
apply \eqref{eq:joint-deletion} at $y=z_{1,\alpha}/(1+h)$.
Conditioning on the rows in $I$ gives
\[
 \Pp\bigl(|T_j|>y,\ |\xi_{il}|>a/u\text{ for all }i\in I\bigr)
 \le Ce^{Cq}\bPhi(y)\prod_{i\in I}\Pp(|\xi_{il}|>a/u).
\]
Since $hu^2=o(1)$, Lemma~\ref{lem:hazard} gives
$\bPhi(y)\le C\alpha$. Summing over $I,l$ and $j$ gives the bound
\[
 Cp^2\alpha\,
 \frac{\{C_a'H_{n,r}(u)\}^q}{q!}
 \le C\alpha n^{-4}.
\]
Here independence gives the product of the $q$ row probabilities.
The sum of these products over $I$ is at most the
$q$th power of the sum of all row probabilities divided by $q!$.
The factor $e^{Cq}$ is included in $(C_a')^q$.
The last inequality follows from $q\asymp L$ and $q!\ge(q/e)^q$.
This proves \eqref{eq:joint-rare-cov}.

\smallskip\noindent
\textit{Step 6. Upper bound when $u>A\sqrt L$.}
On $\mathcal F$, rejection implies $M_0>z_{1,\alpha}/(1+h)$.
By Step~5, we may therefore restrict the rejection event to
\[
 \mathcal B_{\rm far}=\mathcal F\cap\{\norm{V_g-R}_{\max}\le\nu,\ k\le u^2\}
\]
at a cost of $O(\alpha n^{-4})$.
Let $\mathcal I=\{j:B_{jj}\le1\}$ and $m=|\mathcal I|$. On $\mathcal B_{\rm far}$,
the smallest eigenvalue of every principal submatrix of $V_g$ of order at most two is at
least $1-\rho_0-2\nu\ge(1-\rho_0)/2$ for small $\nu$.
Adding $B$ preserves this bound, and $V_{jj}\le2+\nu$ on $\mathcal I$.
For $j,l\in\mathcal I$, $j\ne l$, the smaller eigenvalue of the
normalized two-dimensional submatrix is $1-|\corr(V)_{jl}|$.
It is at least $(1-\rho_0)/\{2(2+\nu)\}$ by the diagonal bound.
Thus \eqref{eq:joint-centering} gives
\[
 1-|\widehat R_{jl}|
 \ge \frac{1-\rho_0}{2(2+\nu)}-h
 \ge \frac{1-\rho_0}{12}
\]
for $\nu\le1$ and large $n$. If $m>0$, the conditional multiplier
tail restricted to $\mathcal I$ at $\widehat c$ is at most the full tail
$\alpha$. Hence \eqref{eq:joint-union} with
$\rho=1-(1-\rho_0)/12$ and $\widehat c\ge z_{1,\alpha}$ gives
\[
 \widehat c\ge y_m,\qquad
 2m\bPhi(y_m)=\alpha/(1-n^{-3}).
\]
For $k=0$, $m=p$. As $y_p\le z_{p,\alpha}\le u$, \eqref{eq:scalar-md},
the union bound and Lemma~\ref{lem:hazard} give
\[
 \begin{aligned}
 \Pp(M>\widehat c,\mathcal B_{\rm far},k=0)
 &\le \Pp\{M_0>y_p/(1+h)\}\\
 &\le (1+C\varepsilon_n)2p\bPhi(y_p/(1+h))
 \le\alpha(1+C'\varepsilon_n).
 \end{aligned}
\]

For each possible nonempty $J$ with $k\le u^2$, fix the values of its
rows above the cutoff. These values determine $B,\mathcal I,m$.
On $\mathcal B_{\rm far}$ with this exact set of large rows, rejection requires
$|T_j|>\widehat c/(1+h)$ for some $j$. We derive the necessary
inequalities on this event and bound their probabilities under the
unconditional law of the rows outside $J$. In doing so, we drop the
restriction that these rows lie below the cutoff.

If $j\in \mathcal I$, we need $|T_j|>y_m/(1+h)$. By
\eqref{eq:joint-deletion} and Lemma~\ref{lem:hazard}, the probability
for each such coordinate is at most $Ce^{Ck}\alpha/m$.
If $j\notin \mathcal I$, set $v=\sqrt{B_{jj}/(V_g)_{jj}}\ge1/\sqrt{1+\nu}$.
Using $|\sum_{i\in J}\xi_{ij}|\le\sqrt{kB_{jj}}$, we obtain
\[
 |T_j^{(-J)}|>
 \frac{z_{1,\alpha}}{1+h}\sqrt{1+v^2}-\sqrt k\,v .
\]
For $k\le c_0 z_{1,\alpha}^2$, the right-hand side is at least
$z_{1,\alpha}\{(1+h)^{-1}-\sqrt{c_0}\}\sqrt{1+1/(1+\nu)}>1.1z_{1,\alpha}$
for sufficiently small $c_0,\nu$ and large $n$.
By \eqref{eq:joint-deleted}, the probability is then bounded by
$C\bPhi(1.1z_{1,\alpha})\le C\alpha e^{-c z_{1,\alpha}^2}$.
For $k>c_0z_{1,\alpha}^2$, the trivial bound one is at most
$Ce^{Ck}\alpha e^{-c z_{1,\alpha}^2}$ after increasing $C$, since
$\alpha=2\bPhi(z_{1,\alpha})$. Taking $A$ large enough that
$pe^{-c z_{1,\alpha}^2}\le1$ gives a total bound $Ce^{Ck}\alpha$ over the
coordinates, including when $\mathcal I$ is empty.

Integrating over the specified large rows and summing over nonempty
sets $J$ now gives
\[
 \Pp(M>\widehat c,\mathcal B_{\rm far},k>0)
 \le C\alpha\left[\prod_i\{1+e^C\Pp(\norm{\xi_i}_\infty>L^{-1/2})\}-1\right]
 \le C'\alpha\Lambda_n.
\]
This and Step~4 prove \eqref{eq:joint-target}.
Under the assumptions of (ii),
$\Lambda_n\le D_{n,r}/\ell^{r-1}
\le D_{n,r}^{1/(r+1)}$ for large $n$.
Combining the estimates for the two ranges of $u$ gives
\eqref{eq:calibration-rate} and its Welch counterpart with $n=N$.
All bounds are uniform when the stated small quantities tend to zero
uniformly, since the constants are independent of the array and of
$n,p,\alpha$.
\end{proof}

\subsection{Relative approximation at deterministic thresholds}
\label{app:deterministic}
We now derive the bound used in the proofs of
Theorems~\ref{thm:gaussian} and~\ref{cor:sparse-power}.
We use Steps~2 and~3 of the preceding proof, which are independent
of the bound in \eqref{eq:remote-only}.

\begin{lemma}\label{cor:local-sharp}
Assume \eqref{ass:envelope} and put $\lambda_n=J_{n,r}(v_n)$ for $v_n\ge0$.
For arbitrary $R_n$, if $\lambda_n\le c$ and $n\ge n_0$, then
\[
 \sup_{0\le x\le v_n}
 \biggl|\frac{\Pp(M_n>x)}{q_n(x)}-1\biggr|
 \le C\lambda_n^{1/(r+1)}.
\]
The same bound holds for the one-sided maximum with its one-sided
Gaussian tail. If $\lambda_n\to0$, then
\[
 \sup_{0\le x\le v_n}
 \biggl|\frac{\cstar(M_n^*>x)}{q_n(x)}-1\biggr|
 =O_{\Pp}(\lambda_n^{1/r}).
\]
Consequently, the direct relative error on this interval is
$O_{\Pp}(\lambda_n^{1/(r+1)})$. The constants depend only on $r$.
\end{lemma}
\begin{proof}
Use the one-sample notation of Steps~1--3 in the proof of
Theorem~\ref{thm:calibration}, with $\mathcal B$ as in \eqref{eq:joint-medium}.
Take $u=v_n$, $H=1+u$ and $d^{r+1}=A_{n,r}H^r=\lambda_n$.
Since $M=M_0$ for one sample, set $\mathcal F=\Omega$ and $h=0$.
For the first assertion, it suffices to obtain an $O(d)$ bound
along every sequence with $n\to\infty$ and $d\to0$. Otherwise,
for each $m$ we could choose $n\ge m$ and $d\le1/m$ with relative
error exceeding $md$.
Here we need not assume that $\ell\le H^2$.
Take $k_*=C_1(\ell+H^2)$. For $k\le k_*$, the bounds in
\eqref{eq:joint-truncation} still give $\min_j S_{jj}\ge1/2$
since $(k_*+\lambda)b^2\le C d^2$.
With $t=\frac12\log(1/d)$, \eqref{eq:count-mgf} gives
$\Pp(k>k_*)\le d\bPhi(u)$ for large $C_1$ and small $d$.
For any fixed $C_0>0$, it also gives
\begin{equation}\label{eq:local-count}
 p\,\E\bigl[e^{C_0 k}\1\{k>C_1\ell\}\bigr]
 \le p\exp\{C\sqrt d\,\ell-(t-C_0)C_1\ell\}\le d .
\end{equation}

Fix $0\le x\le u$. In the joint estimate following
\eqref{eq:tilt-joint}, replace $\widehat c$ and $z$ by $x$.
The same sum over $q$ has $\bPhi(x)$ in place of $\alpha$.
Indeed, $x\le H$ and $x\lambda b\le d^2$ suffice for the threshold
comparison there. Integrating over $k\le k_*$ therefore gives
\[
 \Pp\bigl(\mathcal L,\ k\le k_*,\
         \{M>x\}\cup\{\norm{W^0}_\infty>x\}\bigr)
 \le Cd\bPhi(x).
\]

Restrict first to $k\le C_1\ell$. By \eqref{eq:joint-truncation},
$\norm{S-R}_{\max}\ell H^2\le C(k+\lambda)b^2\ell H^2\le Cd^2$.
Lemma~\ref{lem:joint-fixed} with no Gaussian term, followed by
Lemma~\ref{lem:comparison}, compares the tail of $\norm{W^0}_\infty$
with $Q_R$ to relative error $O(d)$ up to $u+1$.
On $\mathcal A\cap\mathcal B$, the inclusions in Step~3 become
\[
 \{\norm{W^0}_\infty>x+C_3d/H\}
 \subseteq\{M>x\}\subseteq
 \{\norm{W^0}_\infty>x-C_3d/H\}.
\]
By Lemma~\ref{lem:hazard}, each outer event has probability
$Q_R(x)\{1+O(d)\}$ under $\Pp_J$ before intersection with $\mathcal A$.
The leftmost event implies $\norm{W^0}_\infty>x$, so the joint bound above
controls its loss on $\mathcal L$. Together with
$\Pp(\mathcal B^c)+\Pp(k>C_1\ell)\le Cd$, this proves the lower bound and controls
the contribution of $\mathcal B\cap\{k\le C_1\ell\}$ to the upper bound.

On $\mathcal B^c$ with $k\le C_1\ell$, delete just the $k_1$ rows in $J_1$.
If $x^2>k_1$, set $y=\sqrt{x^2-k_1}$.
On $\mathcal A$, Lemma~\ref{lem:delete} shows that $M>x$ implies
\[
 \norm{W^0}_\infty>y-C(d+T)/H .
\]
Indeed, the retained quadratic sums are at least $(V_g)_{jj}$, and
the retained numerators differ from $\sum_{i\notin J}U_{ij}$ by at
most $T/H+C\lambda b$. For a nonnegative shifted threshold,
apply the comparison for $W^0$ and then \eqref{eq:hazard-shift}
and \eqref{eq:hazard-square} to obtain
\[
 \Pp_J(M>x,\mathcal A)
 \le C e^{C(d+T)}Q_R(y)
 \le C'e^{C(k_1+T)}Q_R(x).
\]
For a negative shifted threshold, the first inequality follows
from $Q_R(0)=1$ and $Hy\le C(d+T)$. For $x^2\le k_1$ the last
bound dominates one by \eqref{eq:hazard-square} if $k_1\ge1$,
and by $Q_R(0)=1$ if $k_1=0$. Equation~\eqref{eq:joint-medium} gives a total contribution
$O(d Q_R(x))$ on $\mathcal B^c$ with $k\le C_1\ell$.

For $C_1\ell<k\le k_*$, use the same deletion argument on $\mathcal A$
with $Q_S$ in place of $Q_R$. Lemma~\ref{lem:joint-fixed} still
applies to $W^0$, since the third-moment bound in
\eqref{eq:joint-truncation} is unchanged. Thus the conditional
probability is at most $Ce^{C(k_1+T)}Q_S(x)$, where
$Q_S(x)\le2p\bPhi(x)\le p Q_R(x)$ and $k_1+T\le k$.
By \eqref{eq:local-count}, its integrated contribution is $O(d Q_R(x))$.
This proves the first assertion.
For the bootstrap bound, $\ell\le n$ by \eqref{eq:joint-log}. With $d_{n,r}$ as
in \eqref{eq:bf-bootstrap-rates}, the centered
covariance bound in \eqref{s3-eq:covariance-event} and
\eqref{s3-eq:correlation-lipschitz} yield
\[
 \norm{\widehat R_n-R_n}_{\max}\ell H^2
 =O_{\Pp}(d_{n,r}\ell H^2)=O_{\Pp}(\lambda_n^{2/r}).
\]
The same covariance bound gives $\min_j(\widehat\Sigma_n)_{jj}\ge1/2$
with probability tending to one. Now \eqref{eq:bf-multiplier-law}
and Lemma~\ref{lem:comparison} give the rate
$O_{\Pp}(\lambda_n^{1/r})$. Since $1/r>1/(r+1)$, division gives
the asserted direct bound.

All constants in the first assertion are uniform in $u$, $p$ and
the array once $n$ is sufficiently large and $d$ sufficiently small.
For the one-sided assertion, use $M_n^+$ and $\max_j W^0_j$
in the inclusions above. Lemma~\ref{lem:delete} applies to the
exceeding coordinate without a change of sign. The joint loss on
$\mathcal L$ is bounded by the corresponding absolute exceedances,
and the loss on $k>k_*$ by the count estimate. Together these are
$O(d\bPhi(x))$, hence $O(dq_R(x))$.

For $k\le C_1\ell$, use the one-sided versions of
Lemmas~\ref{lem:joint-fixed} and~\ref{lem:comparison}. On
$\mathcal B$, they cover both thresholds $x\pm C_3d/H$, including
negative values down to $-1$. On $\mathcal B^c$, the deletion
bound is $Ce^{C(k_1+T)}q_R(x)$. If the shifted threshold is
negative, use $1\le2q_R(0)$ and \eqref{eq:hazard-shift}. Thus
\eqref{eq:joint-medium} bounds the integrated contribution of
$\mathcal B^c$ in this range by $O(dq_R(x))$.
For $C_1\ell<k\le k_*$, use $q_S(x)\le p\bPhi(x)\le p q_R(x)$
and \eqref{eq:local-count}. This gives the same order and
completes the one-sided proof.
\end{proof}

\subsection{Calibration at a fixed nominal level}
\begin{proof}
We prove the assertion at the end of Section~\ref{sec:critical-values}.
Fix $0<\eta<\min(\alpha,1-\alpha)$ and let $c_-$ and $c_+$ satisfy
$q_n(c_-)=\alpha+\eta$ and $q_n(c_+)=\alpha-\eta$.
By a Gaussian union bound, $c_+\le\sqrt{2\log\{2p/(\alpha-\eta)\}}$.
Since $s_{n,r}\to0$ and $B_n\ge1$, we have
$\ell_p=o(n^{1-2/r})$, whence $I_{n,r}(c_+)\to0$.
By the pointwise assertion of Theorem~\ref{thm:bootstrap},
\[
 \cstar(M_n^*>c_-)=\alpha+\eta+o_{\Pp}(1),\qquad
 \cstar(M_n^*>c_+)=\alpha-\eta+o_{\Pp}(1).
\]
Consequently, $c_-\le\widehat c_{1-\alpha}\le c_+$ with probability
tending to one. Using \eqref{eq:cc-rate} at the two endpoints gives
\[
 \alpha-\eta+o(1)\le\Pp(M_n>\widehat c_{1-\alpha})
 \le\alpha+\eta+o(1).
\]
Letting $\eta\downarrow0$ proves the assertion.
In Examples~\ref{ex:dense-factor} and~\ref{ex:inverse-blocks},
$s_{n,3}\le S_{n,3}\to0$ by \eqref{s3-eq:factor-rates}.
\end{proof}

\section{Proofs for results on sparse signal detection}
\label{app:s4-mean-inference}\label{app:s4-dependent-power}

Throughout this section, write $s_r=(r-2)/2$ and put
$\lambda_n=B_n^r\ell_p^{3r/2-1}/n^{s_r}$ as in
\eqref{eq:sparse-noise-conditions}. We will use the identities
\begin{equation}\label{s4-eq:power-rate-relations}
 d_{n,r}=B_n^2(\ell_p/n)^{1-2/r},\qquad
 d_{n,r}\ell_p^2=\lambda_n^{2/r}.
\end{equation}

\subsection{Studentization and confidence inversion}
The following identities give the confidence intervals in Proposition~\ref{g04-main-a:simultaneous} and the thresholds for the Studentized statistics used to prove Proposition~\ref{g04-main-a:power} and Theorem~\ref{cor:sparse-power}.
In the common-mean model \eqref{eq:sparse-model}, write
$Y_{ij}=\epsilon_{ij}/\sigma_j$ and $\bar\epsilon_j=n^{-1}\sum_i\epsilon_{ij}$.
Let $S_j=\sum_i(X_{ij}-\bar X_j)^2$ and $\widehat\sigma_{j,n}^2=S_j/n$.
We use $T_j(\theta)$ and $M(\theta)$ from \eqref{eq:sparse-statistic} and
$M_n^*$ and $\widehat c_{1-\alpha}$ from \eqref{eq:sparse-bootstrap}.

\begin{lemma}
\label{s4-lem:inversion}
Put $U_{j,n}(\theta)=\sqrt n(\bar X_j-\theta_j)/\widehat\sigma_{j,n}$. If $S_j=0$, take $U_{j,n}(\theta)=0$ when $\bar X_j=\theta_j$ and $U_{j,n}(\theta)=\pm\infty$ according to the sign of $\bar X_j-\theta_j$ otherwise. Then
\begin{equation}\label{s4-eq:student-conversion}
 T_j(\theta)=g_n\bigl(U_{j,n}(\theta)\bigr),\qquad
 g_n(t)=\frac{t}{\sqrt{1+t^2/n}},\qquad g_n(\pm\infty)=\pm\sqrt n.
\end{equation}
For $0\le c<\sqrt n$, let $h_n(c)=c/\sqrt{1-c^2/n}$ and
$w_j(c)=\sqrt{S_j}\,h_n(c)/n$. We have
\[
 M(\theta)>c\quad\Longleftrightarrow\quad
 \max_{j\le p}|U_{j,n}(\theta)|>h_n(c).
\]
For any $c\ge0$ common to all candidates $\theta$,
the nonrejection set is
\begin{equation}\label{s4-eq:confidence-inversion}
 \mathcal C(c)=\{\theta:M(\theta)\le c\}=
 \begin{cases}
 \displaystyle\prod_{j=1}^p[\bar X_j-w_j(c),\bar X_j+w_j(c)],
       &0\le c<\sqrt n,\\
 \R^p, &c\ge\sqrt n.
 \end{cases}
\end{equation}
\end{lemma}

\begin{proof}
Fix $j$ and write $d_j=\bar X_j-\theta_j$. Since
$\sum_i(X_{ij}-\bar X_j)=0$, expanding the denominator in
\eqref{eq:sparse-statistic} gives
\[
 \sum_i(X_{ij}-\theta_j)^2
 =S_j+2d_j\sum_i(X_{ij}-\bar X_j)+nd_j^2=S_j+nd_j^2.
\]
The numerator is $nd_j$. For $S_j>0$, division by $\sqrt{S_j}$ gives
\[
 T_j(\theta)=\frac{nd_j}{\sqrt{S_j+nd_j^2}}
 =\frac{nd_j/\sqrt{S_j}}{\sqrt{1+nd_j^2/S_j}}
 =g_n\bigl(U_{j,n}(\theta)\bigr).
\]
If $S_j=0$, the same identity follows from the endpoint values in
\eqref{s4-eq:student-conversion}. The function $g_n$ is odd and
$g_n'(t)=(1+t^2/n)^{-3/2}>0$. Solving $g_n(t)=c$ for $t\ge0$
gives $t^2(1-c^2/n)=c^2$, and hence $t=h_n(c)$ for $c<\sqrt n$.
Applying this inverse to $c$ and using the monotonicity of $g_n$, including at the endpoints, proves the equivalence
of the two rejection events.
For $0\le c<\sqrt n$, the coordinate nonrejection condition is
\begin{align*}
 |T_j(\theta)|\le c
 &\quad\Longleftrightarrow\quad n^2d_j^2\le c^2(S_j+nd_j^2)\\
 &\quad\Longleftrightarrow\quad n(n-c^2)d_j^2\le c^2S_j
 \quad\Longleftrightarrow\quad |d_j|\le w_j(c).
\end{align*}
Intersecting over $j$ gives the closed intervals in
\eqref{s4-eq:confidence-inversion}, including their endpoints.
For $c\ge\sqrt n$, Cauchy--Schwarz gives
$|\sum_i(X_{ij}-\theta_j)|^2\le n\sum_i(X_{ij}-\theta_j)^2$ for every
$j$ and $\theta$. Thus $M(\theta)\le\sqrt n\le c$, which proves the
second branch of \eqref{s4-eq:confidence-inversion}.
\end{proof}

\subsection{Proof of Proposition~\ref{g04-main-a:simultaneous}}
\begin{proof}
In \eqref{eq:sparse-model}, put $Y_{ij}=\epsilon_{ij}/\sigma_j$ and
$\bar Y_j=n^{-1}\sum_iY_{ij}$. Since $\sigma_j>0$,
\begin{equation}\label{s4-eq:translation}
 M(\mu)=\max_{j\le p}\frac{|\sum_iY_{ij}|}{(\sum_iY_{ij}^2)^{1/2}},
 \qquad X_{ij}-\bar X_j=\sigma_j(Y_{ij}-\bar Y_j).
\end{equation}
By the second identity, $\sigma_j$ cancels between the numerator and
the denominator of each coordinate in \eqref{eq:sparse-bootstrap}.
Thus \eqref{s4-eq:translation} shows that the statistic and its random
critical value coincide with those computed from $Y_1,\ldots,Y_n$.
Under either set of conditions in Theorem~\ref{thm:calibration}, \eqref{eq:calibration-rate} applied to the $Y_i$ gives, with $\alpha=\alpha_n$,
\begin{equation}\label{s4-eq:size-before-optimization}
 \biggl|\frac{\Pp_\mu\{M(\mu)>\widehat c_{1-\alpha}\}}{\alpha}-1\biggr|
 \le Ce_{n,\alpha}.
\end{equation}

At $\mu=\mu^0$, the event in \eqref{s4-eq:size-before-optimization} is
$\{\varphi_{n,\alpha}(\mu^0)=1\}$. For arbitrary $\mu$,
\eqref{s4-eq:confidence-inversion} gives
$\{M(\mu)>\widehat c_{1-\alpha}\}=\{\mu\notin\mathcal C(\widehat c_{1-\alpha})\}$.
This proves both relative error bounds.
If $j\in\widehat{\mathcal S}_\alpha\cap\mathcal H_0(\mu)$, its interval excludes
$\mu_j^0=\mu_j$. Hence, by \eqref{s4-eq:size-before-optimization},
\[
 \Pp_\mu\{\widehat{\mathcal S}_\alpha\cap\mathcal H_0(\mu)\ne\varnothing\}
 \le\Pp_\mu\{\mu\notin\mathcal C(\widehat c_{1-\alpha})\}
 \le\alpha(1+Ce_{n,\alpha}).
\]

\end{proof}

\subsection{Proof of Proposition~\ref{g04-main-a:power}}
\begin{proof}
For $0<\alpha<1$, put $b=b_{p,\alpha}=\sqrt{2\log(2p/\alpha)}$ as in
\eqref{eq:sparse-critical-upper}. Conditional on the observations, $T_{n,j}^*=0$ if $S_j=0$.
If $S_j>0$, the squared coefficients of the independent standard normal multipliers in \eqref{eq:boot-centered} sum to one, so $T_{n,j}^*$ is conditionally standard normal. For $x\ge0$, the union bound gives
\[
 \cstar(M_n^*>x)\le\sum_{j:S_j>0}\cstar(|T_{n,j}^*|>x)
 \le 2p\bPhi(x)\le2pe^{-x^2/2}.
\]
At $x=b$, the last bound equals $\alpha$. Thus $\cstar(M_n^*\le b)\ge1-\alpha$.
By \eqref{eq:sparse-bootstrap}, it follows that for every sample,
\begin{equation}\label{s4-eq:critical-upper}
 \widehat c_{1-\alpha}\le b.
\end{equation}

Now assume that $b<\sqrt n$ and fix a coordinate $j$ satisfying
\begin{equation}\label{s4-eq:power-signal}
 \Delta_j=\sqrt n|\mu_j-\mu_j^0|/\sigma_j>a+\sqrt{1+v}\,h_n(b).
\end{equation}
Since the errors in \eqref{eq:sparse-model} are centered and independent across observations,
\[
 \Var\biggl(\frac{\sqrt n\,\bar\epsilon_j}{\sigma_j}\biggr)
 =\frac{1}{n\sigma_j^2}\sum_i\E\epsilon_{ij}^2=1.
\]
Thus Chebyshev's inequality gives $\Pp(\sqrt n\,|\bar\epsilon_j|>a\sigma_j)\le a^{-2}$. To bound the empirical variance, put $q=r/2$ and $V_i=Y_{ij}^2$. We have
$n^{-1}\sum_i\E V_i=1$. Since $X_{ij}-\bar X_j=\epsilon_{ij}-\bar\epsilon_j$,
\[
 \frac{\widehat\sigma_{j,n}^2}{\sigma_j^2}
 =\frac1n\sum_i V_i-\biggl(\frac{\bar\epsilon_j}{\sigma_j}\biggr)^2
 \le\frac1n\sum_i V_i.
\]
Independently of the sample, draw i.i.d.\ Rademacher variables $\eta_i$
and write $\E_\eta$ for expectation over these signs. Apply
\eqref{s3-eq:symmetrization} in the proof of Lemma~\ref{s3-lem:finite-moment}
to the random variables $V_i$ with exponent $q$. Since $q\le2$,
\begin{align*}
 \E\biggl|\sum_i(V_i-\E V_i)\biggr|^q
 &\le 2^q\E\E_\eta\biggl|\sum_i\eta_iV_i\biggr|^q
 \le 2^q\E\biggl(\E_\eta\biggl|\sum_i\eta_iV_i\biggr|^2\biggr)^{q/2}\\
 &=2^q\E\biggl(\sum_iV_i^2\biggr)^{q/2}
 \le 2^q\sum_i\E|V_i|^q\le2^qnK.
\end{align*}
The last two inequalities use $q/2\le1$ and
$\E|V_i|^q=\E|Y_{ij}|^r\le K$ from \eqref{ass:marginal}.
Markov's inequality therefore yields
\[
 \Pp\biggl(\frac{\widehat\sigma_{j,n}^2}{\sigma_j^2}>1+v\biggr)
 \le\Pp\biggl(\sum_i(V_i-\E V_i)>nv\biggr)
 \le\frac{2^qnK}{(nv)^q}.
\]
Combining the two inequalities gives, for $a,v>0$,
\begin{equation}\label{s4-eq:coordinate-tails}
 \Pp\biggl(\frac{\sqrt n\,|\bar\epsilon_j|}{\sigma_j}>a\biggr)\le a^{-2},\qquad
 \Pp\biggl(\frac{\widehat\sigma_{j,n}^2}{\sigma_j^2}>1+v\biggr)
 \le 2^{r/2}K n^{-s_r}v^{-r/2}.
\end{equation}

On $D_j=\{\sqrt n|\bar\epsilon_j|\le a\sigma_j,\
\widehat\sigma_{j,n}^2\le(1+v)\sigma_j^2\}$, we have
\[
 \sqrt n|\bar X_j-\mu_j^0|
 \ge\sigma_j(\Delta_j-a)
 >\sigma_j\sqrt{1+v}\,h_n(b)
 \ge\widehat\sigma_{j,n}h_n(\widehat c_{1-\alpha}),
\]
where the last inequality uses \eqref{s4-eq:critical-upper} and the monotonicity of $h_n$ on $[0,\sqrt n)$. Since $\widehat\sigma_{j,n}=\sqrt{S_j/n}$, division by $\sqrt n$ shows that the interval in \eqref{s4-eq:confidence-inversion} excludes $\mu_j^0$, even if $S_j=0$.
Thus $D_j\subseteq\{j\in\widehat{\mathcal S}_\alpha\}\subseteq\{\varphi_{n,\alpha}(\mu^0)=1\}$. By \eqref{s4-eq:coordinate-tails},
\begin{equation}\label{s4-eq:power-bound}
 \Pp_\mu(j\in\widehat{\mathcal S}_\alpha)\ge1-\Pp(D_j^c)
 \ge1-a^{-2}-2^{r/2}K n^{-s_r}v^{-r/2}.
\end{equation}
If \eqref{s4-eq:power-signal} holds on a set $\mathcal S$ of size $s_0$,
then $\Pp_\mu(\mathcal S\nsubseteq\widehat{\mathcal S}_\alpha)
\le\sum_{j\in\mathcal S}\Pp(D_j^c)
\le s_0(a^{-2}+2^{r/2}K n^{-s_r}v^{-r/2})$.

For the consistency assertion, take $\alpha=\alpha_n$ and $b=b_{p,\alpha_n}$.
Under \eqref{eq:sparse-single-consistency}, $b\to\infty$ and $b^2/n\to0$.
For a coordinate attaining $\max_j\Delta_j$, take $a=\eta b/3$ and $v=n^{-s_r/r}$. Then
\[
 \frac{a+\sqrt{1+v}\,h_n(b)}b
 =\eta/3+\sqrt{(1+v)/(1-b^2/n)}\to1+\eta/3<1+\eta ,
\]
so \eqref{s4-eq:power-signal} holds eventually. In
\eqref{s4-eq:power-bound}, $a^{-2}\to0$ and $n^{-s_r}v^{-r/2}=n^{-s_r/2}\to0$, proving consistency.

For the expected half-widths, take any $0<\alpha<1$ with $b=b_{p,\alpha}<\sqrt n$.
By \eqref{s4-eq:critical-upper} and \eqref{s4-eq:confidence-inversion},
\begin{equation}\label{s4-eq:samplewise-width}
 w_j(\widehat c_{1-\alpha})
 =\frac{\sqrt{S_j}}n h_n(\widehat c_{1-\alpha})
 \le\frac{\sqrt{S_j}}n h_n(b).
\end{equation}
Independence and centering of the errors give
$\E\bar\epsilon_j^2=n^{-2}\sum_i\E\epsilon_{ij}^2=\sigma_j^2/n$.
Hence $\E S_j=\sum_i\E\epsilon_{ij}^2-n\E\bar\epsilon_j^2=(n-1)\sigma_j^2$.
Taking expectations in \eqref{s4-eq:samplewise-width} and applying Jensen's inequality gives
\[
 \E_\mu w_j(\widehat c_{1-\alpha})
 \le n^{-1}h_n(b)\E\sqrt{S_j}
 \le n^{-1}h_n(b)\sqrt{\E S_j}
 =\frac{\sigma_j\sqrt{n-1}}n h_n(b).
\]

For the last assertion, assume only the conditions of Proposition~\ref{g04-main-a:simultaneous}
and take $\alpha=\alpha_n$ and $b=b_{p,\alpha_n}$.
Either set of conditions implies $A_{n,r}\to0$ and $b^r/n^{s_r}\to0$.
Hence $d_{n,r}\ell_p=A_{n,r}^{2/r}\to0$ and $b^2/n\to0$,
so $\ell_p\le n$ and $b<\sqrt n$ for all sufficiently large $n$.
For $t\ge1$, let $D(t)=\{\norm{\widehat\Sigma_n-R_n}_{\max}\le t^{2/r}d_{n,r}\}$ for the matrix
in \eqref{s3-eq:empirical-covariances} computed from the $Y_i$.
Equation~\eqref{s3-eq:covariance-event} gives $\Pp(D(t)^c)\le C_r/t$.
On $D(t)$, $S_j/(n\sigma_j^2)=(\widehat\Sigma_n)_{jj}\le1+t^{2/r}d_{n,r}$,
so \eqref{s4-eq:samplewise-width} gives
\[
 \max_{j\le p}\frac{\sqrt n\,w_j(\widehat c_{1-\alpha})}{\sigma_j b}
 \le\sqrt{\frac{1+t^{2/r}d_{n,r}}{1-b^2/n}} .
\]
Take $t=d_{n,r}^{-r/4}$. Then $t^{2/r}d_{n,r}=\sqrt{d_{n,r}}\to0$
and $\Pp(D(t)^c)\le C_r/t\to0$. Since $b^2/n\to0$, it follows that
$\max_{j\le p}\sqrt n\,w_j(\widehat c_{1-\alpha})/(\sigma_j b)\le1+o_{\Pp}(1)$.
\end{proof}

\subsection{Proof of Example~\ref{ex:sparse-minimax}}
\label{app:s4-heavy-tail-one-sparse}
\begin{proof}
Write $Y_i=D_\sigma^{-1}(X_i-\mu)=a_iA_i Z_i$ and $L=L_{n,p}$.
By the definition of $\mathfrak P_{n,p}$ in Example~\ref{ex:sparse-minimax},
\begin{equation}\label{s4-eq:amplitude-tail}
 \E A_i^2=1,\qquad \Pp(A_i>x)\le C_Ax^{-\nu}\quad(x>0).
\end{equation}
Independence of $A_i$ and $Z_i$ gives $\E Y_i=0$ and
$n^{-1}\sum_i\E(Y_iY_i^\top)=n^{-1}\sum_i a_i^2R=R$. Since $r<\nu$,
integration of \eqref{s4-eq:amplitude-tail} gives
\[
 \E A_i^r\le 1+rC_A\int_1^\infty x^{r-1-\nu}\,dx
 =1+\frac{rC_A}{\nu-r}.
\]
To bound $\E\norm{Z_i}_\infty^r$, take $m=\lceil\max(2,\log p)\rceil$.
Each coordinate is standard normal, so
\[
 (\E\norm{Z_i}_\infty^r)^{1/r}
 \le\biggl(\sum_{j=1}^p\E |Z_{ij}|^{2m}\biggr)^{1/(2m)}
 =\{p(2m-1)!!\}^{1/(2m)}
 \le p^{1/(2m)}\sqrt{2m}\le C\sqrt{\ell_p}.
\]
Consequently, $\max_{i,j}\E|Y_{ij}|^r\le K$ and
$\max_i\E\norm{Y_i}_\infty^r\le C\ell_p^{r/2}$, with constants
depending only on $r,\nu,A_0,C_A$. Taking $B_n^r=C\ell_p^{r/2}$
in \eqref{ass:envelope} gives
\begin{equation}\label{s4-eq:minimax-rates}
 D_{n,r}\le C n^{-s_r}\ell_p^{3r/2-1}L^{r/2},
 \qquad H_{n,r}(u)=n^{-s_r}(1+u)^r .
\end{equation}

The choice $a_i=A_i=1$ gives the Gaussian submodel. For the Pareto
example, put $c_\nu=\sqrt{(\nu-2)/\nu}$ and $A_i=c_\nu V_i$, where
$\Pp(V_i>x)=x^{-\nu}$ for $x\ge1$. Then
$\E A_i^2=c_\nu^2\nu/(\nu-2)=1$ and
$\Pp(A_i>x)=\min\{1,(c_\nu/x)^\nu\}\le x^{-\nu}$.
Moreover, $\E V_i^4=\nu\int_1^\infty x^{3-\nu}\,dx=\infty$.
Hence $\E|Y_{ij}|^4=a_i^4c_\nu^4\E V_i^4\E|Z_{ij}|^4=\infty$
for every row with $a_i>0$. Since $\sigma_j>0$ and
$|Y_{ij}|^4\le8\sigma_j^{-4}(|X_{ij}|^4+|\mu_j|^4)$,
$\E|X_{ij}|^4=\infty$ as well.

Fix $P\in\mathfrak P_{n,p}^{\,0}$, put $\alpha=\alpha_n$ and take
$u=\sqrt{2\log(4p/\alpha)}$ as in \eqref{eq:calibration-threshold}.
By the moment bounds and Theorem~\ref{thm:calibration}, the relative
size bound holds uniformly under either set of conditions. In
particular, for $\alpha=n^{-a}$ with fixed $a>0$ and either dimension
range, $L\asymp\ell_p$ and $u=O(\sqrt{\ell_p})$. Hence
$J_{n,r}(u)\le C n^{-s_r}\ell_p^{2r-1}$. Taking the power $1/(r+1)$
and substituting $\ell_p\asymp\log n$ or $\ell_p\asymp n^d$ gives
the two rates in Example~\ref{ex:sparse-minimax}, even when $\rho_0=1$.

For $\rho_0<1$, \eqref{s4-eq:minimax-rates} also gives
$D_{n,r}+H_{n,r}(u)=o(1)$ in both dimension
ranges whenever $\log(1/\alpha)=o(n^{1-2/r})$. Theorem~\ref{thm:calibration}(ii)
then gives the last assertion of Example~\ref{ex:sparse-minimax}.
\end{proof}

\subsection{Proof of Theorem~\ref{thm:one-sparse}}
\begin{proof}
Write $\alpha=\alpha_n$ and $u=\sqrt{2\log(4p/\alpha)}$.
We begin with the first limit in \eqref{eq:sparse-minimax-bounds}.
In both cases of \eqref{eq:calibration-conditions}, $u^r/n^{s_r}\to0$.
Since $\alpha\to0$,
$L_*=\log(p/\alpha)\to\infty$ and $L_*=o(n^{1-2/r})$.
For $b=b_{p,\alpha}=\sqrt{2(L_*+\log2)}$ in
\eqref{eq:sparse-critical-upper}, we have $b^2/n\to0$ and
\[
 \frac{h_n(b)}{\sqrt{2L_*}}
 =\sqrt{1+\frac{\log2}{L_*}}\,(1-b^2/n)^{-1/2}\to1 .
\]
Fix $0<\eta<1$ and put $a_1=(\eta/2)\sqrt{2L_*}$ and
$v_1=n^{-s_r/r}$. Then
\[
 \frac{a_1+\sqrt{1+v_1}\,h_n(b)}{\sqrt{2L_*}}
 \to 1+\eta/2<1+\eta .
\]
Every $P\in\mathcal A_n((1+\eta)\sqrt{2L_*})$ therefore satisfies
\eqref{eq:sparse-finite-power-condition} in its signal coordinate
for all sufficiently large $n$. By \eqref{eq:sparse-finite-power}, this implies
\[
 \inf_{P\in\mathcal A_n((1+\eta)\sqrt{2L_*})}
 \E_P\varphi_{n,\alpha}(\mu^0)
 \ge1-\frac{2}{\eta^2L_*}-2^{r/2}K n^{-s_r/2}\to1 .
\]

For the second limit in \eqref{eq:sparse-minimax-bounds}, set $t=(1-\eta)\sqrt{2L_*}$ and restrict attention to the Gaussian submodel
$a_i=A_i=1$, $D_\sigma=R=I_p$. Let $P_0$ have mean $\mu^0$ and
let $P_j$ have mean $\mu^0+t\boldsymbol e_j/\sqrt n$, where
$\boldsymbol e_j$ is the $j$th coordinate vector.
Under $P_0$, the variables $G_j=\sqrt n(\bar X_j-\mu_j^0)$ are independent
standard normals. The likelihood ratios for the entire sample satisfy
\begin{equation}\label{s4-eq:minimax-likelihood}
 L_j=\frac{dP_j}{dP_0}=e^{tG_j-t^2/2},\qquad
 \E_0 L_j=1,\qquad \E_0 L_j^q=e^{q(q-1)t^2/2}.
\end{equation}
Choose $1<q\le2$ with $q<(1-\eta)^{-2}$ and put
$\bar L=p^{-1}\sum_j L_j$. Applying \eqref{s3-eq:finite-q} in
dimension one to the $p$ independent variables $L_j$ gives
\[
 \E_0|\bar L-1|^q
 \le C_q p^{-q}\sum_j\E_0 L_j^q
 =C_q p^{1-q}e^{q(q-1)t^2/2}.
\]
For any $\psi\in\mathcal T_n(C_0\alpha)$, we have
$\E_0\psi^{q/(q-1)}\le\E_0\psi\le C_0\alpha$ since $0\le\psi\le1$.
By H\"older's inequality and \eqref{s4-eq:minimax-likelihood},
\begin{align*}
 \frac1p\sum_{j=1}^p\E_{P_j}\psi
 &=\E_0(\bar L\psi)
 \le C_0\alpha+(\E_0|\bar L-1|^q)^{1/q}
                   (\E_0\psi^{q/(q-1)})^{1-1/q}\\
 &\le C_0\alpha+C_{q,C_0}(\alpha/p)^{(q-1)/q}e^{(q-1)t^2/2}\\
 &=C_0\alpha+C_{q,C_0}
   \exp\bigl[-(q-1)\{1/q-(1-\eta)^2\}L_*\bigr]\to0 .
\end{align*}
Here $\alpha\to0$ and $1/q>(1-\eta)^2$. Each $P_j$ belongs to $\mathcal A_n(t)$, so
$\inf_{P\in\mathcal A_n(t)}\E_P\psi\le p^{-1}\sum_j\E_{P_j}\psi \to 0$.
The bound on the average power in the preceding display is independent of $\psi$ and hence also
bounds the supremum in the second line of \eqref{eq:sparse-minimax-bounds}.
Dividing $\sqrt{2L_*}$ by $\sqrt n$ gives the boundary
$\sqrt{2\log(p/\alpha_n)/n}$ on the scale $|\mu_j-\mu_j^0|/\sigma_j$.
\end{proof}

\subsection{Gaussian reference maxima for sparse signal detection}

For Theorem~\ref{cor:sparse-power}, we need to bound the maximum over all $p$ Gaussian coordinates from above and the signed maximum over the signal coordinates from below.

\begin{lemma}\label{s4-lem:factor-reference}
Let $p\to\infty$, $a_p=\sqrt{2\log p}$, $\kappa=1-\beta\in(0,1)$ and
$k=\lfloor p^\kappa\rfloor$. Fix $0<\tau\le1$. As in
\eqref{eq:sparse-covariance-class} and \eqref{eq:sparse-correlation-graph},
assume that, for a deterministic $\gamma_n\downarrow0$,
\begin{align}
 R_n&=Q_n+\tau^2\Gamma_n,\quad Q_n,\Gamma_n\succeq0,\quad
 (Q_n)_{jj}=1-\tau^2,\quad (\Gamma_n)_{jj}=1,
 \label{s4-eq:population-decomposition}\\
 \omega_n&=\E\norm{Z^{Q_n}}_\infty=o(a_p),
 \label{s4-eq:small-component}\\
 d_n&=\max_{j\le p}\#\{l\ne j:|(\Gamma_n)_{jl}|>\gamma_n\},
 \qquad \log(d_n+1)=o(\log p).
 \label{s4-eq:residual-graph}
\end{align}
For each fixed $\eta>0$,
\begin{equation}\label{s4-eq:reference-upper}
 \Pp\bigl(\norm{Z^{R_n}}_\infty>(\tau+\eta)a_p\bigr)\to0.
\end{equation}
For each deterministic $\mathcal S\subseteq\{1,\ldots,p\}$ of size $k$,
one can choose a deterministic $J=J(\mathcal S)\subseteq\mathcal S$ such that
\begin{equation}\label{s4-eq:weak-subset-size}
 |J|\ge k/(d_n+1),\qquad |(\Gamma_n)_{jl}|\le\gamma_n
 \quad(j,l\in J,\ j\ne l).
\end{equation}
For this choice of $J(\mathcal S)$ and each fixed $0<\eta<\tau\sqrt\kappa$,
\begin{equation}\label{s4-eq:reference-signal-lower}
 \sup_{|\mathcal S|=k}\ \sup_{s\in\{-1,1\}^{J(\mathcal S)}}
 \Pp\Bigl(\max_{j\in J(\mathcal S)}s_j Z^{R_n}_j
                 \le(\tau\sqrt\kappa-\eta)a_p\Bigr)\to0.
\end{equation}
For a class $\mathcal C_n$ of triples $(Q_n,\Gamma_n,\gamma_n)$,
\eqref{s4-eq:reference-upper} and \eqref{s4-eq:reference-signal-lower}
also hold with a supremum over $\mathcal C_n$ if
\[
 \sup_{(Q_n,\Gamma_n,\gamma_n)\in\mathcal C_n}
 \biggl(\frac{\omega_n}{a_p}+\gamma_n+\frac{\log(d_n+1)}{\log p}\biggr)\to0 .
\]
\end{lemma}

\begin{proof}
\textit{Step 1. Bound the full maximum.}
Take independent $U\sim N(0,Q_n)$ and $W\sim N(0,\Gamma_n)$.
By \eqref{s4-eq:population-decomposition}, $U+\tau W$ has the law of
$Z^{R_n}$. Since $\E\norm U_\infty=\omega_n$ and every $W_j$ is standard
normal, Markov's inequality and the union bound give
\begin{align}
 \Pp\bigl(\norm{U+\tau W}_\infty>(\tau+\eta)a_p\bigr)
 &\le\Pp(\norm U_\infty>\eta a_p/2)
   +\Pp\bigl(\norm W_\infty>(1+\eta/(2\tau))a_p\bigr)\notag\\
 &\le \frac{2\omega_n}{\eta a_p}+2p^{1-(1+\eta/(2\tau))^2}.
 \label{s4-eq:ref-full-bound}
\end{align}
Since $\omega_n/a_p\to0$ in \eqref{s4-eq:small-component}, this proves
\eqref{s4-eq:reference-upper}.

\textit{Step 2. Choose $J(\mathcal S)$ and compare the signed coordinates.}
We start with $\mathcal S$. At each step, we retain its smallest remaining
index $j$ and then remove $j$ and all remaining indices $l$ with
$|(\Gamma_n)_{jl}|>\gamma_n$. By \eqref{s4-eq:residual-graph}, each
step removes at most $d_n+1$ indices. Thus we can stop after retaining
$m=\lceil k/(d_n+1)\rceil$ indices. Their set $J(\mathcal S)$ satisfies
\eqref{s4-eq:weak-subset-size} and
\[
 \log k-\log(d_n+1)\le\log m\le\log k .
\]
For every $s\in\{-1,1\}^J$ and distinct $j,l\in J$,
$\E[(s_jW_j)(s_lW_l)]=s_js_l(\Gamma_n)_{jl}\le\gamma_n$.
Let $g_0,g_1,\ldots,g_m$ be independent standard normals and put
$G_m=\max_{1\le h\le m}g_h$. The variables
$\sqrt{\gamma_n}g_0+\sqrt{1-\gamma_n}g_h$, $1\le h\le m$, have
unit variance and pairwise covariance $\gamma_n$ for all large $n$.
Slepian's inequality~\cite{slepian1962} therefore gives, for $v\in\R$,
\begin{equation}\label{s4-eq:slepian-residual}
 \Pp\Bigl(\max_{j\in J}s_jW_j\le v\Bigr)
 \le\Pp\bigl(\sqrt{1-\gamma_n}G_m+\sqrt{\gamma_n}g_0\le v\bigr).
\end{equation}

\textit{Step 3. Bound the probability in \eqref{s4-eq:reference-signal-lower}.}
Put $h=\eta/(8\tau)$ and $b=\sqrt\kappa-2h$. Then $0<b<\sqrt\kappa$
and $b\sqrt{1-\gamma_n}\ge b-h$ for all large $n$. If $G_m>ba_p$
and $\sqrt{\gamma_n}|g_0|\le h a_p$, we have
$\sqrt{1-\gamma_n}G_m+\sqrt{\gamma_n}g_0>(\sqrt\kappa-4h)a_p$.
On $\{\norm U_\infty\le\eta a_p/2\}$ we also have
\[
 \max_{j\in J}s_j(U_j+\tau W_j)
 \ge \tau\max_{j\in J}s_jW_j-\eta a_p/2 .
\]
Since $4h=\eta/(2\tau)$, \eqref{s4-eq:slepian-residual} and Chebyshev's
inequality now give
\begin{align}
 \Pp\Bigl(\max_{j\in J}s_j Z_j^{R_n}\le(\tau\sqrt\kappa-\eta)a_p\Bigr)
 &\le \frac{2\omega_n}{\eta a_p}+\Pp(G_m\le ba_p)
                  +\Pp(\sqrt{\gamma_n}|g_0|>ha_p)\notag\\
 &\le \frac{2\omega_n}{\eta a_p}
       +\exp\{-m\bPhi(ba_p)\}+\frac{\gamma_n}{h^2 a_p^2}.
 \label{s4-eq:ref-signed-bound}
\end{align}
Here $\Pp(G_m\le ba_p)=(1-\bPhi(ba_p))^m$. By \eqref{eq:hazard-shift} and $m\ge k/(d_n+1)$,
\[
 m\bPhi(ba_p)\ge \frac{c k p^{-b^2}}{(d_n+1)(1+ba_p)}\to\infty ,
\]
since $\log k/\log p\to\kappa>b^2$ and
$\log(d_n+1)/\log p\to0$ in \eqref{s4-eq:residual-graph}.
The bound in \eqref{s4-eq:ref-signed-bound} is independent of $\mathcal S$ and $s$ and tends to zero, proving
\eqref{s4-eq:reference-signal-lower}. For the uniform assertion, in both
\eqref{s4-eq:ref-full-bound} and \eqref{s4-eq:ref-signed-bound}, the
first term is bounded by $2\sup_{\mathcal C_n}(\omega_n/a_p)/\eta$.
The lower bound for $m\bPhi(ba_p)$ still diverges when $d_n+1$ is
replaced by $p^{\sup_{\mathcal C_n}\log(d_n+1)/\log p}$, and
$\sup_{\mathcal C_n}\gamma_n\to0$ gives $b\sqrt{1-\gamma_n}\ge b-h$
throughout $\mathcal C_n$ for all large $n$.
\end{proof}

\subsection{Proof of Theorem~\ref{cor:sparse-power}}
\begin{proof}
Put $a_p=\sqrt{2\log p}$, $\kappa=1-\beta$ and $k=\lfloor p^\kappa\rfloor$.

\textit{Step 1. Compare the signed maxima and bound the critical value.}
For each nonempty deterministic $J\subseteq\{1,\ldots,p\}$ and each
$s\in\{-1,1\}^J$, put
\begin{equation}\label{s4-eq:signed-maxima}
 T_{j,n}^{\epsilon,s}
 =\frac{s_j\sum_iY_{ij}}{\bigl(\sum_iY_{ij}^2\bigr)^{1/2}},
 \qquad N_{J,s}=\max_{j\in J}T_{j,n}^{\epsilon,s},\qquad
 q_{J,s}(x)=\Pp\Bigl(\max_{j\in J}s_jZ_j^{R_n}>x\Bigr),
\end{equation}
where $Y_{ij}=\epsilon_{ij}/\sigma_j$ as in \eqref{s4-eq:translation}.
Put $d=|J|$ and $W_i=(s_jY_{ij}:j\in J)^\top$. These rows are independent and centered, with
$n^{-1}\sum_i\E(W_iW_i^\top)=(s_js_l(R_n)_{jl})_{j,l\in J}$,
the covariance matrix of $(s_j Z_j^{R_n}:j\in J)^\top$.
Since $\norm{W_i}_\infty\le\norm{Y_i}_\infty$, \eqref{ass:envelope} holds with the same $B_n$ for every such $J,s$.

For each fixed $A>0$, \eqref{eq:sparse-noise-conditions} gives
\begin{equation}\label{s4-eq:dimension-consequences}
 n^{-s_r}\ell_p^{3r/2-1}\le \lambda_n\to0,\qquad
 J_{n,r}((A+1)a_p)\le C_A\lambda_n.
\end{equation}
Apply the one-sided version of Lemma~\ref{cor:local-sharp}
proved in Subsection~\ref{app:deterministic} to $W_i$. Since $\ell_d\le\ell_p$,
\begin{equation}\label{s4-eq:signed-transfer}
 \sup_{\substack{\varnothing\ne J\subseteq\{1,\ldots,p\}\\ s\in\{-1,1\}^J}}
 \ \sup_{0\le x\le Aa_p}
 \biggl|\frac{\Pp(N_{J,s}>x)}{q_{J,s}(x)}-1\biggr|
 \le C_A\lambda_n^{1/(r+1)}.
\end{equation}
All bounds are uniform since the moment constants are unchanged.
For the rest of the proof, take $A=1$ and set
$e_n=C_1\lambda_n^{1/(r+1)}\to0$.

Write $\widetilde V_j=n^{-1}\sum_iY_{ij}^2$ and
$V_j=n^{-1}\sum_i(Y_{ij}-\bar Y_j)^2$. By \eqref{eq:sparse-noise-conditions} and \eqref{s4-eq:power-rate-relations},
$\lambda_n\to0$ and $\ell_p\le n$ for all large $n$. Take
$t=\lambda_n^{-1/2}$ and define
\begin{equation}\label{s4-eq:power-variance-event}
 \mathcal V_n=\bigl\{\max_j\max(|\widetilde V_j-1|,|V_j-1|)\le v_n\bigr\},
 \qquad v_n=t^{2/r}d_{n,r}=\lambda_n^{1/r}/\ell_p^2.
\end{equation}
By \eqref{s3-eq:covariance-event}, with probability at least $1-C/t$ both
$\widetilde\Sigma_n$ and $\widehat\Sigma_n$ differ from $R_n$ by at most $v_n$ in the maximum norm.
Their diagonals are $(\widetilde V_j)_{j\le p}$ and $(V_j)_{j\le p}$, so $\mathcal V_n$ holds on this event.
For large $n$, $v_n\le1/2$. On the same event, \eqref{s3-eq:correlation-lipschitz} implies that $\widehat\Sigma_n$ has positive diagonal and $\norm{\widehat R_n-R_n}_{\max}\le6v_n$.
Thus \eqref{s4-eq:translation} and \eqref{eq:bf-multiplier-law} give $\cstar(M_n^*>x)=Q_{\widehat R_n}(x)$.
Since $v_n\ell_p(1+2a_p)^2\le C\lambda_n^{1/r}=o(1)$, Lemma~\ref{lem:comparison} for absolute maxima implies that the event
\begin{equation}\label{s4-eq:power-bootstrap-event}
 \mathcal E_n=
 \biggl\{\sup_{0\le x\le2a_p}
 \biggl|\frac{\cstar(M_n^*>x)}{q_n(x)}-1\biggr|
 \le C\lambda_n^{1/(2r)}\biggr\}
\end{equation}
also holds. In particular, $\Pp\{(\mathcal V_n\cap\mathcal E_n)^c\}\le C/t$.
Fix $0<\eta<\tau$. At $x=(\tau+\eta)a_p<2a_p$,
\eqref{s4-eq:reference-upper} gives $q_n(x)\to0$.
Since $\alpha>0$ is fixed, \eqref{s4-eq:power-bootstrap-event} gives
$\cstar(M_n^*>x)<\alpha$ on $\mathcal E_n$ for all large $n$, so
$\widehat c_{1-\alpha}\le x$ by \eqref{eq:sparse-bootstrap}.
By \eqref{s4-eq:dimension-consequences}, $\ell_p=o(n^{s_r/(3r/2-1)})$, so $a_p^2/n\to0$.
Thus $x<\sqrt n$ for all large $n$, and on $\mathcal E_n$ we have
\begin{equation}\label{s4-eq:student-critical-leading}
 \frac{h_n(\widehat c_{1-\alpha})}{a_p}
 \le \frac{\tau+\eta}{\sqrt{1-(\tau+\eta)^2a_p^2/n}}
 =\tau+\eta+o(1).
\end{equation}

For the lower bound, choose $0<\beta'<1$ so small that
$\tau\sqrt{1-\beta'}>\tau-\eta/2$. Applying
\eqref{s4-eq:reference-signal-lower} with $\beta'$ in place of
$\beta$, $\eta/2$ in place of $\eta$ and all signs positive gives
$q_n((\tau-\eta)a_p)\to1$. By \eqref{s4-eq:power-bootstrap-event},
$\widehat c_{1-\alpha}\ge(\tau-\eta)a_p$ with probability tending to one.
Together these bounds give $\widehat c_{1-\alpha}/a_p\to\tau$
in probability. Since $\widehat c_{1-\alpha}\le b_{p,\alpha}
=O(a_p)=o(\sqrt n)$, the same limit holds for
$h_n(\widehat c_{1-\alpha})/a_p$.

\textit{Step 2. Power above the boundary.}
Fix $\mu\in\mathcal B_n(\beta,\varrho)$ and choose a set
$\mathcal S$ of size $k$ with $\Delta_j\ge\sqrt\varrho\,a_p$
for $j\in\mathcal S$. Under the strict inequality in
\eqref{eq:sparse-factor-power}, take
\[
 0<\eta<\min\bigl\{\tau\sqrt\kappa/2,\,
              (\sqrt\varrho+\tau\sqrt\kappa-\tau)/4\bigr\}.
\]
Choose $J=J(\mathcal S)$ as in \eqref{s4-eq:weak-subset-size}
and put $s_j=\operatorname{sign}(\mu_j-\mu_j^0)$ on $J$.
Put $x_0=(\tau\sqrt\kappa-\eta)a_p$. Since $0<x_0<a_p$ and $q_{J,s}(x_0)\le1$, \eqref{s4-eq:signed-transfer} gives
\begin{align}
 \Pp(N_{J,s}\le x_0)
 &\le 1-(1-e_n)q_{J,s}(x_0)\notag\\
 &\le \Pp\Bigl(\max_{j\in J}s_jZ_j^{R_n}\le x_0\Bigr)+e_n .
 \label{s4-eq:noise-signal-gain}
\end{align}
Taking the supremum over $|\mathcal S|=k$ and $s\in\{-1,1\}^{J(\mathcal S)}$
in \eqref{s4-eq:noise-signal-gain} gives $o(1)$ by
\eqref{s4-eq:reference-signal-lower} and $e_n=C_1\lambda_n^{1/(r+1)}\to0$.
On $\mathcal V_n\cap\{N_{J,s}>x_0\}$, choose $j\in J$ attaining the maximum.
By \eqref{s4-eq:signed-maxima},
$s_j\sqrt n\,\bar\epsilon_j/\sigma_j=\sqrt{\widetilde V_j}\,T_{j,n}^{\epsilon,s}$.
Since $v_n\to0$, we have $V_j\ge1-v_n>0$ on $\mathcal V_n$ for all large $n$.
Substituting into the Studentized statistic $U_{j,n}(\mu^0)$ of Lemma~\ref{s4-lem:inversion} gives
\begin{align}
 s_jU_{j,n}(\mu^0)
 &=\frac{\Delta_j+\sqrt{\widetilde V_j}\,T_{j,n}^{\epsilon,s}}{\sqrt{V_j}}
 \ge a_p\frac{\sqrt\varrho+\sqrt{1-v_n}(\tau\sqrt\kappa-\eta)}
                    {\sqrt{1+v_n}} .
 \label{s4-eq:student-signal-lower}
\end{align}
The coefficient of $a_p$ tends to $\sqrt\varrho+\tau\sqrt\kappa-\eta>\tau+3\eta$.
By \eqref{s4-eq:student-critical-leading} and \eqref{s4-eq:student-conversion},
the test therefore rejects on
$\mathcal V_n\cap\mathcal E_n\cap\{N_{J,s}>x_0\}$ for all large $n$. In particular,
\[
 \sup_{\mu\in\mathcal B_n(\beta,\varrho)}\Pp_\mu\{\varphi_{n,\alpha}(\mu^0)=0\}
 \le C\lambda_n^{1/2}
 +\sup_{|\mathcal S|=k}\sup_s\Pp(N_{J(\mathcal S),s}\le x_0)\to0 .
\]
Here the inner supremum on the right ranges over the signs in \eqref{s4-eq:reference-signal-lower}.
The same bound holds uniformly over error arrays when the supremum of
$\lambda_n+\omega_n/a_p+\gamma_n+\log(d_n+1)/\log p$ tends to zero,
with $r,\tau,\beta,\varrho$ fixed, by \eqref{s4-eq:dimension-consequences}
and Lemma~\ref{s4-lem:factor-reference}.

\textit{Step 3. Power below the boundary.}
For fixed $\alpha$, $J_{n,r}(u_n)\le C\lambda_n\to0$.
Hence the null rejection probability tends to $\alpha$ by
Theorem~\ref{thm:calibration}(i) and \eqref{s4-eq:size-before-optimization}.
Choose $\eta>0$ such that $\sqrt\varrho+\tau\sqrt\kappa<\tau-4\eta$.
Couple the null and alternative by using the same errors and
let $\mathcal S$ be a deterministic set of $k$ coordinates containing
all the nonzero shifts, with $\max_j\Delta_j\le\sqrt\varrho\,a_p$.
Put $y=(\tau\sqrt\kappa+\eta)a_p<a_p$. As in
\eqref{s4-eq:ref-full-bound}, Markov's inequality for the common
component and a union bound over $\mathcal S$ give
\[
 \Pp\Bigl(\max_{j\in\mathcal S}|Z_j^{R_n}|>y\Bigr)
 \le \frac{2\omega_n}{\eta a_p}
   +2k\bPhi\bigl((\sqrt\kappa+\eta/(2\tau))a_p\bigr)=o(1).
\]
Apply \eqref{s4-eq:signed-transfer} with $J=\mathcal S$ and
both constant choices of sign. The probability that the absolute
self-normalized noise maximum on $\mathcal S$ exceeds $y$ is at
most $2(1+e_n)$ times the preceding bound, uniformly in $\mathcal S$.
When this maximum is at most $y$ and $\mathcal V_n$ holds, the
absolute Studentized statistics on $\mathcal S$ are at most
\[
 a_p\frac{\sqrt\varrho+\sqrt{1+v_n}(\tau\sqrt\kappa+\eta)}
              {\sqrt{1-v_n}}<(\tau-2\eta)a_p
\]
for large $n$, by the triangle inequality applied to
$\sqrt n\,(\bar X_j-\mu_j^0)/\sigma_j$.
The absolute self-normalized statistics are no larger.
The same bound holds under the coupled null with the shifts set to zero.
By Step~1, $\widehat c_{1-\alpha}\ge(\tau-\eta)a_p$ with probability
tending to one. Centering leaves the critical value unchanged, and all
coordinates outside $\mathcal S$ coincide. The two decisions thus
agree with probability tending to one, uniformly over the support and
shifts. Since the null rejection probability converges to $\alpha$,
the same holds under these alternatives.

\textit{Step 4. Minimax lower bound for $3/4\le\beta<1$.}
Consider the equicorrelated Gaussian submodel
\[
 X_{ij}=\mu_j+\sqrt{1-\tau^2}\,G_i+\tau G_{ij},
\]
where all the normal variables are independent and standard. Suppose that the
common factors $G_1,\ldots,G_n$ are also observed. In this enlarged
experiment, the statistics
\[
 Z_j=\frac{1}{\tau\sqrt n}
 \sum_{i=1}^n\bigl(X_{ij}-\mu_j^0-\sqrt{1-\tau^2}\,G_i\bigr),
 \qquad j\le p,
\]
are sufficient for the shifts. They are independent normal variables
with unit variances and means $\sqrt n(\mu_j-\mu_j^0)/\tau$.

Put $b=\sqrt\varrho/\tau<1-\sqrt\kappa$. Mix uniformly over all
supports of size $k$, with shifts $\sqrt{2\varrho\log p/n}$ on the
support and zero elsewhere. Since $\sigma_j=1$, every such mean
belongs to $\mathcal B_n(\beta,\varrho)$. The shifted $Z_j$ have mean $ba_p$.
We use a truncated second-moment argument for this fixed support
size, as in Gaussian sparse detection~\cite{donohojin2004}.
In the likelihood ratio for each support, replace
each signal factor by
\[
 W_j=\exp(ba_p Z_j-b^2a_p^2/2)\,\1\{Z_j\le a_p\}.
\]
Write $L$ for the mixture likelihood ratio and $\widetilde L$ for
its truncated version. Under the null,
\[
 \E_0\widetilde L=\Phi((1-b)a_p)^k\to1,\qquad
 A=\E_0W_j^2=p^{2b^2}\Phi((1-2b)a_p),
\]
where $k\bPhi((1-b)a_p)\le p^{\kappa-(1-b)^2}\to0$.
Let $J$ be the size of the intersection of two independent uniform
supports. By independence of the $Z_j$,
\[
 \E_0\widetilde L^2
 =\E\bigl[A^J\{\E_0 W_1\}^{2(k-J)}\bigr]
 \le \E\bigl[\{1+(A-1)_+\}^J\bigr].
\]
For $0\le h\le k$, counting the $h$-subsets of the first support
also contained in the second gives
$\E\binom Jh=\binom kh^2/\binom ph\le\binom kh(k/p)^h$.
Expanding $\{1+(A-1)_+\}^J$ and taking expectations gives
\[
 \E_0\widetilde L^2
 \le \{1+(k/p)(A-1)_+\}^k
 \le \exp\{k^2(A-1)_+/p\}=1+o(1).
\]
For $b\le1/2$, the exponent of $p$ in $k^2A/p$ is bounded above
by $2\kappa-1+2b^2<0$, since $\kappa\le1/4$ and equality would
require both $\kappa=1/4$ and $b=1/2$. For $b>1/2$, it is at most
$2\kappa-1+2b^2-(2b-1)^2=2\{\kappa-(1-b)^2\}<0$.
Since $\widetilde L\le L$, we obtain
\[
 \E_0|L-1|\le1-\E_0\widetilde L+
 \bigl\{\E_0(\widetilde L-1)^2\bigr\}^{1/2}\to0.
\]
Any test $0\le\psi\le1$ of asymptotic level $\alpha$ in the original
experiment can be used in the enlarged experiment by ignoring the
additional observations.
Its average power in this submodel is
$\E_0(\psi L)\le\E_0\psi+\E_0|L-1|\le\alpha+o(1)$.
For each $n$, there is a support in the mixture for which the power
of $\psi$ is no greater than this average. Choosing such a support for
each $n$ gives the required sequence of means.

\textit{Step 5. Vanishing nominal levels.}
First suppose that $\log(1/\alpha_n)=O(\log p)$. Then
$u_n=O(a_p)$ and $J_{n,r}(u_n)\le C\lambda_n\to0$, so
Theorem~\ref{thm:calibration}(i) gives the desired relative size bound.

If $\log(1/\alpha_n)=o(\log p)$, fix $\eta$ as in Step~2.
For $\tau<1$, the map $g\mapsto\norm{Q_n^{1/2}g}_\infty$ has
Lipschitz constant $\sqrt{1-\tau^2}$ in the Euclidean norm.
Since $\omega_n=o(a_p)$, Gaussian concentration gives, for large $n$,
\[
 \Pp(\norm{Z^{Q_n}}_\infty>\eta a_p/2)
 \le \exp\{-\eta^2a_p^2/[32(1-\tau^2)]\}.
\]
For $\tau=1$ this probability is zero.
\par The residual component contributes at most $2p^{1-(1+\eta/(2\tau))^2}$ by
\eqref{s4-eq:ref-full-bound}. Since $\alpha_n=p^{-o(1)}$, we
obtain $q_n((\tau+\eta)a_p)=o(\alpha_n)$.
On $\mathcal E_n$, \eqref{s4-eq:power-bootstrap-event} therefore
gives $\widehat c_{1-\alpha_n}\le(\tau+\eta)a_p$ for all large $n$.
The power argument in Step~2 now applies unchanged.

If $\alpha_n\to0$ and
$\log(1/\alpha_n)/\log p\to a_*\in(0,\infty)$, \eqref{eq:sparse-critical-upper} gives
\[
 \frac{b_{p,\alpha_n}^2}{a_p^2}
 =1+\frac{\log(2/\alpha_n)}{\log p}\to1+a_*,
 \qquad \frac{h_n(b_{p,\alpha_n})}{a_p}
 =\frac{b_{p,\alpha_n}/a_p}{\sqrt{1-b_{p,\alpha_n}^2/n}}\to\sqrt{1+a_*}.
\]
If $\sqrt\varrho+\tau\sqrt\kappa>\sqrt{1+a_*}$, choose
$0<\eta<\min\{\tau\sqrt\kappa/2,
(\sqrt\varrho+\tau\sqrt\kappa-\sqrt{1+a_*})/4\}$.
The coefficient in \eqref{s4-eq:student-signal-lower} then exceeds
$h_n(b_{p,\alpha_n})/a_p$ for all large $n$. Since
$\widehat c_{1-\alpha_n}\le b_{p,\alpha_n}$ on every sample,
\eqref{s4-eq:power-variance-event} and \eqref{s4-eq:noise-signal-gain}
give power tending to one uniformly in $\mu\in\mathcal B_n(\beta,\varrho)$.
For $\tau=1$, $p\asymp n^D$ and $\alpha_n=n^{-a}$, we have $a_*=a/D$, giving
$\sqrt\varrho+\sqrt{1-\beta}>\sqrt{1+a/D}$.
\end{proof}

\section{Proofs for results on two-sample inference}
\label{app:two-sample-proofs}

\subsection{Jackknife covariance for two-sample \texorpdfstring{$U$}{U}-statistics}

The data event below controls the conditional covariance matrix
$\widehat R_{\boldsymbol n}$ of the multiplier vector in
\eqref{s5-eq:two-u-bootstrap} and yields the multiplier tail bound
\eqref{s5-eq:two-u-bootstrap-event} in Theorem~\ref{s5-prop:two-u}.

Write $Z_{1i}=X_i$, $Z_{2i}=Y_i$, $n=\min(n_1,n_2)$, and $G=A_{n,r}$. Put
\begin{equation}\label{s5-app-eq:projection-rates}
 a=B_n\sqrt{\ell_p/n},\qquad d_{n,r}=B_n^2(\ell_p/n)^{1-2/r},
\end{equation}
so that $d_{n,r}\ell_p=G^{2/r}$. For $\nu=1,2$, let $z_{\nu i}$ and
$A_{\nu i}$ be the vectors with coordinates
$z_{\nu i,j}=g_{\nu j}(Z_{\nu i})/\sigma_{\nu j}$ and
$A_{\nu i,j}=(q_{\nu i,j}-\theta_j)/\sigma_{\nu j}-z_{\nu i,j}$.
Use a bar for the average over $i=1,\ldots,n_\nu$, and put
\begin{equation}\label{s5-app-eq:score-error-size}
 e_\nu^2=\max_{j\le p}\frac1{n_\nu}\sum_i(A_{\nu i,j}-\bar A_{\nu j})^2.
\end{equation}

\begin{lemma}
\label{s5-lem:jackknife-event}
Assume \eqref{s5-ass:projection-balance} and
\eqref{s5-ass:projection-envelope}--\eqref{s5-ass:projection-correlation}.
Let $e_\nu$ be
as in \eqref{s5-app-eq:score-error-size}. Write $R_\nu=\E(z_{\nu1}z_{\nu1}^\top)$ and
$C_\nu^o=n_\nu^{-1}\sum_i(z_{\nu i}-\bar z_\nu)(z_{\nu i}-\bar z_\nu)^\top$.
Define
\begin{equation}
\label{s5-app-eq:jackknife-data-event}
 \mathcal E_{\boldsymbol n}(t)=
 \bigl\{\max_\nu\norm{C_\nu^o-R_\nu}_{\max}\le t^{2/r}d_{n,r}\bigr\}
 \cap\bigl\{\max_\nu e_\nu\le t^{1/r}a\bigr\}.
\end{equation}
There are $c,C,n_0$ depending only on $r,A,b_0,\rho_0,s_1,s_2$
such that, for $n\ge n_0$, $t\ge1$ and $tG\le c$,
$\Pp\{\mathcal E_{\boldsymbol n}(t)^c\}\le C/t$.
On $\mathcal E_{\boldsymbol n}(t)$,
\begin{gather}
 \min_{\nu,j}\widehat\sigma_{\nu j}^2>0,\qquad
 \min_j\widehat v_j>0,\qquad
 \norm{\widehat R_{\boldsymbol n}-R_{\boldsymbol n}}_{\max}\le Ct^{2/r}d_{n,r},
 \label{s5-app-eq:jackknife-correlation}\\
 \sup_{x\ge0}\biggl|\frac{\cstar(M_{\boldsymbol n}^{U,*}>x)}{q_{\boldsymbol n}(x)}-1\biggr|
 \le C(tG)^{2/r}.
 \label{s5-app-eq:jackknife-relative-event}
\end{gather}
\end{lemma}
\begin{proof}
Write $q=q_{\boldsymbol n}$ and fix $t\ge1$ with $tG\le c$.
We first bound the projection errors $e_\nu$ in
\eqref{s5-app-eq:score-error-size}.

Consider a separately symmetric $\R^p$-valued kernel $H$ of orders
$0\le k_\nu\le N_\nu$, $k_1+k_2>0$, for two independent samples.
The sample sizes are $N_\nu$, with i.i.d.\ observations in each sample.
Let $U_H$ denote the kernel average over all pairs of index sets
of the prescribed orders. Let $\mu_H=\E H$ and
put $b=\min_{\nu:k_\nu>0}\lfloor N_\nu/k_\nu\rfloor\ge1$.
For each $\nu$ with $k_\nu>0$, draw a uniform permutation $\pi_\nu$ of
the $N_\nu$ indices, independently across samples and of the data. For
$1\le l\le b$, let $H^{(l)}$ be the value of $H$ on the observations
in positions $(l-1)k_\nu+1,\ldots,lk_\nu$ of each permuted sample.
Each $k_\nu$-element subset occurs in these positions with probability
$\binom{N_\nu}{k_\nu}^{-1}$. By symmetry of $H$, averaging over the permutations given the
data gives $\E_\pi H^{(l)}=U_H$ for each $l$. For fixed permutations,
the $b$ blocks are disjoint, so $H^{(1)},\ldots,H^{(b)}$ are independent copies
of $H$. By Jensen's inequality and \eqref{s3-eq:mean-moment} with $s=r$,
\begin{align}
 \E\norm{U_H-\mu_H}_\infty^r
 &\le b^{-r}\E\biggl\|\sum_{l=1}^b(H^{(l)}-\mu_H)\biggr\|_\infty^r\notag\\
 &\le C_r b^{-r}\ell_p^{r/2}b^{r/2-1}
          \sum_{l=1}^b\E\norm{H^{(l)}-\mu_H}_\infty^r
 =C_r\ell_p^{r/2}b^{-r/2}\E\norm{H-\mu_H}_\infty^r.\label{s5-app-eq:block-r-moment}
\end{align}
If $H$ also depends on an independent variable $W$, the same bound
holds conditionally on $W$ with $\mu_H=\E(H\mid W)$.

Fix $\nu$ and evaluate $H_\nu=((h_j-\theta_j)/\sigma_{\nu j})_{j\le p}$
on the first $s_\mu$ observations of each sample $\mu$.
Since $\sigma_{\mu j}\le\varsigma_j\le b_0^{-1}\sigma_{\nu j}$ by
\eqref{s5-ass:projection-balance}, \eqref{s5-ass:kernel-growth} gives
\[
 \norm{H_\nu}_\infty^2\le A b_0^{-2}\biggl(1+
        \sum_{\mu=1}^2\sum_{l=1}^{s_\mu}\norm{z_{\mu l}}_\infty^2\biggr).
\]
Using $(\sum_{l=1}^m u_l)^{r/2}\le m^{r/2-1}\sum_{l=1}^m u_l^{r/2}$
for $u_l\ge0$, followed by \eqref{s5-ass:projection-envelope}, gives
\[
 \E\norm{H_\nu}_\infty^r\le
 C\biggl(1+\sum_{\mu=1}^2\sum_{l=1}^{s_\mu}\E\norm{z_{\mu l}}_\infty^r\biggr)
 \le C B_n^r.
\]
By exchangeability, it suffices to bound $\E\norm{A_{\nu1}}_\infty^r$.
Fix $Z_{\nu1}$. The conditional mean of $H_\nu$ is $z_{\nu1}$ by the
definition of $g_\nu$. The $j$th coordinate of the kernel average over
the other arguments is $(q_{\nu1,j}-\theta_j)/\sigma_{\nu j}$. The remaining
sample sizes and kernel orders are $N_\mu=n_\mu-\1_{\{\mu=\nu\}}$
and $k_\mu=s_\mu-\1_{\{\mu=\nu\}}$. For $k_\mu>0$,
$\lfloor N_\mu/k_\mu\rfloor\ge N_\mu/(2k_\mu)
\ge n/(4\max(s_1,s_2))$. Applying \eqref{s5-app-eq:block-r-moment}
conditionally on $Z_{\nu1}$ and then taking expectations yields
\begin{align*}
 \E\norm{A_{\nu1}}_\infty^r
 \le C(\ell_p/n)^{r/2}\E\norm{H_\nu-z_{\nu1}}_\infty^r \le 2^r C(\ell_p/n)^{r/2}\E\norm{H_\nu}_\infty^r\le C a^r,
\end{align*}
where the second inequality follows by applying Jensen's inequality conditionally to bound the moment of $z_{\nu1}$.
Since centering cannot increase the sum of squares in any coordinate,
Jensen's inequality gives
\[
 \E e_\nu^r\le\E\biggl(\frac1{n_\nu}\sum_i\norm{A_{\nu i}}_\infty^2\biggr)^{r/2}
 \le\frac1{n_\nu}\sum_i\E\norm{A_{\nu i}}_\infty^r\le C a^r.
\]
Summing $\Pp(e_\nu>t^{1/r}a)\le \E e_\nu^r/(t a^r)$ over $\nu=1,2$
gives, for $t\ge1$,
\begin{equation}\label{s5-app-eq:projection-error}
 \max_{\nu=1,2}\E e_\nu^r\le C a^r,\qquad
 \Pp\bigl(\max_{\nu=1,2}e_\nu>t^{1/r}a\bigr)\le C/t .
\end{equation}

By \eqref{s5-app-eq:projection-rates},
$t^{2/r}d_{n,r}=(tG)^{2/r}/\ell_p\le c^{2/r}$. Since $t,B_n\ge1$,
taking $c\le1$ gives $\ell_p\le n\le n_\nu$.
Each $z_{\nu i}$ is centered, $(R_\nu)_{jj}=1$, and
$\E\norm{z_{\nu i}}_\infty^r\le B_n^r$ by \eqref{s5-ass:projection-envelope}.
In \eqref{s3-eq:covariance-event} with $s=r$, the bound in sample $\nu$ is $t^{2/r}B_n^2(\ell_p/n_\nu)^{1-2/r}\le t^{2/r}d_{n,r}$. By the definition of $\mathcal E_{\boldsymbol n}(t)$ in \eqref{s5-app-eq:jackknife-data-event},
\begin{align*}
 \Pp\{\mathcal E_{\boldsymbol n}(t)^c\}
 &\le\sum_{\nu=1}^2\Pp\bigl(\norm{C_\nu^o-R_\nu}_{\max}>t^{2/r}d_{n,r}\bigr)
       +\Pp\bigl(\max_\nu e_\nu>t^{1/r}a\bigr)\le C/t
\end{align*}
by \eqref{s5-app-eq:projection-error}. We now bound the conditional correlation on $\mathcal E_{\boldsymbol n}(t)$.

Let $\widehat z_{\nu i,j}=\widehat g_{\nu i,j}/\sigma_{\nu j}$. Since
$\bar q_\nu=U_{\boldsymbol n}$, \eqref{s5-eq:two-u-studentizer} gives
\begin{equation}\label{s5-app-eq:two-exact-projection-identity}
 \widehat z_{\nu i,j}=z_{\nu i,j}-\bar z_{\nu j}
                      +A_{\nu i,j}-\bar A_{\nu j}.
\end{equation}
Set $u_{\nu i}=z_{\nu i}-\bar z_\nu$, $b_{\nu i}=A_{\nu i}-\bar A_\nu$ and
$\widehat F_\nu=n_\nu^{-1}\sum_i\widehat z_{\nu i}\widehat z_{\nu i}^\top$.
Expanding \eqref{s5-app-eq:two-exact-projection-identity} gives
\[
 (\widehat F_\nu-C_\nu^o)_{jk}
 =\frac1{n_\nu}\sum_i
 (u_{\nu i,j}b_{\nu i,k}+b_{\nu i,j}u_{\nu i,k}+b_{\nu i,j}b_{\nu i,k}).
\]
By Cauchy--Schwarz, the absolute value of the first average is at most
$\sqrt{(C_\nu^o)_{jj}}\,e_\nu$, the second at most
$e_\nu\sqrt{(C_\nu^o)_{kk}}$, and the third at most $e_\nu^2$.
Since $\max_j(C_\nu^o)_{jj}\le1+t^{2/r}d_{n,r}\le3/2$ for small $c$,
\[
 \norm{\widehat F_\nu-R_\nu}_{\max}
 \le t^{2/r}d_{n,r}+2\sqrt{3/2}\,t^{1/r}a+t^{2/r}a^2\le Ct^{2/r}d_{n,r}.
\]
The last inequality uses $t^{1/r}a/(t^{2/r}d_{n,r})
=(\ell_p/n)^{2/r-1/2}/(t^{1/r}B_n)\le1$ and
$a^2/d_{n,r}=(\ell_p/n)^{2/r}\le1$. Decreasing $c$ so that $Ct^{2/r}d_{n,r}\le1/2$
gives $(\widehat F_\nu)_{jj}\ge1/2$. Hence \eqref{s5-eq:two-u-studentizer} gives
\[
 \widehat\sigma_{\nu j}^2=
 \frac{n_\nu}{n_\nu-1}\sigma_{\nu j}^2(\widehat F_\nu)_{jj}>0,
 \qquad \widehat v_j^2=\sum_{\nu=1}^2 s_\nu^2\widehat\sigma_{\nu j}^2/n_\nu>0.
\]

Set $w_{\nu j}=s_\nu\sigma_{\nu j}/(\sqrt{n_\nu}v_j)$. Then
$\sum_\nu w_{\nu j}^2=1$ and
$(R_{\boldsymbol n})_{jk}=\sum_\nu w_{\nu j}w_{\nu k}(R_\nu)_{jk}$.
Given the data, let $\widehat C$ be the covariance of the vector
with $j$th coordinate $\widehat v_j T_{\boldsymbol n,j}^{U,*}/v_j$.
By independence of the normal multipliers in \eqref{s5-eq:two-u-bootstrap},
\begin{align*}
 \widehat C_{jk}
 &=\sum_{\nu=1}^2\frac{s_\nu^2\sum_i\widehat g_{\nu i,j}\widehat g_{\nu i,k}}
                         {n_\nu(n_\nu-1)v_jv_k}
 =\sum_{\nu=1}^2 w_{\nu j}w_{\nu k}\frac{n_\nu}{n_\nu-1}(\widehat F_\nu)_{jk},\\
 \widehat C_{jj}&=\widehat v_j^2/v_j^2,\qquad
 \widehat R_{\boldsymbol n}=\corr(\widehat C).
\end{align*}
Since $\sum_\nu |w_{\nu j}w_{\nu k}|\le1$ by Cauchy--Schwarz and
$|(R_\nu)_{jk}|\le1$, subtracting $(R_{\boldsymbol n})_{jk}$ gives
\[
 \norm{\widehat C-R_{\boldsymbol n}}_{\max}
 \le\frac{n}{n-1}\max_\nu\norm{\widehat F_\nu-R_\nu}_{\max}
     +\frac1{n-1}\le Ct^{2/r}d_{n,r}.
\]
Here $d_{n,r}\ge n^{-(1-2/r)}\ge n^{-1}$ by \eqref{s5-app-eq:projection-rates}.
For small enough $c$, \eqref{s3-eq:correlation-lipschitz} gives
$\Delta:=\norm{\widehat R_{\boldsymbol n}-R_{\boldsymbol n}}_{\max}
\le Ct^{2/r}d_{n,r}$, proving \eqref{s5-app-eq:jackknife-correlation}.
By \eqref{s5-eq:two-u-bootstrap}, conditional on the data,
$(T_{\boldsymbol n,j}^{U,*})_{j\le p}\sim N(0,\widehat R_{\boldsymbol n})$.
Now \eqref{s5-ass:projection-correlation} gives
$\max_{j<k}|(R_{\boldsymbol n})_{jk}|\le\rho_0$, and
$\Delta\ell_p\le C(tG)^{2/r}$ by \eqref{s5-app-eq:projection-rates}.
Take $C c^{2/r}\le c_{\rho_0}$ as required by Lemma~\ref{s3-lem:global-gaussian}.
Then \eqref{s3-eq:global-gaussian} gives, with $M^*=M_{\boldsymbol n}^{U,*}$,
\begin{equation}\label{eq:bf-u-error}
 D_n^*:=\sup_{x\ge0}\biggl|\frac{\cstar(M^*>x)}{q(x)}-1\biggr|
 \le C(tG)^{2/r}.
\end{equation}
\end{proof}

\subsection{Proof of Theorem~\ref{s5-prop:two-u}}
\label{s5-app:u-bootstrap}
\begin{proof}
Lemma~\ref{s5-lem:jackknife-event} gives
\eqref{s5-eq:two-u-bootstrap-event}. We retain the notation
$G=A_{n,r}$, $q=q_{\boldsymbol n}$ and $M^*=M_{\boldsymbol n}^{U,*}$
and use $D_n^*$ as defined in \eqref{eq:bf-u-error}.
Suppose $G\to0$. For
any $\varepsilon>0$, fix $t\ge\max(1,C/\varepsilon)$.
For all large $n$, $tG\le c$, and \eqref{eq:bf-u-error} fails with
probability at most $\varepsilon$. Thus
$D_n^*=O_{\Pp}(G^{2/r})$.

For the original statistic, we use the result for the absolute maximum
in Wu et al.~\cite[Theorem~4.2]{wu2026cramer}.
Their Section~4.1 assumes two independent samples, each i.i.d.,
and uses the same scores and Studentizer as
\eqref{s5-eq:two-u-studentizer}, since the averages of $q_{1i}$
and $q_{2k}$ both equal $U_{\boldsymbol n}$. To check their assumptions, put
$h_j'=(h_j-\theta_j)/\varsigma_j$ and $g_{\nu j}'=g_{\nu j}/\varsigma_j$.
By \eqref{s5-ass:projection-balance} and \eqref{s5-ass:projection-marginal},
\[
 b_0\le (\E|g_{\nu j}'|^2)^{1/2}=\sigma_{\nu j}/\varsigma_j\le1,
 \qquad \E|g_{\nu j}'|^r
 = (\sigma_{\nu j}/\varsigma_j)^r\E|g_{\nu j}/\sigma_{\nu j}|^r\le K.
\]
Dividing \eqref{s5-ass:kernel-growth} by $\varsigma_j^2$ and taking
expectations gives
\begin{align*}
 |h_j'|^2&\le A\biggl\{1+\sum_{\nu=1}^2
                   \sum_{i=1}^{s_\nu}|g_{\nu j}'(Z_{\nu i})|^2\biggr\},\\
 \E|h_j'|^2&\le A\biggl(1+\sum_{\nu=1}^2
                    s_\nu\sigma_{\nu j}^2/\varsigma_j^2\biggr)
                  \le A(1+s_1+s_2).
\end{align*}
Thus their Condition~(C.1) holds with $B_r=K^{1/r}$, $b=b_0$ and
$B=\{A(1+s_1+s_2)\}^{1/2}$. Their Condition~(C.2) holds with $c=A$
and $\tau_0=1$ since the two projection variances sum to one.
Positive coordinate scaling preserves both $R_{\boldsymbol n}$ and
$T_{\boldsymbol n,j}^{U}$. Thus \eqref{s5-ass:projection-correlation}
gives their Condition~(C.3) uniformly along the sequence of sample sizes.

To verify the threshold transformation in their equation~(A.85), put
$b_j=U_{\boldsymbol n,j}-\theta_j$ and
$\gamma_{\boldsymbol n}=\sum_{\nu=1}^2s_\nu^2/(n_\nu-1)$.
Since $n_\nu^{-1}\sum_iq_{\nu i,j}=U_{\boldsymbol n,j}$, the cross
term in the expansion of $(q_{\nu i,j}-U_{\boldsymbol n,j}+b_j)^2$
sums to zero. Consequently,
\begin{equation}\label{eq:bf-u-transform}
 Q_j:=\sum_{\nu=1}^2\frac{s_\nu^2}{n_\nu(n_\nu-1)}
                 \sum_i(q_{\nu i,j}-\theta_j)^2
     =\widehat v_j^2+\gamma_{\boldsymbol n}b_j^2 .
\end{equation}
Hence $|b_j|>x\widehat v_j$ is equivalent to
$|b_j|>x\sqrt{Q_j}/\sqrt{1+\gamma_{\boldsymbol n}x^2}$ for $x\ge0$.
The effective sample size in the proofs of their Lemmas~A.16 and~A.18 satisfies
$n/2\le m:=n_1n_2/(n_1+n_2)\le n$. Thus, for any fixed
$\kappa<\kappa'<\kappa_*(r,\rho_0)$, $p\le n^\kappa$ implies
$p\le m^{\kappa'}$ eventually, and
$u_n=o(n^{1/2-1/r})$ implies $u_n=o(m^{1/2-1/r})$.
With $\kappa_*(r,\rho_0)$ as in their equation~(2.3), we obtain
\begin{equation}\label{s5-app-eq:wu-gaussian-input}
 \varepsilon_n^U(u_n):=\sup_{0\le x\le u_n}
 \biggl|\frac{\Pp(M_{\boldsymbol n}^{U}>x)}{q(x)}-1\biggr|\to 0,
\end{equation}
for every fixed $0\le\kappa<\kappa_*(r,\rho_0)$, uniformly over
$p\le n^\kappa$, whenever $u_n=o(n^{1/2-1/r})$.

Since $\max_j |z_{\nu i,j}|^r\le\sum_j|z_{\nu i,j}|^r$ for
$z_{\nu i,j}=g_{\nu j}(Z_{\nu i})/\sigma_{\nu j}$,
\eqref{s5-ass:projection-marginal} permits the envelope
$B_{\rm eff}^r=\min(B_n^r,Kp)$. For the rest of this proof, use
$B_{\rm eff}$ in place of $B_n$ in \eqref{eq:sharp-rate},
\eqref{s5-app-eq:projection-rates} and the event
$\mathcal E_{\boldsymbol n}(t)$ in \eqref{s5-app-eq:jackknife-data-event}.
Write $G_{\rm eff}$ for the resulting value of $G=A_{n,r}$. For
$p\le n^\kappa$ and $s=(r-2)/2$,
\[
 G_{\rm eff}
 \le C n^{\kappa-s}\log^{r-1}(en)\to0,
 \qquad
 \frac{\kappa_*(r,\rho_0)}s
 =\frac{2\varkappa_{\rho_0}}{r+1+2\varkappa_{\rho_0}}<1 .
\]
Apply \eqref{eq:bf-u-error} with this envelope. Since
$1-\varepsilon_n^U(u_n)\ge1/2$ for all large $n$,
\eqref{s5-app-eq:wu-gaussian-input} gives
\[
 \sup_{0\le x\le u_n}
 \biggl|\frac{\cstar(M^*>x)}{\Pp(M_{\boldsymbol n}^U>x)}-1\biggr|
 \le\frac{D_n^*+\varepsilon_n^U(u_n)}{1-\varepsilon_n^U(u_n)}
 =o_{\Pp}(1),
\]
which proves \eqref{s5-eq:two-u-direct}.

For the test, let $\alpha=\alpha_n$, $u=\sqrt{2\log(4p/\alpha)}$
and $b=G_{\rm eff}/\alpha\to0$. Since $B_{\rm eff}\ge1$, we have
$G_{\rm eff}\ge n^{-(r-2)/2}$, so $u=O(\sqrt{\log(en)})$
in the stated dimension range. Take $t=b^{-1/2}/\alpha$.
Then $t G_{\rm eff}=b^{1/2}$ and $(t\alpha)^{-1}=b^{1/2}$.
By \eqref{s5-app-eq:wu-gaussian-input} and \eqref{eq:bf-u-error},
Proposition~\ref{prop:quantile-transfer} applies with
$M=M_{\boldsymbol n}^U\wedge2u$, $e=\varepsilon_n^U(u)$,
$d=Cb^{1/r}$ and $\zeta=C/t$. Indeed, $q(u)\le\alpha/2$ and
the multiplier coordinates are conditionally standard normal on
$\mathcal E_{\boldsymbol n}(t)$. Outside this event, their conditional variances are
at most one, so the conditional quantile is below $u$ on every
sample. Truncation at $2u$ therefore preserves the rejection event.
Since $d\to0$ and $\alpha\le\bar\alpha<1$, both inequalities in
\eqref{eq:quantile-localization} hold for all large $n$.
The relative size error is at most
$(e+d)/(1-d)+Cb^{1/2}\to0$.
\end{proof}

\subsection{Two-block covariance estimation for Welch statistics}

In the proof of Proposition~\ref{ex:s5-welch}, we use the following covariance estimate to control the multiplier statistic in \eqref{eq:s5-welch-bootstrap}. We also use the bound on the diagonal entries to prove the power bound \eqref{eq:s5-welch-finite-power}.
Let $I_1,I_2$ partition $\{1,\ldots,N\}$, with $n_a=|I_a|\ge2$.
For independent centered vectors $A_l\in\R^p$, write
$\bar A_a=n_a^{-1}\sum_{l\in I_a}A_l$ and
$R=N^{-1}\sum_{l=1}^N\E(A_lA_l^\top)$.

\begin{lemma}\label{lem:s5-two-block-covariance}
Suppose $R_{jj}=1$ for $1\le j\le p$, and put
\begin{equation}\label{eq:s5-block-estimator}
 \widehat C=\frac1N\sum_{a=1}^2\frac{n_a}{n_a-1}
 \sum_{l\in I_a}(A_l-\bar A_a)(A_l-\bar A_a)^\top.
\end{equation}
Then $\E\widehat C=R$. Write $C_0=N^{-1}\sum_{l=1}^NA_lA_l^\top$ for the
uncentered estimator. Fix $2<r\le3$. If $\ell_p\le N$ and
$n_a^{-1}\sum_{l\in I_a}\E\norm{A_l}_\infty^r\le B^r$ for $a=1,2$, then
\begin{equation}\label{eq:s5-centering-moment}
 \E\norm{\widehat C-C_0}_{\max}\le C_rB^2\ell_p/N
\end{equation}
and
\begin{equation}\label{eq:s5-two-block-covariance-moment}
 \E\norm{\widehat C-R}_{\max}^{r/2}
 \le C_r\bigl\{B^2(\ell_p/N)^{1-2/r}\bigr\}^{r/2}.
\end{equation}
The diagonal bound requires neither $\ell_p\le N$ nor a bound on
the maximal $r$th moment. For each $j$ satisfying
$\max_l\E|A_{lj}|^r\le K$, we have
\begin{equation}\label{eq:s5-two-block-diagonal-moment}
 \E|\widehat C_{jj}-1|^{r/2}\le C_rK N^{-(r-2)/2}.
\end{equation}
\end{lemma}

\begin{proof}
For $a=1,2$, set $C_a=N^{-1}\sum_{l\in I_a}A_lA_l^\top$,
$R_a=\E C_a$, $B_a=(n_a/N)\bar A_a\bar A_a^\top$, and
$\kappa_a=n_a/(n_a-1)$. Expanding \eqref{eq:s5-block-estimator}
gives $\widehat C=\sum_{a=1}^2\kappa_a(C_a-B_a)$. Since
$\E(A_l A_h^\top)=0$ for $l\ne h$, we have
\[
 \E B_a=\frac1{Nn_a}\sum_{l\in I_a}\E(A_lA_l^\top)=\frac{R_a}{n_a},
 \qquad \E\widehat C=\sum_{a=1}^2\kappa_a(1-1/n_a)R_a=R.
\]
Subtracting the expectation gives
\begin{equation}\label{eq:s5-two-block-centered-decomposition}
 \widehat C-R=\sum_{a=1}^2\kappa_a\bigl\{(C_a-R_a)-(B_a-\E B_a)\bigr\}.
\end{equation}
Put $q=r/2$. View $A_lA_l^\top$ as a vector of $p^2$ entries.
Since $\norm{A_lA_l^\top}_{\max}=\norm{A_l}_\infty^2$ and
$\log(ep^2)\le2\ell_p$, \eqref{s3-eq:finite-q} gives
\begin{equation}\label{eq:s5-block-product-bound}
 \E\norm{C_a-R_a}_{\max}^q
 \le \frac{C_r\ell_p^{q-1}}{N^q}\sum_{l\in I_a}\E\norm{A_l}_\infty^{2q}
 \le \frac{C_r n_a B^r\ell_p^{q-1}}{N^q}.
\end{equation}
Applying \eqref{s3-eq:mean-moment} to the $n_a$ rows in $I_a$ gives
\begin{align*}
 \E\norm{B_a}_{\max}^q
 &=\frac{1}{(Nn_a)^q}\E\biggl\|\sum_{l\in I_a}A_l\biggr\|_\infty^r\\
 &\le\frac{C_r\ell_p^q n_a^{q-1}}{(Nn_a)^q}
       \sum_{l\in I_a}\E\norm{A_l}_\infty^r
 \le\frac{C_r B^r\ell_p^q}{N^q}.
\end{align*}
Also, $\E\norm{C_a}_{\max}\le n_aB^2/N$ by Jensen's inequality.
Since $\kappa_a-1=1/(n_a-1)$ and $\kappa_a\le2$,
\[
 \E\norm{\widehat C-C_0}_{\max}
 \le\sum_{a=1}^2\biggl\{\frac{\E\norm{C_a}_{\max}}{n_a-1}
              +2\bigl(\E\norm{B_a}_{\max}^q\bigr)^{1/q}\biggr\}
 \le C_r B^2\ell_p/N.
\]
This proves \eqref{eq:s5-centering-moment}.
Jensen's inequality bounds $\E\norm{B_a-\E B_a}_{\max}^q$ by
$2^q\E\norm{B_a}_{\max}^q$. Substituting this bound and
\eqref{eq:s5-block-product-bound} into \eqref{eq:s5-two-block-centered-decomposition},
and using $\kappa_a\le2$ and $n_1+n_2=N$, gives
\[
 \E\norm{\widehat C-R}_{\max}^q
 \le C_r B^r\frac{N\ell_p^{q-1}+\ell_p^q}{N^q}
 \le C_r B^r(\ell_p/N)^{q-1}.
\]
The last inequality uses $\ell_p\le N$, proving
\eqref{eq:s5-two-block-covariance-moment}. Apply
\eqref{eq:s5-two-block-covariance-moment} to the observations
$A_{lj}$ with $p=1$, $\ell_1=1$, and $B^r=K$.
The estimator in \eqref{eq:s5-block-estimator} then equals
$\widehat C_{jj}$ and $R_{jj}=1$, proving \eqref{eq:s5-two-block-diagonal-moment}.
\end{proof}

\subsection{Proof of Proposition~\ref{ex:s5-welch}}
\begin{proof}
\textit{(i) Gaussian approximation.}
Let $\theta=\mu_1-\mu_2$ and use $Q_R$ from \eqref{eq:absolute-gaussian-tail}.
To prove \eqref{eq:s5-welch-gaussian}, take $N$ sufficiently large and
$u\ge0$ with $D_{N,r}\le c$ and $H_{N,r}(u)\le c$.
Write $H=1+u$, $L=L_{N,p}$, $s=(r-2)/2$, and
$\bar\epsilon_j^{(a)}=n_a^{-1}\sum_{i=1}^{n_a}\epsilon_{ij}^{(a)}$. Put
\begin{equation}\label{eq:s5-welch-raw-ratios}
 V_{0j}=\sum_{a=1}^2\frac1{n_a^2}\sum_{i=1}^{n_a}(\epsilon_{ij}^{(a)})^2,
 \qquad S_j^\pm=\frac{\bar\epsilon_j^{(1)}\pm\bar\epsilon_j^{(2)}}{\sqrt{V_{0j}}},
 \qquad M_0=\max_j|S_j^-|.
\end{equation}
In \eqref{eq:s5-t-standardized-array}, the factor $\sqrt N/v_j$ cancels
from the self-normalized sum of column $j$, giving $S_j^-$. Write
$I_1,I_2$ for the two blocks of rows. Reversing the signs in $I_2$
gives $S_j^+$. This sign change preserves the outer product of each row
and the absolute value of each coordinate, so both arrays have
aggregate covariance $R$ and satisfy \eqref{ass:marginal},
\eqref{ass:envelope} and \eqref{ass:absgap} with the same constants.
Take $w=\sqrt{8(H^2+L)}$ and put
\begin{equation}\label{eq:s5-welch-raw-event}
 \mathcal F=\bigl\{\max_j|S_j^-|\le w\bigr\}\cap
            \bigl\{\max_j|S_j^+|\le w\bigr\}.
\end{equation}
Since $L^{r/2}/N^s\le D_{N,r}$ by the definition in
Section~\ref{sec:gaussian}, we have
\[
 H_{N,r}(w)=\frac{(1+w)^r}{N^s}
 \le C_r\frac{H^r+L^{r/2}}{N^s}
 \le C_r\bigl\{H_{N,r}(u)+D_{N,r}\bigr\}.
\]
Choose $c$ small enough that Theorem~\ref{thm:gaussian} applies with
upper endpoint $w$. Since $D_{N,r}\le1$, \eqref{eq:mainbound}
gives
\begin{equation}\label{eq:s5-welch-raw-relative}
 \max_{\sigma\in\{+,-\}}\sup_{0\le y\le w}
 \biggl|\frac{\Pp(\max_j|S_j^\sigma|>y)}{Q_R(y)}-1\biggr|
 \le e_N^{\rm raw},\quad
 e_N^{\rm raw}=C\bigl\{D_{N,r}^{1/(r+1)}+H_{N,r}(u)+N^{-2}\bigr\}.
\end{equation}
In particular, $\Pp(\mathcal F^c)\le2(1+e_N^{\rm raw})Q_R(w)$.
By the union bound, $Q_R(w)\le2p e^{-w^2/2}$, and by
\eqref{eq:hazard-shift}, $Q_R(u)\ge2\bPhi(u)\ge c H^{-1}e^{-u^2/2}$.
Substituting $w^2=8(H^2+L)$ gives
\begin{equation}\label{eq:s5-studentization-exception}
 \frac{\Pp(\mathcal F^c)}{Q_R(u)}
 \le CpH e^{(u^2-w^2)/2}
 =C p e^{-4L}H e^{u^2/2-4H^2}\le CN^{-4},
\end{equation}
where $L=\log(eNp)$ and $H=1+u$.

Let $m=\min(n_1,n_2)\ge\lambda_0N$, and set
$V_{c,aj}=n_a^{-2}\sum_i(\epsilon_{ij}^{(a)}-\bar\epsilon_j^{(a)})^2$
and $V_{cj}=V_{c,1j}+V_{c,2j}$. Expanding the squares,
using \eqref{eq:s5-welch-raw-ratios}, and then applying
\eqref{eq:s5-welch-raw-event}, we obtain on $\mathcal F$
\begin{align*}
 0\le V_{0j}-V_{cj}
 &=\sum_{a=1}^2\frac{(\bar\epsilon_j^{(a)})^2}{n_a}
 \le \frac{(\bar\epsilon_j^{(1)})^2+(\bar\epsilon_j^{(2)})^2}{m}\\
 &=\frac{V_{0j}}{2m}\bigl\{(S_j^-)^2+(S_j^+)^2\bigr\}
 \le \frac{w^2}{m}V_{0j}.
\end{align*}
By \eqref{eq:s5-welch-statistic},
$\widehat v_j^2=\sum_a\{n_a/(n_a-1)\}V_{c,aj}$.
Set $\delta_N=w^2/m$ and $\kappa_N=m/(m-1)$. Since
$1\le n_a/(n_a-1)\le\kappa_N$, for every $j$ on $\mathcal F$,
\begin{equation}\label{eq:s5-welch-raw-sandwich}
 (1-\delta_N)V_{0j}\le V_{cj}\le\widehat v_j^2
 \le\kappa_N V_{cj}\le\kappa_N V_{0j}.
\end{equation}

Put $V_N(u)=H^2(H^2+L)/N$. Since $H^r/N^s\le c$ and
$L^{r/2}/N^s\le c$, we have $H\le\sqrt N$ and $L\le N$. Hence
\[
 \frac{H^4}{N}=\frac{H^r}{N^s}\biggl(\frac H{\sqrt N}\biggr)^{4-r}
 \le H_{N,r}(u),\qquad
 \frac{L^2}{N}=\frac{L^{r/2}}{N^s}\biggl(\frac LN\biggr)^{(4-r)/2}
 \le D_{N,r}.
\]
Using $2H^2L\le H^4+L^2$ yields
\begin{equation}\label{eq:s5-studentization-displacement}
 V_N(u)\le\frac{3H^4+L^2}{2N}
 \le C\bigl\{H_{N,r}(u)+D_{N,r}\bigr\}.
\end{equation}
Thus $\delta_N\le8V_N(u)/\lambda_0\le1/2$ upon decreasing $c$.
For $0\le x\le u$, write $x_-=x\sqrt{1-\delta_N}$ and
$x_+=x\sqrt{\kappa_N}$. The numerators of $S_j^-$ and
$T_{\boldsymbol n,j}^{U}$ have the same absolute value, $|\bar\epsilon_j^{(1)}-\bar\epsilon_j^{(2)}|$.
Comparing their denominators by \eqref{eq:s5-welch-raw-sandwich} gives,
on $\mathcal F$,
\[
 \{M_0>x_+\}\subseteq\{M_{\boldsymbol n}^{U}>x\}\subseteq\{M_0>x_-\}.
\]
Consequently,
\begin{equation}\label{eq:s5-welch-tail-sandwich}
 \Pp(M_0>x_+)-\Pp(\mathcal F^c)\le\Pp\{M_{\boldsymbol n}^{U}>x\}
 \le\Pp(M_0>x_-)+\Pp(\mathcal F^c).
\end{equation}
Since $\kappa_N-1=1/(m-1)$ and $m\ge\lambda_0N$,
\[
 x_+-x_-\le x\bigl\{(\kappa_N-1)+\delta_N\bigr\}
 \le C_{\lambda_0}x w^2/N.
\]
Apply \eqref{eq:hazard-integral} to $(Z^R,-Z^R)$, whose maximum
has tail $Q_R$. Since $0\le x_-\le x\le x_+\le2u$,
\[
 0\le\log\frac{Q_R(x_-)}{Q_R(x_+)}
 \le\int_{x_-}^{x_+}\frac{\phi(z)}{\bPhi(z)}\,dz
 \le CH(x_+-x_-)\le C_{\lambda_0}V_N(u).
\]
Exponentiating and using \eqref{eq:s5-studentization-displacement} gives
$|Q_R(x_\pm)/Q_R(x)-1|\le C V_N(u)$. Finally, $x_+\le2u\le w$.
Divide \eqref{eq:s5-welch-tail-sandwich} by $Q_R(x)$, apply
\eqref{eq:s5-welch-raw-relative} at $x_\pm$, and use
\eqref{eq:s5-studentization-exception} with $Q_R(x)\ge Q_R(u)$. We obtain
\[
 (1-e_N^{\rm raw})\bigl(1-CV_N(u)\bigr)-CN^{-4}
 \le\frac{\Pp\{M_{\boldsymbol n}^{U}>x\}}{Q_R(x)}
 \le(1+e_N^{\rm raw})\bigl(1+CV_N(u)\bigr)+CN^{-4}.
\]
Substituting $e_N^{\rm raw}$ from \eqref{eq:s5-welch-raw-relative} and $V_N(u)$
from \eqref{eq:s5-studentization-displacement} proves
\eqref{eq:s5-welch-gaussian} uniformly for $0\le x\le u$.

\smallskip\noindent
\textit{(ii) Estimation of the Gaussian tail.}
Put $D_j^*=V_{1j}^*-V_{2j}^*$ in \eqref{eq:s5-welch-bootstrap}
and let $\widehat C$ be the matrix in \eqref{eq:s5-block-estimator}
for the rows in \eqref{eq:s5-t-standardized-array}.
Independence of the standard normal multipliers gives
\begin{align}
 \operatorname{Cov}^*\bigl(D_j^*/v_j,D_k^*/v_k\bigr)
 &=\sum_{a=1}^2\frac{\sum_{i=1}^{n_a}
    (X_{ij}^{(a)}-\bar X_j^{(a)})(X_{ik}^{(a)}-\bar X_k^{(a)})}
     {n_a(n_a-1)v_jv_k}=\widehat C_{jk},\notag\\
  \widehat C_{jj}&=\widehat v_j^2/v_j^2 .
 \label{eq:bf-welch-cov}
\end{align}
Here $\operatorname{Cov}^*$ denotes conditional covariance given the observations.
Consequently, when $\min_j\widehat C_{jj}>0$,
$(D_j^*/\widehat v_j)_{j\le p}$ has conditional law
$N(0,\corr(\widehat C))$.

To apply Lemma~\ref{lem:s5-two-block-covariance}, put
\[
 C_0=\frac1N\sum_{l=1}^N A_lA_l^\top,\qquad
 B^r=\max_{a=1,2}\frac1{n_a}\sum_{l\in I_a}\E\norm{A_l}_\infty^r.
\]
When $\min(n_1,n_2)\ge\lambda_0N$, \eqref{ass:envelope} gives
$B^r\le B_N^r/\lambda_0$. For arbitrary $n_1,n_2\ge2$, the separate
moment bounds give $B^r\le B_N^r$. In either case, $S_{N,r}\to0$
implies $\ell_p=o(N^{a_r})$, where $a_r=1-2/r$.
Let $\bar A=N^{-1}\sum_l A_l$ and $\check C=C_0-\bar A\bar A^\top$.
By \eqref{eq:s5-centering-moment}, \eqref{s3-eq:mean-moment}
and Markov's inequality,
\[
 \ell_p\norm{\widehat C-\check C}_{\max}
 =O_{\Pp}(B_N^2\ell_p^2/N)=o_{\Pp}(S_{N,r}),
\]
since $\ell_p/(N^{1-a_r}z_p^{a_r})\to0$ for $a_r\le1/3$.
By \eqref{s3-eq:raw-covariance-moment}, $\norm{C_0-R}_{\max}=o_{\Pp}(1)$.
Hence $\widehat C$ and $\check C$ lie in the neighborhood of $R$ used in
Subsection~\ref{app:sharp} with probability tending to one.
By the Lipschitz bound in Step~1 of the proof there,
\[
 \sup_{x\ge0}\bigl|\log Q_{\corr(\widehat C)}(x)
              -\log Q_{\corr(\check C)}(x)\bigr|
 \le C\ell_p\norm{\widehat C-\check C}_{\max}
\]
on this event. For the independent rows $A_l$, the sample
covariance in Theorem~\ref{thm:bootstrap} is $\check C$.
As in Section~\ref{sec:bootstrap}, set $\check R=\corr(\check C)$
if all diagonal entries of $\check C$ are positive and $\check R=I_p$ otherwise.
Thus \eqref{eq:bootstrapglobal} and \eqref{eq:bf-multiplier-law} give
$\sup_{x\ge0}|Q_{\check R}(x)/Q_R(x)-1|=O_{\Pp}(S_{N,r})$.
Exponentiating the log tail bound and using \eqref{eq:bf-welch-cov}
proves \eqref{eq:s5-welch-bootstrap-gaussian}.

\smallskip\noindent
\textit{(iii) Direct bootstrap approximation.}
As in part~\textup{(i)}, assume that $\min(n_1,n_2)\ge\lambda_0N$
and that \eqref{ass:marginal}, \eqref{ass:envelope} and
\eqref{ass:absgap} hold. Take $u=u_N=o(N^{1/2-1/r})$.
If $D_{N,r}\to0$, then
$S_{N,r}\le A_{N,r}^{2/r}\le D_{N,r}^{1/(r+1)}$ eventually,
since $z_p\le\ell_p$. Dividing the two ratios in
\eqref{eq:s5-welch-bootstrap-gaussian} and \eqref{eq:s5-welch-gaussian}
gives \eqref{eq:s5-welch-direct}.
If $S_{N,r}\to0$ in place of $D_{N,r}\to0$, then
$L=o(N^{1-2/r})$ and $w=o(N^{1/2-1/r})$.
Thus $I_{N,r}(w)=N^{1-r/2}\{\log(eN)+w^2\}^{r/2}\to0$.
By \eqref{eq:cc-rate}, the left-hand side of \eqref{eq:s5-welch-raw-relative}
is now bounded by $C\omega(I_{N,r}(w))=o(1)$. The bound in
\eqref{eq:s5-studentization-exception} still holds.
Since $V_N(u)=O(w^4/N)=o(1)$ for $r\le3$, applying
\eqref{eq:s5-welch-tail-sandwich} as above gives a relative Gaussian
approximation error of order $o(1)$. Combining this bound with
\eqref{eq:s5-welch-bootstrap-gaussian} proves the last assertion.
\end{proof}

\subsection{Proof of Proposition~\ref{thm:s5-welch-inference}}
\begin{proof}
By \eqref{eq:bf-welch-cov}, conditional on the data, the signed
multiplier coordinates in \eqref{eq:s5-welch-bootstrap} are standard
normal when $\widehat v_j>0$ and zero otherwise. A union bound gives
\begin{equation}\label{eq:bf-welch-critical}
 \cstar(M_{\boldsymbol n}^{U,*}>x)\le2p e^{-x^2/2}\quad(x\ge0),\qquad
 \widehat c^{U}_{1-\alpha}\le b_{p,\alpha}=\sqrt{2\log(2p/\alpha)} .
\end{equation}
Under $H_0$, we apply the argument of Subsection~\ref{app:joint}
to the rows in \eqref{eq:s5-t-standardized-array}, using
\eqref{eq:bf-welch-cov} for the two separately centered samples.
This gives \eqref{eq:s5-welch-relative-size} in both cases of
\eqref{eq:s5-welch-level-conditions}.

For power, choose a deterministic $j$ attaining $\max_k\Delta_k$,
where $\Delta_j=|\theta_j-\theta_j^0|/v_j$. Put
$Z_j=(\bar\epsilon_j^{(1)}-\bar\epsilon_j^{(2)})/v_j$.
Independence and the definition of $v_j$ give $\E Z_j=0$, $\E Z_j^2=1$.
For $a,\delta>0$, define
\[
 \mathcal P_j=\{|Z_j|\le a\}\cap
               \{\widehat v_j^2/v_j^2\le1+\delta\}.
\]
By Chebyshev's inequality and \eqref{eq:s5-two-block-diagonal-moment}
applied to column $j$ of \eqref{eq:s5-t-standardized-array},
\begin{align*}
 \Pp(\mathcal P_j^c)
 &\le a^{-2}+\delta^{-r/2}\E|\widehat C_{jj}-1|^{r/2}\\
 &\le a^{-2}+C_rK N^{-(r-2)/2}\delta^{-r/2}.
\end{align*}
On $\mathcal P_j$, \eqref{eq:s5-welch-finite-power-condition} implies
\begin{align*}
 \big|\bar X_j^{(1)}-\bar X_j^{(2)}-\theta_j^0\big|
 &\ge v_j(\Delta_j-|Z_j|)>v_j\sqrt{1+\delta}\,b_{p,\alpha}\\
 &\ge \widehat v_j b_{p,\alpha}
 \ge\widehat v_j\widehat c^{U}_{1-\alpha}.
\end{align*}
Hence $\mathcal P_j\subseteq\{\varphi^{U}_{\boldsymbol n,\alpha}=1\}$, proving
\eqref{eq:s5-welch-finite-power}. For \eqref{eq:s5-welch-consistency}, put $b=b_{p,\alpha_N}$, $a=\eta b/4$ and fix $\delta>0$ with
$\sqrt{1+\delta}<1+\eta/2$. Then
$a+\sqrt{1+\delta}\,b<(1+\eta)b\le\max_j\Delta_j$, while
$a^{-2}=16/(\eta^2 b^2)\to0$ and
$N^{-(r-2)/2}\delta^{-r/2}\to0$. If $p,\alpha$ are fixed and
$D_N:=\max_j\Delta_j\to\infty$, take $a=D_N/2$ and $\delta=1$
in \eqref{eq:s5-welch-finite-power}. The error is then at most
$4/D_N^2+C_rK N^{-(r-2)/2}\to0$.
\end{proof}

\end{appendix}

\ifcsname lx@add@author\endcsname
\def\bauthor#1{\textsc{#1}}
\def\batitle#1{#1}
\def\bjtitle#1{\textit{#1}}
\def\bbtitle#1{\textit{#1}}
\def\bctitle#1{#1}
\def\bsertitle#1{\textit{#1}}
\def\bfpage#1{#1}
\def\blpage#1{#1}
\def\bvolume#1{\textbf{#1}}
\def\bdoi#1{\url{https://doi.org/#1}}
\fi

\end{document}